\documentclass[aps,physrev,reprint,groupedaddress,amsmath,amssymb,longbibliography]{revtex4-2}

\usepackage{amsthm}
\usepackage{bm}
\usepackage{booktabs}
\usepackage{graphicx}
\usepackage[hidelinks]{hyperref}

\newtheorem{theorem}{Theorem}
\newtheorem{proposition}{Proposition}
\newtheorem{corollary}{Corollary}
\newtheorem{counterexample}{Counterexample}
\DeclareMathOperator{\Tr}{tr}
\DeclareMathOperator{\supp}{supp}
\DeclareMathOperator{\TV}{TV}

\newcommand{\dd}{\mathrm{d}}
\newcommand{\ii}{\mathrm{i}}
\newcommand{\ee}{\mathrm{e}}
\newcommand{\Id}{\mathbb{I}}
\newcommand{\expect}{\mathbb{E}}
\newcommand{\ket}[1]{\lvert #1\rangle}
\newcommand{\bra}[1]{\langle #1\rvert}
\newcommand{\op}[1]{\ket{#1}\!\bra{#1}}
\newcommand{\norm}[1]{\lVert #1\rVert}
\newcommand{\abs}[1]{\lvert #1\rvert}

\newcommand{\dmin}{d_{\min}}

\begin{document}

\title{Hidden Memory in Continuous-Time Quantum Processes}

\author{He Wang}
\email{dr\_hewang19@163.com}

\begin{abstract}
How much memory does a continuous-time quantum process require, and how much of it can an experiment certify? We use a system reset to isolate the persistent register of a simulator and bound its dimension from the resulting past--future statistics. A stationary sinusoidal field requires infinite exact memory with freely timed interventions, yet its complete full-period grid statistics agree with identity propagation. For any stationary classical Gaussian field with a
finite spectral measure of positive mass, exact simulation of qubit dephasing requires infinite-dimensional memory on every positive time window. Three freely timed interventions suffice to witness this obstruction. A two-state telegraph field nevertheless reproduces the full power spectrum of an Ornstein--Uhlenbeck (OU) field. The same reset reveals a distinction between generating a process and predicting its future. The telegraph and OU fields have identical
lossless prediction costs on short Ramsey tables despite their different memory requirements. For finite cut rank $D_c>1$, the worst cost of predicting classical records grows as
$\frac{D_c-1}{2}\log_2(1/\eta)$ at small information loss $\eta$, for both classical and quantum encoders. At operational error $\varepsilon$, the sinusoidal and OU processes admit matching dimension bounds of order $\log(1/\varepsilon)/\log\log(1/\varepsilon)$ on fixed windows.
A Jaynes--Cummings mode obeys the same law. Successive coupling to independent modes attains the general vacuum bounds for both storage and prediction. The experimental cost depends on what the interventions can read. For smooth periodic pulses, three interventions access pair correlations. A fourth combines interference between past paths with a future test of the resulting memory states. This reduces the optimal log sample size for excluding dimension $d_0$ from order $d_0^2\log d_0$ to $d_0\log d_0$. Near the timing threshold, the accessible pulse-edge phase governs the sample cost. These results distinguish memory hidden by temporal sampling from memory
that is accessible but costly to predict, simulate or certify.
\end{abstract}

\maketitle

\section{Introduction}
\label{sec:introduction}

A qubit in a sinusoidal dephasing field accumulates zero net phase
over each full period, regardless of the field's initial phase.
Experiments at the period boundaries therefore see identity
propagation, even when their settings depend on earlier outcomes.
An intervention within a period can reveal information about
the initial phase, which continues to affect later periods. How much simulation memory
can remain hidden when the complete statistics on a time grid are
known?

Temporal access matters even when two processes have the same
uncontrolled endpoint channel: they can yield different optimal
transmission errors \cite{access}. Here we ask what the access
restriction costs in memory dimension, using the complete joint
instrument statistics on a grid as the restricted record. Quantum
combs and process tensors organize such multitime statistics
\cite{gutoski,chiribella08,chiribella09,pollock18,milz}. They provide
operational characterizations of Markovianity and Markov order
\cite{pollockmarkov,tarantoorder,tarantostruct}, and tools for process
characterization and control \cite{white20,white22}. A continuous
process tensor (cPT) describes the same process under both grid and
freely timed instruments \cite{wassner,fuksa}. The target remains
fixed as we vary the timing interface.

Quantum causal models relate the statistics of local interventions
to the causal structure of a process \cite{costashrapnel,allenetal}.
Process-matrix methods for causal discovery can detect dependencies
mediated by external memory \cite{giarmatzicosta}. Here the temporal
order of the interventions is given, and we measure memory by the
smallest persistent register that can simulate the accessible
statistics. This question is related to predictive models in
computational mechanics
\cite{crutchfield,gu12,thompson,elliott,berk} and complements work on
protocol memory, multitime compression, and dimension witnesses
\cite{bisio,guo,liu}. To isolate the register, we reset the system at a
fixed time. With independent controls on the two sides, the future
starts from a fresh system state. Only the simulator's memory can
carry information across the reset. The rank of the resulting
past--future responses bounds the dimension of that register.

An observer who sees the past record faces a related compression
problem. How many bits about the record must be kept to preserve
its predictions? The information bottleneck
\cite{ib,stillib,grimsmo} measures this cost for a given experiment.
A simulator can carry a hidden cause of both records. For example,
it can store the current sign of a fluctuating field. An observer
who sees only the qubit may have to track a continuously varying
probability for that sign.

For a fixed stochastic process, Marzen and Crutchfield bound
predictive coding costs using the fractal dimensions of the
posterior state distribution \cite{marzen}. Here the laboratory
can vary the experiment itself.
By mixing past operations it can vary every independent prediction
allowed by the reset rank. We show that this rank fixes the leading
cost at small loss, maximized over local protocols, even for quantum
encoders. A fluctuating sign and an exchange-coupled spin both fit
in two dimensions. The sign exposes one posterior coordinate and
the spin exposes all three coordinates of its Bloch vector.

Two Ramsey intervals meeting at the reset probe both the sum and
the difference of their accumulated phases. For a stationary Gaussian
field these responses constrain the free coherence and its reciprocal.
Together they rule out finite exact memory for every finite spectral
measure of positive mass. For each proposed dimension bound, three
finite control pulses still suffice to rule it out, even if the
reset leaves information in the qubit. Yet a two-state telegraph field
can have exactly the spectrum of an Ornstein--Uhlenbeck (OU) field.
Randomizing the Ramsey durations gives the two fields the same
lossless prediction cost on a short table. We determine the exact
classical and quantum dimensions needed to generate each table.

Allowing arbitrary finite local protocols separates the prediction
costs as well. At information loss $\eta$ the worst cost grows as
$\log(1/\eta)$ for the telegraph field and as
$\log^2(1/\eta)/\log\log(1/\eta)$ for OU and for a random-phase
sinusoid. For Gaussian fields we relate this growth to the number
of independent field coordinates shared across the cut. A static
Cauchy detuning raises the cost to order $1/\eta$.

Returning to the sinusoid, we show that free timing reveals
infinite exact memory behind the identity evolution seen on the
grid. How much of this memory survives at finite accuracy?
The sinusoid and the OU field obey the same dimension law.
Angular harmonics control the approximation in one model and
oscillator excitations in the other. In both, future channel tests
constrain how much the simulator's conditional states can overlap.

How many runs suffice to reject a smaller simulator? We use a
finite time table to locate the threshold beyond which timing
uncertainty can erase identifiability. Below the threshold, the
budget of interventions can change what the data constrain.
A small quantum register can match the sinusoidal Ramsey kernel
while remaining distinguishable in a same-side echo. We characterize
which inner products of squared memory responses the complete
three-intervention record determines for a diagonal initial state.
At zeros of the angular Fourier coefficients, different internal
products can persist as the record error vanishes. A second constraint
comes from the entanglement between a label for past paths and the
degrees of freedom discarded by a simulator. Bounding this entanglement
gives matching sample and timing laws for the sinusoid at budget three.
The unrestricted quantum problem remains open.

For periodic pulses a small register can reproduce the complete
three-intervention record of a truncation. A fourth intervention
lets two past paths interfere while leaving time to test the
resulting memory states. In a finite family this raises the exact
dimension from $p^{k/2}$ to $p^k$ for even $k$ independent digits
in base $p$, with $p$ prime. In an infinite pulse train it changes
both the optimal sample size and the required clock precision.
Near the timing threshold, the phase that remains accessible
governs the sample cost. We quantify this connection for grouped
pulse widths and study the corresponding critical behavior for
analytic experiments.

The periodic examples use a common two-period window. The same
reset probes a quantum environment on any positive window. A spin
and a resonant oscillator in their ground states transmit a single
excitation in the same way. Only the oscillator can accumulate
successive excitations. We use interference between different
excitation numbers to obtain matching bounds on storage, prediction
and certification for one Jaynes--Cummings mode and for several
modes coupled in succession, even with vacuum loss. For a quantum
output we also determine how much information an encoder can save
at small predictive loss.

\section{Continuous process tensors and operational memory}
\label{sec:framework}

\subsection{Pairing with instruments}

Grid and freely timed experiments probe the same cPT. We begin
with the pairing that gives the probabilities in either case.
Fix a finite-dimensional system $S$ and a window $[0,T]$.
In the ordered Fock representation
\cite{wassner,fuksa}, let $P_0=\mathrm{id},P_1,\ldots,P_q$ be a real
basis of Hermiticity-preserving system superoperators, with
$q=(\dim S)^4-1$. Complex superoperators use the complexified basis.
Write the nonvacuum coefficients as $\Upsilon^{(k)}_{\bm\nu}(\bm t)$, where
$0<t_1<\cdots<t_k<T$ and all $\nu_j$ are nonzero. The coefficient for
a sequence containing $P_0$ is obtained by omitting that identity
operation and its time. We regard a cPT as a physically valid vector in
the multi-species bosonic Fock space whose smeared finite-order marginals
define valid process tensors. Throughout this work, we restrict attention
to cPT coefficients admitting continuous representatives on the closed
ordered simplices. This regularity lets us define instantaneous
test statistics as limits of randomized-time instruments.
When adjacent times coincide, the continuous limit agrees
with composition of the operations in their specified order.

The cPT pairs directly with a randomized-time instrument. Consider a
branch $\mathcal A_j=\sum_\nu a_{j\nu}P_\nu$ in each of $k$ disjoint,
ordered time boxes. The instrument independently draws its times
from bounded densities $f_j$ in the boxes. For
$I(\bm\nu)=\{j:\nu_j\ne0\}$, its branch probability is
\begin{multline}
 p_\Upsilon=
 \sum_{\bm\nu}\Bigl(\prod_j a_{j\nu_j}\Bigr)
 \int \Upsilon^{(|I|)}_{\bm\nu_I}(\bm t_I)
       \prod_{j\in I} f_j(t_j)\,\dd\bm t_I .
 \label{eq:box}
\end{multline}
The term with $I=\varnothing$ uses the vacuum coefficient. The test
kernels in Eq.~\eqref{eq:box} have finite order and are square
integrable. These pairings are thus bounded in the Fock norm.
Shrinking the boxes turns each time average into the coefficient at a
chosen time. This gives the pairing for instantaneous control and readout.

\begin{proposition}[Point instruments and separation]
\label{prop:point}
On the continuous cPT class above, any finite sequence of instantaneous
instruments has a well-defined pairing. The statistics of all such
instruments at freely chosen times separate the cPTs in this class.
\end{proposition}

The point limit makes a timed reset and a Ramsey readout tests of the
continuous process itself. In Appendix~\ref{app:foundations}, the oscillation of a coefficient on
shrinking boxes controls the point limit. Instrument branches span
the local maps and thus distinguish any two different coefficients.
The same pairing covers terminal measurements on $S$ and a local
reference. Expanding the system maps and contracting ancillary indices
reduces such a measurement to a finite linear combination of cPT
coefficients.

A realization is \emph{faithful} when its cPT agrees with the target.
By Proposition~\ref{prop:point}, this is equivalent to reproducing all
finite instrument statistics with free timing. Fuksa et al.~\cite{fuksa}
treat instantaneous instruments by duality on a regular process
space. Here continuity at each finite order suffices for the
point pairing. To quantify the memory needed for a particular
experimental interface $\mathcal I$, we measure how much any
experiment in that interface can change its record probabilities:
\begin{equation}
 \Delta_{\mathcal I}(\Upsilon,\Xi)=
 \sup_{\mathcal B\in\mathcal I}
 \TV\bigl(p^\mathcal B_\Upsilon,p^\mathcal B_\Xi\bigr),
 \label{eq:distance}
\end{equation}
where $\TV(p,q)=\sup_E|p(E)-q(E)|$. Unless specified otherwise,
we allow finite adaptive protocols with finite-outcome instruments
on finite local registers. Independent classical randomization
can be continuous. Settings and records take values in standard
Borel spaces. Times can be chosen anywhere in the window.
We write $\operatorname{dist}_T$ for $\Delta_{\mathcal I}$ when
$\mathcal I$ contains all finite tests on $[0,T]$.

Random timing averages the statistics over the possible
times of an operation. If the experiment can narrow each timing
window at will, this averaging preserves the maximum distance
that it can resolve.

\begin{proposition}[Equivalence under timing randomization]
\label{prop:box-equivalence}
Let $\mathcal I_{\rm box}$ randomize the free times of a point
interface $\mathcal I_{\rm pt}$ as in Eq.~\eqref{eq:box}. Every
realized schedule must be admissible, and ordered boxes must be
able to shrink to every allowed schedule. Use the same budget,
fixed times and feedback rules, and the same randomization under
both hypotheses. For any two continuous processes
in our class,
\begin{equation}
 \Delta_{\rm box}=\Delta_{\rm pt},\qquad
 \dmin^{\rm box}(\varepsilon)=\dmin^{\rm pt}(\varepsilon)
 \label{eq:box-equivalence}
\end{equation}
where the second equality uses the same class of continuous
candidates at every tolerance $\varepsilon\ge0$.
\end{proposition}

Conditioning on the common random seed gives a point protocol.
Convexity of total variation bounds the randomized distance by
the point distance. Conversely, shrink the boxes on a finite
protocol tree. Proposition~\ref{prop:point} gives convergence of
both laws on every leaf, hence in total variation. Independent
randomization can be averaged by dominated convergence. Taking
suprema gives the first equality, and applying it to each
candidate gives the second. In particular, a prescribed reset
stays at the cut in both interfaces.

\subsection{Implementing a local instrument over time}
\label{sec:finite-control}

A laboratory can transfer the state of the probe to a fresh
ancilla and read it out after the ancilla has been isolated.
During this transfer the probe continues to interact with its
environment. The resulting error depends on the coupling throughout
the pulse \cite{pasini}. We allow arbitrary
local Hamiltonian control of the system and finite laboratory
registers, with a finite peak strength for each pulse. We use
$\hbar=1$.

\begin{theorem}[Finite-duration control of a continuous process]
\label{thm:finite-control}
For the continuous cPTs of Proposition~\ref{prop:point}, define
a local drive by interleaving its unitary increments with the process
and taking the mesh size to zero. This limit exists. For every
fixed finite point protocol, one smooth pulse per slot with
isolated ancillary readout suffices to approximate the record law
in total variation as the widths tend to zero. With no cap on the
finite number of pulses, the supremum record distance equals
$\operatorname{dist}_T$ for each pair of such processes.

For a Hamiltonian realization, work in a frame that removes
bath-only evolution and compensates known local drift. Suppose the
remaining drift $H_{\rm r}(s)$ is bounded in operator norm by $J$
during the pulses. For disjoint control intervals $I_j$ containing
their assigned point times, the construction gives
\begin{equation}
 \TV(p_{\rm pulse},p_{\rm pt})
 \le 2J\sum_j\tau_j,\qquad \tau_j=|I_j|.
 \label{eq:control-error}
\end{equation}
For adaptive schedules use the largest total duration along a branch.
\end{theorem}

The proof in Appendix~\ref{app:finite-control} implements an
instrument by a local unitary $\ee^{-\ii G}$ with $\|G\|\le\pi$.
A smooth pulse of fixed area generates this unitary with peak
strength of order $1/\tau$. In the short-pulse limit all actions
within a slot coalesce in their physical order. For example, a
swap with a qubit prepared in $\ket{+}$ supplies a new Ramsey input
and moves the old state to the detector. Any residual information
in the probe matters when using the reset to bound memory.

\subsection{Persistent memory at a reset}

To infer a memory cost from these statistics, we need to identify which
degrees of freedom can carry information across the cut. A realization
retains a persistent register $M$ of dimension $d$.
Between interventions, completely positive trace-preserving (CPTP)
channels on $S\otimes M$ compose causally at intermediate times. All simulator degrees of freedom carrying information
from past to future must be represented in $S\otimes M$. Classical labels
that persist, including retained random seeds, are part of $M$, represented
by orthogonal states. A deterministic clock, fresh independent randomness,
and ancillas discarded on their own side of a cut do not contribute to
$d$. The channels may depend on time, but not on the instrument choice
except through its action on the accessible system. Denote
by $\dmin(\varepsilon)$ the least persistent dimension of a realization
within distance $\varepsilon$ of the target for the stated interface.
We assign value $\infty$ if no finite dimension suffices.

\begin{figure*}[t]
\centering
\includegraphics[width=4.74in]{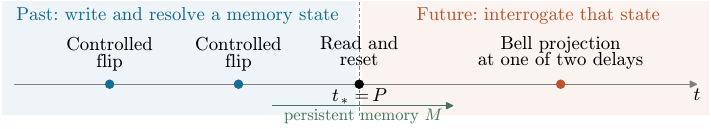}
\caption{\label{fig:cut}
The fixed reset erases the observed system's past state. Only the
simulator's persistent memory can influence both sides. The
four-intervention witness uses two controlled flips, a cut instrument
that records an outcome and prepares a fresh Bell pair, and a terminal
Bell projection. The two future delays are alternatives across runs.
The past control ancilla and future reference are distinct.}
\end{figure*}

At a fixed interior time $0<t_*<T$ a replacement channel prepares $S$ in a prescribed
state. A joint measurement-and-replacement instrument may record a
past outcome and then prepare the same state for every outcome. The
past and future tests do not share an ancillary state across this reset,
and the future does not receive past settings or outcomes. The past
records are retained for the final analysis. Figure~\ref{fig:cut}
shows the cut and the four-intervention experiment used below.

Let $A$ and $B$ denote past and future test events. Their joint
probability has the factorization
\begin{equation}
 H(A,B)=\Tr(X_A E_B),\qquad X_A,E_B\succeq0 ,
 \label{eq:cut}
\end{equation}
where $X_A$ is the unnormalized state of $M$ and $E_B$ is a future
effect on $M$. Let $D_c(t_*)$ be the supremum of the ranks of the
finite matrices $(H(A_i,B_j))_{ij}$. Equivalently, it is the dimension,
finite or infinite, of the span of the unnormalized future functionals
conditioned on past events. Using normalized futures from the
nonzero-probability histories does not change the span.

\begin{proposition}[Cut rank]
\label{prop:rank}
At an interior cut, $D_c(t_*)$ equals the Schmidt rank of the cPT with the fixed
replacement channel contracted at $t_*$, across its past and future
Fock spaces. Every faithful realization of persistent dimension $d$
satisfies $D_c(t_*)\le d^2$.
\end{proposition}

A Hermitian operator on $M$ has $d^2$ real coordinates. Each past
event changes only those coordinates in Eq.~\eqref{eq:cut}, so the
future responses span at most $d^2$ directions. Without the reset,
$S$ can also carry information and the bound becomes $(d\dim S)^2$.
The resulting rank counts the independent past-to-future responses
that the tests can resolve.

Sander et al.~\cite{sanderresponse} use a response matrix across a
causal break to study this dependence in discrete time. When the
probes span both operator spaces, their Proposition~2 identifies the
response-matrix rank with the operator-Schmidt rank of the discrete-time
process tensor. For the fixed reset in Proposition~\ref{prop:rank},
Appendix~\ref{app:point} uses the density of instrument pairings to
recover the Schmidt rank of the reset-contracted cPT as the supremum
of response-matrix ranks over finite families of freely timed tests.

Positivity gives another useful dimension inequality. For a finite
matrix $Q_{ij}=\Tr(X_i E_j)$ as in Eq.~\eqref{eq:cut}, set
$F=\sum_jE_j$. On $\supp F$, define
$X_i'=F^{1/2}X_iF^{1/2}$ and $E_j'=F^{-1/2}E_jF^{-1/2}$.
Then $\sum_j E_j'=\Id$ on that support and
$\Tr X_i'=\sum_jQ_{ij}$. Since
$X_i'\preceq(\Tr X_i')\Id$, each diagonal term obeys
$Q_{ii}\le(\sum_j Q_{ij})\Tr E_i'$. Summing and using
$\sum_i\Tr E_i'=\dim\supp F\le d$ gives
\begin{equation}
 \sum_i Q_{ii}\ \le\ d\,\max_i\sum_j Q_{ij}.
 \label{eq:psd}
\end{equation}
This positive-semidefinite factorization bound \cite{fawzi,lee}
is particularly useful when the future test identifies a label selected
by the past. A matrix close to a balanced diagonal then forces the
memory dimension to be close to the number of labels. In
Sec.~\ref{sec:samples}, the same use of positive conditional states
lets us bound the overlap of quantum encodings of nearby phases.

\subsection{Predictive information at a reset}
\label{sec:prediction}

Let $H$ include the past settings and outcomes. Let $U$ select a
future protocol independently of the past and the simulator, and
write $F=(U,Y)$ for the future setting and record. The two sides
use independent local resources and retain all trials. We measure
information in bits.

\begin{proposition}[Predictive information across a reset]
\label{prop:cut-information}
For any such test on a realization of dimension $d$,
\begin{equation}
 I(H;F)=I(H;Y\mid U)\le I(H:M)\le\log_2 d .
 \label{eq:holevo-cut}
\end{equation}
In particular, if $\mathcal I_{\rm pred}^{(n)}$ is the supremum
of this conditional mutual information over these reset tests
with at most $n$ interventions, then
$\dmin^{(n)}(0)\ge 2^{\mathcal I_{\rm pred}^{(n)}}$.
\end{proposition}

Indeed, Eq.~\eqref{eq:cut} assigns a state $\rho_h$ to each
history of positive probability. For each $u$ the same ensemble
is read by a channel from $M$ to $Y$. Data processing and the
Holevo bound \cite{holevo} give
\[
 I(H;Y\mid U=u)\le S(\bar\rho)-\expect_h S(\rho_h)
 \le S(\bar\rho)\le\log_2 d ,
\]
where $\bar\rho=\expect_h\rho_h$. Averaging gives
Eq.~\eqref{eq:holevo-cut}, also for continuously randomized settings
using conditional states. On the unrestricted interface the two
lower bounds combine to give
\[
 \log_2\dmin(0)\ge
 \max\{\tfrac12\log_2 D_c(t_*),\mathcal I_{\rm pred}\},
\]
where the supremum allows all finite local protocols at the cut.

For comparison, an observer encodes $H$ into a register $Q$ after
the experiment. The predictive information bottleneck
\cite{ib,stillib,grimsmo} for this record law is
\begin{equation}
 R_\alpha(\eta)=\inf_{H\to Q}
 \{I(H:Q)\mid I(H;F\mid Q)\le\eta\} .
 \label{eq:record-cost}
\end{equation}
For $\alpha=\mathrm{cl}$ the encoder is a classical stochastic
kernel. For $\alpha=\mathrm q$ it prepares a finite-dimensional
state. Given $h$, the encoded register and the actual future have
product law $\rho_h^Q\otimes p(F\mid h)$. Thus the loss equals
$I(H;F)-I(Q:F)$ whenever $I(H;F)$ is finite, by the chain rule.
In Eq.~\eqref{eq:holevo-cut} the physical register itself generates
the future. A simulator can therefore use less storage than an
observer needs to preserve the predictions of the recorded history.
We use $\log_2$ for information and natural logarithms for
asymptotic scales.

Fix the cut and replacement state. Write
$\mathcal R_\alpha(\eta)=\sup_{\mathcal B}R_{\alpha,\mathcal B}(\eta)$,
choosing the encoder separately for each record law. The supremum
allows all finite local protocols, continuous random settings and
instruments with unobserved internal branches. All trials count.
In particular a laboratory may mix several tests and report one sign.

\begin{theorem}[Cut rank and the cost of prediction]
\label{thm:rank-cost}
For $\alpha=\mathrm{cl},\mathrm q$,
\begin{equation}
 \lim_{\eta\downarrow0}
 \frac{\mathcal R_\alpha(\eta)}{\log_2(1/\eta)}
 =\frac{D_c(t_*)-1}{2}.
 \label{eq:rank-cost}
\end{equation}
For rank one the cost vanishes. For infinite rank the ratio
diverges in the extended real sense.
\end{theorem}

Normalization removes one direction from the span of future
probabilities. Each remaining direction can carry a continuously
variable prediction. At loss $\eta$ a local mixture of tests
forces an encoder to resolve each coordinate to root mean square
error of order $\sqrt\eta$ (Appendix~\ref{app:binary-loss}).
Conversely, quantizing the conditional
future laws attains the same leading cost even near zero
probabilities (Appendix~\ref{app:rank-cost}). The result concerns
the supremum over protocols. A fixed experiment with finitely many
histories always has bounded cost.

\subsection{Non-oracularity at a continuous-time cut}

The cut rank compares future responses across histories.
Computational mechanics also asks whether a model can assign
different futures to internal states compatible with the \emph{same}
history \cite{berk}. To express this question with cPT pairings, fix a
cut and a history $h$ with conditional memory state $\rho_h$. For each allowed
future test $\mathcal B$, let $\Lambda_{h,\mathcal B}$ be the channel
from $M$ to its classical output $Z$. Use the same future test for
every component of $\rho_h$. If a system state is transported instead
of reset, include that state in the memory for this definition.

\begin{proposition}[Non-oracularity and realization faithfulness]
\label{prop:oracle}
For a faithful finite-dimensional realization, fix a history of
positive probability and a separating family of future tests.
Vanishing mutual information between
a purifying reference of $\rho_h$ and every future test output is equivalent
to the following condition: every positive-weight pure component of every
ensemble of $\rho_h$ gives the target conditional future cPT.
For continuously randomized histories the equivalence holds
almost surely when the tests include all finite point experiments.
\end{proposition}

Appendix~\ref{app:oracle} shows that each future test acts as a
replacement channel on $\supp\rho_h$. Selecting a pure component
through the reference therefore leaves all accessible future
statistics unchanged. If the tests separate cPTs, those statistics
determine the entire conditional future. The dimension witnesses
below apply to every faithful realization through
Eq.~\eqref{eq:cut}, irrespective of its internal ensemble structure.

\section{Equal spectra, unequal minimum memory}
\label{sec:same-spectrum}

\subsection{Ramsey correlations across a reset}

Dephasing gives a direct way to relate the cut rank to an observable.
A Ramsey experiment converts the phase accumulated during free evolution
into an outcome probability. Consider a qubit with conditional Hamiltonian $H_\xi(t)=\xi(t)Z/2$.
On a free interval $[s,t]$, the propagator for a field trajectory is
\begin{equation}
 U_\xi(t,s)=\exp\!\left[-\frac{\ii Z}{2}
                       \int_s^t \xi(u)\,\dd u\right].
 \label{eq:dephasing}
\end{equation}
Averaging the instrument probabilities over trajectories defines the
cPT for this classical-field model.
The initial system state is fixed independently of the noise trajectory.
The field is exogenous: interventions act on the qubit and local
ancillas, not on $\xi$. The trajectory formula makes the relevant
cPT coefficients continuous by dominated convergence, including
the zero-duration composition limit.

Noise spectroscopy commonly characterizes a field by its second-order
correlations \cite{kubo,anderson,cywinski,alvarez,bylander,yuge,sza}.
Correlated readouts and higher-order spectroscopy can distinguish
noise sources that agree at second order \cite{fink,norris,sung}.
Each Ramsey outcome probes a nonlinear function of the accumulated
phase. By varying the durations on both sides of the reset, we can
use those responses to bound the persistent memory of any faithful
simulator, including a quantum one.

Set the time origin at an interior reset, with available durations
$T_-,T_+>0$ on its two sides. For $0<a<T_-$ and $0<b<T_+$ write
\[
 X_a=\int_{-a}^0\xi(u)\,\dd u,\qquad
 Y_b=\int_0^b\xi(u)\,\dd u .
\]
Prepare the positive $X$ eigenstate at $-a$. At zero, measure
$P\in\{X,Y\}$ and prepare the same positive $X$ eigenstate for
either outcome. At $b$ measure $Q\in\{X,Y\}$. These are three
interventions. The future setting is chosen independently of the
past. Write $C_{PQ}(a,b)$ for the mean product of the two signs.
Conditional on the field, the two outcomes are independent, with
means given by the cosine or sine of the corresponding phase.
Combining separate settings after the runs gives
\begin{equation}
 \begin{aligned}
 K_\pm(a,b)&=\expect\ee^{\ii(X_a\pm Y_b)}\\
 &=C_{XX}\mp C_{YY}+\ii(C_{YX}\pm C_{XY}).
 \end{aligned}
 \label{eq:ramsey-signs}
\end{equation}
For any candidate, let $A_P(a)$ be the signed sum of its two
unnormalized memory states at the reset and $B_Q(b)$ the signed
sum of its future effects. By Eq.~\eqref{eq:cut}, the same combinations
of its records give
\[
 K_\pm^{\rm cand}(a,b)=
 \Tr[(A_X+\ii A_Y)(B_X\pm\ii B_Y)] .
\]
Thus each complex response matrix on any finite duration table has
rank at most $d^2$ over the complex numbers. Each individual
$C_{PQ}$ obeys the same bound.

\subsection{Infinite memory of stationary Gaussian fields}

Let $\xi$ be a real centered stationary Gaussian field with
covariance $C(t)=\int\ee^{\ii\omega t}\,\mu(\dd\omega)$, where
$\mu$ is a finite symmetric positive measure. For a spectral density
our convention is $\mu(\dd\omega)=S_\xi(\omega)\,\dd\omega/(2\pi)$.
A known constant mean can be removed by deterministic qubit rotations.
The free coherence and integrated phase variance are
\begin{equation}
 \begin{aligned}
 v(t)&=\expect\exp\!\left(\ii\int_0^t\xi(u)\,\dd u\right)=\ee^{-V(t)/2},\\
 V(t)&=\int\frac{4\sin^2(\omega t/2)}{\omega^2}\,\mu(\dd\omega),
 \end{aligned}
 \label{eq:gaussian-variance}
\end{equation}
with integrand $t^2$ at zero frequency. The continuous covariance
ensures mean-square integrability on finite intervals. In particular,
the result includes static Gaussian detunings, discrete lines,
continuous spectra and their mixtures. Write $\dmin^{(n)}(\varepsilon)$
for the minimum dimension at total variation tolerance $\varepsilon$
with at most $n$ interventions, counting the measurement and
repreparation at the cut as one.

\begin{theorem}[Infinite memory of stationary Gaussian dephasing]
\label{thm:gaussian-memory}
For Eq.~\eqref{eq:dephasing} with the Gaussian field above and
$0<\sigma^2=C(0)<\infty$, fix any interior cut on any positive
observation window. With at most three freely timed interventions,
including the Ramsey reset to the positive $X$ eigenstate at the
cut, the minimum persistent dimension satisfies
\begin{equation}
 \dmin^{(3)}(0)=\infty,\qquad
 \lim_{\varepsilon\downarrow0}\dmin^{(3)}(\varepsilon)=\infty .
 \label{eq:gaussian-memory}
\end{equation}
Every positive tolerance admits a finite-dimensional realization.
\end{theorem}

By stationarity the phase sum has variance $V(a+b)$. The difference
has variance $2V(a)+2V(b)-V(a+b)$. Gaussian averaging gives
\begin{equation}
 K_+(a,b)=v(a+b),\qquad
 K_-(a,b)=\frac{v(a)^2v(b)^2}{v(a+b)} .
 \label{eq:gaussian-reciprocal}
\end{equation}
Since $v>0$, finite ranks for both responses would force finite
ranks for the two Hankel kernels generated by $v$ and $1/v$.
On a finite interval this makes both functions exponential
polynomials (Theorem~4.4 of Ref.~\cite{anderssoncarlsson}).
Their product is one, so
$v(0)=1$ forces $v(t)=\ee^{ct}$ throughout the window.
Yet Eq.~\eqref{eq:gaussian-variance} gives
\[
 v(t)=1-\tfrac12\sigma^2 t^2+o(t^2).
\]
The zero initial slope forces $c=0$, in conflict with the nonzero
curvature. Appendix~\ref{app:hankel} proves the finite-interval
step. Appendix~\ref{app:gaussian-finite} gives a finite table with
a positive error gap for each dimension bound. For a centered field,
at least one of the two
readout pairs $XX$ and $YY$ alone has unbounded rank.

A finite swap may leave part of the old state in the probe. We
can allow the simulator to use that entire qubit at the cut and
still exclude any prescribed memory dimension.

\begin{corollary}[Gaussian memory with finite control pulses]
\label{cor:gaussian-pulses}
Under Theorem~\ref{thm:gaussian-memory}, for each integer $D\ge1$
a finite table of three-pulse Ramsey experiments separates the
target by a positive record distance from every simulator with
$d\le D$. Each experiment uses a preparation, a swap ending at
the cut and a final readout, all of positive duration and finite
strength. Only $S\otimes M$ can convey information across the cut.
The future setting is independent of the past. With arbitrarily
short pulses allowed, the minimum dimension for the family
of all such experiments satisfies
\begin{equation}
 d_{\min}^{\rm pulse}(0)=\infty,\qquad
 \lim_{\varepsilon\downarrow0}d_{\min}^{\rm pulse}(\varepsilon)
 =\infty .
 \label{eq:gaussian-pulses}
\end{equation}
\end{corollary}

The candidate's sign correlation matrix now has rank at most
$(2d)^2$. We choose a nonsingular target table of size $4D^2+1$
and shorten the pulses until its smallest singular value stays
positive. Appendix~\ref{app:gaussian-finite} gives a sufficient
width using only the field variance and the chosen table. The
required control strength can depend on $D$.

The ideal responses also determine the covariance at every lag
inside the window. Indeed,
\[
 \tfrac12\log(K_-/K_+)=\operatorname{Cov}(X_a,Y_b)
 =\int_0^a\!\int_0^b C(u+v)\,\dd v\,\dd u ,
\]
whose mixed derivative is $C(a+b)$. The dimension witness uses
the responses directly. The finite-power assumption enters through
the short-time curvature. For ideal Gaussian white noise the phase
is Brownian with independent increments of variance $2\gamma t$
over duration $t$. Its coherence $\ee^{-\gamma t}$ and all its
records follow from a dephasing semigroup with $d=1$.

\subsection{Equal spectra with finite and infinite memory}

To see how the field statistics beyond the covariance enter the
memory cost, consider two fields with the same exponential covariance.

\begin{theorem}[Exact memory at a common spectrum]
\label{thm:same}
Let $\sigma,\lambda>0$. A stationary symmetric telegraph field with
values $\pm\sigma$ and flip rate $\lambda/2$, and a stationary
Ornstein--Uhlenbeck field with covariance
$\sigma^2\ee^{-\lambda|t-s|}$, have the common power spectrum
\begin{equation}
 S_\xi(\omega)=\frac{2\sigma^2\lambda}{\lambda^2+\omega^2}.
 \label{eq:spectrum}
\end{equation}
On every positive observation window, their minimum exact persistent
memory dimensions are $2$ and $\infty$, respectively.
\end{theorem}

For the telegraph field, retaining the current sign is sufficient.
For necessity, use a $Y$-Ramsey readout on each side of an interior
cut. For a short window of duration $a$, the mean outcome conditional
on the sign at the cut is $\pm(\sigma a+O(a^2))$. The sign has a
symmetric stationary distribution. Past and future fields are
conditionally independent given the sign, and the chain is
reversible. Thus the two means vanish after averaging, but the
outcome product has a nonzero expectation for sufficiently short
windows. A one-dimensional memory gives independent records after
the fixed reset and cannot reproduce this statistic.

Theorem~\ref{thm:gaussian-memory} gives the infinite dimension for
the OU field \cite{uo}. In this example one can see the independent
responses in a single readout basis. Define
\begin{equation}
 \begin{aligned}
 r(a)&=\frac{\sigma(1-\ee^{-\lambda a})}{\lambda},\\
 v(a)&=\exp\!\left[-\sigma^2\left(
        \frac{a}{\lambda}
        -\frac{1-\ee^{-\lambda a}}{\lambda^2}\right)\right].
 \end{aligned}
 \label{eq:ou-factors}
\end{equation}
The integrated phases have cross covariance $r(a)r(b)$, while
$v(a)$ is the mean cosine of the phase in the past window. The
$X$-Ramsey outcome product has expectation
\begin{equation}
 C_X^{\mathrm{OU}}(a,b)
   =v(a)v(b)\cosh[r(a)r(b)] .
 \label{eq:ou-kernel}
\end{equation}
Here $C_X=C_{XX}$ and similarly $C_Y=C_{YY}$. Expanding the
hyperbolic cosine gives a Gram matrix with features
$v(a)r(a)^{2k}/\sqrt{(2k)!}$. At any $N$ distinct durations fitting
on both sides, the first $N$ features are independent by the
Vandermonde determinant in $r(a)^2$. Varying the window length
therefore resolves arbitrarily many responses to the OU detuning
at the cut.

\begin{figure*}[t]
\centering
\includegraphics[width=\textwidth]{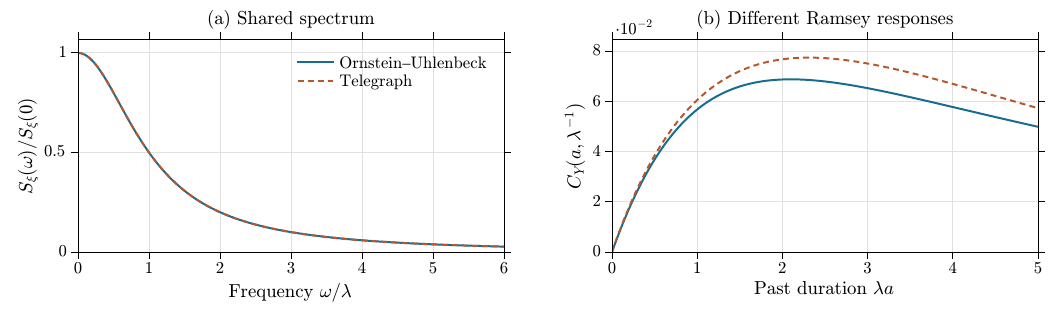}
\caption{\label{fig:spectrum}
(a) The power spectra coincide at all frequencies.
(b) Correlated $Y$-Ramsey readouts distinguish the fields for
$\sigma/\lambda=0.4$ and future duration $b=1/\lambda$.
The curves show the analytic expectations from
Appendix~\ref{app:ramsey-signals}. Varying both durations in the
$X$-readout pairing resolves arbitrarily many independent OU responses.}
\end{figure*}

Figure~\ref{fig:spectrum}(b) illustrates the related Ramsey dynamics.
The $Y$ correlations first build as the past window accumulates phase,
then decay as the longer interval weakens the conditional Ramsey signal.
For the Gaussian field, the covariance with the future phase saturates
while the variance of the accumulated past phase continues to grow. For
the telegraph field, sign flips progressively wash out the phase bias
associated with the cut label. Appendix~\ref{app:ramsey-signals} derives
these curves.

\subsection{Predicting and generating Ramsey records}
\label{sec:yy}

How much of the distinction in Fig.~\ref{fig:spectrum} survives
compression of the measured record? Choose durations $A,B$
independently and read $Y$ on each side. Denote the two signs by
$X,Y$ and take $H=(A,X)$, $F=(B,Y)$. Only the encoder sees $A$.
For either field in Theorem~\ref{thm:same}, the signs are unbiased and
\begin{equation}
 p(x,y\mid a,b)=\tfrac14[1+xyK(a,b)],\qquad K=C_Y .
 \label{eq:yy-law}
\end{equation}
The conditional future mean is $xK(a,b)$. The observer must
preserve its dependence on $b$ even though each run produces only
one future sign.

\begin{theorem}[Equal prediction costs and unequal generating memories]
\label{thm:yy}
Fix a sufficiently short interval $[0,\tau]$ available on both sides
of the reset. Draw each duration uniformly from the same $N$
distinct positive points in this interval. For both fields,
\begin{equation}
 R_{\rm cl}(0)=R_{\rm q}(0)=\log_2(2N).
 \label{eq:yy-lossless}
\end{equation}
The minimum persistent dimensions generating Eq.~\eqref{eq:yy-law}
at every pair of points are
\begin{equation}
\begin{array}{c|cc}
 &\mathrm{classical}&\mathrm{quantum}\\ \hline
 \mathrm{telegraph}&2&2\\
 \mathrm{OU}&N+1&\lceil\sqrt{N+1}\rceil
\end{array}
\label{eq:yy-dimensions}
\end{equation}
The short-time threshold depends only on $\sigma,\lambda$.
Classical memory counts persistent orthogonal labels with classical
updates. Both classes allow a deterministic clock.
\end{theorem}

Indeed, $K(a,b)$ increases strictly with $a$ at these durations,
so all $2N$ histories predict different futures. Lossless encoding
must distinguish them even with quantum storage. A telegraph
generator simply carries the actual sign of the field. For OU the
matrix of joint probabilities has rank $N+1$, including the constant
direction. A quantum register uses its traceless observables to
carry the other $N$ directions. Appendix~\ref{app:yy} constructs a
single continuous evolution attaining both dimension bounds in
their respective classes.

For independent uniform durations on $[0,\tau]$, both fields obey
\begin{equation}
 R_\alpha(\eta)=\tfrac12\log_2(1/\eta)+O(1)
 \qquad(\eta\downarrow0).
 \label{eq:yy-continuous}
\end{equation}
This law also holds for every field of
Theorem~\ref{thm:gaussian-memory} on a sufficiently short fixed
window. The relevant continuous variable is the past duration.
An error of order $\sqrt{\eta}$ in that duration costs order
$\eta$ in prediction. Appendix~\ref{app:record} proves the converse
for noncommuting encodings.

The amount of information being preserved can itself be small.
A binary future readout gives at most one bit even if the past
record includes all the past settings. For Eq.~\eqref{eq:yy-law},
writing $h_2$ for binary entropy,
\begin{equation}
 I(H;F)=\expect J(K(A,B)),\quad
 J(z)=1-h_2((1+z)/2).
 \label{eq:yy-info}
\end{equation}
For the two fields of Fig.~\ref{fig:spectrum},
$K(a,b)=\sigma^2ab+O((a+b)^3)$. Since
$J(z)=z^2/(2\ln2)+O(z^4)$, at fixed durations
\[
 I(X;Y\mid a,b)=\frac{\sigma^4a^2b^2}{2\ln 2}+O((a+b)^5).
\]
Its supremum over $a,b\le\tau$ and its uniform average are both
$\Theta(\tau^4)$. Yet the OU table has unbounded rank as $N$ grows
on every such interval. Weak correlations can occupy arbitrarily
many independent directions.

\subsection{Prediction with arbitrary local protocols}
\label{sec:full-prediction}

Could a more elaborate readout extract much more information in
a short time? Allow any finite number of interventions and local
ancillas on each side, under the reset conditions of
Sec.~\ref{sec:prediction}. We use the worst prediction cost of
Theorem~\ref{thm:rank-cost} to compare different infinite-rank fields.

\begin{theorem}[Prediction across a Gaussian reset]
\label{thm:full-prediction}
For any field of Theorem~\ref{thm:gaussian-memory},
\begin{equation}
 \mathcal I_{\rm pred}\le
 \log_2\!\left[1+
 \prod_{\nu\in\{-,+\}}(\ee^{2\sigma^2 T_\nu^2}-1)\right].
 \label{eq:full-info}
\end{equation}
With the Ramsey reset, as both half-window lengths shrink,
$\mathcal I_{\rm pred}=\Theta(\sigma^4T_-^2T_+^2)$.
Fix any two positive half-window lengths. For both classical
and quantum encodings $\mathcal R_\alpha(\eta)$ is finite for
every $\eta>0$. With $\ell=\log(1/\eta)$ as $\eta\downarrow0$,
\begin{equation}
 \begin{aligned}
 \mathcal R_\alpha^{\rm Gaussian}(\eta)
   &=\Omega(\ell^2/\log\ell),\\
 \mathcal R_\alpha^{\rm OU}(\eta)
   &=\Theta(\ell^2/\log\ell),\\
 \mathcal R_\alpha^{\rm tel}(\eta)
   &=\tfrac12\log_2(1/\eta)+O(1).
 \end{aligned}
 \label{eq:full-record}
\end{equation}
The last two lines refer to the fields of Theorem~\ref{thm:same}.
For the Slepian field with covariance $C(t)=(1-|t|)_+$ and
$T_-+T_+>1$, one has the stronger lower bound
\begin{equation}
 \mathcal R_\alpha^{\rm Slepian}(\eta)=\Omega(\eta^{-1/8}).
 \label{eq:slepian-prediction}
\end{equation}
\end{theorem}

The distinction comes from the number of independently variable
predictions. The posterior probability of the telegraph sign
determines every future law. For a Gaussian field, a local
instrument can mix an arbitrarily large finite set of independent
past responses. Varying the fraction of each interval over which
the phase accumulates with positive sign produces a common family
of responses for all the Gaussian fields. For OU a matching
encoder keeps a finite list of conditional Hermite moments of
the detuning at the cut. Appendix~\ref{app:full-prediction}
gives the construction and the uniform bounds. The number of
operations in the lower bounds can grow as the allowed loss falls.
For Slepian noise, the change in covariance at lag one lets the
experiment isolate many more responses at a given loss.

The number of independent Gaussian variables shared across the
cut gives a sharper law. Let $r$ be the rank of the real kernel
$C(u+v)$ on the past and future half-windows, defined by the
supremum of finite evaluation ranks.

\begin{corollary}[Finite covariance rank]
\label{cor:gauss-rank}
For $1\le r<\infty$ and either encoder,
\begin{equation}
 \mathcal R_\alpha(\eta)
 =\Theta_r\!\left(\ell(\ell/\log\ell)^r\right).
 \label{eq:gauss-rank}
\end{equation}
For infinite covariance rank the cost grows faster than the
right side for every fixed positive integer $r$.
\end{corollary}

Here the covariance rank counts linear field coordinates.
The probability rank $D_c$ is infinite in all these cases.
For Slepian noise on $T_-+T_+\le1$ the kernel $1-u-v$
has rank two. Once the window crosses lag one, the moving
corner produces the polynomial lower bound in
Eq.~\eqref{eq:slepian-prediction}. Appendix~\ref{app:gauss-rank}
also gives a polynomial upper bound in this regime.

\subsection{Finite-state jump fields and a common \texorpdfstring{$1/f$}{1/f} band}

The exact memory obstruction in Theorem~\ref{thm:gaussian-memory}
applies directly to sums of OU fields. To make
the comparison for a sum of telegraph fields, we first extend the
finite-state construction to an $N$-state stationary
continuous-time Markov chain with finite transition rates, pairwise
distinct emitted detunings, and positive stationary weights. Retaining
the chain state gives an $N$-dimensional realization.

For the lower bound, a short Ramsey sequence suppresses all but one of
the possible detunings. Using these sequences on both sides of the cut
gives a matrix of joint successes that approaches a positive diagonal
after rescaling. Randomizing the past setting equalizes its limiting
diagonal entries, so Eq.~\eqref{eq:psd} forces $d\ge N$.
Appendix~\ref{app:jump-filter} shows that paths with jumps vanish in the
rescaled limit. Physically, the two test families resolve the same
chain label before it is likely to change.

The same table has rank $N$ for small positive durations.
The classical realization gives $D_c\le N$, hence $D_c=N$ and
the prediction slope in Eq.~\eqref{eq:rank-cost} is $(N-1)/2$.

For $K$ independent symmetric telegraph fields, suppose their
$2^K$ signed sums of amplitudes are distinct. The sum field requires
exactly $2^K$ dimensions. The sum of $K$ independent
Ornstein--Uhlenbeck fields with the corresponding variances and rates
has the same sum of Lorentzians. Theorem~\ref{thm:gaussian-memory}
already forces infinite exact memory for this Gaussian sum at
three interventions. The finite-state lower bound above allows
longer sequences of tests.
For $K$ distinct positive decay rates the Gaussian covariance
rank is $K$ by independence of the exponentials on both
windows. Thus Eq.~\eqref{eq:gauss-rank} gives the prediction
cost of the Gaussian mixture, while the telegraph sum has
slope $(2^K-1)/2$. Equal rates combine into one Gaussian term.

Several correlation times can therefore coexist with the same
finite-versus-infinite memory separation. A log-uniform spread of
rates provides a common approximate $1/f$ band \cite{dutta,falco,paladino}. With variance weight
$w\,\dd\lambda/\lambda$ on $[\lambda_-,\lambda_+]$, the Lorentzian
mixture is
\begin{multline}
 \frac{2w}{|\omega|}
 \left[
  \arctan\!\left(\frac{\lambda_+}{|\omega|}\right)
  -\arctan\!\left(\frac{\lambda_-}{|\omega|}\right)
 \right].
 \label{eq:oneoverf}
\end{multline}
This approaches $\pi w/|\omega|$ in the interior band. Finite
quadratures on the rate interval yield pairs of fields with
\emph{exactly equal} spectra, each approximating that band. Small
common perturbations of the component amplitudes can make the signed
sums distinct while preserving exact spectral equality. The memory
separation therefore persists when the common spectrum resembles
$1/f$ noise over a prescribed finite band.

For the continuous log-uniform mixture the covariance has
infinite rank. On the common part of the two windows its
evaluation matrices are Gram matrices of distinct functions
$\ee^{-u_i\lambda}$ under a positive interval weight. They are
positive definite for every number of distinct $u_i$. Thus the
continuous mixture exceeds every fixed finite-mixture prediction
order although each finite quadrature has its own fixed order.

\subsection{A common reduced semigroup}

Matching spectra fixes only second-order field statistics. One can
also ask whether knowing every free one-interval channel determines
the memory cost. Let a quasi-static detuning $B$ have
a centered Cauchy law of scale $\gamma>0$. Its characteristic function
is $\expect\ee^{\ii u B}=\ee^{-\gamma|u|}$. The free reduced channels
are the dephasing semigroup generated by
$\mathcal L(\rho)=(\gamma/2)(Z\rho Z-\rho)$, as in the multitime
dephasing setting of Ref.~\cite{budini}. Implementing this generator
between interventions uses no persistent environment register.

In the quasi-static realization both Ramsey experiments sample the
same detuning. The reset pairing for $X$ readouts is
\begin{equation}
 C_X(a,b)=\tfrac12\bigl(
   \ee^{-\gamma|a-b|}+\ee^{-\gamma(a+b)}\bigr).
 \label{eq:cauchy}
\end{equation}
For distinct positive $a_i$, this is the Gram matrix of
$\cos(a_i B)$. If a linear combination vanishes in mean square, it
vanishes everywhere because the density is positive and the
combination is continuous. Its even derivatives at zero then give an
invertible Vandermonde system in $a_i^2$. Hence this cPT requires
infinite exact memory. The conditional propagator is continuous at
every finite $B$, and the unitary bound lets us take the point limit
even for this heavy-tailed distribution. The exponential Ramsey
envelope comes from averaging over a static detuning. The paired
Ramsey experiment picks up the detuning shared by the two intervals,
a correlation absent when the dephasing generator is implemented
without persistent memory.

The semigroup realization has zero prediction cost at a reset.
The static realization has a polynomial cost even on short windows.

\begin{proposition}[Static Cauchy detuning]
\label{prop:cauchy-cost}
For any fixed positive half-windows and either encoder,
\begin{equation}
 \mathcal R_\alpha^{\rm Cauchy}(\eta)=\Theta(1/\eta),\qquad
 \dmin(\varepsilon)=\Theta(1/\varepsilon).
 \label{eq:cauchy-cost}
\end{equation}
The dimension law allows all finite tests and also holds
with a compulsory reset at the cut.
More generally, for a symmetric static density comparable on
$\mathbb R$ to $(1+|B|)^{-1-\nu}$, $\nu>0$, the two orders
become $\Theta(\eta^{-1/\nu})$ and
$\Theta(\varepsilon^{-1/\nu})$, respectively.
\end{proposition}

The Cauchy tail places probability of order $1/m$ on order
$m$ resolvable frequency intervals at detunings of order $m$.
A coherent choice of interrogation times resolves their signs.
For the upper bound an observer spends fewer bits on intervals
of smaller prior weight (Appendix~\ref{app:cauchy-cost}).

\section{A process invisible on an entire time grid}
\label{sec:grid}

The Cauchy example leaves memory undetermined even when every free
reduced channel is known. We now strengthen the observation set to
all multitime instrument statistics on a fixed grid. Temporal sampling
can obscure dynamical parameters \cite{ding}, and endpoint agreement
can leave an operational task undetermined \cite{access}. Here even
complete grid records can miss the memory needed to reproduce the
same process under freely timed interventions.

Fix $A_0,P>0$, set $\omega_0=2\pi/P$, and draw a uniform phase
$\Theta$ on $[0,2\pi)$. Let
\begin{equation}
 \xi(t)=A_0\cos(\omega_0t+\Theta).
 \label{eq:periodic}
\end{equation}
This is a bounded stationary process: a time translation adds a
constant to the uniform phase. Its integral over each period is zero
for every trajectory. Thus Eq.~\eqref{eq:dephasing} is the identity
between consecutive full-period grid points. With interventions
restricted to those points, the noisy cPT and identity propagation
give the same complete record law, including for adaptive
instruments on the grid. In particular,
$\dmin^{\mathrm{grid}}(\varepsilon)=1$ for every $\varepsilon\ge0$.

\begin{figure}[t]
\centering
\includegraphics[width=\columnwidth]{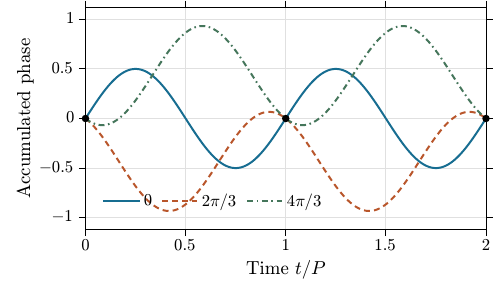}
\caption{\label{fig:grid}
Integrated phase $\int_0^t\xi(u)\dd u$ for three initial phases
and $A_0/\omega_0=1/2$. The filled markers are the
full-period grid. Net phase is zero on each grid interval for every
trajectory, whereas Ramsey experiments within a period access
different phase-dependent responses.}
\end{figure}

Allow times within $[0,2P]$ and take the cut at $P$. Place independent
Ramsey experiments at centers $P/2$ and $3P/2$, with respective
durations $a,b$ in $(0,P/2)$. After local preparation, their
accumulated phases are $u(a)z$ and $u(b)z$, where
\begin{equation}
 u(a)=\frac{2A_0}{\omega_0}\sin(\omega_0a/2),
 \qquad z=\cos(\Theta+\pi).
 \label{eq:periodicphase}
\end{equation}
The common $z$ has density $1/(\pi\sqrt{1-z^2})$ on $(-1,1)$.
With $X$ readouts, the reset pairing is
\begin{equation}
 C_X(a,b)=\int_{-1}^{1}
 \cos[u(a)z]\cos[u(b)z]\,
 \frac{\dd z}{\pi\sqrt{1-z^2}} .
 \label{eq:periodicgram}
\end{equation}
The $u(a_i)$ are positive and distinct for positive, distinct
$a_i<P/2$. A zero direction of their Gram matrix would make
$\sum_i c_i\cos[u(a_i)z]$ vanish on $(-1,1)$. Taking even
derivatives at $z=0$ gives the same Vandermonde argument as in the
Cauchy model. Hence $D_c(P)=\infty$, and Proposition~\ref{prop:rank}
rules out every finite persistent dimension with free timing.
In Fig.~\ref{fig:grid}, all three trajectories rephase exactly at
the full-period markers. Their excursions between markers still
depend on the initial phase. The grid records miss that dependence
even with arbitrarily many runs, because every allowed interval ends
at a rephasing point. The same complete grid statistics thus admit
one-dimensional identity propagation and a continuous process with
infinite exact memory.

\section{Minimum memory at finite precision}
\label{sec:precision}

Once interventions can occur within a period, the grid equivalence
breaks. At nonzero error a finite simulator can still suffice, because
only some of the responses to those interventions can be resolved.
We determine how its dimension grows as the tolerance decreases and
then return to the OU field from Sec.~\ref{sec:same-spectrum}.
Appendix~\ref{app:precision} develops the phase and oscillator
approximations used in the two models.

As in Sec.~\ref{sec:same-spectrum}, $\dmin^{(n)}(\varepsilon)$ counts
the cut measurement and immediate replacement as one of at most
$n$ instantaneous interventions.
Preparations or terminal readings at separate times count separately.
Local ancillas may be initialized before their first use. We use
$\dmin(\varepsilon)$ for the distance in Eq.~\eqref{eq:distance}
with no cap on the finite number of interventions. Candidates can
use a deterministic clock as in Sec.~\ref{sec:framework}.

\subsection{Stationary sinusoidal dephasing}

\begin{theorem}[Sinusoidal finite-precision memory]
\label{thm:approx}
For the process in Eq.~\eqref{eq:periodic} on $[0,2P]$, put
$L=\log(1/\varepsilon)$. With $A_0,P$ fixed, for
$\varepsilon\downarrow0$,
\begin{equation}
 \dmin(\varepsilon)=\Theta_{A_0,P}\!\left(\frac{L}{\log L}\right).
 \label{eq:eps-main}
\end{equation}
The same scaling holds for $\dmin^{(n)}(\varepsilon)$ for every
$n\ge4$, even with a compulsory reset at $P$.
\end{theorem}

The finite dimension comes from compressing weak phase harmonics.
The upper bound shows how much can be discarded; the converse
identifies the responses that still force the register to grow.

For the upper bound, replace the uniform phase by a uniform label
on $d$ equally spaced phases. This is a physical $d$-dimensional
realization. The $r$th total Dyson order of any event probability is
a trigonometric polynomial of degree at most $r$ in $\Theta$.
Its absolute value is bounded by $(A_0T)^r/r!$. Equally spaced phases
match the uniform phase average in all orders $r<d$. Consequently,
the total-variation distance is bounded, for all finite tests, by
\begin{equation}
 \beta_d=\min\!\left\{1,\,
  2\ee^{A_0T}\frac{(A_0T)^d}{d!}\right\},
 \qquad T=2P .
 \label{eq:quadrature}
\end{equation}
Appendix~\ref{app:dyson} shows why the estimate is uniform in the
number of interventions and covers feedback. Physically, the phase
register reproduces all low harmonics exactly, and the fixed observation
window suppresses higher Dyson orders by the factorial factor. This gives
the upper half of Eq.~\eqref{eq:eps-main}. The lower bound uses the
conditional programs constructed in Sec.~\ref{sec:sinprogram}.

The same angular harmonics also determine the cost of prediction.
For any two positive half-windows on the freely timed interface,
\begin{equation}
 \mathcal R_\alpha^{\rm sin}(\eta)=\Theta(\ell^2/\log\ell).
 \label{eq:sin-cost}
\end{equation}
Thus the sinusoid and OU agree in both prediction and simulation
orders. The sinusoidal encoder retains conditional Fourier moments
of the phase, where the OU encoder uses Hermite moments of the
current detuning. Appendix~\ref{app:angle-cost} proves
Eq.~\eqref{eq:sin-cost} and gives the law for several independent
phases. On the full-period grid all prediction costs vanish.

The same quadrature works for a larger class of phase processes.
Suppose the latent angle is uniform and, at each time, the classical
dephasing field has angular Fourier degree at most $q$ and a common
integrable envelope. An equally spaced $d$-state phase register
matches all Dyson orders below $\lceil d/q\rceil$. Proposition~
\ref{prop:bandwidth-quad} gives the corresponding uniform factorial
error bound for arbitrary finite point instruments and feedback.
The angular bandwidth determines how soon an unmatched harmonic
can appear. The converse instead depends on which conditional
future responses the process can produce.

At fixed intervention budget the same register also controls
relative, rather than just absolute, error in each recorded event.
This matters in certification because an event may be arbitrarily
rare. Let $S_{*,n}$ denote the minimum number of runs to exclude
dimension at most $d_0$ at the stated budget and error probability.
For a bounded continuous accumulated phase of angular degree $q$,
the common register gives the necessary sample bound
\begin{equation}
 \log S_{*,n}\ge (2/q)d_0\log d_0-O(d_0)
 \label{eq:relative-sample}
\end{equation}
at fixed $n$ and error probability whenever certification is possible.
Appendix~\ref{app:relative-quadrature} proves the relative bound.
For the sinusoid $q=1$. Since the phase register is itself an
allowed quantum realization, the lower bound also applies against
general quantum candidates.

\begin{proposition}[Relative quadrature with several latent angles]
\label{prop:torus-quadrature}
Let the latent variable be uniform on the $r$-torus, independent
of the initial qubit state, and let the
accumulated phase have uniformly bounded, continuous coefficients
with angular Fourier support in $\{k:\|k\|_1\le q\}$.
For a finite subgroup $F$ of that torus, let $R_F$ be the
smallest $\ell^\infty$ norm of a nonzero integer frequency whose
character is identically one on $F$. At fixed intervention budget
the $|F|$-state phase register approximates all event probabilities
with relative error at most
$\exp[-(R_F/q)\log(R_F+1)+O(R_F)]$.
With $|F|\le d_0$, this gives a lower bound
$(2/q)R_F\log R_F-O(R_F)$ on $\log S_{*,n}$.
\end{proposition}

For a product grid with $\lfloor d_0^{1/r}\rfloor$ points per
angle, the bound is
$(2/(qr))d_0^{1/r}\log d_0-O(d_0^{1/r})$.
The relevant quadrature quantity is the first missed angular
frequency, not the time smoothness of any one measured response.
The proof in Appendix~\ref{app:torus-quadrature} also covers
subgroups other than product grids.

\subsection{Ornstein--Uhlenbeck dephasing}

Theorem~\ref{thm:gaussian-memory} implies that the dimension for
the OU field diverges even at three interventions. To determine
the rate for the full interface, we allow the number of interventions
to grow as the tolerance decreases. A simulator that updates its
register continuously then achieves the same accuracy law as for
the sinusoid.

\begin{theorem}[OU finite-precision memory]
\label{thm:ou-precision}
Consider Eq.~\eqref{eq:dephasing} driven by a classical stationary OU
field with covariance $\sigma^2\ee^{-\lambda|t-s|}$, where
$\sigma,\lambda>0$. On any fixed $[0,T]$ with $T>0$, let
$L=\log(1/\varepsilon)$. For general quantum memory realizations,
\begin{equation}
 d_{\min}^{\mathrm{OU}}(\varepsilon)
   =\Theta_{\sigma,\lambda,T}\!\left(\frac{L}{\log L}\right)
 \qquad (\varepsilon\downarrow0).
 \label{eq:ou-precision}
\end{equation}
The upper bound is uniform over finite local instruments and
feedback. The lower bound uses a fixed interior reset and freely
timed finite instruments whose number may grow with $L$.
\end{theorem}

For the upper bound we realize the OU field with a vacuum oscillator
whose quadrature decays at rate $\lambda$ and receives independent
vacuum increments. The construction is related to damped-mode
representations of open dynamics \cite{garraway,tamascelli}.
Keeping the lowest $d$ levels gives an explicit finite-dimensional
Lindblad simulator. Starting at vacuum, at least $d$ qubit--oscillator
interactions in the Dyson expansion are needed to reach the truncation
boundary. The first omitted orders give the uniform bound
\begin{equation}
 \beta_d^{\mathrm{OU}}
   =\min\!\left\{1,\frac{2(\sigma T)^d}{\sqrt{d!}}\right\}.
 \label{eq:ou-beta}
\end{equation}

The lower bound uses the fact that the instantaneous field value
predicts the near future. A successful coherent filter on a short
past interval localizes that value around one of $m$ selected
centers. The future probe is short enough to suppress fresh OU
innovations. It can then distinguish the conditional phases with
sufficient accuracy to constrain the overlap of the simulator's
conditional memory states. The purity of their average is $O(1/m)$,
so a simulator needs dimension proportional to $m$. The unnormalized
probabilities used in the filter and channel tests give a separation
of at least $\exp[-C m\log(m+1)]$ at that dimension scale.
Appendix~\ref{app:ou} derives the oscillator bound and implements the
filter with finite point instruments. The oscillator may omit high
occupations because they are hard to reach in a fixed run. The
probe uses a different feature of OU dynamics: the field value at
the cut persists long enough to predict a short future phase.

Together, Theorems~\ref{thm:approx} and \ref{thm:ou-precision} give
matching resource laws for a conserved phase and a fluctuating
Gaussian field. They also make the same-spectrum result quantitative.
Two persistent dimensions still suffice at every tolerance for the
telegraph field, while the dimension for OU grows as the tolerance
shrinks.

Other stationary Gaussian fields can require substantially more
memory. For the triangular covariance $C(t)=(1-|t|)_+$, three
interventions already force $\dmin^{(3)}(\varepsilon)
=\Omega(\varepsilon^{-1/7})$ on every fixed window of length
$T>1$. Appendix~\ref{app:spectral-tail} relates the dimension to
the singular-value tails of the two Hankel kernels, and
Appendix~\ref{app:slepian} evaluates those tails for this field.

\subsection{Finite accuracy for the two Ramsey signs}

Restrict the OU experiment to Eq.~\eqref{eq:yy-law} with a fixed
reset and take the worst total variation error over duration pairs.
Write $d_\alpha^{YY}$ for its minimum generating dimension.

\begin{theorem}[Optimal compression of the OU Ramsey signs]
\label{thm:yy-precision}
On the fixed short interval of Theorem~\ref{thm:yy}, with freely
chosen durations and $L=\log(1/\varepsilon)$,
\begin{equation}
 \begin{aligned}
 d_{\rm cl}^{YY}(\varepsilon)&=(1+o(1))\frac{L}{2\log L},\\
 d_{\rm q}^{YY}(\varepsilon)&=(1+o(1))\sqrt{\frac{L}{2\log L}} .
 \end{aligned}
 \label{eq:yy-precision}
\end{equation}
\end{theorem}

The OU sign correlation is $v(a)v(b)\sinh[r(a)r(b)]$. Its first
$m$ odd powers leave an error of order
$\exp[-2m\log m+O(m)]$. The construction for
Theorem~\ref{thm:yy} stores these powers in $m$ traceless directions.
A matching singular-value estimate on a duration table fixes the
factor of two in Eq.~\eqref{eq:yy-precision}
(Appendix~\ref{app:yy}). In the full experiment the future can
also test the channels induced by conditional states. These tests
give the larger quantum dimension in Eq.~\eqref{eq:ou-precision}.

\subsection{Storage in bits}

The dimension laws give a one-shot storage cost with a worst-case
distortion constraint. In the language of rate--distortion theory
\cite{ratedist}, the reproduction is an entire causal process.
For an interface $\mathcal I$ define
\begin{equation}
 B_{\mathcal I}(\varepsilon)=
 \min_{\Xi:\,\Delta_{\mathcal I}(\Upsilon,\Xi)\le\varepsilon}
 \log_2\dim M_\Xi=\log_2\dmin^{\mathcal I}(\varepsilon).
 \label{eq:storage}
\end{equation}
The minimum uses common composable dynamics as in
Sec.~\ref{sec:framework}. Rounding up gives the number of qubits.
Here $\varepsilon$ controls record probabilities, whereas $\eta$ in
Eq.~\eqref{eq:record-cost} measures lost predictive information.
For the sinusoid at budget $n\ge4$ and OU with all finite tests,
\[
 B_{\mathcal I}(\varepsilon)=\log_2 L-\log_2\log L+O(1).
\]
The OU sign experiment alone halves these two logarithmic terms
for quantum storage. The telegraph field needs at most one bit.
For Slepian noise at $T>1$, even three interventions require
$B_{\mathcal I_3}(\varepsilon)\ge
\tfrac17\log_2(1/\varepsilon)-O(1)$. The static Cauchy realization
requires $\log_2(1/\varepsilon)+O(1)$ bits on the full interface.
For the successive $r$-mode experiment in Sec.~\ref{sec:jc},
the storage law is $r(\log_2 L-\log_2\log L)+O_r(1)$.

\section{Certification with a fixed intervention budget}
\label{sec:samples}

A simulation lower bound shows that every smaller register
disagrees with the target in some experiment. A certification
protocol must expose this disagreement within its intervention
budget and resolve it with finitely many runs. We quantify certification through the number
of independent runs needed to reject all candidates up to a given
dimension, with both error probabilities at most a fixed
$0<\alpha<1/2$. Each run includes the reset. A terminal reading
at the reset counts in that same intervention, while a later reading
costs one more. The two sides of the cut use separate local registers, and
past settings and outcomes are saved for analysis after the run.
Future controls are independent of past settings and outcomes
within a run. A finite design prescribes a list of complete
protocols. Before each run the experimenter selects one protocol
and records its index. The independence condition applies within
each selected protocol. Each run starts anew, and the selection
can depend on earlier runs. A repeatable clock,
when used, assigns a fixed actual time to each label with a deviation
at most $\delta$, preserves order within each side, and keeps the
cut and window endpoints fixed. Access to an endpoint as an
intervention depends on the interface. Coincident operations
retain their prescribed order.

\subsection{From continuous timing to a finite certification test}

Let $\delta_c(d)$ be the supremum of clock deviations for which a
finite number of runs can certify the target against dimension at most
$d$. At budget $n$ we also write this threshold as $\delta_{*,n}(d)$.
For a finite table $G$ of
permitted labels, let $\delta_G(d)$ be the corresponding threshold when
tests use only $G$. We assign threshold zero if certification is
impossible even at exact timing. The table retains the fixed anchors.
Its covering radius $h(G)$ is the supremum, over free labels, of
the distance to the nearest permitted grid label on the same side
of the cut.

\begin{proposition}[Timing threshold from a finite table]
\label{prop:threshold-grid}
Suppose the target has a uniform Lipschitz bound on its accessible
point-pairing coordinates at fixed intervention budget. The candidates
are continuous, composable joint CPTP propagations on the system and a
memory of dimension at most $d$, with arbitrary deterministic time
reparametrization allowed. Then
\begin{equation}
 \delta_G(d)\le\delta_c(d)\le\delta_G(d)+h(G).
 \label{eq:threshold-grid}
\end{equation}
On $G$, zero separation is equivalent to exact agreement of all
accessible statistics with one initial state and one common sequence of
adjacent channels in the same-dimension endpoint closure.
\end{proposition}

The table gives a physical test at resolution $h(G)$. Conversely,
a clock with an additional $h(G)$ of freedom can round every label
to that table. Any common realization of the complete table
statistics then reproduces the freely selected tests under the
rounded clock. This design grid can be refined, unlike the
fixed full-period grid in Sec.~\ref{sec:grid}.
Appendices~\ref{app:grid-comparison}, \ref{app:grid-samples}
and \ref{app:grid-enclosure} give the grid comparison, the
finite-sample test and the proof of Eq.~\eqref{eq:threshold-grid}.
For classes with a common time-continuity bound,
Appendix~\ref{app:common-continuity} gives a finite-design criterion
without the retiming assumption.

Suppose the phase frame returns to the identity at the cut and both
endpoints. If each of $G$ matched pairs of interior labels has the
same phase multiplier on every trajectory, both sides can share a
single memory space. Appendix~\ref{app:matched-grid}
constructs a single smooth realization of dimension
$3G+O(\sqrt G)$ for all three-intervention records, including
same-side controls. For the sinusoid this gives the necessary
timing bound $\delta_{*,3}\le (3/2+O(d_0^{-1/2}))P/d_0$
by rounding to equally spaced midpoint labels. Here it matters that one simulator matches the full table. Separate
fits of individual past--future matrices would not supply a common
process for the clock to conceal.

\subsection{Certifying sinusoidal memory}

We now ask how many runs suffice when the sinusoidal phase can be
accessed within each period. The same phase filter that lower-bounds
the simulation dimension gives a test using four interventions.
Appendix~\ref{app:witness} develops this test and the spectral
test available with three interventions.

\begin{theorem}[Four-intervention sample order]
\label{thm:samples}
Fix $A_0,P>0$ and $0<\alpha<1/2$. On $[0,2P]$ allow at most $n$
interventions per run, including a reset at $P$, with local ancillas
on each side.
Assume independent restarts and a classical record at the end of
each run. Let $S_{*,n}(d_0,\alpha)$ be the minimum number of runs
needed to reject the composite hypothesis $d\le d_0$ against
Eq.~\eqref{eq:periodic}, with each error probability at most $\alpha$.
For $n\ge4$,
\begin{equation}
 \log S_{*,n}(d_0,\alpha)
  =\Theta_{A_0,P,\alpha}\!\bigl(d_0\log(d_0+1)\bigr)
  \qquad (d_0\to\infty).
 \label{eq:samples}
\end{equation}
The upper bound also holds on a repeatable clock with
$\delta/P\le c/(d_0+1)$ for a sufficiently small constant $c$.
The cut is fixed. Each timing label has a common realized time across
settings and repetitions, including all readout choices at that time.
The shifts need not be known.
\end{theorem}

\begin{figure*}[t]
\centering
\includegraphics[width=\textwidth]{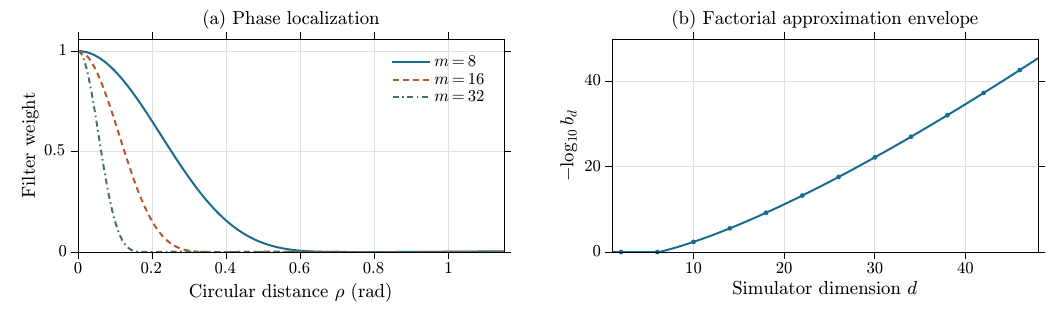}
\caption{\label{fig:precision}
(a) The target filter weight
$|\sin(m\rho/2)/(m\sin(\rho/2))|^4$ has angular width of order $1/m$.
Its integral is of order $1/m$, and its normalized second moment
is of order $1/m^2$. Thus increasing $m$ localizes the phase program
more sharply. (b) At $A_0T=2$, the Stirling bound
$d!\ge\sqrt{2\pi d}(d/\ee)^d$ gives
$b_d=\min\{1,2\ee^2\,2^d/[\sqrt{2\pi d}(d/\ee)^d]\}$ with
$\beta_d\le b_d$. The rapid decay illustrates why repeated runs are
needed to resolve the residual difference at larger $d$.}
\end{figure*}

The late harmonics of the phase have two roles. They are the first
responses that a small phase register misses, and their weak signal
sets the accuracy required of an experiment. Figure~\ref{fig:precision}
shows the localization of the filter and the size of the neglected
response.

\subsubsection{From a phase filter to a memory dimension}
\label{sec:sinprogram}

To show that four interventions suffice, we use the cut to separate
preparation of a phase-dependent memory state from testing the channel
it induces. Figure~\ref{fig:cut} shows the sequence. The past protocol uses a control qubit to compare two paths, each
with a single $X$ pulse at a different time. At the cut, a system
measurement selects a branch, after which the system is replaced by
half of a newly prepared maximally entangled pair. Taking a
quadratic combination of the measured path interference terms
reconstructs an unnormalized positive memory operator $X_i$.
The reconstruction uses different settings across runs; a single
run uses just two pulse times. Positivity holds for arbitrary
quantum candidates because the same combination can be obtained
from an amplitude sum of the corresponding physical paths.

For the target, the reconstructed state weights the phase by
$|h_i(\theta)|^2$, where $h_i$ is a linear combination of past
pulse responses. Fourier--Bessel interpolation chooses $h_i$
close to a squared Dirichlet amplitude centered at
$\theta_i=2\pi i/m$. Its normalized phase distribution has width of
order $1/m$ in root-mean-square circular distance. The number of
timing labels is $O(m)$, and the sum of the moduli of the
reconstruction coefficients is
$\exp[O_{A_0,P}(m\log(m+1))]$ (Appendix~\ref{app:interpolation}).
In Fig.~\ref{fig:precision}(a), the
peak narrows as $m$ grows, so the reconstructed program samples a
smaller neighborhood of $\theta_i$. The same narrowing demands more
precise interference data because the large coefficients amplify
errors in the raw statistics.

A single short future delay senses one sinusoidal component of the
phase. Two distinct delays give two linearly independent components.
At each delay the terminal Bell projection tests the channel that
would result from a specified phase $\theta_i$. A localized program
state therefore produces a Choi state close to the ideal unitary
channel. The inner-product constraint for quantum programming
\cite{nielsen,hillery,yang} bounds how much two such program states
can overlap when their ideal unitaries differ.

In detail, write $\sigma_i=X_i/\Tr X_i$ and
$D_{ij}=\min(|i-j|,m-|i-j|)$. Appendix~\ref{app:reconstruct}
constructs the positive operators $X_i$. For a candidate that
reproduces their reconstructed traces and channel losses to the
required precision, Appendix~\ref{app:overlap} gives
\begin{equation}
 \begin{gathered}
 \Tr(\sigma_i\sigma_j)\le \frac{C}{D_{ij}^2}\quad (i\ne j),\\
 \frac{1}{d}\le\Tr\!\left[\left(\frac{1}{m}\sum_i\sigma_i\right)^2\right]
 \le \frac{C'}{m},
 \end{gathered}
 \label{eq:purity}
\end{equation}
for constants independent of $m$. The first purity inequality is
Cauchy--Schwarz on the eigenvalues of the average memory state.
The upper purity bound follows from the summability of $k^{-2}$.
States for nearby phase labels may overlap, but the total overlap
per label stays bounded as more labels are resolved. Their average
must therefore have low purity, which forces $d\ge m/C'$ even for a
simulator using nonorthogonal states.

\subsubsection{One separation gap gives two resource bounds}

To turn the overlap bound into a test, we need enough accuracy in
both the reconstructed mass and the reconstructed channel loss.
The reconstruction can tolerate errors of order $m^{-3}$ in these
unnormalized quantities. After allowing for the coefficients
of the quadratic reconstruction, there is a constant $C_1$ such that
all models with $d\le c_1m$ differ from the target on at least one
four-intervention setting by total variation greater than
\begin{equation}
 \eta_m=\exp[-C_1m\log(m+1)] .
 \label{eq:gap}
\end{equation}
Taking $m$ proportional to $L/\log L$ with a sufficiently small
constant proves the lower half of Theorem~\ref{thm:approx}, already
at $n=4$. Taking $m$ proportional to $d_0$ and estimating the
required bounded statistics proves the upper bound of
Theorem~\ref{thm:samples}. Appendix~\ref{app:gap-test} derives the
separation gap and the statistical decision rule.

For the sample lower bound, use the $d_0$-phase realization from
Eq.~\eqref{eq:quadrature}. For two histories that have agreed up to
the current run, the next record laws have total variation at most
$\beta_{d_0}$, even if that run's setting depends on earlier records.
Coupling the two experiments run by run bounds their $S$-run distance
by $1-(1-\beta_{d_0})^S\le S\beta_{d_0}$. A test with each error at
most $\alpha$ needs distance at least $1-2\alpha$. Therefore
\begin{equation}
 S\ge\frac{1-2\alpha}{\beta_{d_0}}.
 \label{eq:sample-lower}
\end{equation}
Equations~\eqref{eq:gap} and \eqref{eq:sample-lower} match on the
logarithmic scale. In Fig.~\ref{fig:precision}(b), the analytic
upper envelope on the record distance falls rapidly with $d$ once
the factorial suppression sets in. A single run then has very
little power to distinguish the target from the phase-register
simulator. Repeated runs are needed to resolve the difference,
even when the intervention times are freely chosen.

With three interventions, one can still measure a Ramsey Gram matrix.
Its rank tests how many independent memory-operator directions the
experiment accesses. Resolving $d_0^2+1$ Fourier components gives the
exact-time upper bound in Table~\ref{tab:samples}, while relative
quadrature gives the lower bound in Eq.~\eqref{eq:relative-sample}.
Appendix~\ref{app:sinthree} derives the rank test.
Using both frequency signs sharpens the sample bound
(Appendix~\ref{app:two-sided-cost}). The weakest resolved spectral
weights set the required precision. The same idea applies to
other response kernels with controlled spectral tails.

\begin{proposition}[Two-sided spectral certification]
\label{prop:two-sided-spectrum}
In the two-period experiment, choose the two labels independently,
one over a full period on each side of the reset. Suppose a uniformly
bounded complex score from three interventions has target expectation
at the realized times $t,s$ given by
\begin{equation}
 K(t,s)=\sum_k p_k\ee^{2\pi\ii k(s-t)/P},
 \qquad p_k\ge0,\quad \sum_k p_k=1 .
\end{equation}
The sum is over integer frequencies. Assume
$p_k\asymp\exp(-a|k|^\beta)$ in both tails for fixed
$a>0$ and $\beta\ge1$. If the raw candidate kernel has rank at
most $r_0$, there is a three-intervention test, at fixed error
probability and repeatable clock tolerance $\delta\le cP/r_0$,
with sufficient log sample size
\begin{equation}
 2a(r_0/2)^\beta+O(r_0^{\beta-1}+\log(r_0+1)).
 \label{eq:spectral-cert}
\end{equation}
The two sides may have independent clock offsets.
\end{proposition}

Taking both frequency signs lets the test find $r_0+1$
independent directions without going beyond orders near $r_0/2$.
The weakest weights in that retained band set the precision
required of the Ramsey estimates (Appendix~\ref{app:spectral-cert}).
When the score is a product
of local scores, linearity of Eq.~\eqref{eq:cut} gives a candidate
kernel $\Tr(A_t B_s)$, with one operator from each side. Thus
$r_0=d_0^2$ suffices for a quantum memory and $r_0=d_0$ for a
classical register. For a sum of $h$ such products, subadditivity
of rank gives $h$ times these bounds.

\subsection{A compressed Ramsey kernel and the full three-intervention record}

The rank of a measured kernel can certify a minimum dimension.
To see how much information that kernel carries, we now ask the
converse question: can a physical memory attain its square-root
rank bound? For the sinusoid the answer can be compared with
another experiment at the same intervention budget.

\begin{proposition}[Physical compression of the sinusoidal Ramsey kernel]
\label{prop:ramsey-compress}
Put $A=A_0/\omega_0$. On each side of the cut use the same $G$
angular labels $\varphi_j=\varphi_0+2\pi j/G$ modulo $2\pi$,
$0\le j<G$. The complex Ramsey kernel of the stationary sinusoid
has minimum exact realization dimension $\Theta_A(\sqrt G)$.
A single smooth controlled-unitary process realizes the upper
bound, including the diagonal perfect echoes. For free timing,
the best uniform error for this kernel at dimension $d$ is
$\exp[-\Theta_A(d^2\log(d+1))]$.
With free timing, a same-side three-intervention echo separates the
constructed simulator from the target by a positive constant
at fixed $A>0$ for sufficiently large $G$.
\end{proposition}

The compressed simulator uses energy differences in a quantum
register to place many weak spectral weights in the kernel
(Appendix~\ref{app:ramsey-blocks}).
A same-side echo probes a different moment: an operation that
reverses a qubit coherence can double the phase exponent at a
single control time. More generally, under a three-intervention budget,
write $v_t$ for the scalar phase at a free label of a random
qubit dephasing process with trajectory-wise returns at the
anchors. Each path pair has a population difference in
$\{-1,0,1\}$, and an operation contributes the change of that
difference as an exponent of $v_t$. The accessible products
depend on whether the two free labels are before, across, or
after the reset. For instance, the same-side future moment
$v_t^2v_s^{-1}$ can be read, whereas $v_t^2v_s$ is not generated
by this ordered pair. A compact latent distribution can be
replaced by $O(G^2)$ original trajectories while preserving
all the moments of a table with at most $G$ labels per side.
Appendix~\ref{app:phase-products} gives the complete exponent
sets and the quadrature argument. Appendix~\ref{app:ramsey-echo}
derives the optimal kernel bounds and the echo separation.
The same physical compression extends to symmetric spectra with
weights comparable to $\exp(-a|k|^\beta)$ for $\beta\ge1$
(Appendix~\ref{app:kernel-tail-compression}).

\subsection{What the full record determines about memory}
\label{sec:path-memory}

The same-side echo rules out the particular Ramsey simulator above.
How tightly do all such experiments constrain the internal products
of a simulator? Consider the past half-window and use angular time
$t=\omega_0 t_{\rm phys}$. Label the more populated initial level by
0, with probability $p\ge1/2$, reversing the sign of $A=A_0/\omega_0$
if the levels are exchanged. A successful flip $F=\ket{1}\bra{0}$
at $t$, followed by selection of level 1 at the cut, has target
amplitude $\sqrt p\,g_t$ up to a common purification, where
\[
 g_t(\theta)=\exp\{\ii A[\sin\theta-\sin(\theta+t)]\}.
\]
We use the uniform circle measure and inner products linear in the
second argument. A pair of flips $F,F^\dagger$ at $t<s$ gives
$\sqrt p\,g_t\bar g_s$. Its interference with a single flip at $s$
reads $p\langle g_t,g_s^2\rangle$. Thus the square enters a measurable
overlap even though the experiment has only two free times.

For a candidate, purify the initial state and dilate the successive
channels on a common time table, keeping discarded outputs for the
calculation. Choose a past time $r$ between the early and late labels.
From level 1 at $r$, let $L$ be the free propagation block ending in
level 1 at the cut, and $T_s$ the block with $F^\dagger$ at $s>r$
ending in level 0. Both map the memory to the memory and the same
discarded outputs. Hence $D_s=T_s^\dagger L$ acts on the memory at
$r$. Let $W$ be the normalized path at $r$ obtained by flipping at
the start and selecting level 1 at $r$ (equivalently, use the
right limit at the start). Earlier purification legs carry identities.
The internal product we study is
\begin{equation}
 C_{ij}=\langle D_{s_i}^2 W,D_{s_j}^2 W\rangle .
 \label{eq:internal-square}
\end{equation}
The second application of $D_s$ is a matrix product within the
realization. The experiment measures overlaps with the early paths,
so the span of these paths determines how much of the product is
visible. In the sinusoidal model, a zero of a Bessel coefficient
removes a whole angular mode from this span.

\begin{proposition}[Identifiable squared responses of sinusoidal dephasing]
\label{prop:identified-squares}
Take $A\ne0$, exact timing, a $Z$-diagonal target initial state independent of
the phase, and finitely many distinct $s_i\in(r,2\pi)$ with $0<r<2\pi$. Let $Q$ project
onto the orthonormal modes
\[
 e_k(\theta)=\ee^{\ii A\sin\theta+\ii k\theta},\qquad J_k(-A)=0.
\]
Set $q_i=Qg_{s_i}^2$, $h_i=g_{s_i}^2-q_i$ and
$K_{ij}=\langle h_i,h_j\rangle$. Among finite-dimensional realizations
whose complete three-intervention record laws converge uniformly in
total variation to the target, the set of limits of
Eq.~\eqref{eq:internal-square} is exactly
\begin{equation}
 \bigl\{K+R:\ R\succeq0,\quad R_{ii}\le\norm{q_i}_2^2\bigr\}.
 \label{eq:square-set}
\end{equation}
Dimensions may grow and candidates may have initial system--memory
correlations. Every limit is attainable with smooth joint unitaries.
The inclusion in this set holds for any independent target initial state.
\end{proposition}

When every $J_k(-A)$ is nonzero, the data determine the entire
squared Gram matrix. If a mode is missing, every open late arc
contains a pair of labels with $\norm{q_i}_2\norm{q_j}_2>0$.
Even with both diagonal entries fixed at one, the possible limits
of $C_{ij}$ fill the disk centered at $K_{ij}$ with this radius.
Two sequences of realizations can therefore approach the same full
record while their internal products differ by the diameter of the
disk in the limit. Appendix~\ref{app:path-products} proves both
directions of the characterization.

\subsection{Path entanglement and certification}

We can constrain the cost of a realization directly from the paths
with one flip. Let $a_t\in M\otimes E$ be the unnormalized path at
the cut after selection of level 1. Here $E$ collects the initial
purification and all discarded outputs. For any $N$ linearly
independent such paths take an orthonormal basis $w_j$ of their span.
Introduce a label space $H$ of dimension $N$ and set
\begin{equation}
 \ket{\Psi}=\frac1{\sqrt N}\sum_{j=1}^N\ket j_H w_j,
 \qquad \sigma=\Tr_M\op{\Psi}.
 \label{eq:path-state}
\end{equation}
Changing the basis acts by a local unitary on $H$. A common
isometry on $E$ also preserves the trace norm of the partial
transpose $\sigma^\Gamma$, with $\Gamma=T_H$.

\begin{proposition}[Path entanglement and persistent memory dimension]
\label{prop:path-entanglement}
Every realization with $\dim M=d$ satisfies
\begin{equation}
 \frac Nd\le N\Tr\sigma^2\le\norm{\sigma^\Gamma}_1 .
 \label{eq:path-bound}
\end{equation}
\end{proposition}
\begin{proof}
The rank of $\sigma$ is at most $d$. Define $V\ket j=w_j$ and
$\Phi(X)=\Tr_M(VXV^\dagger)$. With $F_E$ the swap on $E\otimes E$,
expansion in matrix units gives
\[
 N\sigma^\Gamma=(\Phi^*\otimes\mathrm{id}_E)(F_E).
\]
The map on the right is unital and completely positive, so
$\norm{\sigma^\Gamma}_\infty\le1/N$. Partial transposition preserves
the Hilbert--Schmidt norm. Thus $\Tr\sigma^2\le
\norm{\sigma^\Gamma}_\infty\norm{\sigma^\Gamma}_1$.
\end{proof}

For fixed $B\ge1$ restrict the candidate realizations to those with
$\norm{\sigma^\Gamma}_1\le B$ for every independent finite family of
these past paths. This condition concerns the realization. The test
only measures pairs of paths. For example, if in a fixed memory basis
each row of the paths has a single common environment direction, tracing
out $M$ yields a separable mixture on $H\otimes E$ and $B=1$ suffices.

\begin{theorem}[Optimal three-intervention certification under bounded path entanglement]
\label{thm:path-certification}
For the stationary sinusoid at any fixed nonzero amplitude, any
independent target initial state and fixed $0<\alpha<1/2$, the above
class has
\begin{align}
 \log S_{*,3}^{(B)}(d_0,\delta,\alpha)
 &=\Theta(d_0\log(d_0+1)),\notag\\
 \delta_{*,3}^{(B)}(d_0)&=\Theta(P/d_0).
 \label{eq:path-orders}
\end{align}
The sample law holds uniformly for $0\le\delta\le cP/d_0$ with
sufficiently small fixed $c>0$. The two repeatable clocks may differ.
\end{theorem}

The test resolves $\lfloor Bd_0\rfloor+1$ independent paths.
Equation~\eqref{eq:path-bound} then excludes the entire restricted
class up to dimension $d_0$. Appendix~\ref{app:path-cert} gives
the precision estimate and the matching simulators.

\begin{counterexample}[Exact three-intervention realizations with negative partial transpose]
\label{ex:path-npt}
On any matched sinusoidal grid with at least six distinct interior
phases, the same complete three-intervention records admit both a
classical phase register with separable $\sigma$ and a realization
in which $\sigma^\Gamma$ has a negative eigenvalue for six paths.
\end{counterexample}

The second realization embeds a five-dimensional quantum register
in a mixture preserving all required two-label moments
(Appendix~\ref{app:path-npt}). Thus the records alone cannot
impose $B=1$ on every realization. Whether the unrestricted cost
reaches the order in Eq.~\eqref{eq:path-orders} remains open.

\subsection{A strict separation between three and four interventions}

For a different periodic process we can determine the cost for all
quantum candidates. Each time addresses a single latent variable,
and pairwise independence allows a quantum register to compress the
complete record at budget three. Consider a fixed smooth pulse train
repeated every $P$ on $[0,2P]$,
with reset at $P$. Pulse $j$ has a flat top, width
$w_j=c_\nu Pj^{-\nu}$ for $\nu>1$, and phase amplitude
$a_j=a_0(j+1)^{-j}$ for $0<a_0\le1/4$. Its sign is a Walsh character
of a common sequence of independent fair bits. Distinct characters
supply pairwise independent signs. Their products also encode the
underlying bits, which remain the same in the two periods. We specify
the phase path in Appendix~\ref{app:pulse}.

\begin{theorem}[Intervention-budget separation]
\label{thm:pulse}
For this periodic pulse process, at exact timing and fixed error
probability $0<\alpha<1/2$, the optimal number of independent runs to
exclude all persistent dimensions at most $d_0$ satisfies
\begin{equation}
 \log S_{*,n}^{\rm pulse}(d_0,\alpha)=
 \begin{cases}
  \Theta\bigl(d_0^2\log(d_0+1)\bigr), & n=3,\\
  \Theta\bigl(d_0\log(d_0+1)\bigr), & n\ge4 .
 \end{cases}
 \label{eq:pulse-samples}
\end{equation}
The constants can depend on the fixed pulse parameters and $\alpha$.
The bounds allow general quantum memory and adaptive choices across
runs. Proposition~\ref{cor:pulse-time} gives the matching timing orders.
\end{theorem}

The reset uses one of the three interventions, leaving at most two
variable times. For a truncation to $D^2-1$ pulses, a single $D$-dimensional
realization for $D$ a power of two reproduces every such protocol by
assigning the signs to traceless Pauli operators. A pair of different
signs is sampled independently in the classical process. In the
quantum model, the normalized trace of the corresponding Pauli product
vanishes and yields the same pair statistics. All three-intervention
records agree for the truncation, including protocols with both
variable times on the same side of the reset. Resolving the unseen
tail sets the necessary sample order. The three-intervention Ramsey
Gram matrix attains this order by probing $d_0^2+1$ directions.

The fourth intervention gives access to the interference of two past
control paths while retaining a future channel test. Combining their
cross terms reconstructs positive conditional states that select a
complete set of bit labels. For any two labels a future pulse reads a
differing bit. The channel test then constrains the overlap of their
physical programs. The dimension requirement is linear in the number
of labels, whereas the three-intervention trace can resolve a number
of operator directions quadratic in the dimension. The proof in
Appendix~\ref{app:pulses} turns these two counts into the sample laws in
Eq.~\eqref{eq:pulse-samples}.

The flat tops have a second use. The accumulated phase is constant
there, so the field vanishes while the control acts. On the target,
a pulse of duration $\tau$ centered at the nominal midpoint of
phase plateau $j$ reproduces the point statistics exactly for any center
error at most $\delta$ if
\begin{equation}
 \delta+\tau/2\le w_j/4 .
 \label{eq:plateau-margin}
\end{equation}
Proposition~\ref{prop:plateau-control} in Appendix~\ref{app:pulse}
gives sufficient control widths for both witnesses. The sample
bounds in Theorem~\ref{thm:pulse} count point interventions.
Extending them to a fixed number of control windows would require
accounting for the simulator's evolution during each pulse.

\subsection{A family with quadratic-to-linear certification scales}

The binary construction uses two features: pairwise independence
at distinct pulse labels, and the ability to recover a full latent
label from all the character responses. Both extend to several
phase values per pulse. Fix a prime $p$ and take a
sequence of independent uniform variables in $\mathbb F_p$. Each pulse
addresses one linear form, with one representative per projective
line. Distinct forms are pairwise independent, and all the characters
of the first $k$ coordinates are recovered by collecting the nonzero
multiples of the first $M_k=(p^k-1)/(p-1)$ lines. Several plateaus
resolve the $p$ values of each form. The construction is specified in
Appendix~\ref{app:field-pulses}.

\begin{theorem}[Finite-field pulse family]
\label{thm:field-pulses}
For the disjoint pulse windows and smooth profiles of
Appendix~\ref{app:field-pulses}, let $a_j$ and $w_j$ be the
nonincreasing amplitudes and widths specified there, and set
$\Phi(j)=\log(1/a_j)$. Assume $\log(j+1)=O(\Phi(j))$ and that both
$\Phi(j)$ and $w_j$ are comparable at indices differing by a fixed
factor. For fixed budget and error probability, the optimal exact-time
log sample sizes and timing thresholds obey
\begin{equation}
\begin{array}{c|cc}
n & \log S_{*,n} & \delta_{*,n} \\ \hline
3    & \Theta(\Phi(d_0^2)) & \Theta(w_{d_0^2})\\
\ge4 & \Theta(\Phi(d_0)) & \Theta(w_{d_0})
\end{array}
\label{eq:field-pulse-laws}
\end{equation}
The sufficient sample orders also hold at a sufficiently small fixed
fraction of their timing scales. For the truncation to the first $M_k$
lines, the exact three-intervention minimum dimension lies between
$\lceil p^{k/2}\rceil$ and $p^{\lceil k/2\rceil}$, and is $p^{k/2}$
for even $k$. With four or more interventions the exact minimum is
$p^k$. These dimensions refer to the entire budgeted interface and
allow general quantum memory.
\end{theorem}

For even $k$, the same finite process therefore needs either
$p^{k/2}$ or $p^k$ dimensions, depending on which interventions are
available. The asymptotic sample separation comes from this exact
compression mechanism: the three-intervention simulator matches
two-variable data, whereas the four-intervention test checks the states
indexing all $p^k$ latent labels. The envelope $a_j$ sets the strength of
the weakest response needed in the test; $w_j$ sets the time resolution
needed to reach it. For example, $a_j=a_0\ee^{-c j^\beta}$ and
$w_j\asymp Pj^{-\nu}$ with $\beta>0$ and $\nu>1$ give log sample
orders $d_0^{2\beta}$ and $d_0^\beta$, and timing scales
$P/d_0^{2\nu}$ and $P/d_0^\nu$, respectively.

With all finite local protocols, the complete truncation has
$D_c=p^k$ and prediction slope $(p^k-1)/2$. For the infinite
train with $a_j=a_0\ee^{-c j^\beta}$ the prediction cost is
$\Theta(\ell^{1+1/\beta})$ for both encoders. The Walsh train
and its grouped-width version have cost $\Theta(\ell^2/\log\ell)$
at exact timing. Appendix~\ref{app:pulse-cost} relates these
rates to the number of accessible pulse labels. The binary
analytic echo considered below has only one hidden sign and
therefore slope $1/2$ whenever both sides resolve it.

\subsection{Sample cost up to the timing threshold}

For fields with $\mathbb E\sup_t|\xi(t)|^2<\infty$,
Appendix~\ref{app:threshold-samples} bounds the sample cost from
below near the timing threshold. For pulses, the width sets the
threshold and the profile sets the surviving phase. For the binary
Walsh family, take the full support widths
$w_j=c_\nu P4^{-\nu\lfloor\log_4 j\rfloor}$, with $\nu>1$ and
$\sum_jw_j=P/8$. Thus $w_j\asymp Pj^{-\nu}$, and the width
decreases from one group $[4^l,4^{l+1})$ to the next.
The amplitudes remain $a_j=a_0(j+1)^{-j}$.

\begin{theorem}[Sample--timing law for grouped widths]
\label{thm:pulse-tradeoff}
For the nonincreasing grouped widths above, let
$\psi\in C^\infty(\mathbb R)$ satisfy $\psi(u)>0$ for
$0<u<1$ and $\psi(u)=0$ for $u\notin(0,1)$. Assume $\psi$ is
symmetric about $1/2$, nondecreasing on $[0,1/2]$, and
$\psi(1/2)=1$.
Let $D$ be the largest power of two at most $d_0$, and put $k=D^2$ for
$n=3$ and $k=D$ for any fixed $n\ge4$. The exact timing threshold is
$\delta_*=w_k/2$. For $0\le\delta<\delta_*$, write
$R(\delta)=\psi(1/2-\delta/w_k)>0$. Then
\begin{multline}
 \log(1+S_{*,n}(d_0,\delta,\alpha))\\
 =\Theta\!\left(k\log(k+1)+\log[1/R(\delta)]\right).
 \label{eq:pulse-tradeoff}
\end{multline}
At and above $\delta_*$ no finite number of runs suffices.
\end{theorem}

Appendix~\ref{app:pulse-tradeoff} proves the necessary bound with a
single time map and a single low-dimensional process for all allowed
tests. The sufficient four-intervention test first calibrates the
surviving phase and then tests conditional programs. Two smooth profiles
with the same width and amplitude scales can thus have different sample
costs near the same threshold. For example, a profile with
$-\log\psi(u)\asymp u^{-s}$ near its edge, $s>0$, contributes a term
of order $(w_k/(\delta_*-\delta))^s$ to the log sample size.

\subsection{Critical exponents of analytic certification experiments}

The pulse-edge result depends on the smooth profile. Analytic data
give a different constraint when the experiment uses a fixed table
and design. Let $\delta_{\mathcal D}$ denote the threshold of one
finite, randomized design $\mathcal D$, with settings and outcomes
recorded but not actual times. This threshold may be lower than the
threshold of all tests on the same table.

\begin{proposition}[Rational exponent for a fixed design]
\label{prop:analytic-design}
Suppose the target record probabilities extend analytically near
each closed ordered timing region and the candidate record family
for $\mathcal D$ is fixed, compact, and semialgebraic. If the minimum
squared Hellinger distance $\gamma_{\mathcal D}(\delta)$ is positive
just below a finite positive $\delta_{\mathcal D}$ and zero there, then
\begin{equation}
 \gamma_{\mathcal D}(\delta)
  =c(\delta_{\mathcal D}-\delta)^\beta[1+o(1)],
 \qquad \beta\in\mathbb Q_{>0},\ c>0 .
\end{equation}
At fixed error probability, repeated use of $\mathcal D$ requires
and suffices with $\Theta((\delta_{\mathcal D}-\delta)^{-\beta})$
runs. If the target record law is Lipschitz in Hellinger distance
with respect to the actual times, then $\beta\ge2$.
\end{proposition}

For a fixed design the optimized Hellinger gap is a definable
function of the timing tolerance. Its first nonzero power sets
the required number of runs.
Appendix~\ref{app:analytic-design} derives this power for
fixed-dimensional joint-unitary candidates and for the
finite-table relaxation with arbitrary adjacent CPTP channels.
The relaxation treats those channels as free parameters, so its
record family is specified directly on the table.

Optimizing over experiments can change which responses govern
the opening of the gap. A family with an exact end echo
allows this optimization explicitly and relates the resulting
exponent to the order of the phase return.

\begin{proposition}[Global exponents at a fixed end echo]
\label{prop:analytic-echo}
For a binary random phase $\pm A\sin^m(\pi t/P)$, where $0<A\le1$
and $m$ is a positive integer, fix the reset at $P$ and allow an
optional anchored readout at $2P$ that counts towards the budget when used. Against
all dimension-one CPTP candidates, the timing threshold is $P/2$.
For any fixed $n\ge2$, the optimal sample size near threshold is
$\Theta((P/(P/2-\delta))^{2m})$. The stationary sinusoidal process
at any fixed nonzero amplitude obeys the same result with exponent
two in this anchored interface.
\end{proposition}

The exact end echo requires a candidate to undo the intermediate
Choi mixing. The population away from the ideal Bell state is
quadratic in the surviving phase, which vanishes to order $m$ near
the anchors. Appendix~\ref{app:analytic-echo} constructs a single clock
that gives the matching lower bound for all allowed protocols.

The end anchor itself is a resource. For the stationary sinusoid
with no access to the start and end anchors, the three-intervention
threshold for excluding one-dimensional memory is still $P/2$
in the following cases: a pure initial state with nonzero
$Z$ coherence at any fixed nonzero amplitude, or a full-rank
initial state or $Z$ eigenstate at sufficiently small fixed
amplitude. The corresponding global sample exponents are two
and four, respectively (Appendix~\ref{app:open-echo}).
Initial coherence supplies a pure-state echo at the cut. Without
this purity test, the optimized certification cost can instead
be set by correlations between two weak local responses.

\begin{table*}[t]
\caption{\label{tab:samples}Independent runs to exclude persistent
memory dimension at most $d_0$ with each error probability bounded by a
fixed $0<\alpha<1/2$. The cut and any separate terminal reading count as interventions.
Times in this table are exact. Entries give the order or bounds
on $\log S_{*,n}$. The bounded row imposes the fixed path condition
of Theorem~\ref{thm:path-certification} at both budgets. The other
rows allow all quantum realizations.}
\begin{ruledtabular}
\begin{tabular}{lll}
Process and candidate class & At most three interventions & At most four interventions \\
\colrule
Stationary sinusoid, unrestricted
  & $\Omega(d_0\log(d_0+1))$, $O(d_0^2\log(d_0+1))$
  & $\Theta(d_0\log(d_0+1))$ \\
Stationary sinusoid, bounded $\norm{\sigma^\Gamma}_1$
  & $\Theta(d_0\log(d_0+1))$ & $\Theta(d_0\log(d_0+1))$ \\
Smooth periodic pulses, unrestricted
  & $\Theta(d_0^2\log(d_0+1))$ & $\Theta(d_0\log(d_0+1))$
\end{tabular}
\end{ruledtabular}
\end{table*}

Table~\ref{tab:samples} compares certification costs, whereas
Table~\ref{tab:results} collects the memory dimensions required for
simulation. The latter question also arises when the memory is
carried by excitations in a quantum mode, rather than by a latent
dephasing field.

\begin{table*}[t]
\caption{\label{tab:results}
Persistent memory costs for the access interfaces in the text. An exact dimension
of one means that no persistent register beyond the observed
system is needed.}
\begin{ruledtabular}
\begin{tabular}{p{.32\textwidth}p{.33\textwidth}p{.27\textwidth}}
Process or interface & Common observations or access restriction
                     & Minimum persistent dimension \\
\colrule
Stationary Gaussian dephasing
  & Finite nonzero power, three freely timed interventions
  & $\infty$ exactly, finite for every $\varepsilon>0$ \\
Telegraph / Ornstein--Uhlenbeck
  & Identical Lorentzian spectra & $2$ / $\infty$ exactly \\
OU: two $Y$ signs
  & $N$ common short positive durations
  & $\lceil\sqrt{N+1}\rceil$ (q), $N+1$ (cl) \\
OU: two $Y$ signs, finite error
  & Free short durations, $L=\log(1/\varepsilon)$
  & $\sim\sqrt{L/(2\log L)}$ quantum \\
Slepian field: finite error
  & Three interventions, $T>1$
  & $\Omega(\varepsilon^{-1/7})$ \\
$K$ telegraph fields / Gaussian sum
  & Identical Lorentzian mixture, distinct signed sums of amplitudes
  & $2^K$ / $\infty$ exactly \\
Dephasing semigroup / quasi-static Cauchy field
  & Identical free reduced channels & $1$ / $\infty$ exactly \\
Quasi-static Cauchy field
  & All finite tests & $\Theta(1/\varepsilon)$ \\
Stationary sinusoid: full-period grid
  & Identity process on every grid test & $1$ exactly \\
Stationary sinusoid: free timing
  & Fixed two-period observation window & $\infty$ exactly \\
Stationary sinusoid: finite error
  & Two periods, intervention budget $n\ge4$
  & $\Theta(\log(1/\varepsilon)/\log\log(1/\varepsilon))$ \\
Ornstein--Uhlenbeck: finite error
  & All finite point instruments on $[0,T]$
  & $\Theta(\log(1/\varepsilon)/\log\log(1/\varepsilon))$ \\
Single exchange-coupled spin
  & Three interventions, $\varepsilon<\sqrt p/2$, $p>0$
  & $2$ \\
Jaynes--Cummings interaction
  & All finite tests, fixed vacuum loss rate $\lambda\ge0$
  & $\infty$ exactly, $\Theta(L/\log L)$ for small $\varepsilon$ \\
$r$ successive Jaynes--Cummings modes
  & Fixed write and read blocks, all finite tests
  & $\Theta_r((L/\log L)^r)$ at finite error \\
$r$ successive Jaynes--Cummings modes
  & At most $n$ interventions
  & $\Theta_r(n^r)$ exactly as $n$ grows
\end{tabular}
\end{ruledtabular}
\end{table*}

\section{Quantum memory beyond dephasing}
\label{sec:jc}

An excitation can leave the probe before the reset and return
afterwards. We first compare two environments that transmit a
single excitation in exactly the same way. Repeated writes
then reveal their different storage capacities.
Appendix~\ref{app:quantum} derives the memory and prediction
bounds from these transfer experiments.

\subsection{A single spin as a memory}
\label{sec:spin}

Let a qubit exchange excitations with a spin initially in its
ground state through
$H=g(\sigma_+\tau_-+\sigma_-\tau_+)$, where $\tau_\pm$ act on
the spin and $g$ is real and nonzero. Start the qubit in its
ground state. Prepare an input at time $-a$ relative to the cut,
replace the qubit by its ground state at the cut and read it at
$b$. In the one-excitation sector the transfer amplitude in time
$t$ is $-\ii\sin(gt)$. Up to a known phase the resulting channel
is amplitude damping with survival probability
$p=\sin^2(ga)\sin^2(gb)$. The other branches leave the excitation
in the discarded qubit or in the spin.

\begin{proposition}[Single-spin memory]
\label{prop:spin}
Choose $a,b$ with $p>0$ inside any two positive half-windows.
At the ground-state reset,
\begin{gather}
 D_c=4,\qquad
 \dmin^{(3)}(\varepsilon)=\dmin(\varepsilon)=2
 \quad(0\le\varepsilon<\sqrt p/2),\notag\\
 \mathcal R_\alpha(\eta)\sim\tfrac32\log_2(1/\eta).
 \label{eq:spin-cost}
\end{gather}
The last assertion uses all finite local protocols and holds
for both encodings.
\end{proposition}

Indeed the linear part of the Bloch map has diagonal
$(\sqrt p,\sqrt p,p)$. Spanning input states and measurement
effects therefore give rank four, and the spin realizes the
upper bound. The two $X$ eigenstates give terminal $X$ laws at
TV distance $\sqrt p$ after phase correction. A dimension-one
candidate gives the same law for either preparation after the
reset, proving the finite-error claim by the triangle inequality.
Theorem~\ref{thm:rank-cost} gives the last line. A telegraph
sign uses the same dimension but has only one independent
posterior coordinate.

On a short symmetric window of half-length $t$, the best
dimension-one error is of order $g^2t^2$ already at budget three.
For the upper bound omit the coupling. All first-order terms
trace to zero on the ground-state spin, and the instrument
expansion as in Appendix~\ref{app:dyson} bounds the remaining
record error by $\sum_{k\ge2}(4|g|t)^k/k!$ for every finite
protocol. Taking $a=b=t/2$ gives the matching lower bound.

The same short window permits a sharp certification test.
For fixed $g\ne0$ and $t\downarrow0$, excluding dimension one
at fixed error probability takes
\begin{equation}
 S_{*,n}(1,\alpha)=\Theta((|g|t)^{-2}),\qquad n\ge3 .
 \label{eq:spin-cert}
\end{equation}
This order holds for repeatable clock errors at most $ct$ for a
sufficiently small constant $c>0$. The upper bound uses a phase reversal
halfway from preparation to the cut. The spin returns the
excitation coherently, while a memoryless process capable of
this echo must have nearly equal upward and downward transition
probabilities without the reversal. The experiment reads and
replaces at the cut (Appendix~\ref{app:spin-cert}).

\subsection{Repeated excitation transfer}

Replace the spin by a vacuum oscillator with resonant Jaynes--Cummings
interaction \cite{jc}
\begin{equation}
 H=g(\sigma_+a+\sigma_-a^\dagger),\qquad g\in\mathbb R\setminus\{0\},
 \label{eq:jc}
\end{equation}
with the oscillator initially in vacuum and the qubit initially in
its ground state. Exact auxiliary-mode representations are widely
used in open-system simulation \cite{garraway,tamascelli,pleasance}.
Bounds for continuum discretization address the approximation of
specified dynamics \cite{woods}. Here the question is how many
persistent degrees of freedom any process-equivalent simulator
must retain.

Fix an interior cut and an arbitrary integer $N$. Choose a duration
$\tau$ such that $N\tau$ fits on either side and
$0<|g|\sqrt N\,\tau<\pi/2$. A past writing step prepares the qubit
excited, evolves for $\tau$, and records successful transfer when
the qubit is found in the ground state. If the oscillator has
$k-1$ excitations, the transfer succeeds with probability
$s_k=\sin^2(|g|\sqrt k\,\tau)$ and leaves $k$ excitations.
A future reading step starts with the qubit in its ground state
and tests for excitation, removing one oscillator quantum on
success. Sequential excitation transfer and number-dependent
Rabi oscillations have been observed in the underlying physical
systems \cite{brune,hofheinz}.

Take past setting $i$ to consist of $i$ writes ending at the cut,
and future setting $j$ to consist of $j$ reads beginning there.
The qubit is reset to the ground state at the cut. With
$A_i=\prod_{k=1}^i s_k$, the joint probability that all selected
writes and reads succeed is
\begin{equation}
 H_{ij}=
 \begin{cases}
  A_i\displaystyle\prod_{r=0}^{j-1}s_{i-r},&j\le i,\\
  0,&j>i .
 \end{cases}
 \label{eq:jc-triangle}
\end{equation}
The matrix is triangular with positive diagonal $A_i^2$. A spin
cannot accept the second consecutive successful write. The
oscillator can accept arbitrarily many. The zeros in the matrix
express excitation conservation during readout. After $i$ successful
writes, at most $i$ reads can succeed. The oscillator retains that
record through the qubit reset. Since $N$ is arbitrary, the exact
persistent dimension is infinite on every positive window containing
an interior reset. The Hamiltonian is a direct sum of finite excitation
blocks, which yields a well-defined cPT despite its unbounded spectrum. Its strongly continuous
unitary propagator acts continuously by conjugation on trace-class
operators, which gives the point limits in
Proposition~\ref{prop:point}. Each finite test needs only finitely many excitation blocks.
Obtaining rank $N$ for every $N$ uses rare write-and-read events
that are legitimate at exact precision. This raises the natural
finite-accuracy question: how much does the record change when
large occupations are discarded?

\subsection{Finite-accuracy memory of vacuum-damped modes}

The excitation argument above shows how a coherent mode can retain
an unbounded exact record. To bound finite-accuracy memory for
linearly coupled damped modes, the relevant quantity is how many
excitations can be reached within one run. Occupation truncation
controls bosonic dynamics \cite{tongtrunc}; here we use it to bound
the error in all finite instrument records of one cPT realization.

\begin{proposition}[Vacuum occupation truncation]
\label{prop:vacuum-trunc}
Let a finite-dimensional system couple to $r$ vacuum modes through
\begin{equation}
 H_{\rm int}(t)=\sum_{j=1}^{r}
 \bigl[L_j(t)\otimes a_j^\dagger+L_j(t)^\dagger\otimes a_j\bigr],
\end{equation}
with bounded, piecewise continuous coefficients, bounded piecewise
continuous system Hamiltonian, oscillator frequencies $\omega_j$,
and independent vacuum losses $2\lambda_j\mathcal D[a_j]$,
$\lambda_j\ge0$. Write $\mathcal D[a](X)=aXa^\dagger-
\{a^\dagger a,X\}/2$ and
$\Lambda=2T\sum_j\sup_t\|L_j(t)\|$. For every integer $q\ge1$,
the projection to total persistent occupation below $q$ gives a
common continuous realization with
\begin{gather}
 d_q=\binom{q+r-1}{r},\notag\\
 \operatorname{dist}_T(\Upsilon,\Upsilon_q)
 \le\min\{1,2\Lambda^q/\sqrt{q!}\}.
 \label{eq:vacuum-trunc}
\end{gather}
The distance is uniform over finite point instruments and local
feedback. For fixed $r$, it implies
$d_{\min}(\varepsilon)=O((L/\log L)^r)$ with
$L=\log(1/\varepsilon)$.
\end{proposition}

Appendix~\ref{app:vacuum-trunc} compares the full and truncated
processes in a common vacuum dilation. Passive loss can
redistribute excitations but cannot create them, so reaching the
truncation boundary requires $q$ active couplings even under
system control. The same mechanism that suppresses high orders
in the OU simulator gives an error bound for noncommuting
quantum environments. For example, with one mode and
$L_1=gZ/2$, the free quadrature $X=a+a^\dagger$ obeys
$[X(t),X(s)]=-2\ii\ee^{-\lambda(t-s)}\sin[\omega(t-s)]\Id$ for
$t\ge s$. For nonzero $\omega$, the quadratures at distinct times need not
commute. The occupation bound applies directly to this quantum
memory. For finite control pulses, the truncated coupling grows
at most as $\sqrt q$. We can thus choose the cutoff first and
then the pulse width to reach any prescribed accuracy
[Eq.~\eqref{eq:vacuum-control} in Appendix~\ref{app:vacuum-trunc}].

\subsection{Predicting records of a quantum environment}
\label{sec:jc-record}

In the Gaussian examples a local measurement updates the
observer's distribution over a field. For a quantum environment
it can prepare a conditional state with coherences between
different occupation numbers. How much information about this
state does an observer need to predict future measurements?
We first keep the classical records and either encoding class of
Eq.~\eqref{eq:record-cost}. The supremum $\mathcal R_\alpha$
again allows all finite local protocols at a fixed interior reset.

\begin{theorem}[Prediction and simulation of quantum modes]
\label{thm:jc-record}
On a fixed window, for the $r$ modes of
Proposition~\ref{prop:vacuum-trunc}, with $\ell=\log(1/\eta)$,
\begin{equation}
 \mathcal R_\alpha(\eta)=
 O\!\left(\ell\left(\frac{\ell}{\log\ell}\right)^{2r}\right)
 \quad(\alpha=\mathrm{cl},\mathrm q).
 \label{eq:mode-record}
\end{equation}
For the resonant Jaynes--Cummings model of Eq.~\eqref{eq:jc},
including any fixed vacuum loss $2\lambda\mathcal D[a]$ with
$\lambda\ge0$, on any fixed positive window,
\begin{equation}
 \begin{aligned}
 \mathcal R_\alpha^{\rm JC}(\eta)
   &=\Theta\!\left(\frac{\ell^3}{(\log\ell)^2}\right),\\
 d_{\min}^{\rm JC}(\varepsilon)
   &=\Theta\!\left(\frac{L}{\log L}\right),
   \qquad L=\log(1/\varepsilon).
 \end{aligned}
 \label{eq:jc-rates}
\end{equation}
The simulation law holds for all finite tests and also with a
compulsory ground-state reset at a fixed interior cut.
For every fixed $r$, a single qubit coupled successively to $r$
independent resonant modes with nonzero couplings and fixed
vacuum losses attains both general upper bounds. With one
write block and one read block per mode as specified below,
\begin{align}
 d_{\min}(\varepsilon)
 &=\Theta_r((L/\log L)^r),\notag\\
 \mathcal R_\alpha(\eta)
 &=\Theta_r\!\left(\ell(\ell/\log\ell)^{2r}\right).
 \label{eq:multi-rates}
\end{align}
Here and below constants can depend on all fixed model parameters
and the window.
\end{theorem}

Retaining occupations $0,\ldots,q-1$ leaves $q^2-1$ real state
parameters for one mode. The upper bound quantizes the conditional
state and controls the entropy in the discarded tail. Counting
excitations probes the populations. To probe a relative phase,
we prepare a superposition of two strings of incoming qubits
with different excitation numbers. Interference then reveals an
off-diagonal matrix element. Local binary measurements resolve
all $q(q-1)$ such real directions. Their joint strength fixes both rates in
Eq.~\eqref{eq:jc-rates} (Appendix~\ref{app:jc-record}).
The protocols can use more interventions as the tolerances fall.

For the multimode example take $r$ disjoint interaction blocks
strictly inside each half-window, one per mode. Leave positive
idle gaps between blocks, at the window endpoints and on both
sides of the cut.
In a block only its assigned coupling $g_j$ is on, for a fixed
time $t_j>0$ with $|g_j|t_j<\pi/4$. Work in the resonant rotating
frame. The gaps allow ground-state replacements between blocks.
The schedule is fixed before choosing either tolerance. During
the wait between writes and reads a stored excitation may decay.
If all selected transfers succeed, the matrix of joint success
probabilities has support only on read counts componentwise
bounded by the write counts. Its diagonal is positive because
the trajectory with no loss and all transfers successful has
positive probability. Thus the exact dimension is infinite.
The coherent protocol in Appendix~\ref{app:multi-jc} resolves
the matrix elements between different occupation vectors.

\begin{corollary}[Intervention and certification costs of excitation transfer]
\label{cor:jc-budget}
For this family and for the single resonant mode ($r=1$) with
fixed vacuum loss, $\dmin^{(n)}(0)=\Theta_r(n^r)$ as $n$ grows.
Put $m_0=d_0^{1/r}$. At any budget $n\ge C_r m_0$,
\begin{align}
 \log S_{*,n}(d_0,\alpha)&=\Theta_r(m_0\log(m_0+1)),\notag\\
 \delta_{*,n}(d_0)&=\Theta_r(1/m_0).
 \label{eq:jc-cert}
\end{align}
The sample order holds also for repeatable clock errors bounded
by a sufficiently small constant times $1/m_0$.
\end{corollary}

Each operation on the qubit can add at most one excitation.
Conversely, subdividing the blocks into $m$ slots accesses
$(m+1)^r$ occupation vectors. The proof in
Appendix~\ref{app:multi-jc} uses slot lengths bounded above and
below by constant multiples of $1/m$. It covers clocks whose
actual slot lengths are unknown to the experimenter.

\subsection{A quantum information bottleneck at the reset}
\label{sec:jc-quantum}

Now let the past laboratory retain a quantum output $A$ and
the future laboratory a quantum output $B$. The past laboratory
isolates $A$ from all subsequent operations on the process.
The laboratories have independent initial resources. They choose
local tomographic settings independently, each after isolating
its output. All settings thus probe the same state $\rho_{AB}$,
and the original interface suffices to infer its entries.
The reset gives a channel from $M$ to $B$, hence
\begin{equation}
 I(A:B)\le I(A:M)\le 2\log_2 d .
 \label{eq:quantum-cut-info}
\end{equation}
The last step uses the entropy triangle inequality. A classical
persistent register gives a separable state on $AB$.

To compress a quantum output, let $R$ purify $\rho_A$ in a
separate evaluation of the encoder cost. In the quantum
information bottleneck \cite{grimsmo,ratedist} we use
\begin{equation}
 \begin{aligned}
 \mathcal B_\alpha(\eta;\rho_{AB})
 &=\inf_{\mathcal E:A\to Q} I(R:Q),\\
 I(A:B)&-I(Q:B)\le\eta .
 \end{aligned}
 \label{eq:quantum-bottleneck}
\end{equation}
The same channel acts on the purification for the cost and on
$\rho_{AB}$ for the constraint. It may output a classical label
(a measurement) or a quantum register. The cost counts mutual
information in bits. Keeping one half of a Bell pair intact costs
two such bits and uses one qubit.

\begin{proposition}[Coherent prediction through a reset]
\label{prop:jc-quantum}
For every input dimension $N\ge2$ the single Jaynes--Cummings mode
admits a local protocol on any positive pair of half-windows
with $\rho_A=\Id/N$ and
\begin{equation}
 \mathcal B_{\rm q}(0;\rho_{AB})=2\log_2 N .
 \label{eq:jc-qib}
\end{equation}
Lossless encoding requires a quantum output of dimension at
least $N$, and every measurement on $A$ incurs positive loss.
For the $r$-mode construction the corresponding statements hold
with total input dimension $N=(m+1)^r$ for $m$ slots per block.
The single spin realizes the two-level experiment.
For $N=2$ let $p>0$ be the probability of transferring
an excitation through both slots. Without loss in the mode,
$p=\sin^2(ga)\sin^2(gb)$ for write and read times $a,b$.
Even with unlimited classical storage
the least possible loss is
\begin{equation}
 \begin{aligned}
 \eta_{\rm cl}^{\min}
 &=1-h_2((1-p)/2)\\
 &\quad+h_2\!\left((1+\sqrt{1-p(1-p)})/2\right)>0 .
 \end{aligned}
 \label{eq:jc-discord}
\end{equation}
\end{proposition}

For two levels a Bell preparation, a ground-state replacement
and a readout suffice. Together they realize an amplitude-damping
channel across the reset, with transfer probability $p$ fixed
by the two interaction times. The partial transpose of the two
outputs has eigenvalue $-p/2$. Thus any nonzero transfer witnesses
quantum memory even if a simulator has unlimited classical storage.
When $p=1$, the outputs form a Bell
pair and any classical encoder loses at least one bit. For weak
transfer $I(A:B)$ tends to zero, yet exact preservation for every
$p>0$ still requires the full qubit. The minimum classical loss
is the one-sided quantum discord with measurements on $A$
\cite{discord,henderson}. Appendix~\ref{app:jc-record} derives it
and proves Eq.~\eqref{eq:jc-qib} from the same transfer amplitudes
that control the classical records.

This entanglement witness has a finite error margin for the
spin and for any one of the successive modes. In the latter
case use one write and one read on the selected mode and fresh
ground-state probes elsewhere. A wait of length $s$ contributes
$\ee^{-2\lambda s}$ to $p=|b_1(a)b_1(b)|^2\ee^{-2\lambda s}$
with the amplitudes in Appendix~\ref{app:jc-record}. Let $W$
be the partial transpose of the projector onto the negative
eigenvector of $\rho_{AB}^{\Gamma}$. Its expectation is $-p/2$
on the target and nonnegative on every separable output.
Since $\Tr W^2=1$, its sixteen Pauli-product coefficients
have squared sum $1/4$ and absolute sum at most two. Each
expectation changes by at most $2\varepsilon$ in the record
metric. Hence even an arbitrarily large classical memory incurs
error at least $p/8$.

Partial transfer changes the shape of the cost curve near zero
loss. A small incoherent excitation of the past output can save
more information than erasing the output on a random fraction
of runs.

\begin{corollary}[Small loss under partial transfer]
\label{cor:partial-qib}
For the two-level experiment with a spin or a mode, uniformly for
$0<p\le p_0<1$ as $\eta/p\to0$,
\begin{equation}
 2-\mathcal B_{\rm q}(\eta;\rho_{AB})
 =\Theta_{p_0}\!\left(\frac{\eta}{p}\log_2\frac p\eta\right).
 \label{eq:partial-qib}
\end{equation}
At $p=1$ the saving is $\min\{\eta,2\}$. At $p=0$ the cost is zero.
\end{corollary}

Two complementary readouts on $B$ constrain the same recovery
map on the compressed register. Their errors bound the loss of
Bell fidelity (Appendix~\ref{app:partial-qib}).

\section{Discussion}
\label{sec:discussion}

A system reset removes the qubit's state while leaving its
environment free to influence later measurements. A phase that
cancels over a full period is invisible on the period grid. An
intervention inside the period makes that same phase observable
on both sides of the reset. The resulting correlations constrain
the memory of every simulator that reproduces the record.

How closely must the laboratory approximate a reset? During a
swap the environment can continue to write information into the
probe. Counting the whole qubit as an extra carrier still lets
three finite pulses rule out any prescribed memory dimension for
a Gaussian field of finite, positive variance. The required
strength can grow with that dimension. On a phase plateau the
transfer can be exact at finite strength.

Table~\ref{tab:prediction} compares the information an observer
needs to predict the future record. At finite reset rank, each
independent prediction left after normalization contributes
$\tfrac12\log_2(1/\eta)$ to the leading worst-case cost. At
infinite rank the strength of successive directions determines
how many matter at a given accuracy.

\begin{table*}[t]
\caption{\label{tab:prediction}Worst cost of predicting classical
records for both encoders on the freely timed interface with
all finite local protocols. Here $\ell=\log(1/\eta)$ and
$q=\ell/\log\ell$. Window lengths and model parameters are fixed.
The rank $r$ for Gaussian fields refers to $C(u+v)$.}
\begin{ruledtabular}
\begin{tabular}{lll}
Environment & $\mathcal R_\alpha(\eta)$ & Accessible predictions \\
\colrule
$N$ distinct jump labels, $N\ge2$ &
$\sim (N-1)\log_2(1/\eta)/2$ & Posterior label weights \\
Single exchange-coupled spin &
$\sim 3\log_2(1/\eta)/2$ & Three Bloch coordinates \\
Finite covariance rank $r$, including OU at $r=1$ &
$\Theta_r(\ell q^r)$ & Conditional Hermite moments \\
$r$ independent phases, distinct positive frequencies &
$\Theta_r(\ell q^r)$ & Conditional Fourier moments \\
Walsh pulses, including grouped widths &
$\Theta(\ell q)$ & Sign characters \\
Finite-field pulses, $a_j=a_0\exp(-cj^\beta)$ &
$\Theta(\ell^{1+1/\beta})$ & Linear forms on latent digits \\
Static Cauchy detuning &
$\Theta(1/\eta)$ & Mass in resolved detuning intervals \\
Slepian field, $T_-+T_+>1$ &
$\Omega(\eta^{-1/8})$ & Correlations across lag one \\
$r$ successive Jaynes--Cummings modes &
$\Theta_r(\ell q^{2r})$ & Coherences between occupation vectors
\end{tabular}
\end{ruledtabular}
\end{table*}

One hidden sign can generate many distinct predictions. On a
short Ramsey table with $N$ durations, both the telegraph and
OU fields give $2N$ predictions. A lossless encoder must preserve
all of them. To generate the same signs, the telegraph process
needs just two states. For OU a quantum register reduces the
classical dimension $N+1$ to $\lceil\sqrt{N+1}\rceil$.

The prediction costs separate when the laboratory can vary its
protocol. The telegraph field exposes one posterior coordinate.
For OU the worst cost grows as $\ell^2/\log\ell$ on a fixed
window, even though the accessible information vanishes quartically
as a symmetric window shrinks. This cost is the smallest possible
order for stationary Gaussian fields of finite nonzero variance.
For the Slepian field a window spanning the corner in the covariance
at lag one gives a polynomial lower bound in $1/\eta$. A matching
upper bound remains open.

For stationary Gaussian dephasing (Appendix~\ref{app:spectral}),
varying two adjacent Ramsey durations determines the covariance
at lags within the window.
The singular values of the reciprocal kernels bound the required
dimension in Eq.~\eqref{eq:gaussian-singular}. Can a common physical
memory attain this order for the full three-intervention record?
Even for OU the question remains open beyond the two $Y$ signs
of Theorem~\ref{thm:yy-precision}.

With more interventions, the sinusoid, OU field and a
Jaynes--Cummings mode share a sharp dimension law. On a fixed
window, high angular harmonics of the sinusoid and high
excitation orders in the OU realization are suppressed at a
factorial rate. Future channel tests resolve the conditional
states needed to carry these weak responses. This operational
dimension complements compact tensor-network and Fock-space
representations of multitime processes \cite{verstraete,haegeman,fuksa}.

In the Jaynes--Cummings experiment each write can add one
excitation. Counting returned excitations resolves populations.
Interference between input strings also resolves coherences.
At prediction loss $\eta$ the OU encoder tracks order
$\ell/\log\ell$ Hermite moments, while a single mode exposes
order $(\ell/\log\ell)^2$ real coordinates. Coupling the qubit
to independent modes in succession attains the full powers of
the occupation cutoff for storage and prediction.

Retaining a quantum output gives a different test. A spin and
an oscillator transmit a single excitation in the same way.
Even arbitrarily weak nonzero transfer leaves entanglement across
the reset and forces positive predictive loss under every classical
encoding. At fixed transfer probability $0<p<1$ a quantum encoder
can save order $\eta\log(1/\eta)$ bits at small loss. At perfect
transfer the saving is exactly $\eta$ in this regime. The full
curve at intermediate loss remains open.

Local preparation alone can also raise the quantum encoding cost.
A telegraph sign can select between two high-dimensional
noncommuting states in the past laboratory. The joint outputs
are separable. If only the prepared state reaches the encoder,
arbitrary local preparations give unbounded worst-case cost at
every cut with $D_c>1$ for sufficiently small fixed loss
(Appendix~\ref{app:local-qib}, Refs.~\cite{songzong,junge}).
The exchange experiment instead probes entanglement transmitted
through the memory.

For the pulses, three interventions probe pair statistics that fit
in the operator space of a small register. A fourth lets past paths
interfere before a future channel test. The data then constrain
overlaps of the encoded states. In the finite-field construction this
already changes the exact dimension. In an infinite train it
selects which pulse the experiment must resolve. The amplitude
at that index governs the number of repetitions. The width
determines whether a clock can erase the response altogether.

A finite table locates the timing threshold to within its covering
radius (Appendix~\ref{app:grid-gap}), even for candidates with
arbitrarily fast propagation in the retiming class. Just below that threshold the pulse profile
determines how much phase remains accessible. The analytic
experiments in Appendix~\ref{app:analytic} show how an accessible
pure-state echo can change the sample exponent without moving
the threshold.
The timing and preparation of the reference experiment thus
affect the cost of certification.

For the sinusoid, three interventions reveal some internal products
through interference between paths. With a diagonal initial state,
zeros of the angular Fourier coefficients leave precisely the freedom
in Eq.~\eqref{eq:square-set}. Different squared responses can therefore
survive arbitrarily accurate agreement of the complete records.
Appendix~\ref{app:ramsey-compress} relates this ambiguity to the
phase products accessible with two free times. The memory cost
also depends on how many independent paths a realization carries.
Encoding $N$ paths in $d$ dimensions requires a partial-transpose
trace norm of at least $N/d$ in Eq.~\eqref{eq:path-state}.
For a uniform bound on this norm, three interventions already attain
the four-intervention log sample order, with timing threshold of
order $P/d_0$. For unrestricted quantum candidates the optimal
three-intervention sample order in Table~\ref{tab:samples} and the
timing threshold between $\Omega(P/d_0^2)$ and $O(P/d_0)$ remain open.

Longer runs can bring more harmonics or excitation levels into
reach. How the memory laws change with duration depends on which
of the resulting states future tests can distinguish. A reset lets
us compare the memory a simulator needs with the memory an
experiment can certify.

\begin{samepage}
\section*{AI USE DISCLOSURE}
The author used ChatGPT 6.3 Astra (OpenAI) to assist with developing and checking mathematical proofs and with  editing the manuscript.
\par
\end{samepage}

\appendix

\section{Reset statistics, cut rank and prediction}
\label{app:foundations}

\subsection{Point evaluation and cut Schmidt rank}
\label{app:point}

The randomized-time pairings connect point experiments with
the Hilbert-space rank. Shrinking time boxes gives the point
pairings, while varying the boxes and branches supplies dense
test spans on both sides of the reset.

For each finite instrument sequence in Eq.~\eqref{eq:box},
shrink the ordered boxes to distinct target times. The difference between
a coefficient's average and its point value is bounded by the
oscillation of its continuous representative on the shrinking
product of boxes. This tends to zero. At an endpoint use one-sided
boxes. At coinciding times use the ordered diagonal-composition
rule. Thus the limit is independent of the box densities and uses
only the continuous representative of each coefficient. Positivity
and causal normalization hold at the target times by closedness
of the corresponding finite-dimensional comb constraints. The
point limit is continuous in the relevant coefficientwise uniform
norms. For finite local ancillas, expand each joint map in a
product basis of system and ancillary superoperators. The system
factors are the $P_\nu$ or their complex linear combinations.
Contracting the ancillary factors against the preparation and readout
leaves a finite sum of continuous system coefficients. The same
construction applies to each branch of a finite adaptive record.

To prove separation, express each basis superoperator as a finite
linear combination of CP, trace-nonincreasing maps. One can do this
by splitting its Choi matrix into Hermitian real and imaginary
parts, then positive and negative parts \cite{choi}. In the
unnormalized Choi convention, scale each positive part $J$ so
that $\Tr_{\rm out}J\preceq\Id_{\rm in}$. The resulting map is
trace nonincreasing. To complete the instrument, the remaining
probability can be assigned to preparation of a fixed state. By
multilinearity, the resulting physical branches recover the cPT
coefficient at any ordered time tuple. Equality of all test
statistics therefore gives equality of the coefficients. Applying
the same construction to randomized-time tests produces linear
combinations with a single coefficient label and a product of box
densities. These kernels span a dense subspace of the corresponding
$L^2$ sector. Indeed, step functions on products of disjoint
ordered grid cells approximate $L^2$ functions on the simplex as
the grid is refined; same-cell coincidences occupy a vanishing
part of the simplex. Truncation in the order then yields density
in the Fock space. This proves Proposition~\ref{prop:point} and
provides dense test families for the cut on each side.

To identify the rank measured by these families, contract the fixed
reset and split the remaining ordered simplex at $t_*$. Each sector of the resulting
tensor is indexed by a past and a future label sequence. Its
coefficients are bounded in modulus by $C^{k+\ell}$, where
$C$ is a uniform bound obtained by expanding each local basis
operator into scaled physical branches and $k,\ell$ are the two
orders. Summing the squared bound with the two simplex volumes gives
\begin{equation}
 \sum_{k,\ell\ge0}\frac{(qC^2t_*)^k}{k!}
 \frac{[qC^2(T-t_*)]^\ell}{\ell!}=\ee^{qC^2T}<\infty.
\end{equation}
Thus the reset tensor lies in the Hilbert tensor product of the two
Fock spaces. Regard this tensor as a Hilbert--Schmidt
operator, with complex conjugation on the input space understood.
The randomized instrument pairings are dense on both sides by
the preceding argument. If the operator has rank at least $r$,
one can select $r$ inputs with independent images and $r$ dual
vectors whose pairing matrix is invertible. Approximate them in
the dense spans; invertibility persists by continuity. Because
each approximant is a finite linear combination of tests, some
finite matrix of physical test pairings has rank at least $r$.
Conversely, if the Hilbert--Schmidt operator has finite rank $r$, any
matrix of randomized-time pairings has rank at most $r$. Instantaneous
test matrices are entrywise limits of these matrices; all minors of
order $r+1$ still vanish. Since $0<t_*<T$, a readout just before
the reset can approach the cut from the past. Ordered composition
then gives the joint readout and replacement at the cut.
Finite ancillary contractions and adaptive branch
sums are linear combinations of these pairings on their respective
sides and preserve the rank bound. Thus the supremum is the Schmidt
rank, also when it is infinite. Real test matrices have the same rank
over $\mathbb R$ and $\mathbb C$. This establishes
Proposition~\ref{prop:rank}. Each independent Schmidt direction can
thus be resolved through finite instruments that vary the past and
future settings separately across the reset.

\subsection{From a local unitary to a control pulse}
\label{app:finite-control}

\subsubsection{Transferring a record to a detector}

For Kraus operators $K_{x\alpha}$ of a finite instrument, the map
\[
 \ket{\psi}\longmapsto
 \sum_{x,\alpha}K_{x\alpha}\ket{\psi}\otimes\ket{x,\alpha}
\]
is an isometry since $\sum_{x,\alpha}K_{x\alpha}^\dagger
K_{x\alpha}=\Id$. Extend it to a local unitary on a larger register
initialized with a fresh ancilla \cite{stine}. Reading $x$ and
discarding $\alpha$ gives the instrument including its conditional
output. Once isolated, the detector can be read at any time before
its outcome is needed. Choose a Hermitian logarithm $G$ so that the
unitary is $\ee^{-\ii G}$ and $\|G\|\le\pi$. On $I=[u,u+\tau]$
apply
\begin{equation}
 H_{\rm c}(s)=f_\tau(s)G,\qquad
 f_\tau(s)=\tau^{-1} f((s-u)/\tau),
 \label{eq:control-shape}
\end{equation}
where $f$ is smooth, nonnegative, supported in $(0,1)$ and of
unit integral. The peak norm is at most $\pi\|f\|_\infty/\tau$.

For a qubit swap with detector $A$, take
\[
 G=\tfrac{\pi}{4}(X_S X_A+Y_S Y_A+Z_S Z_A).
\]
Indeed the sum is twice the swap minus the identity, so the pulse
swaps up to a global phase in the absence of drift. Prepare $A$
in $\ket{+}$ and read the old probe on $A$ in the desired basis.
For a fresh Bell input, swap in one half of a locally prepared
Bell pair and keep its partner for the future test. A flip
conditioned on control state $\ket{0}$ uses
$G=(\pi/2)\op{0}\otimes(\Id-X)$, which preserves the relative
phase between paths. A final swap to a detector also allows a
joint projection with a local reference after isolation.

\subsubsection{Convergence on a continuous cPT}

We prove the first assertion of Theorem~\ref{thm:finite-control}
for a fixed branch. In each pulse divide the interval into cells
and insert the channel $\exp(w\mathcal L)$ at a sample time in each
cell, with $w$ the integral of $f_\tau$ on that cell and
$\mathcal L(\rho)=-\ii[G,\rho]$. Expand the exponential. A power
$\mathcal L^l$ inserts $l$ ordered actions at the same time by
the composition rule. For any finite list of insertions the
absolute branch contraction is bounded by the product of their
diamond norms. Indeed a finite comb has a sequential channel
dilation, and the intervening channels and selected physical
branches are completely trace-norm contractive. Each commutator
has diamond norm at most $2\|G\|$.

Writing $G_j$ for the generator at slot $j$, the sum of absolute
bounds at total order $k$ is at most
\[
 \frac{(2\sum_j\|G_j\|)^k}{k!}.
\]
This bound is independent of both the mesh and the pulse widths.
At fixed orders $k_j$ in the slots, the coefficient is the average
contraction at $k_j$ ordered independent draws from each pulse
density, divided by $\prod_j k_j!$. On the mesh the draws are
rounded to their cell representatives, with the factorials for
tied draws supplied by the exponential. Continuity thus gives a
unique limit under mesh refinement. This construction also gives
the usual Hamiltonian drive in a dilation with additive local
control. In the interaction picture of the uncontrolled propagator,
the increments sample the conjugated bounded control. Strong
continuity and the same summable Dyson bound give the driven
propagator on each input vector.

As the intervals shrink to their assigned times, continuity and
ordered composition now collapse each group to $\mathcal L_j^{k_j}$.
Summing the series recovers the intended unitary channels.
Endpoint pulses use one-sided intervals. Tied slots use successive
intervals approaching the same time in the specified order.
For a finite tree one may reserve ordered intervals for all slots
at each time before choosing a branch. Summing over the leaves
gives record convergence. With independent randomization, condition
on the seed. For a fixed finite budget, one can leave room
for equal pulse widths on every branch by compressing all nominal
times into a slightly shorter interval and adding a one-width
offset per preceding slot. The shifts vanish with the width.
Dominated convergence gives the result after averaging.

Consequently, with unrestricted finite numbers of operations, the
supremum record distance over these pulse protocols equals
$\operatorname{dist}_T$. One inequality follows by shrinking
pulses, the other by refining the mesh for each fixed drive.
Both limits use the same controls on the two processes. Thus
the minimum dimensions also agree for the same continuous
candidate class. Mesh refinement can use many point operations
per pulse, so the reverse comparison uses the unrestricted budget.

\subsubsection{Error at a specified width}

In the frame of Theorem~\ref{thm:finite-control}, deleting the
residual drift on $I$ changes the driven unitary by at most
$\int_I\|H_{\rm r}(s)\|\dd s$ in operator norm by Duhamel's
formula. Deleting the drift on either side of the ideal point
operation costs at most the same integral in total. Both deletions
leave $\ee^{-\ii G}$. The unitary difference bounds the output
trace distance even on a purification. Readout, discarding and
later feedback contract this distance. Successive replacement of
the pulses therefore gives Eq.~\eqref{eq:control-error}. With
feedback each replacement cost is averaged over the common
prefix law obtained by taking the actual pulses up to that slot
and ideal operations thereafter.

For the dephasing Hamiltonian $\xi(s)Z/2$ and predetermined
intervals, apply the integral estimate on each trajectory and
average to obtain
\begin{equation}
 \TV(p_{\rm pulse},p_{\rm pt})
 \le \sum_j\int_{I_j}\expect|\xi(s)|\,\dd s .
 \label{eq:control-field}
\end{equation}
The sinusoid gives at most $A_0\sum_j\tau_j$, and a centered
stationary Gaussian field gives $\sigma\sqrt{2/\pi}\sum_j\tau_j$.
For the latter a measurable version exists by mean-square
continuity, and finite first moment gives almost sure local
integrability. These estimates concern complete records before
any conditioning on success.

Even a static detuning $\Delta$ can change the statistics at
positive width. Starting in $\ket{0}$ under
$(\Delta Z+\Omega X)/2$ for time $\pi/\Omega$, $\Omega>0$,
the transition probability is
\[
 \frac{\Omega^2}{\Omega^2+\Delta^2}
 \sin^2\!\left(\frac{\pi\sqrt{\Omega^2+\Delta^2}}{2\Omega}\right).
\]
This is strictly below the ideal flip probability for every
$\Delta\ne0$, hence also on averaging over a nondegenerate
Gaussian detuning.

\subsection{Conditional channels and non-oracularity}
\label{app:oracle}

Proposition~\ref{prop:oracle} uses separation after applying a
channel criterion to each future test. Fix a history and one
future test, and suppress both labels. Let
$\rho=\sum_i\lambda_i\op{i}$, where all displayed $\lambda_i>0$,
and purify it as
$\ket{\psi}=\sum_i\sqrt{\lambda_i}\ket{i}_R\ket{i}_M$.
For a fixed future test, the channel into the classical output
register is $\Lambda$. Define
$\omega=(\mathrm{id}_R\otimes\Lambda)(\op{\psi})$ and
$\omega_Z=\Lambda(\rho)$. Then $I(R:Z)_\omega=0$ if and only if
$\omega=\omega_R\otimes\omega_Z$. Comparing matrix blocks on $R$
gives
\begin{equation}
 \Lambda(\ket{i}\!\bra{j})=\delta_{ij}\omega_Z .
 \label{eq:oracle}
\end{equation}
This is exactly the replacement-channel condition
$\Lambda(X)=(\Tr X)\omega_Z$ on the support of $\rho$.
The support comprises the pure states that can occur in decompositions
of the conditional memory. The replacement channel makes them
indistinguishable in the chosen future test.

Conversely, every unit vector $\ket{v}$ in the support can occur
with positive weight in an ensemble of $\rho$. For example,
$\rho-p\op{v}\succeq0$ for sufficiently small $p>0$, after which
one can decompose the remainder into pure states. This is
consistent with the purification--ensemble correspondence
\cite{hjw}. If each such component has the same output, every
rank-one projector on the support has that output. Polarization
then gives Eq.~\eqref{eq:oracle}. Applying this equivalence to all
future tests gives identical output laws for every ensemble component
and for $\rho$. Faithfulness identifies the latter with the target
conditional laws.

Continuity of these laws extends to each component with
$\rho\succeq p\op v$, $p>0$. To compare a fixed future branch at
two nearby time tuples, use a common dilation on their ordered
union. A local control in $\ket{+}$ selects the two schedules,
inserting identities at idle slots. Projecting the control onto
$\ket{-}$ on success gives one quarter of the squared norm of
the difference of the two branch vectors. For input $\rho$ this
probability tends to zero by continuity and ordered composition
at coalescence, since the two arms then coincide. Positivity
bounds the probability for $\op v$ by the same probability
divided by $p$. Thus the component branch probabilities are
continuous as well. By the spanning argument of
Appendix~\ref{app:point}, so are their coefficients.
Proposition~\ref{prop:point} then identifies the
cPTs when the family separates them, completing the proof of
Proposition~\ref{prop:oracle}.

For continuously randomized settings, condition first on the
independent past seed and the finite outcome branch. On every
positive-probability branch at that seed, faithfulness for the
fixed past protocol gives the conditional future for all times.
For a coarser record, average these conditional laws using the
regular conditional distribution of the seed and branch given
the record. Bounded convergence preserves continuity for each
fixed sequence of future operations. The same averaging gives
the conditional memory state. For a fixed test the conditional
mutual information is
the history average of the corresponding nonnegative
$I(R:Z)$. To obtain a common full-measure set, choose the finite
CP decompositions of the superoperator basis once and use
sequences of those branches at times in a countable dense
subset, including the endpoints. Their point statistics determine
the future cPT by coefficient continuity. The union of their
exceptional null sets is still null. On the resulting full-measure
set the support and continuity arguments above apply to every
component, so equality on the countable tests gives equality of
the conditional future cPTs.

\subsection{Loss of binary predictions under quantum encoding}
\label{app:binary-loss}

Consider a history $H$ and a future unbiased sign $Y$ with
$Z=Z(H)=\expect[Y\mid H]$. A quantum encoding has states $\rho_h$,
average $\rho$ and $D=\expect[Z\rho_H]$. Restrict inverses to
$\supp\rho$. Measure the encoding by the square-root POVM
\[
 E(\dd h')=\rho^{-1/2}\rho_{h'}\rho^{-1/2}p_H(\dd h').
\]
Its result $H'$ has the law of $H$. We claim that for $Z'=Z(H')$,
\begin{equation}
 \expect(Z-Z')^2\le4\ln 2\, [I(H;Y)-I(Q:Y)] .
 \label{eq:pgm-loss}
\end{equation}
The same measurement works for every choice of the predicted
sign. This feature lets us control a whole family of future tests.

To prove the claim, the two states given $Y=\pm1$ are $\rho\pm D$.
Write
\[
 \begin{aligned}
 B_s&=(\rho+s\Id)^{-1/2}D(\rho+s\Id)^{-1/2},\\
 g(t)&=\sum_{\pm}\Tr(\pm D-t\rho)_+,\quad
 g_0(t)=\expect(|Z|-t)_+ .
 \end{aligned}
\]
We use the positive-part representation of entropy differences
\cite{frenkel} in the binary form used for continuous qubit
records in Ref.~\cite{qubitrecords}. For completeness,
\begin{equation}
 \begin{aligned}
 I(Q:Y)\ln2&=-\tfrac12\int_0^\infty
                  \Tr\log(\Id-B_s^2)\,\dd s\\
            &=\int_0^1\frac{g(t)}{1-t^2}\,\dd t .
 \end{aligned}
 \label{eq:record-entropy}
\end{equation}
Indeed, integrate the log determinants of $\rho\pm D+s\Id$
minus twice that of $\rho+s\Id$ using the primitive
$x\log x-x$ on each eigenvalue. The boundary at infinity cancels
and the boundary at zero gives the entropy difference. Factoring
out $\rho+s\Id$ gives the first integral. By congruence the number
of eigenvalues of $B_s$ of modulus above $t>0$ equals the sum of
the positive eigenvalue counts of $\pm D-t\rho-ts\Id$.
Its integral in $s$ is $g(t)/t$. Integrating the scalar logarithm
by levels gives the second equality, and applying the same count
to the square gives
$2\int_0^1g(t)\dd t=\int_0^\infty\Tr B_s^2\dd s$.
These identities include singular conditional states by limits.

The classical quantity $I(H;Y)\ln2$ has the second expression in
Eq.~\eqref{eq:record-entropy} with $g_0$, by integrating $J''$.
The variational formula $\Tr A_+=\max_{0\le E\le I}\Tr EA$
implies $g(t)\le g_0(t)$ term by term in the two signs. Dropping
the weight $(1-t^2)^{-1}\ge1$ in the difference gives
\[
 2\ln2\,[I(H;Y)-I(Q:Y)]
 \ge\expect Z^2-\int_0^\infty\Tr B_s^2\dd s .
\]
For eigenvalues $x,y>0$ of $\rho$, Cauchy--Schwarz bounds
$\int_0^\infty[(x+s)(y+s)]^{-1}\dd s\le1/\sqrt{xy}$.
Thus the integral is at most
$\Tr D\rho^{-1/2}D\rho^{-1/2}=\expect ZZ'$.
Equal marginals now give Eq.~\eqref{eq:pgm-loss}. For a classical
encoder sample $H'$ from the posterior given its output. The
same conclusion follows from $J''\ge1/\ln2$ and the conditional
variance identity.

\subsection{Prediction from the dimension of conditional futures}
\label{app:rank-cost}

We prove Theorem~\ref{thm:rank-cost}. Fix $k\ge1$ with
$k+1\le D_c$. Choose independent normalized future functionals
$f_0,\ldots,f_k$ obtained on past events $A_i$ with probabilities
$p_i>0$. There are future events $B_j$, $1\le j\le k$, for which
$G_{ji}=(f_i-f_0)(B_j)$, $1\le i\le k$, is nonsingular.
Let $\bar f$ be the average unconditional future when the past
laboratory chooses the $k+1$ protocols uniformly.

Draw the recorded setting $\theta$ uniformly on $[-1,1]^k$.
Set $t_i=\theta_i$ for $i>0$ and $t_0=-\sum_{i>0}\theta_i$.
Choose protocol $i$ uniformly inside the instrument. On $A_i$
return a sign $X$ of mean $c(k+1)t_i/p_i$, and otherwise return
a fair sign. Here $0<c\le\min_i p_i/[k(k+1)]$. The laboratory
can control the union of the finite schedules with a private
register and discard it along with the intermediate outcomes.
Since $\sum_i t_i=0$, $X$ is fair for each $\theta$ and the
conditional future is
\[
 f_{\theta,X}=\bar f+cX\sum_{i=1}^k\theta_i(f_i-f_0).
\]
In the future choose $j$ uniformly and report a sign of mean
$1_{B_j}-\bar f(B_j)$ given the event result. Its marginal
is fair. The vector of predictions $Z=cGX\theta$ has a uniform
density on a full-dimensional parallelepiped. Applying
Eq.~\eqref{eq:pgm-loss} to all settings with the same measurement
gives $\expect\norm{Z-Z'}^2\le4k(\ln2)\eta$. Data processing and
the Gaussian maximum-entropy inequality in bits yield
\[
 I(H:Q)\ge h_{\rm diff}(Z)
 -\tfrac k2\log_2(8\pi e(\ln2)\eta).
\]
This proves the lower bound, including divergence for infinite
rank by taking arbitrarily large fixed $k$.

For finite rank put $k=D_c-1$. In any protocol the conditional
future laws have affine dimension $m\le k$, since restriction
to the recorded events preserves normalization and can only
reduce rank. For continuous histories take conditional averages
on refining finite partitions. Convergence on a countable
generating algebra of the record space suffices because finitely
many evaluations determine a functional in the finite-dimensional
span. If $m=0$ a constant encoder suffices.

In the compact closed convex hull of these laws take a simplex of
maximum $m$-volume, with vertices $P_0,\ldots,P_m$. Write
$P_x=\sum_{i=0}^m x_i P_i$ in barycentric coordinates, eliminating
$x_0=1-\sum_{i>0}x_i$. Replacing vertex $i$ by $P_x$ multiplies
volume by $|x_i|$, so $|x_i|\le1$. Relative to
$\mu=\sum_i P_i/(m+1)$ every density $p_x$ lies in $[0,m+1]$.
Smooth to $p_x^t=(1-t)p_x+t$, $0<t<1/2$, and set
\[
 g(x)=\nabla_x\int p_x^t\log p_x^t\,\dd\mu,\qquad
 M=2\log((m+1)/t).
\]
The density derivatives have $L^1$ norm at most two and integral
zero, so $\norm{g(x)}_\infty\le M$. With $D$ in nats and
$w(x)=\sqrt M\,x+g(x)/\sqrt M$, expansion gives
\begin{align*}
 &D(P_x^t\Vert P_y^t)+D(P_y^t\Vert P_x^t)\\
 &\quad=(x-y)\cdot(g(x)-g(y))
 \le\tfrac12\norm{w(x)-w(y)}^2 .
\end{align*}
Partition the cube of side $4\sqrt M$ containing $w$ into cells
of diameter at most $\sqrt{2u}$. At most
$(1+C_m\sqrt{M/u})^m$ cells suffice. Encode the cell index $Q$.
Convexity in the second argument bounds the average divergence
to the cell mean by $u$. The smoothed future $F_t$ replaces $F$
by an independent draw from $\mu$ with probability $t$. Revealing
the replacement flag $J$ gives
\[
 (1-t)I(H;F\mid Q)=I(H;F_t,J\mid Q)
 \le u/\ln2+h_2(t).
\]
With $t=\eta^2$ and $u=\eta(\ln2)/2$ this is at most
$(1-t)\eta$ for small $\eta$. The index costs at most
$(k/2)\log_2(1/\eta)+O_k(\log\log(1/\eta))$ bits uniformly in
the record alphabet. Orthogonal states implement this code
also for quantum encoding.

\section{Memory and prediction in classical dephasing fields}
\label{app:spectral}

\subsection{Reciprocal Hankel kernels on a finite window}
\label{app:hankel}

We prove Theorem~\ref{thm:gaussian-memory} directly for finite
tables. This also gives the one-dimensional case of the finite-rank
criterion in Ref.~\cite{anderssoncarlsson} needed here.
Put $I=(0,T_-)$, $J=(0,T_+)$ and $T=T_-+T_+$. Both $v$ and $1/v$
are continuously differentiable on $(0,T)$ since
\[
 V(t)=2\int_0^t(t-u)C(u)\,\dd u
\]
and $C$ is continuous by finiteness of $\mu$. In particular,
$V(t)=\sigma^2t^2+o(t^2)$ at zero.

Let $f$ be either function. Suppose the matrices
$[f(a_i+b_j)]$ on $I\times J$ have uniformly bounded rank.
Then the functions $f_b(a)=f(a+b)$ for $b\in J$ span a
finite-dimensional space $U$ on $I$. Indeed, any independent
list admits an invertible evaluation matrix, since its evaluation
vectors span the full coordinate space. For a basis of $U$ choose
such evaluation points. The coordinates of $f_b$ are then fixed
linear combinations of its values at these points and hence are
differentiable in $b$. Differentiating the basis expansion gives
\[
 \partial_a f_b=\partial_b f_b\in U .
\]
Thus differentiation acts on $U$ by a fixed matrix. Its
characteristic polynomial gives a common constant-coefficient
differential equation for every $f_b$. Translating back gives the
same equation for $f$ on each $I+b$, hence on $(0,T)$. Its
solutions are finite sums of polynomial multiples of exponentials.

If both Hankel ranks were finite, write $v$ and $1/v$ in this form,
combining equal exponents and removing zero coefficients. Order
the complex exponents lexicographically by real and imaginary
parts. In the product the least exponent is the sum of the two
least exponents and occurs from a unique pair, so its polynomial
coefficient is nonzero. The same holds for the greatest exponent.
Distinct exponentials are independent over polynomials on an open
interval. To isolate the term at $\lambda$, apply
$(\partial_t-\nu)^{1+\deg p_\nu}$ for each other exponent $\nu$
with coefficient $p_\nu$. These factors kill the other terms and
act invertibly on the polynomial part at $\lambda$. Since the
product is one, both extreme sums must be zero. Each factor thus
has just one exponent, and the two polynomial coefficients multiply
to one, so both are constant. Continuity at zero gives
$v(t)=\ee^{ct}$, contradicting the short-time expansion in the text.

\subsection{Finite tables and finite-accuracy realizations}
\label{app:gaussian-finite}

At least one of the two responses in Eq.~\eqref{eq:gaussian-reciprocal}
has unbounded table rank, as the row and column factors multiplying
$1/v(a+b)$ are strictly positive. For the centered Gaussian target
both mixed sine--cosine averages vanish by sign symmetry. Hence at
least one of $C_{XX},C_{YY}$ itself has unbounded table rank.
For any integer $D\ge1$ take a nonsingular $N$-by-$N$ submatrix
$M$ of that correlation with $N=D^2+1$. Its candidate counterpart
has rank at most $D^2$ whenever $d\le D$. Total variation error at
most $\varepsilon$ changes each mean sign product by at most
$2\varepsilon$, hence the operator norm error is at most
$2N\varepsilon$. It follows that
\begin{equation}
 \varepsilon<\frac{s_{\min}(M)}{2N}
 \quad\Longrightarrow\quad \dmin^{(3)}(\varepsilon)>D .
 \label{eq:gaussian-table-gap}
\end{equation}
This argument permits arbitrary quantum candidates and uses a
fixed readout basis throughout the chosen table.

For the converse at positive tolerance, approximate $\xi$ by
its left endpoint samples on a partition of mesh $h$. The expected
integrated absolute error is at most
\[
 T\sup_{0\le u\le h}\sqrt{2[C(0)-C(u)]},
\]
which tends to zero. Clip and round the sampled values to a
finite alphabet. The extra expected integrated error can be made
arbitrarily small by the finite first moment and stationarity.
The resulting field $\tilde\xi$ has finitely many possible step
trajectories. Retain the trajectory index as a classical register
with its induced probabilities. Each conditional propagator is
continuous in its endpoints and composes exactly.

For two coupled trajectories the unitary difference on each
interval has operator norm at most half the integral of
$|\xi-\tilde\xi|$ there. The same bound holds for the trace
distance of the outputs with any ancillary input. For an adaptive
test take the union of its scheduled times, with idle operations
on inactive branches. Telescoping the propagators and using
contractivity of the intervening instruments with outcomes retained
gives a record distance at most
\[
 \tfrac12\expect\int_{-T_-}^{T_+}|\xi(u)-\tilde\xi(u)|\,\dd u .
\]
The estimate survives classical randomization. It holds uniformly
even over all finite intervention budgets. The field integrals
can equivalently be defined by the mean-square limits of the step
approximations, so the argument requires no sample-path continuity.

\subsubsection{A finite table with a residual system at the cut}

To prove Corollary~\ref{cor:gaussian-pulses}, take instead
$N=4D^2+1$ and a nonsingular table $M_0$ for a single readout
pair as above. Keep the cut at zero. For entry $(i,j)$ use
swaps on $[-a_i-\tau,-a_i]$, $[-\tau,0]$ and $[b_j,b_j+\tau]$.
The first supplies $\ket{+}$, the second supplies another
$\ket{+}$ while transferring the past sign measurement to a
detector, and the third transfers the future readout. All
detectors are isolated immediately after use. The finite table
lies in the open duration ranges, so sufficiently short pulses
fit inside the window and are disjoint.

Let $M_\tau$ be the resulting sign correlation table. A product
of signs changes in mean by at most twice the record distance.
Equation~\eqref{eq:control-field} gives
\[
 \|M_\tau-M_0\|_{\rm op}
 \le 6N\sigma\sqrt{2/\pi}\,\tau .
\]
Choose a common positive width satisfying the geometric constraints
above and
\begin{equation}
 \tau<\frac{s_{\min}(M_0)}{12N\sigma\sqrt{2/\pi}} .
 \label{eq:gaussian-pulse-width}
\end{equation}
Then $s_{\min}(M_\tau)>s_{\min}(M_0)/2$.

For a candidate take the signed difference of the two past
subnormalized states on $S\otimes M$ just after the second pulse.
The future sign gives a Hermitian observable on this same space.
Each depends only on its own setting, since the detector is
isolated and the future input controls are independent of the past.
Their trace pairing has rank at most $(2d)^2$, irrespective of the
dynamics inside the windows. For $d\le D$ the candidate table is
singular. Its maximum record distance from the target is thus at
least $s_{\min}(M_\tau)/(2N)>s_{\min}(M_0)/(4N)$. This single
finite experiment design works against the entire dimension
class. Taking $D$ arbitrarily large gives
Eq.~\eqref{eq:gaussian-pulses}.

\subsection{Singular-value tails and memory dimension}
\label{app:spectral-tail}

Give $I,J$ their uniform probability measures and let
$H_\pm:L^2(J)\to L^2(I)$ have kernels $v(a+b)^{\pm1}$. Put
$m=\min_{[0,T]}v>0$. For an operator $H$ with decreasing singular
values $s_k(H)$ write
\[
 E_r(H)=\left(\sum_{k>r}s_k(H)^2\right)^{1/2}.
\]
This is the best rank-$r$ Hilbert--Schmidt error since the leading
$r$ left singular vectors maximize the squared norm captured by
an $r$-dimensional output projection.
Any dimension-$d$ realization with record error at most
$\varepsilon$ satisfies
\begin{equation}
 \max\{E_{d^2}(H_+),\,m^4 E_{d^2}(H_-)\}
 \le 4\sqrt{2}\,\varepsilon .
 \label{eq:gaussian-singular}
\end{equation}
Equation~\eqref{eq:ramsey-signs} bounds each complex entry error
by $4\sqrt{2}\,\varepsilon$. Dividing both minus responses by
$v(a)^2v(b)^2$ preserves rank and costs at most a factor $m^{-4}$.
Extend midpoint samples on rectangular meshes to step kernels.
The candidate ranks stay at most $d^2$, and the entry bounds control
Hilbert--Schmidt errors under the probability measures. The target
step kernels converge uniformly, proving Eq.~\eqref{eq:gaussian-singular}.

For either kernel let $s_n$ denote its singular values and put
$L=\log(1/\varepsilon)$. With $c,\beta>0$, the following rates
give necessary dimensions at three interventions:
\begin{equation}
\begin{array}{lc}
 \text{Singular values} & \text{Lower bound on }\dmin^{(3)}(\varepsilon)\\[2pt]
 s_n\asymp n^{-p},\quad p>1/2
 & \Omega(\varepsilon^{-1/(2p-1)})\\
 s_n\asymp\exp(-cn^\beta) & \Omega(L^{1/(2\beta)})\\
 s_n\asymp\exp(-cn\log n) & \Omega(\sqrt{L/\log L})
\end{array}
\label{eq:gaussian-rates}
\end{equation}
The first line sums the tail $E_r\asymp r^{1/2-p}$. The others
invert $s_{r+1}\le E_r$ at $r=d^2$.

\subsection{Polynomial memory lower bound for Slepian noise}
\label{app:slepian}

For two-sided standard Brownian motion $W$, the Slepian process
$\xi(t)=W(t+1)-W(t)$ \cite{slepianprocess} has covariance given
by the increment overlap length and spectrum given by its Fourier transform,
\[
 C(t)=(1-|t|)_+,\qquad
 S_\xi(\omega)=\frac{4\sin^2(\omega/2)}{\omega^2},
\]
with $S_\xi(0)=1$. Integrating the covariance gives
\[
 v(t)=
 \begin{cases}
  \exp(-t^2/2+t^3/6),&0\le t\le1,\\
  \exp(-t/2+1/6),&t\ge1 .
 \end{cases}
\]
For any interior cut with $T=T_-+T_+>1$ we claim
\begin{equation}
 s_n(H_\pm)\asymp n^{-4},\qquad
 \dmin^{(3)}(\varepsilon)=\Omega(\varepsilon^{-1/7}).
 \label{eq:slepian-rate}
\end{equation}
It suffices to prove the singular-value estimates and apply
Eq.~\eqref{eq:gaussian-rates}. Write $f=v$ or $1/v$ and $H$ for
the corresponding operator. Both functions are $C^2$ and piecewise
analytic. At $t=1$ the third derivative has jump
$J_f=f'''(1+)-f'''(1-)$, equal to $-v(1)$ for $v$ and $1/v(1)$
for its reciprocal.

For the upper estimate partition $I$ into $N$ equal cells.
At fixed $b$, use a cubic Taylor expansion in $a$ about the midpoint
of each cell lying on one side of $a=1-b$. On a cell straddling
this point use the common quadratic Taylor polynomial there.
The errors are uniformly $O(N^{-4})$ on the smooth
cells and $O(N^{-3})$ on at most one crossing cell per $b$.
The approximant has range in a space of dimension $4N$, so
$E_{4N}(H)^2=O(N^{-7})$. Since $4N s_{8N}(H)^2\le E_{4N}(H)^2$,
this gives $s_n(H)=O(n^{-4})$.

For the lower estimate choose $a_*\in I,b_*\in J$ with
$a_*+b_*=1$. Set $h=\rho/N$ and
\[
 a_i=a_*+6hi,\qquad b_j=b_*-6hj,\qquad 1\le i,j\le N .
\]
Choose $\rho>0$ sufficiently small that all intervals used below
lie inside $I,J$. The fourth centered difference has weights
$(c_{-2},\ldots,c_2)=(1,-4,6,-4,1)$. For bounded $z$,
\[
 \sum_{k=-2}^2 c_k f(1+h(z+k))
 =\frac{J_f h^3}{6}\sum_{k=-2}^2 c_k(z+k)_+^3+O(h^4).
\]
Indeed the smooth cubic part cancels. The sum multiplying
$J_f h^3/6$ equals four at zero and stays positive for
$|z|\le\eta$ with $\eta>0$ small and fixed.

To test the integral operator, let $u_x$ and $w_y$ be the
$L^2$-normalized indicators of intervals of length $\eta h$
centered at $x$ in $I$ and $y$ in $J$, respectively. Form
\[
 U_i=\frac1{\sqrt{70}}\sum_{k=-2}^2 c_k u_{a_i+kh},
 \qquad M_{ij}=\langle U_i,H w_{b_j}\rangle .
\]
For $\eta<1$ the two test families are each orthonormal by
disjointness. Each entry is the fourth difference averaged over
the two interval offsets, times $\eta h/\sqrt{70T_-T_+}$.
For $i=j$ the combined offset divided by $h$ lies in
$[-\eta,\eta]$, so $\abs{M_{ii}}\ge c_0h^4$. For $i\ne j$ the
whole stencil stays on one smooth side, giving
$\abs{M_{ij}}\le C_0h^5$. The off-diagonal part has operator
norm at most $C_0Nh^5$ by its row and column sums. Taking
$C_0\rho<c_0/2$ yields
\[
 s_N(H)\ge s_{\min}(M)\ge c_0h^4/2 .
\]
Consequently $E_{d^2}(H_\pm)\asymp (d^2)^{-7/2}=d^{-7}$,
which gives Eq.~\eqref{eq:slepian-rate}. The lower bound also
holds for the full interface, which includes these three-intervention
tests. The condition $T>1$ places the break inside the range of
accessible sums $a+b$.

\subsection{Telegraph and Ornstein--Uhlenbeck signals}
\label{app:ramsey-signals}

The power spectrum and the Ramsey kernels use different averages
of the same field. The spectrum follows from the two-point covariance.
The kernels follow from phase factors averaged over two intervals.
For a stationary telegraph sign with flip rate $\lambda/2$, the
conditional expectation of the sign at delay $u\ge0$ is its
initial value times $\ee^{-\lambda u}$. The stationary covariance
is $\sigma^2\ee^{-\lambda|u|}$. Its two-sided Fourier transform
is Eq.~\eqref{eq:spectrum}, which also holds for the Gaussian
field. For the Gaussian field, the past-phase variance is
\begin{equation}
 \sigma^2\int_0^a\!\!\int_0^a
  \ee^{-\lambda|u-v|}\dd u\dd v
 =2\sigma^2\left(\frac{a}{\lambda}
              -\frac{1-\ee^{-\lambda a}}{\lambda^2}\right).
\end{equation}
The cross covariance is
$\sigma^2\int_0^a\int_0^b\ee^{-\lambda(u+v)}\dd u\,\dd v
=r(a)r(b)$. Applying the Gaussian characteristic function to
the phase sum and difference yields Eq.~\eqref{eq:ou-kernel} and
\begin{equation}
 C_Y^{\mathrm{OU}}(a,b)=v(a)v(b)\sinh[r(a)r(b)].
 \label{eq:ou-y}
\end{equation}

For the telegraph field, let $c(t)\pm\ii s(t)$ be the expectation
of the integrated phase factor given initial sign $\pm$. A
first-step expansion of the chain gives $c'=-\sigma s$ and
$s'=\sigma c-\lambda s$, with $c(0)=1$ and $s(0)=0$. Thus
$s''+\lambda s'+\sigma^2 s=0$ and, for
$\nu=\sqrt{\lambda^2/4-\sigma^2}>0$,
\begin{equation}
 s(t)=\frac{\sigma}{\nu}\ee^{-\lambda t/2}\sinh(\nu t).
\end{equation}
At the parameters of Fig.~\ref{fig:spectrum}, $\nu=0.3\lambda$.
Reversibility and conditional independence across the cut give
$C_Y^{\mathrm{tel}}(a,b)=s(a)s(b)$. The sign at the cut is the
common variable controlling the mean of each outcome.

\subsection{Classical and quantum generators of the two signs}
\label{app:yy}

Here we prove the dimension statements of Theorems~\ref{thm:yy}
and \ref{thm:yy-precision}. On the common table let
$K_{ij}=K(a_i,a_j)$. The joint probability matrix has entries
$(1+xyK_{ij})/(4N^2)$. Taking sums and differences in each sign
splits it into a constant block of rank one and a block proportional
to $K$. Its rank is therefore $1+\operatorname{rank}K$. A classical
register of $d$ labels gives a sum of $d$ products in
Eq.~\eqref{eq:cut}, and a quantum register gives rank at most $d^2$.
For the telegraph field $K$ has rank one on a short positive table,
and the actual sign process attains the resulting integer bounds.

For OU write $K(a,b)=\langle f(a),f(b)\rangle$ with
\begin{equation}
 f_k(a)=v(a)r(a)^{2k+1}/\sqrt{(2k+1)!},\qquad k\ge0 .
 \label{eq:yy-features}
\end{equation}
The first $N$ columns on the table are nonsingular by the
Vandermonde determinant in $r(a_i)^2$. To realize their full Gram
matrix let $P$ project onto the span of the $N$ complete feature
vectors. Apply Gram--Schmidt in order to $Pe_0,Pe_1,\ldots$,
skipping zero residuals, and call the resulting basis $u_j$,
$0\le j<N$. Put $q_j(a)=\langle u_j,f(a)\rangle$ for all durations.
Since $u_j$ is orthogonal to $Pe_k$ for $k<j$ and lies in the range
of $P$, its first $j$ coordinates vanish. Consequently
\begin{equation}
 \sum_j |q_j(a)|\le\sum_{k\ge0}(k+1)
 \frac{(\sigma\tau)^{2k+1}}{\sqrt{(2k+1)!}} .
 \label{eq:yy-small}
\end{equation}
This uses $r(a)\le\sigma a$ and $v(a)\le1$. The bound is uniform
in the table and also applies to truncation at $m$ features with
$q_j=f_j$, $0\le j<m$. Choose $\tau$ so the right side is less
than $1/\sqrt2$.

For $m$ coordinates ($m=N$ on the exact table) take $m$ traceless
Hermitian matrices $G_j$ with
$d^{-1}\Tr G_jG_k=\delta_{jk}$ and $\norm{G_j}_\infty\le\sqrt2$.
For $d=\lceil\sqrt{m+1}\rceil$, pair the nonidentity Weyl shift
and phase products with their adjoints up to phase. For a distinct
pair use $(W+W^\dagger)/\sqrt2$ and
$(W-W^\dagger)/(\ii\sqrt2)$. A self-paired product can be rephased
to be Hermitian. Orthogonality of Weyl products gives $d^2-1$
such directions. For a classical register use $d=m+1$ and just
the diagonal phase products in the same construction.

Set $D(a)=\sum_jq_j(a)G_j$. Then $D(0)=0$,
$\norm{D(a)}_\infty<1$ and
\[
 d^{-1}\Tr D(a)D(b)=\sum_jq_j(a)q_j(b).
\]
The right side agrees with $K$ at every table pair since
$Pf(a_i)=f(a_i)$. To implement it define a continuous unitary frame
\[
 \begin{aligned}
 V(a)&=\exp[-\ii Z\otimes\arcsin D(a)/2],\\
 W(-a)&=V(a)^\dagger,\qquad W(b)=V(b),\\
 U(t,s)&=W(t)W(s)^\dagger .
 \end{aligned}
\]
Extend the frame constantly outside the two intervals. This
composes at every intermediate time. Start the register in
$\Id/d$ independently of the qubit. Before the first preparation
the frame is controlled in the $Z$ basis, so tracing out the old
qubit leaves the register maximally mixed for any initial qubit
state. Both Ramsey intervals begin with the positive $X$ eigenstate.
Diagonalizing $D$ separately on each interval gives the past
unnormalized state and the future effect
\[
 X_{a,x}=\frac{\Id+xD(a)}{2d},\qquad
 E_{b,y}=\frac{\Id+yD(b)}2 .
\]
Their trace pairing gives Eq.~\eqref{eq:yy-law} with the specified
Gram kernel. For diagonal $G_j$ this evolution only reads a fixed
classical label. The construction uses no access to a setting
other than the instrument acting at its scheduled time.

For continuous timing truncate Eq.~\eqref{eq:yy-features} at $m$
terms. The TV distance equals half the absolute kernel error and
is bounded by
\[
 \tfrac12\sum_{k\ge m}
 \frac{(\sigma\tau)^{4k+2}}{(2k+1)!}
 \le\exp[-2m\log m+O(m)] .
\]
For the converse, take $N\ge2$ values $z_i=r(a_i)^2$ equally
spaced on a fixed closed subinterval of $(0,r(\tau)^2)$.
The first $N$ columns form the matrix
\[
 F=\operatorname{diag}(v(a_i)r(a_i))\,
 (z_i^k)_{i,\,0\le k<N}\,
 \operatorname{diag}(((2k+1)!)^{-1/2}).
\]
The inverse Vandermonde columns are coefficients of the Lagrange
polynomials. Their numerators have coefficient sums at most
$(1+\max_i z_i)^{N-1}$ in absolute value. With spacing $h$ and
$1\le i\le N$ their denominators have modulus
$h^{N-1}(i-1)!(N-i)!\ge\exp[-O(N)]$ by the binomial bound and
Stirling's formula. The first diagonal factor is bounded below,
so
\[
 \lambda_{\min}(K)\ge s_{\min}(F)^2
 \ge\exp[-2N\log N-O(N)] .
\]
A candidate's matrix of sign products has rank at most $d$ or
$d^2$, respectively, even with biased marginal signs. Its operator
norm error is at most $2N\varepsilon$. For each fixed $0<\delta<1$,
take $N=\lfloor(1-\delta)L/(2\log L)\rfloor$. The error is then
smaller than $\lambda_{\min}(K)$ for large $L$. Conversely
$m=\lceil(1+\delta)L/(2\log L)\rceil$ suffices in the truncation.
Sending $\delta$ to zero proves Eq.~\eqref{eq:yy-precision}.

\subsection{Predicting Ramsey signs at discrete and continuous durations}
\label{app:record}

For the Gaussian sign experiment write
\[
 w(a,b)=\int_0^a\int_0^b C(u+v)\dd v\,\dd u .
\]
Then $K(a,b)=v(a)v(b)\sinh w(a,b)$. By continuity at zero,
$\partial_a w=b(\sigma^2+o(1))$ uniformly for $a,b\le\tau$
as $\tau\downarrow0$. Since $v'(a)=O(a)$,
\[
 \partial_a K(a,b)=b(\sigma^2+o(1)).
\]
The telegraph formula gives the same estimate from $s'(0)=\sigma$.
Thus for sufficiently small $\tau$, $K$ is positive at positive
durations, strictly increasing in $a$ for $b>0$, and uniformly
bounded away from one. For the discrete table apply
Eq.~\eqref{eq:pgm-loss} to $Z_b=XK(A,b)$ and average over $B$,
which is independent of $H,Q$. Zero loss forces $H'=H$ almost
surely since these predictions separate all histories. Data
processing then gives $I(H:Q)\ge H(H)=\log_2(2N)$, attained by
storing the history. This proves Eq.~\eqref{eq:yy-lossless}.

For uniform continuous durations, put
$\bar Z(H)=X\expect_B K(A,B)$. The derivative bound and the
uniform law of $A$ give $\bar Z$ a bounded density on a compact
set and finite differential entropy $h_{\rm diff}$ in bits.
Averaging Eq.~\eqref{eq:pgm-loss} and using Jensen's inequality
gives $\expect|\bar Z(H)-\bar Z(H')|^2\le4\ln2\,\eta$.
By data processing and the Gaussian maximum-entropy bound,
\[
 \begin{aligned}
 I(H:Q)&\ge I(\bar Z(H);\bar Z(H'))\\
 &\ge h_{\rm diff}(\bar Z)-\tfrac12\log_2(8\pi e(\ln2)\eta).
 \end{aligned}
\]
Conversely, store $X$ and bin $A$ at width $\Delta$. For each
$b$ the loss is the average Jensen gap of $J$ within the bins.
Bounded $J''$ on the range and a uniform Lipschitz bound on $K$
give loss $O(\Delta^2)$. A sufficiently small constant times
$\sqrt\eta$ for $\Delta$ proves Eq.~\eqref{eq:yy-continuous}.
The window is held fixed in this limit.

\subsection{Uniform prediction bounds for local protocols}
\label{app:full-prediction}

We prove Theorem~\ref{thm:full-prediction}. Let $G$ denote
the Gaussian field. The two complete records are independent
conditional on $G$ by the fixed replacement and independent local
resources. First consider one side of length $t$ and a fixed
finite protocol with output $i$. We show
\begin{equation}
 \chi^2(i;G):=\sum_{\bar p_i>0}
 \frac{\expect p_i(G)^2}{\bar p_i}-1
 \le \ee^{2\sigma^2t^2}-1 ,
 \quad \bar p_i=\expect p_i(G),
 \label{eq:local-chi}
\end{equation}
where $p_i(G)$ is the conditional output probability.

Use the ordered union of times in the finite decision tree.
The interval phases can be written $g_l\cdot Z$ for a finite
standard real Gaussian vector $Z$, with
$\norm{g_l}\le\sigma\Delta t_l$ by the covariance bound.
Purify all inputs and implement the instruments by isometries
retaining orthogonal branch labels, with later controls conditional
on those labels. Write $A=(A_i)_i$ for the resulting unit vector
with $p_i=\norm{A_i}^2$. For every $j\ge1$,
\begin{equation}
 \norm{\nabla^j A}_{\rm HS}\le
 \left(\tfrac12\sum_l\norm{g_l}\right)^j
 \le(\sigma t/2)^j .
 \label{eq:hermite-derivative}
\end{equation}
Indeed, each derivative assigned to interval $l$ inserts the
Pauli generator divided by two and a tensor factor $g_l$.
For a fixed assignment the intervening maps have norm one.
Summing over assignments of the $j$ labeled derivatives gives
Eq.~\eqref{eq:hermite-derivative}, including repeated intervals.

Let $a_{ik}$ be the squared Gaussian $L^2$ norm of the degree-$k$
orthogonal Hermite component of $A_i$. Gaussian hypercontractivity
\cite{nelson} gives
$\norm{A_i}_{L^4}^2\le\sum_k3^k a_{ik}$.
Here the scalar inequality uses the Ornstein--Uhlenbeck
averaging operator with multiplier $3^{-k/2}$ from $L^2$ to
$L^4$, applied to the reweighted Hermite series. Apply it to
real coordinates and use the triangle inequality in $L^2$ for
their squares. The weighted sums are finite since
\begin{align}
 \sum_{i,k}9^k a_{ik}
 &=\sum_{j\ge0}\frac{8^j}{j!}
             \expect\norm{\nabla^j A}_{\rm HS}^2
 \le \ee^{2\sigma^2t^2} .
 \label{eq:hermite-sum}
\end{align}
In fact, differentiation of normalized Hermite polynomials gives
the multiplier $k!/(k-j)!$ on squared norms after summing all
ordered derivative indices. Expanding $(1+8)^k$ yields the
identity by nonnegative summation. Finally,
$(\sum_k3^ka_{ik})^2\le\bar p_i\sum_k9^ka_{ik}$ by
Cauchy--Schwarz. This proves Eq.~\eqref{eq:local-chi}. A private
random seed can be included in the output and conditioned upon
before averaging the bound. Discarding it only decreases $\chi^2$.

For the two sides the joint density relative to the product of
the record marginals, minus one, is the field average of the
product of the centered likelihood ratios
$p_h(G)/\bar p_h-1$ and $p_f(G)/\bar p_f-1$. Cauchy--Schwarz
and integration over the marginals give
\[
 \chi^2(H;F)\le\chi^2(H;G)\chi^2(F;G).
\]
This argument also works with densities for random settings.
Jensen's inequality gives $I(H;F)\le\log_2(1+\chi^2(H;F))$,
proving Eq.~\eqref{eq:full-info}. The $YY$ experiment at fixed
fractions of the two lengths has
$K(a,b)=(\sigma^2+o(1))ab$ by continuity of $C$. It attains
the stated short-time order.

\paragraph{A finite cost uniform over protocols.}
Let $V$ be the index of a finite trajectory approximation
$\tilde\xi_V$ as constructed in Appendix~\ref{app:gaussian-finite}.
The approximation is a function of $G$ and
its expected integrated error can be arbitrarily small.
With reference measure $P_H\otimes P_G$ let $r$ be the joint
likelihood ratio for $(H,G)$ and $r_V=\expect[r\mid H,V]$
under that reference measure. The latter is the density using
the history law averaged within each cell. The trajectory
comparison and the triangle inequality give
\[
 \norm{r-r_V}_1\le
 2\expect\int_{-T_-}^{0}|\xi(u)-\tilde\xi_V(u)|\,\dd u .
\]
Indeed, compare both laws to the protocol run on the cell
representative, using the same local settings. By
Eq.~\eqref{eq:local-chi} both densities have uniformly bounded
$L^2$ norm. Thus their integrals of $x\log_2 x$ differ by
arbitrarily little, uniformly over the protocols. To see this,
clip at $K>e$, use uniform continuity for the clipped function
and bound each tail by $(\log_2 K)/K$ times the second moment.
Since $V$ is a function of $G$, this gives
$I(H;G\mid V)=I(H;G)-I(H;V)\le\eta/2$ with a common finite
partition.

Encode $H$ by a finite quantization $Q$ of the posterior vector
$p(V\mid H)$. Uniform continuity of entropy on this fixed simplex
gives $I(H;V\mid Q)\le\eta/2$ for sufficiently small cell
diameter. Conditional independence gives
\[
 I(H;F\mid Q)\le I(H;G\mid Q)
 \le I(H;V\mid Q)+I(H;G\mid V).
\]
The left side equals the predictive loss. The alphabet bound
depends only on the field, window and $\eta$, proving finiteness
also for quantum encodings.

\paragraph{Independent predictions for every finite-power spectrum.}
Take two adjacent intervals of the same sufficiently short length
$t>0$. Their Gaussian phases $P_-,P_+$ have common variance $v_0$
and cross covariance $c>0$, since $C(0)>0$ and $C$ is continuous.
For a gain $s\in(0,1)$ a finite train of qubit flips approximates
the phase $sP_\pm$. Divide the interval into equal cells and use
sign $+1$ for the first fraction $(1+s)/2$ of each cell and $-1$
for the remainder. An $X$ flip at each change implements this
modulation, with the final frame restored at readout. For a field
constant within each cell the equality is exact. For the true
field the rms error is at most twice $t$ times the mean-square
modulus of continuity at the mesh, which tends to zero.

With the same $m$ gains on both sides the limiting $YY$ matrix is
\[
 K_{ij}=\ee^{-v_0(s_i^2+s_j^2)/2}\sinh(c s_i s_j).
\]
Choose the $s_i^2$ equally spaced in $[1/4,1/2]$. The estimate
in Appendix~\ref{app:yy} applies with $r_i=\sqrt c\,s_i$ and
the displayed diagonal factors, giving
$s_{\min}(K)\ge\exp[-2m\log m-O(m)]$.
For each $m$ choose a common finite mesh fine enough that the
actual correlation matrix $C_m$ has operator norm error below
$s_{\min}(K)/2$. Entrywise convergence suffices here since $m$
is fixed when choosing the mesh. Thus
$\log|\det C_m|\ge-2m^2\log m-O(m^2)$.
Both actual signs are unbiased by Gaussian sign symmetry.

Draw a past setting $\theta$ uniformly on $[-1,1]^m$.
To produce a single binary outcome, choose branch $i$ with
probability $1/m$ and multiply its sign by
an independent sign of mean $\theta_i$. The branch is internal
to the instrument. It can be implemented by an unobserved local
ancilla controlling flips on the union of the $m$ schedules,
discarded at the reset. Only $\theta$ and the binary outcome $X$
are recorded. All trials contribute. The future independently
chooses a uniform $j$ and uses its corresponding sign readout.
For $H=(\theta,X)$ the vector of conditional future means is
\[
 Z(H)=\frac{X}{m}C_m^{\top}\theta .
\]
Since $X$ is unbiased for each $\theta$, $X\theta$ is uniform
on the cube. Thus
\[
 h_{\rm diff}(Z)=m+\log_2|\det C_m|-m\log_2 m .
\]
Applying
Eq.~\eqref{eq:pgm-loss} to each component with the same $H'$
yields $\expect\norm{Z(H)-Z(H')}^2\le4m\ln2\,\eta$. The
maximum-entropy bound at this mean square error gives
\[
 I(H:Q)\ge h_{\rm diff}(Z)
 -\tfrac m2\log_2(8\pi e(\ln2)\eta).
\]
In nats this bound is at least
$m\ell/2-2m^2\log m-O(m^2)$.
Taking $m=\lfloor\ell/(8\log\ell)\rfloor$ gives the first line of
Eq.~\eqref{eq:full-record}. All controls are finite for each loss.
The past setting varies the local instrument continuously, and
the independent future setting selects just one readout per run.

\paragraph{A polynomial separation for Slepian noise.}
The same encoding lower bound works for any invertible matrix
$C_m$ of correlations between unbiased binary tests. For the
Slepian field take $a_*,b_*>0$ with $a_*+b_*=1$ strictly inside
the two windows, as in Appendix~\ref{app:slepian}. In a small
rectangle about this pair the $YY$ kernel is
\[
 K(a,b)=v(a)v(b)\sinh\left(\frac{V(a+b)-V(a)-V(b)}2\right).
\]
Here $V(t)=-2\log v(t)$ has third-derivative jump $2$ at one.
Thus $\partial_a^3 K$ has a strictly positive jump
$v(a)v(b)\cosh w(a,b)$ along $a+b=1$, uniformly bounded below
on the rectangle. All fourth derivatives on either open side
are bounded.

Take $h=\rho/m$, $a_i=a_*+6hi$ and $b_j=b_*-6hj$.
With the same weights $(1,-4,6,-4,1)$ as before, set
\[
 (C_m)_{ij}=\tfrac1{16}\sum_{k=-2}^2 c_k K(a_i+kh,b_j).
\]
Internally choose $k$ with
probability $|c_k|/16$ and return the sign multiplied by
$\operatorname{sgn}c_k$. A local register controls preparation
on the union of the schedules and is discarded at the reset.
As in Appendix~\ref{app:slepian} the diagonal is at least
$c_0 h^3$ for some $c_0>0$, since the stencil crosses the jump.
Off the diagonal it stays on one side, giving $O(h^4)$ entries.
For small $\rho$ their absolute row and column sums are below
$c_0 h^3/2$, so $s_{\min}(C_m)\ge c_1 m^{-3}$.
The preceding cube construction gives, in nats,
\[
 (\ln2) I(H:Q)\ge m[\ell/2-4\log m-O(1)].
\]
Taking $m=\lfloor c_2\eta^{-1/8}\rfloor$ with sufficiently small
fixed $c_2>0$ proves Eq.~\eqref{eq:slepian-prediction}.

\paragraph{Matching OU encoder.}
For OU, $Z_0=\xi(0)/\sigma$ is standard normal and separates
the two records. Indeed, subtracting
$\sigma\ee^{-\lambda|u|}Z_0$ from the field at $u$ leaves a
Gaussian residual independent of $Z_0$, with zero cross covariance
between the two sides. Given $Z_0=z$ let $p_i(z)$ be the past
record law for a fixed private seed, averaged over this residual.
For every $k\ge1$,
\begin{equation}
 \sum_i |p_i^{(k)}(z)|\le(\sigma T_-)^k .
 \label{eq:ou-record-derivatives}
\end{equation}
On each interval the derivative of the channel with respect to
$z$ inserts the commutator with $Z/2$ times the integrated
coefficient of $z$. The commutator has induced trace norm at
most one, also with a local ancilla. Summing all assignments of
the derivatives as in Eq.~\eqref{eq:hermite-derivative} now uses
trace-norm contraction of the instruments with their classical
outputs retained. The bound is uniform in the residual, so it
survives differentiation and averaging. Random settings can be
included in the record by integration over their independent law.

Write $r(h,z)$ for the density of $(H,Z_0)$ relative to
$P_H\otimes\gamma$, with $\gamma$ standard Gaussian. It has
uniformly bounded $L^2$ norm by Eq.~\eqref{eq:local-chi} and
conditional expectation. In the normalized probabilists' Hermite
basis $e_k$, its coefficients are
$a_k(h)=\expect[e_k(Z_0)\mid H=h]$. Gaussian integration by parts
and Eq.~\eqref{eq:ou-record-derivatives} give
\[
 \expect_H|a_k(H)|\le \frac{(\sigma T_-)^k}{\sqrt{k!}},
 \qquad \expect_H a_k(H)^2\le1 .
\]
Indeed the marginal weight of outcome $i$ cancels the denominator
in its posterior, leaving $\int p_i^{(k)}\dd\gamma/\sqrt{k!}$.
The second bound is conditional Jensen. Since $\norm{e_k}_1\le1$,
the $L^1$ tail from $k=m$ is at most
$\exp[-(m/2)\log m+O(m)]$.

For large $\ell$ take $m=\lceil 8\ell/\log\ell\rceil$ and
$\delta=\eta^3/m$. Clip each of the first $m$ coefficients to
$[-1/\delta,1/\delta]$ and round at step $\delta$. Each expected
absolute error is at most $2\delta$ by the second-moment bound.
The resulting classical code $Q$ has entropy
$O(m\log(1/\delta))$. The truncated series with rounded
coefficients approximates $r$ in $L^1$ to $O(\eta^3)$. Taking
the conditional expectation $r_Q$ of $r$ given $(Q,z)$ under
the product reference law at most doubles this error because
the rounded series depends only on $(Q,z)$.

For $\phi(x)=x\log_2 x$ on $x\ge0$,
$|\phi(x)-\phi(y)|\le C(1+x+y)\sqrt{|x-y|}$ by integration of
the derivative. Both $r$ and $r_Q$ have bounded $L^2$ norm, so
Cauchy--Schwarz gives
\[
 \begin{aligned}
 I(H;F\mid Q)&\le I(H;Z_0\mid Q)\\
 &=\int [\phi(r)-\phi(r_Q)]\,\dd(P_H\otimes\gamma)\\
 &=O(\eta^{3/2})\le\eta
 \end{aligned}
\]
for sufficiently small $\eta$. The cost is
$O(\ell^2/\log\ell)$ uniformly over local protocols. Together
with the Gaussian lower bound this proves the OU law for both
encoding classes.

\paragraph{Telegraph comparison.}
Given the sign $S$ at the cut the records are independent.
For $p=\Pr(S=+1\mid H)$ quantize $\arcsin\sqrt p$ into equal
bins of width $\Delta$ on $[0,\pi/2]$. Let $q$ be the squared
sine at the bin midpoint. Within a bin,
$|p-q|\le C\Delta\sqrt{q(1-q)}$ by Taylor expansion and
$\sqrt{q(1-q)}\ge c\Delta$, including at the two ends.
The binary relative entropy in bits is bounded by
$(p-q)^2/[q(1-q)\ln2]$. Averaging it bounds $I(H;S\mid Q)$
from above since the posterior mean in each bin minimizes
expected relative entropy. Thus the loss $I(H;F\mid Q)$ is
$O(\Delta^2)$ uniformly over protocols. Equation~\eqref{eq:yy-continuous}
gives the matching lower bound for both encoding classes.

\subsection{Shared Gaussian coordinates}
\label{app:gauss-rank}

We prove Corollary~\ref{cor:gauss-rank}. First suppose that
the covariance rank is at least $r$. Integrals of the field
over short disjoint intervals on each side have an invertible
$r$ by $r$ cross covariance, since interval averages converge
in mean square to point values. By taking real linear combinations
and rescaling, obtain Gaussian vectors $U,V$ with
$\expect UV^\top=c\Id_r$, $c>0$. The corresponding step functions
can be made small enough that the weights for $s^\top U$ and
$t^\top V$ have modulus at most one for every $s,t\in[0,1]^r$.
The finite flip trains above approximate each such weighted
phase in mean square.

Choose all $D=m^r$ vectors on a product grid, with the $m$
squared values per axis equally spaced in $[1/4,1/2]$.
The limiting sign matrix has entries
\[
 \ee^{-\operatorname{Var}(s^\top U)/2}
 \sinh(c\,s^\top t)
 \ee^{-\operatorname{Var}(t^\top V)/2}.
\]
Both outside diagonal multipliers have a fixed positive minimum.
In the positive Gram series of the middle matrix retain monomials
with exponents $(2j_1+1,2j_2,\ldots,2j_r)$, $0\le j_i<m$.
Their coefficients are $c^{|\bm k|}/\prod_i k_i!$ for exponent
$\bm k$, at least $\exp[-O_r(m\log m)]$. The evaluation matrix
is a tensor product of Vandermonde matrices times the first
coordinate. Each inverse has norm $\exp[O(m)]$ by the Lagrange
formula: the denominator at node $j$ has modulus
$[4(m-1)]^{1-m}j!(m-1-j)!$ for $0\le j<m$, and the numerator
coefficient sum is at most $2^m$. Thus the least singular value
is at least $\exp[-O_r(m\log m)]$. A common finite mesh preserves
half that bound. Applying the cube argument of
Appendix~\ref{app:full-prediction} in $D$ directions with
$m=\lfloor c_r\ell/\log\ell\rfloor$ proves the lower bound.
Increasing $r$ by one proves the stated strict growth at infinite
rank.

For finite rank $r$ project the future field variables in Gaussian
$L^2$ onto the closed span of the past variables. Their projections
span exactly $r$ dimensions: pairings against a dense span of
past variables detect every independent finite set of projections.
Let $Z$ be an orthonormal basis of this space. Its entries are
independent standard Gaussians. The residual future is independent
of the entire past, so $Z$ separates the records. Conditional on
$Z=z$ the past field is a linear function of $z$ plus an independent
Gaussian residual. Each coefficient has modulus at most $\sigma$.
In the product Hermite basis the derivative argument of
Eq.~\eqref{eq:ou-record-derivatives} yields
\[
 \expect_H |a_{\bm k}(H)|
 \le (\sigma T_-)^{|\bm k|}/\sqrt{\prod_j k_j!},
 \qquad \expect_H a_{\bm k}(H)^2\le1 .
\]
Here $a_{\bm k}$ is the posterior expectation of the normalized
basis function. Outside the box $0\le k_i<m$ at least one
one-dimensional series contributes its factorial tail. The
other series have bounded sums. Clipping and rounding as in the
OU proof with step $\eta^3/m^r$ and $m=\lceil8\ell/\log\ell\rceil$
costs $O_r(m^r\ell)$ and gives average $L^1$ error $O_r(\eta^3)$.
Equation~\eqref{eq:local-chi} and the same entropy estimate
complete the proof.

\paragraph{An upper bound across the Slepian corner.}
For $G(t)=W(t+1)-W(t)$ use normalized Haar functions $e_i$
on a fixed interval covering all past increments, including
the constant basis function. The independent normal coordinates
are $\int e_i\,\dd W$. Put
\[
 b_i=\int_{-T_-}^0\left|\int_t^{t+1}e_i(u)\,\dd u\right|\dd t .
\]
A wavelet of support length $h$ has zero integral and can
contribute only when an endpoint is in its support. Thus
$b_i\le2h^{3/2}$ and $\sum_i b_i^s<\infty$ for $2/3<s<1$.
For a finitely supported multi-index the differentiated
instrument estimate now gives
$\expect|a_{\bm k}|\le w_{\bm k}=\prod_i(b_i^{k_i}/\sqrt{k_i!})$.
Indeed the absolute
integrated coefficient for each derivative is at most $b_i$.
The sum $\sum_{\bm k}w_{\bm k}^s$ is finite by multiplying the
one-dimensional series, each $1+O_s(b_i^s)$ for small $b_i$.
The posterior density exists in $L^2$ by Eq.~\eqref{eq:local-chi}
and the product expansion follows by finite-coordinate conditional
expectation. Keeping the $M$ largest weights gives average
$L^1$ error $O_s(M^{1-1/s})$ by summing the decreasing bound
$O_s(j^{-1/s})$. Clip and round at step $M^{-2}$ as in the OU
proof. The error has the same order and the cost is $O(M\log M)$.

For every $0<\nu<1$, the entropy integral error of two densities
bounded in $L^2$ is $O_\nu(\norm{f-g}_1^\nu)$. Indeed integration
of the derivative of $x\log x$ bounds the pointwise difference by
$C_\nu |f-g|^\nu(1+f^{1-\nu}+g^{1-\nu})$ times a logarithmic
factor $1+\log(1+f+g)$, and H\"older's inequality applies.
The past white noise separates the records since subsequent
increments outside its interval are independent. Letting $s$
approach $2/3$ from above and $\nu$ approach one gives
\begin{equation}
 \mathcal R_\alpha^{\rm Slepian}(\eta)=O_\zeta(\eta^{-2-\zeta})
 \quad\text{for every }\zeta>0 .
 \label{eq:slepian-upper}
\end{equation}

\subsection{Finite-state discrimination}
\label{app:jump-filter}

A chain with more than two states still gives conditional independence
across a cut, but a sign measurement no longer identifies its state.
We use short Ramsey tests that suppress chosen emission values one
at a time. The case $N=1$ is immediate. For $N>1$,
write $b_1,\ldots,b_N$ for distinct
emission values and $\pi_1,\ldots,\pi_N>0$ for the stationary
weights. For each label $i$, run $N-1$ consecutive Ramsey tests
of duration $h$ on one side of the cut, one for each $j\ne i$.
After accumulating a phase $\phi$, the $j$th test has a branch
of probability
\begin{equation}
 \frac14\abs{\ee^{\ii\phi}-\ee^{\ii h b_j}}^2 .
 \label{eq:jump-filter}
\end{equation}
This is obtained by choosing the detection vector orthogonal to
the ideal state at phase $hb_j$. Reprepare the system before each
test. For the event that all pass, on a path with no jumps
and with cut label $k$, the probability divided by $h^{2(N-1)}$
converges to
\begin{equation}
 f_i(b_k)=4^{-(N-1)}\prod_{j\ne i}(b_k-b_j)^2 .
\end{equation}
For paths with jumps, the rescaled probability is uniformly
bounded because $\abs{\phi-hb_j}\le 2h\max_k|b_k|$.
The probability of a jump in the two length-$(N-1)h$
windows is $O(h)$. Therefore the matrix of joint success
probabilities, divided by $h^{4(N-1)}$, tends to
$\sum_k\pi_k f_i(b_k)f_j(b_k)$. Since $f_i$ vanishes at all
emissions except $b_i$, this is diagonal with positive entries.
Randomizing the past labels with weights proportional to the
inverses of these entries makes the limiting diagonal constant.
Left multiplication by this positive diagonal of randomization
weights and common positive rescaling preserve the factorization
in Eq.~\eqref{eq:cut}. Equation~\eqref{eq:psd} in the limit gives
$d\ge N$. As $h$ tends to zero, joint successes become rare, but
the labels selected before and after the fixed reset agree in the
rescaled limit. This discrimination enforces the dimension even
when the available time window is short.

\subsection{Prediction and simulation of static detuning}
\label{app:cauchy-cost}

We prove Proposition~\ref{prop:cauchy-cost}. Constants below
may depend on the window and Cauchy scale. Choose a fixed
$\tau>0$ shorter than either half-window and set $x=\tau B$.
Its density is comparable to $(1+x^2)^{-1}$.

\paragraph{Resolving a band of detunings.}
Use $M$ even and divide time $\tau$ into $M$ slots. A local
register in superposition over $0\le k<M$ controls whether the
probe spends the first $k$ slots in the excited state. Return
the probe to its initial basis state before reading the register.
Controlled flips implement the relative phases $\ee^{\ii kx/M}$
up to choice of sign. Take real amplitudes proportional to the
coefficients of $(1+z+\cdots+z^{M/2-1})^2$. Reading in the
Fourier basis gives conditional probabilities
\[
 p_j(x)=\frac{1}{M Z_M}
 \left|\sum_{l=0}^{M/2-1}\ee^{\ii l(x-2\pi j)/M}\right|^4 ,
\]
where $Z_M$ is the squared coefficient norm, of order $M^3$.
With $d_j$ the distance to $2\pi j$ modulo $2\pi M$,
the geometric sum gives $p_j\le C(1+d_j)^{-4}$,
$p_j\ge c$ for $d_j\le1$, and $p_j(-x)=p_{-j}(x)$.
Run independent copies on both sides of the reset.

Use positive indices $i$ between $M/8$ and $M/4$ spaced by
a sufficiently large fixed integer $K$. Their number is
$m\asymp M$. Write $P_{ij}=\expect[p_i(x)p_j(x)]$ and
$P_j=\expect p_j(x)$. For these indices,
\begin{gather*}
 P_j\asymp M^{-2},\qquad P_{jj}\ge cM^{-2},\\
 P_{ij}\le C M^{-2}(1+|i-j|)^{-4}+C M^{-8}.
\end{gather*}
The upper estimate also applies to $-i,j$. Indeed on
$[-\pi M,\pi M]$ the wrapped Cauchy density is bounded by
$C/(1+x^2)$ by summing its translates. On $|x|\le\pi M/8$
both responses are $O(M^{-4})$. Elsewhere the density is
$O(M^{-2})$ and at least one distance is at least half the
circular separation. Integrate the other envelope, whose integral
is bounded. Integrating near $2\pi j$ gives the lower bounds.

Draw $\theta$ uniformly on $[-1,1]^m$. On past Fourier outcomes
$\pm i$ return a sign $X$ of mean $\pm\theta_i$, otherwise a fair
sign. The future reports the absolute index $J$ on the selected
pairs and a null flag elsewhere, along with the sign of a selected
outcome. Reflection symmetry makes $H=(\theta,X)$ independent
of $J$ and makes each selected future sign fair. Its conditional
mean given $H,J=j$ is
\[
 Z_j=X\sum_i A_{ji}\theta_i,\qquad
 A_{ji}=(P_{ij}-P_{-i,j})/P_j .
\]
The diagonal of $A$ is bounded below and the off-diagonal
absolute row and column sums are $O(K^{-4})+o(1)$. Thus
$s_{\min}(A)\ge c'>0$ by taking $K$ large. Each selected flag
has probability $2P_j\asymp M^{-2}$. Since the history law is
common to all flags, Eq.~\eqref{eq:pgm-loss} gives
$\expect\norm{Z-Z'}^2\le C M^2\eta$ with one measurement.
The cube entropy bound now reads
\[
 I(H:Q)\ge \tfrac m2\log_2(1/(C'M\eta)).
\]
Taking $M$ even near a sufficiently small constant times
$1/\eta$ proves the lower bound.

\paragraph{A code adapted to the tail.}
Partition $x$ into unit intervals indexed by $j\in\mathbb Z$.
Write $J$ for this index, $w_j=P(J=j)\asymp(1+|j|)^{-2}$,
and $p_j=P(J=j\mid H)$ in this paragraph. For an integer $m$
encode $\lfloor p_j/\delta_j\rfloor$ for $|j|\le m^3$, with
$\delta_j=w_j((1+|j|)/m)^2$. A nonnegative integer of mean
at most $v$ has entropy at most
$g(v)=(1+v)\log_2(1+v)-v\log_2 v$ by comparison with a geometric
law. Thus all these indices together cost at most
$\sum_j g((m/(1+|j|))^2)=O(m)$ by integral comparison.
Let $Q$ include these indices and the refinements below. With
$\bar p_j=\expect[p_j\mid Q]$ we have $p_j\le\bar p_j+\delta_j$
on each retained interval. Its contribution to $I(H;J\mid Q)$
is at most $w_j\log_2(1+\delta_j/w_j)$ by concavity of
$x\log(1+\delta_j/x)$. These bounds sum to $O(1/m)$ by
splitting at $|j|=m$. The remaining indices contribute at most
$\sum_{|j|>m^3}w_j\log_2(1/w_j)=O(m^{-3}\log m)$.

Within interval $j$, put $z=x-j$. Expand the future record law
as $\sum_{k\ge0}z^k\mu_{jk}$ in signed measures. In the interaction
picture of the known detuning $j/\tau$, the instrument expansion
bounds the total variation norms by $C^k/k!$ with $C=T_+/\tau$,
uniformly in $j$ and the protocol. Relative to the probability
measure proportional to $\sum_k|\mu_{jk}|$, every mixture on
this interval therefore has density bounded by $\ee^C$.
Set $v_j=\min\{1,((1+|j|)/m)^2\}$. For $v_j<1$ encode the
first $\lceil C'(1+\log(1/v_j))\rceil$ posterior moments of $z$
given $H,J=j$ to step $v_j^2$, using arbitrary values when
$p_j=0$. For sufficiently large $C'$ the factorial tail is
$O(v_j^2)$. Within a cell the resulting conditional future laws
differ in $L^1$ by $O(v_j^2)$, also from their conditional mean.
The square-root continuity bound for $x\log x$ on bounded
densities gives $I(H;F\mid Q,J=j)=O(v_j)$. For $v_j=1$ the
common density bound alone suffices. The refinements cost
$O(\sum_{|j|<m}(1+\log(m/(1+|j|)))^2)=O(m)$ bits.
Finally $\sum_jw_jv_j=O(1/m)$, so
\[
 I(H;F\mid Q)\le I(H;J\mid Q)+I(H;F\mid Q,J)=O(1/m).
\]
The code has a finite alphabet for every $m$. Taking $m$ of
order $1/\eta$ completes the proof.

\paragraph{Physical dimension.}
Use the same two Fourier measurements, retaining their full
outcomes. On all positive indices $M/8\le j\le M/4$ the target
diagonal sums to at least $c/M$, and every row has mass at most
$C/M^2$. A candidate within $\varepsilon$ has at most
$\varepsilon M^2/C$ rows in this range with mass above $2C/M^2$,
by the TV bound on the marginal. Delete those indices from both
sides. This removes at most $\varepsilon$ of the target diagonal.
The candidate diagonal on the remaining submatrix is at least
$c/M-2\varepsilon$. Equation~\eqref{eq:psd} therefore gives
$d=\Omega(M)$ for $M$ even near a sufficiently small multiple
of $1/\varepsilon$.

Conversely, discretize the prior on each interval $|j|<m$
by matching moments through degree
$k_j=\lceil C'(1+\log(m/(1+|j|)))\rceil$. At most $k_j+1$
atoms suffice by Carath\'eodory's theorem. The normalized moment
vector belongs to the convex hull of the moment curve on the
closed unit interval in $\mathbb R^{k_j}$.
The signed measure expansion above, now on the entire window,
bounds the record error on this interval by
$2\sum_{k>k_j}(T/\tau)^k/k!=O(((1+|j|)/m)^2)$ for large $C'$.
Map the remaining tail to one atom. Its mass is $O(1/m)$,
and the weighted errors on the retained intervals also sum to
$O(1/m)$. The total atom count is $O(m)$ by summing the logarithms.
Keeping the atom as a static classical detuning implements all
experiments with one continuous evolution. This proves the
matching dimension bound.

\paragraph{Other algebraic tails.}
For the general density of Proposition~\ref{prop:cauchy-cost}
raise the geometric sum in the input polynomial to a fixed
integer power $h>1+\nu$, using $\lfloor M/h\rfloor$ terms.
Its squared coefficient norm is of order $M^{2h-1}$ by the
coefficient sum, the support size and the maximum coefficient
$O(M^{h-1})$. Thus the response envelope has exponent $2h$
and remains bounded below near its center. The wrapped density
is bounded by $C(1+|x|)^{-1-\nu}$ on the central period.
The same split of the integral gives $P_j\asymp M^{-1-\nu}$,
$P_{jj}\ge c M^{-1-\nu}$ and
\[
 P_{ij}\le C M^{-1-\nu}(1+|i-j|)^{-2h}+C M^{-4h}
\]
on the selected bands. The normalized matrix still has a
constant singular-value gap. The mean square error per coordinate
is now $O(M^\nu\eta)$ and the selected diagonal mass is
$\Omega(M^{-\nu})$. The two lower bounds follow by taking $M$
near small multiples of $\eta^{-1/\nu}$ and
$\varepsilon^{-1/\nu}$, respectively.

For both upper bounds replace the exponent two in
$\delta_j/w_j$ and in $v_j$ by $b>\max\{1,\nu\}$, and choose
the moment cutoff constant large enough to give this power in
the simulation error. The index entropy is still $O(m)$ since
$g(x^{-b})$ is integrable on $(0,\infty)$. The weighted
rounding and refinement errors are $O(m^{-\nu})$ by summing
$w_j((1+|j|)/m)^b$ up to $m$ and
$w_j[1+\log((1+|j|)/m)]$ beyond $m$. The omitted entropy beyond
$m^3$ is $O(m^{-3\nu}\log m)$. This gives the stated orders.

\section{Phase quadrature and oscillator truncation}
\label{app:precision}

\subsection{Uniform approximation by phase quadrature}
\label{app:dyson}

The phase-register approximation must reproduce the whole record
even when the controls respond to past outcomes. We show that
quadrature matches the low angular orders of that record before
bounding the remaining Dyson terms.

\begin{proposition}[Uniform quadrature for bounded angular degree]
\label{prop:bandwidth-quad}
Let $\theta$ be a uniform latent angle, independent of the initial
system state. For almost every $t\in[0,T]$, let the real dephasing
field $\xi_\theta(t)$ be a trigonometric polynomial in $\theta$ of
degree at most $q\ge1$. If $B=\int_0^T\sup_\theta|\xi_\theta(t)|\,\dd t$
is finite, the equally spaced $d$-point angular register realizes
an operational-error upper bound
\begin{equation}
 \min\!\left\{1,2\ee^B\frac{B^m}{m!}\right\},
 \qquad m=\lceil d/q\rceil .
 \label{eq:bandwidth-quad}
\end{equation}
The bound is uniform over finite point instruments and feedback.
\end{proposition}

The phase quadrature bound requires control of the phase harmonics
of an entire adaptive record. For a finite adaptive test, first
condition on its independent random seed. For a finite outcome tree, collect the union of its
scheduled times. At each instant act on the system, local ancillas,
and record register by a trace-preserving map controlled by the
record, inserting the identity on branches that have no operation
then. A final effect reads the event. The same argument for tests
given by common finite outcome and timing approximations passes
to their limiting event laws whenever those approximations converge
in both processes. For the finite interface it suffices to use
finite outcome trees and their classical mixtures.

In this form the test alternates propagation and phase-independent
maps. The conditional generator is
$\mathcal L_\theta(t)=-\ii\xi_\theta(t)[Z/2,\,\cdot\,]$, with diamond
norm at most $\sup_\theta|\xi_\theta(t)|$, also after tensoring on
the local records and ancillas. Expand each interval propagator in
its Dyson series. Let $B_j$ be the integral of the envelope on
interval $j$. Integrating the scalar envelope on the ordered
simplex gives $B_j^{r_j}/r_j!$, so the total order-$r$ bound is
\begin{equation}
 \sum_{\sum_j r_j=r}\prod_j\frac{B_j^{r_j}}{r_j!}
   =\frac{B^r}{r!}.
 \label{eq:dyson-multinomial}
\end{equation}
The inserted trace-preserving maps are contractions, and the
terminal event effect has operator norm at most one. The bound
therefore holds for the event coefficient regardless of the
number of intervening maps. Each generator adds at most $q$ to
the Fourier order in $\theta$, so the event coefficient at Dyson
order $r$ has degree at most $qr$.
The continuous average and the equally spaced $d$-point average
agree on all Fourier modes of absolute order less than $d$.
The event probability discrepancy is at most
$2\sum_{r\ge m}B^r/r!\le 2\ee^B B^m/m!$. The discrete average is a
single physical simulator: retain one angular label and use its
conditional field on every interval. Taking the supremum over
events yields Eq.~\eqref{eq:bandwidth-quad}, also for mixtures of
finite tests.
For the sinusoid take $q=1$ and $B=A_0T$ to recover
Eq.~\eqref{eq:quadrature}; Stirling's bound gives
$d=O_{A_0,P}(L/\log L)$ for $\varepsilon=\ee^{-L}$.
At fixed $B$, additional controls can change the coefficients
within each order, but the total weight at high order remains
limited by Eq.~\eqref{eq:dyson-multinomial}.

\subsection{Prediction from several independent angles}
\label{app:angle-cost}

Consider $\xi(t)=\sum_{j=1}^r A_j\cos(\omega_jt+\Theta_j)$
with independent uniform angles, nonzero amplitudes and pairwise
distinct positive frequencies. For all positive half-windows,
\begin{equation}
 \mathcal R_\alpha(\eta)=
 \Theta_r\!\left(\ell(\ell/\log\ell)^r\right).
 \label{eq:angles-cost}
\end{equation}
The case $r=1$ gives Eq.~\eqref{eq:sin-cost}.

For the upper bound retain all classical outputs in the
instrument expansion. The order $k$ contribution has angular
frequencies of $\ell^1$ norm at most $k$. Its Fourier coefficients
have absolute sum, integrated over the record, at most $C^k/k!$
where $C=T_-\sum_j|A_j|$. Indeed the coefficient norms of each
commutator insertion sum to at most $\sum_j|A_j|$, instruments
contract the trace norm in the direct sum of branches, and the
ordered simplex supplies the factorial. This also applies after
conditioning on a random seed and then averaging. For the posterior
density $r_H$ relative to normalized Haar measure, the history
weight cancels the normalization, giving
\begin{align*}
 \expect\norm{r_H}_2^2&\le\expect\norm{r_H}_\infty\le\ee^C,\\
 \expect\sum_{\norm{s}_1\ge m}|\widehat r_H(s)|
 &\le \sum_{k\ge m} C^k/k!.
\end{align*}
Round both parts of the remaining coefficients, of modulus at
most one, to step $\eta^3/(2m+1)^r$ with
$m=\lceil6\ell/\log\ell\rceil$. Replacing the rounded series by
the true posterior averaged in each cell at most doubles the
$O(\eta^3)$ mean $L^1$ error. As in the OU proof the entropy
error is $O(\eta^{3/2})$. The angles separate the records and
the code costs $O_r(m^r\ell)$ bits. The same upper bound holds
for fixed finite angular bandwidth and an integrable coefficient
envelope by rescaling the order cutoff.

For the converse synthesize the conditional sign means
\[
 f_\phi(\theta)=\sin\left(\rho\sum_j\cos(\theta_j-\phi_j)\right)
\]
on both sides for sufficiently small fixed $\rho>0$. On either
interval the $2r$ functions $A_j\cos\omega_jt,-A_j\sin\omega_jt$
are independent by the Vandermonde determinant at the distinct
signed frequencies. Inverting their Gram matrix gives a linear
combination with inner products $\rho(\cos\phi_j,\sin\phi_j)$
against these pairs. Its modulus is at most one for small $\rho$
uniformly in $\phi$. Approximate this modulation by the finite
flip trains of Appendix~\ref{app:full-prediction}. The phase
error tends to zero uniformly in the angles. The actual signs
remain fair under the common shift of every angle by $\pi$.

Take the product grid of $m$ equally spaced shifts per angle,
$m$ odd. Its limiting correlation matrix is the Gram matrix of
the translates. With $D=m^r$ its Fourier eigenvalues are
$D\sum_{s\equiv k\bmod m}|\widehat f_0(s)|^2$. For odd
$\sum_j s_j$ the coefficient modulus is
$\prod_j|J_{s_j}(\rho)|$ by the exponential expansion. Every
residue has such a representative of norm $\norm{s}_\infty<2m$,
by adding $m$ to the first coordinate if necessary. For
$0<\rho\le1$ the alternating series bounds
$|J_s(\rho)|\ge(3/4)(\rho/2)^{|s|}/|s|!$. Thus the minimum
eigenvalue is at least $\exp[-O_r(m\log m)]$. Choose a finite
mesh preserving half this singular-value bound. The cube proof
of Appendix~\ref{app:full-prediction} with $m$ odd close to
$c_r\ell/\log\ell$ gives the matching lower bound.

\subsection{Relative quadrature at fixed intervention budget}
\label{app:relative-quadrature}

To control certification cost, quadrature must handle events
whose probabilities are very small. The argument bounds the
Fourier tail of each probability relative to its own mean,
before relating this relative error to the distance between
complete record laws.

For a fixed $n$, refine each outcome by local Kraus and final
basis labels. Expanding in the two dephasing basis states on every
free interval writes each resulting amplitude as
$F(z)=\sum_{j=1}^K c_j\ee^{g_j(z)}$, where the $g_j$ have Laurent
degree at most $q$ in $\ee^{\ii z}$. Their coefficients are uniformly
bounded by a constant depending on $n$ and the target envelope.
The number $K$ is bounded at fixed budget regardless of auxiliary
dimension; auxiliary operators change path coefficients but not
the number of system basis paths. On an adaptive branch the
operation times and settings are fixed. No bound on the ratio of
individual $c_j$ to the final amplitude is needed.

To obtain a normalization bound uniform even for colliding phase
parameters, construct an annihilating differential operator as
follows. For $D=\dd/\dd z$, the factor $D-g_j'-\ii k$ acts on
$P\ee^{g_j}$ by applying $D-\ii k$ to $P$. Apply factors for
$-r\le k\le r$ to annihilate this term when $P$ has degree $r$.
On any other term each factor increases the degree by at most $q$.
Start with $r=0$ and repeat for the remaining terms, updating the
degree bound by $r\mapsto r+q(2r+1)$. This constructs a product
of $N=N(K,q)$ first-order factors annihilating $F$. The successive
outputs form an $N$-component state $Y$ with first component $F$,
satisfying $Y'=A(z)Y$. The diagonal entries of $A$ are the
$g_j'$ plus the corresponding fixed imaginary integers, and its
superdiagonal entries are one. For real $z$, the matrix family is
compact in the coefficient parameters. The squared $L^2$ norm
of the first component over the circle has a uniformly positive
minimum on unit initial vectors: it is continuous in the
parameters and initial data, and a vanishing first component
forces every successive component to vanish by the first-order
equations. It follows that $\|Y(0)\|\le C\|F\|_{L^2}$.
Integrating first along the real interval and then vertically,
using $\|A(x+\ii y)\|\le C(1+\ee^{q|y|})$, gives
\[
 |F(x+\ii y)|\le C\exp(C\ee^{q|y|})\,\|F\|_{L^2}.
\]

On the real circle a record density is a sum of $|F|^2$ over
unobserved indices. Each term has analytic continuation
$F(z)\overline{F(\bar z)}$, with the preceding bound relative
to its mean. Thus the bound survives that sum, or integration
over refined outcomes, relative to the mean record probability.
For standard Borel instruments on finite local registers one
can apply the argument to Kraus densities with respect to a
conditional dominating scalar measure at each history; the
constants do not depend on the branch or its probability.
Shift the Fourier contour to height of magnitude
$q^{-1}\log(|k|+1)$ with the sign giving decay. The $k$th
coefficient of a record density is bounded relative to its
mean by $\exp[-(|k|/q)\log(|k|+1)+C|k|+C]$.
Subtracting the circle mean from the $d$-point quadrature leaves
only $k\in d\mathbb Z\setminus\{0\}$. Summing over these aliases yields a
relative error at most
$b_d=\exp[-(d/q)\log(d+1)+O(d)]$. This gives a measure comparison
$(1-b_d)P\le Q_d\le(1+b_d)P$ for the target law and the common
physical quadrature simulator in every allowed tester. Null
events stay null, and for sufficiently large $d$ the one-run
squared Hellinger distance is $O(b_d^2)$ by the square-root
formula. Take $d=d_0$ and use conditional affinities for
sequential runs; exact timing is allowed under every tolerance.
The required total variation for exclusion gives
Eq.~\eqref{eq:relative-sample}.

\subsection{Several latent angles and the first missed frequency}
\label{app:torus-quadrature}

For Proposition~\ref{prop:torus-quadrature}, write the record
density as a function of the $r$ angular coordinates. If $k\ne0$,
choose a coordinate $i$ with $|k_i|=\|k\|_\infty$. Holding all
other angles real, each path exponent in this coordinate has
degree at most $q$ and uniformly bounded coefficients. The
single-angle argument bounds its $k_i$th Fourier coefficient
by $\exp[-(|k_i|/q)\log(|k_i|+1)+C|k_i|+C]$ times the conditional
mean record density. Integrating the remaining angular variables,
whose Fourier characters have modulus one, yields
\begin{multline*}
 |\widehat p(k)|\le \bar p
 \exp\!\big[-(\|k\|_\infty/q)\log(\|k\|_\infty+1)\\
     +C\|k\|_\infty+C\big].
\end{multline*}
This estimate is relative to the full mean $\bar p$ and applies
to every allowed record. The series is absolutely summable since
the number of integer frequencies with $\ell^\infty$ norm $K$
is $O_r((K+1)^{r-1})$. Averaging over $F$ keeps precisely the
characters trivial on $F$: translating a nontrivial character
by an element of $F$ multiplies its average by a factor different
from one. The sum of all nonconstant aliases is therefore bounded
by $\bar p\exp[-(R_F/q)\log(R_F+1)+O(R_F)]$.

This is one physical register for the entire interface, obtained
by storing a uniformly chosen element of $F$ and conditioning the
free propagation on it. The same relative-to-Hellinger argument
as for one angle, and conditional affinity across adaptive runs,
give the sample lower bound. For a product grid with $N$ points
per angle the retained frequency components are all multiples of $N$,
so $R_F=N$. Choosing $N=\lfloor d_0^{1/r}\rfloor$ yields the
stated dimension-scale bound. More generally, the gap to the
first retained alias is what makes the finite phase register
hard to distinguish from the continuous distribution.

\subsection{Matching memory bounds for OU dephasing}
\label{app:ou}

The two bounds in Theorem~\ref{thm:ou-precision} use different
representations of the same process. The upper bound couples the full
and truncated oscillator implementations. The lower bound constructs
past instrument events that select different future channels.

\subsubsection{A uniform oscillator truncation}

A vacuum oscillator with a real quadrature and passive loss
provides a dilation in which the field values can be compared
at all times. Introduce a mesh $\pi=(t_k)$ with interval lengths
$\Delta_k$. Take a persistent oscillator $a$ and fresh oscillators $b_k$, all
initially in vacuum. In interval $k$, let the qubit interact with
$\sigma Z\otimes(a+a^\dagger)/2$ for time $\Delta_k$. Follow the
interaction by a passive beam splitter that replaces $a$ in the
Heisenberg picture by $r_k a+\sqrt{1-r_k^2}b_k$, where
$r_k=\ee^{-\lambda\Delta_k}$. In the interaction picture of these
beam splitters the coupled oscillator mode has an annihilation
operator $c_k$ obeying
$c_0=a$ and $c_{k+1}=r_kc_k+\sqrt{1-r_k^2}b_k$.
The operators $c_k+c_k^\dagger$ commute strongly because they are
real linear combinations of individual mode position quadratures.
Their vacuum joint law is Gaussian. The quadrature of a normalized
mode has variance one, and the covariance for $k<l$ is
$\prod_{k\le i<l}r_i=\ee^{-\lambda(t_l-t_k)}$. System operations
commute with the spectral projections of these quadratures. Taking
the bath trace therefore gives exactly the instrument statistics of
the OU field sampled at the left endpoints and held constant between
samples.

To truncate, project the persistent mode onto levels $0$ through
$d-1$ and replace $a$ by its compression $a_d$. Equivalently embed the
truncated coupling into the full space using $a_d$ and $a_d^\dagger$
with zero extension, leaving the passive transformations unchanged.
A beam splitter acting on the persistent mode and a fresh vacuum
preserves this local truncation because it preserves total occupation.
Dilate all local instruments to isometries on the experimenter's
registers, retaining orthogonal outcome flags for controlled feedback.
The picture defined by the beam splitters and the experimenter's
no-coupling controls preserves total bath particle number. The
interaction $H_I(s)$ in this picture maps bath occupation at most $k$
to occupation at most $k+1$ with norm at most $\sigma\sqrt{k+1}$.
Indeed a normalized-mode annihilation operator has norm at most
$\sqrt{k}$ on that subspace, and creation has norm at most
$\sqrt{k+1}$. Orthogonal feedback flags permit the same estimate
for branch-dependent controls. The compressed interaction obeys
the same estimate, and its action agrees with the full interaction
on bath occupation at most $d-2$.

For a common vacuum input vector $|\Psi_0\rangle$, iterate the
backwards integral identity for the propagator in this picture
through order $d-1$. The two expansions have identical terms
through this order. The remainder is an integral on the ordered
$d$-simplex whose integrand has the form
$U(T,s_d)H_I(s_d)\cdots H_I(s_1)|\Psi_0\rangle$ in each model.
All vectors preceding the last propagator have finite occupation,
so the integral identity applies on the common finite-particle domain.
The remainder norm for each expansion is bounded by
\begin{equation}
 \frac{T^d}{d!}\prod_{j=1}^d\sigma\sqrt j
 =\frac{(\sigma T)^d}{\sqrt{d!}}.
\end{equation}
The trace distance of the terminal pure states is bounded by their
vector distance, and discarding bath modes and reading the records
can only contract it. The resulting total variation bound is
$2(\sigma T)^d/\sqrt{d!}$ independently of the test and mesh.

On a common OU path, the accumulated difference between the exact
and held fields has expected absolute integral at most
$\sigma T\sqrt{2\lambda|\pi|}$, using the Gaussian increment variance.
The unitary comparison in each interval and the contractivity of the
instrument operations give convergence of the full statistics.
On the truncated side the loss channel for a step of length $\Delta$
has transmissivity $\eta=\ee^{-2\lambda\Delta}$. Its Kraus operator
for losing $j$ quanta takes $|k\rangle$ to
$\sqrt{\binom{k}{j}(1-\eta)^j\eta^{k-j}}\,|k-j\rangle$ for $k\ge j$
and annihilates $|k\rangle$ for $k<j$. This follows by expanding the
beam splitter action on $|k\rangle\otimes|0\rangle$. Expanding the
first two Kraus operators gives $A_0=I-\lambda\Delta a_d^\dagger a_d+
O_d(\Delta^2)$ and $A_1=\sqrt{2\lambda\Delta}a_d+O_d(\Delta^{3/2})$.
The higher losses contribute $O_d(\Delta^2)$ to the channel.
Combining with the qubit interaction gives the generator
\begin{multline}
 \mathcal L_d(\rho)=-\ii[\sigma Z\otimes(a_d+a_d^\dagger)/2,\rho] \\
 +2\lambda\left[(I\otimes a_d)\rho(I\otimes a_d^\dagger)
 -\tfrac12\{I\otimes a_d^\dagger a_d,\rho\}\right].
\end{multline}
The error per step relative to $\ee^{\Delta\mathcal L_d}$ is
$O_d(\Delta^2)$ in diamond norm and hence sums to $O_d(T|\pi|)$.
Finite adaptive tests may first be rounded to the mesh by a common
order-preserving clock. For a fixed finite number of interventions,
the rounding error vanishes by the uniform continuity of the
finite-dimensional propagator and, for the OU target, by pathwise
continuity and dominated convergence. This also allows continuously
valued local records. The mesh limit gives the same vacuum-initialized
$\mathcal L_d$ for every test, so the bound survives taking the test
supremum. Stirling's formula then gives the dimension upper bound
in Eq.~\eqref{eq:ou-precision}. Excitations above the cutoff affect
the statistics through high orders of the coupling, even if the
experiment changes the qubit controls during the run.

\subsubsection{Past filters that localize the OU field}

The converse starts from the predictive variable rather than
from the oscillator. We build a filter for a short past average
of the field, then use regression to relate that average to the
field at the reset. Let $\gamma$ be standard Gaussian measure, and choose $m$ real
centers $x_i=(i-(m+1)/2)/\sqrt m$, $1\le i\le m$. We first build
polynomials of degree $O(m)$ that localize Gaussian mass at these
centers. Let $f_i$ be the square root of the density of
$\mathcal N(x_i,1/m)$ relative to $\gamma$. Then $\|f_i\|_2=1$,
$\|(x-x_i)f_i\|_2=m^{-1/2}$ and
$f_i'=[-m(x-x_i)+x]f_i/2$, so $\|f_i'\|_2^2\le C_0m$.
In the orthonormal Hermite basis $h_n$, define $Nh_n=nh_n$.
Gaussian integration by parts gives
$\langle h_{n-1},f_i'\rangle=\sqrt n\langle h_n,f_i\rangle$,
so $\langle f_i,N f_i\rangle\le C_0m$.

Choose a Lipschitz function $\chi$ valued in $[0,1]$, equal to one
on $[0,1]$ and zero on $[2,\infty)$, and put $Q=\chi(N/(Km))$
with $K>4C_0$. Markov's inequality gives $\|Qf_i\|_2^2\ge3/4$.
By $xh_n=\sqrt{n+1}h_{n+1}+\sqrt n h_{n-1}$, the commutator
$[x,Q]$ is a sum of two weighted shifts. Their nonzero weights
have indices at most $2Km+1$ and magnitude bounded by a constant
times $\sqrt m/(Km)$. Hence $\|[x,Q]\|=O(m^{-1/2})$.
Applying $x-x_i$ to $Qf_i$ and commuting $Q$ past it yields, for
$p_i=Q f_i/\|Q f_i\|_2$,
\begin{gather}
 \|p_i\|_2=1,\qquad \deg p_i\le D=\lceil 2Km\rceil,\notag\\
 \|(x-x_i)p_i\|_2\le C m^{-1/2}.
 \label{eq:ou-hermite}
\end{gather}

For $h=c_0m^{-4}$ set $z_h(x)=(\ee^{\ii hx}-1)/(\ii h)$ and
$F_i(x)=p_i(z_h(x))=\sum_{j=0}^D c_{ij}\ee^{\ii jhx}$.
Since $|z_h(x)-x|\le h x^2/2$, the finite Taylor expansion
bounds the $r$th term of the difference by
$(h/2)^r\|x^{2r}p_i^{(r)}\|_2/r!$. Differentiation in the
Hermite basis costs at most $\sqrt D$ per derivative. For
$r\le D$, each multiplication by $x$ costs at most
$2\sqrt{3D+2}$ on the polynomial subspaces that occur. Thus
$\|x^{2r}p_i^{(r)}\|_2\le (CD^{3/2})^r$. Multiplication by
$x-x_i$ increases this bound by at most $C\sqrt m$.
Summing the Taylor estimates gives $\|F_i-p_i\|_2=O(hm^{3/2})$
and $\|(x-x_i)(F_i-p_i)\|_2=O(hm^2)$. In particular
$\int|F_i|^2\dd\gamma\ge c$ and
$\int(x-x_i)^2|F_i|^2\dd\gamma\le C/m$.
The Hermite recurrence bounds the monomial coefficient norm of
$h_n$ by $2^n$. Substituting $z_h$ as a linear polynomial in
$\ee^{\ii hx}$ costs at most $(2/h)^D$ in coefficient norm.
The Hermite coefficients of $p_i$ have Euclidean norm one, so
\begin{equation}
 A_i=\sum_{j=0}^D|c_{ij}|\le (D+1)2^D(2/h)^D
 \le\exp[Cm\log(m+1)] .
 \label{eq:ou-filter-norm}
\end{equation}

Fix an interior cut $t_*$ and take a past sensing window of length
$\ell=\ell_0/m$. Write $\bar\xi$ for the field averaged over this
window, $s_\ell^2=\operatorname{Var}(\bar\xi)$, and
$Y=\bar\xi/s_\ell$. We have $Y\sim\gamma$ and
$\sigma^2\ee^{-\lambda\ell}\le s_\ell^2\le\sigma^2$.
Use a past ancillary register with paths $0$ through $D$ and
initialize the qubit in $|0\rangle$. On path $j$, controlled flips
allocate the $Z$ eigenvalues $\pm1$ in each sensing cell with
average $-2jh/(\ell s_\ell)$, which lies in $[-1,1]$ for small
fixed $c_0$. Restore the system to $|0\rangle$ at the cell end.
On a continuous field trajectory the realized phase factor tends to
$\ee^{\ii jhY}$ as the cells shrink. The absolute phase error is
bounded by $\ell$ times the trajectory modulus of continuity at
the cell size. All path flips on a given mesh constitute a finite
sequence of local controls.

Prepare the ancillary amplitudes $v_j=\sqrt{|c_{ij}|/A_i}$ and
at the cut project onto $w_j=\ee^{-\ii\arg c_{ij}}v_j$.
The limiting success amplitude is $F_i(Y)/A_i$. Reset the qubit
independently of this outcome. The success weights of the finite
protocols are bounded by one and converge pathwise. Dominated
convergence, also with weight $(Y-x_i)^2$, lets us choose a finite
mesh with success probability $p_i^{\rm tar}$ and conditional
variance about $x_i$ satisfying
\begin{gather}
 p_i^{\rm tar}\ge b_m=\exp[-C_b m\log(m+1)],\notag\\
 \mathbb E[(Y-x_i)^2\mid\mathrm{s},i]\le C/m .
 \label{eq:ou-success}
\end{gather}
For instance, it suffices to choose the absolute convergence errors
in both weighted and unweighted probabilities below a small
constant times $A_i^{-2}/m$. The superposition of sensing paths
thus resolves a narrow range of the field using a recorded, rare
success event.

\subsubsection{Future channels force a linear dimension bound}

The filter narrows the preceding field average. To read this
information after the reset, the future evolution must preserve
the differences between filter centers over the chosen probe
duration. Gaussian regression gives $\xi(t_*)=\rho_\ell Y+\zeta$, where
$\rho_\ell=\operatorname{Cov}(\xi(t_*),Y)\asymp\sigma$ and $\zeta$
is independent of $Y$. By optimality of least squares,
$\mathbb E\zeta^2\le\mathbb E(\xi(t_*)-\bar\xi)^2=O(\ell)$,
where the last step uses Jensen's inequality and the OU
increment variance. The success weight in the ideal filter is
a function of $Y$ alone. In the finite implementation choose the
mesh also to approximate its $\zeta^2$-weighted probability to
absolute accuracy at most $A_i^{-2}/m$. This is possible by the
same dominated convergence argument. It gives
$\mathbb E[\zeta^2\mid\mathrm{s},i]=O(1/m)$.

Take a future delay $b=b_0/m$ and let
$g_b=(1-\ee^{-\lambda b})/\lambda$. The accumulated phase
$\Phi_b$ over this delay is $g_b\xi(t_*)+J_b$, where $J_b$ is
independent of the entire past and
$\operatorname{Var}J_b=2\lambda\sigma^2\int_0^b g_u^2\dd u=O(b^3)$.
Writing $a_b=g_b\rho_\ell$, we obtain
\begin{multline}
 \mathbb E[(\Phi_b-a_b x_i)^2\mid\mathrm{s},i] \\
 \le C[(a_b^2+g_b^2)/m+b^3]=O(m^{-3}).
 \label{eq:ou-phase-concentration}
\end{multline}
The reset prepares a Bell input with a fresh future reference.
The terminal measurement tests the normalized Choi projection of
$U_i=\exp(-\ii a_bx_i Z/2)$. The target's conditional failure
probability is the average of $\sin^2[(\Phi_b-a_bx_i)/2]$ and
hence is at most $E/m^3$. The terminal time and Bell preparation
are common across labels. The readout labels can be chosen
independently of the past. Since $a_b\asymp m^{-1}$ and all
phase differences are $O(m^{-1/2})$, distinct labels satisfy
\begin{equation}
 \left|\sin\bigl[a_b(x_i-x_j)/2\bigr]\right|
 \ge c|i-j|m^{-3/2}.
\end{equation}

Let the candidate's success probability and joint success and
future failure probability be $p_i$ and $l_i$. At operational
distance $\varepsilon\le b_m/(2m^3)$, both event probabilities
are within $\varepsilon$ of their target values. Consequently
$p_i\ge p_i^{\rm tar}/2$ and $l_i/p_i\le(2E+1)/m^3$.
For the normalized memory state $\tau_i$ on success, this ratio
is the Choi loss from the common future processor. Apply
Eq.~\eqref{eq:program-overlap}, averaged over pure decompositions
of $\tau_i,\tau_j$. The phase gap gives
$\Tr(\tau_i\tau_j)\le C/|i-j|^2$ for $i\ne j$. It follows that
\begin{equation}
 \frac1d\le \Tr\left[\left(\frac1m\sum_i\tau_i\right)^2\right]
 \le\frac{1+2C\sum_{k\ge1}k^{-2}}{m} .
\end{equation}
Choosing $m$ a sufficiently large fixed multiple of $d+1$
excludes dimension $d$ at error below $\exp[-C'd\log(d+1)]$.
Inverting this bound completes Theorem~\ref{thm:ou-precision}.
The short future exposure suppresses OU innovations at the scale
of the squared adjacent phase spacing. The processor must then
distinguish many positive conditional states, which yields a bound
on Hilbert-space dimension itself.

\section{Timing thresholds and finite experimental designs}
\label{app:grid-gap}

We compare continuous timing with a finite table, then
translate the separation into a sample bound. The grid argument
uses a uniform Lipschitz bound on accessible point-pairing
coordinates at fixed budget. The regular dephasing
examples satisfy it: for an external field on a fixed window set
$B(\xi)=\sup_{0\le t\le T}|\xi(t)|$. On a field trajectory each affected
free channel changes in diamond norm by at most $2B(\xi)$ times the
largest endpoint displacement. Telescoping at most $n+1$ intervals
and averaging proves the Lipschitz bound when $\mathbb E B(\xi)<\infty$.
The near-threshold sample bound below uses $\mathbb E B(\xi)^2<\infty$,
as for the sinusoid and the OU field. For OU,
$\ee^{\lambda t}\xi(t)$ is a square-integrable
martingale on the finite window, and Doob's inequality gives the
claimed moment bound. We use the cut interface of
Sec.~\ref{sec:samples} and allow continuous two-parameter CPTP
propagation on the candidate's system and memory, with the
composition law and unrestricted propagation rate.

\subsection{A same-dimension comparison on finite grids}
\label{app:grid-comparison}

Let $G$ include the cut and the time-window endpoints, with the
latter acting as propagation anchors. All anchors are fixed. Free
labels can be independently retimed on their respective
sides subject to order and a deviation at most $\delta$. Let
$r(G)$ denote the covering radius on the two sides, rounding within
each side and fixing the anchors. On a schedule $\tau$ with at most
$n$ interventions let $W_\tau$ denote the trace-normalized Choi
operator of the restriction accessible across the reset. Its cut
legs allow a past effect and an independent future preparation, with
no system wire passing through the tester. Two operations at the
same time can be described by successive legs connected by identity
propagation. Products of local CP maps, past cut effects, and
independent preparations on the future cut leg span the corresponding
Choi space. In particular one may use measuring and re-preparing
maps from finite spanning sets to reconstruct it. All constants
relating these probability coordinates to the trace norm can be
chosen uniformly for schedules of size at most $n$.

For dimension $b$ let $\mathcal E_b$ be the closure of the endpoint
channels of continuous two-parameter CPTP propagations on $S M$,
$\dim M=b$. It is compact, contains the identity, and is closed
under composition by concatenation of propagations. Define
$\mathcal C_d(G)$ by choosing one dimension $b\le d$, one initial
state, and one common channel from $\mathcal E_b$ for each adjacent
pair on the grid. An unvisited label carries the identity instrument.
Every actual candidate gives such data, and any such set of endpoint
data can be approximated on strictly ordered times by concatenating
same-dimension propagations with arbitrarily accurate endpoints.
Continuous time reparametrization places each propagation in any
chosen subinterval of its adjacent pair. These facts extend to the
case of equality in the grid optimization, by using limits. Write
\begin{gather}
 a_G(d,\delta)=\min_{\boldsymbol s,\ Q\in\mathcal C_d(G)}
 \max_\tau\|W^{\mathcal P,\boldsymbol s}_\tau-W^Q_\tau\|_1,\notag\\
 a(d,\delta)=\sup_G a_G(d,\delta).
 \label{eq:grid-separation}
\end{gather}
The minimum is over allowed target clocks $\boldsymbol s$ and common
candidate grid data. The candidate endpoint comparison also includes
data from any allowed candidate clock. The minimum exists by compactness
and continuity of the target's point restrictions. If actual times
coalesce, the candidate data include a limit obtained by placing the
same endpoint channels at strictly ordered actual times.

The accessible span for each schedule has uniformly bounded dimension, so the
target's Lipschitz bound on point-pairing coordinates gives a Lipschitz
constant $C$ for the distances, independent of grid size.
Given a clock of tolerance $\delta>0$,
interpolate its actual times towards their nominal values by the
factor $\delta'/\delta$ on the deviations. This proves that $a_G$,
and hence $a$, are nonincreasing and Lipschitz in $\delta$.
Rounding the labels of another grid to $G$ and composing the common
candidate channels gives $a(d,\delta+r(G))\le a_G(d,\delta)$.
For a schedule with repeated rounded labels, adding the identity
links gives extra normalized Choi factors of trace one, up to leg
permutations. At the cut the past slots precede the destructive
measurement and the future slots follow the independent preparation.
Thus the added links stay on their respective sides and preserve
the fixed-table trace distance.
Consequently
\begin{equation}
 a_G(d,\delta)\le a(d,\delta)\le a_G(d,\delta)+C r(G).
 \label{eq:grid-radius}
\end{equation}

A bound on all fixed tables also controls arbitrary adaptive tests.
To see this, take a common reference comb with maximally mixed input
and complete depolarization between adjacent nominal labels. Its
cut restrictions on distinct nominal labels have all eigenvalues
at least $b_n>0$, with $b_n$ independent of grid size. If the Choi
difference is at most $u$ in trace norm on every table, each
difference lies between $\pm (u/b_n)W^{\rm ref}_\tau$ in operator
order. An event of an adaptive test decomposes according to the
complete table actually visited. Each part pairs with a positive
fixed-table effect obtained by keeping only the matching branches.
Repeated operations at a single label can first be composed. The
sum of reference probabilities of these parts is bounded by one,
since they are disjoint events of the same reference experiment.
It follows that the full-record distance is at most $u/b_n$.
This avoids a factor that grows with the number of possible tables.

\subsection{From the separation to sample complexity}
\label{app:grid-samples}

A positive continuous separation provides a resolution for a
finite experimental table. Choosing the table at that resolution
lets us estimate the separation with finitely many runs.

Fix $d,n,\delta$, set $a=a(d,\delta)$, and consider sufficiently
small $0<a\le1$. A grid of radius proportional to $a$ has
$O(1/a)$ labels and, by Eq.~\eqref{eq:grid-radius}, separation at
least $a/2$. Since one intervention is at the cut, the number of
tables is $O(a^{-(n-1)})$. Estimate each table by product instrument
measurements to trace norm accuracy $a/8$. The finite number of
coordinates per table depends only on $n$ and the system dimension.
The maximum table distance of the empirical data to $\mathcal C_d(G)$
then distinguishes the two hypotheses by a threshold $a/4$.
Hoeffding's inequality and a union bound give
$S_{*,n}\le C a^{-(n+1)}\log[C/(\alpha a)]$.

For a necessary bound when $\delta>0$, take $r=r(G)<\delta$
and compare the grid at tolerance $\delta-r$. Use its minimizing
clock, made strictly ordered by an arbitrarily small interpolation
towards nominal times, and its common endpoint candidate. Round
any continuous label to $G$ and apply this same clock in both
hypotheses, with the same reported actual time. The total shift
is at most $\delta$. Approximate the endpoint candidate by
same-dimension propagation at the chosen actual times. The adaptive
distance bound gives per-run distance at most
$C_n(a+Cr)$ plus arbitrarily small approximation errors.
Run-by-run coupling and $r\downarrow0$ imply
$S_{*,n}\ge (1-2\alpha)/(C_n a)$, with no finite sufficient $S$
if $a=0$.

At exact timing the clock cannot round labels. Instead fix a proposed
finite-$S$ protocol and a mesh with maximum interval length $h$.
Under the target, the expected count of interventions on a set
of times is a finite measure of mass at most $nS$. In each open
grid interval choose a nonatom and compress the corresponding
candidate endpoint propagation into a subinterval around it.
The total target probability of visiting these subintervals can be
made smaller than any $\zeta>0$. If an endpoint is unavailable
as an intervention, compress its adjacent first or last propagation
near it and discard visits to that shrinking end region, with the
same arbitrarily small probability cost. Stop both experiments
on their first such visit. Until stopping, the candidate statistics
are those of a grid protocol in which an operation sees the endpoint
before or after the compressed propagation. Control logic and time
reports still use the true selected times. The corresponding target
grid protocol uses the same instruments with propagation evaluated
at the rounded times. For each fixed ordered sequence of original
labels, the target Choi operators before and after rounding differ in
trace norm by $O(h)$ by the assumed Lipschitz bound. The rounded
operator retains the original intervention slots, with identity
propagation wherever rounding coalesces them. Operations with
identical original labels can be composed in both descriptions.

For the adaptive comparison, use a reference process on the
original labels that starts maximally mixed and completely
depolarizes whenever time strictly advances. Its fixed-sequence
Choi operators have the same lower eigenvalue bound $b_n$ as on a
finite table. The operator-order bound above therefore dominates the
absolute probability difference for each record branch by $O(h)$
times that branch's reference probability. The reference uses the
same control, reporting, and stopping rules. Summing over the event
gives an $O(h)$ total variation bound per run because the reference
record law has mass one. The branchwise comparison also applies to
random label choices by conditioning on the common random seed and
integrating. The adaptive grid estimate bounds the remaining
per-run distance by $C_n a$ plus the endpoint approximation error.
A coupling of the stopped records extends to the unstopped records
at a further cost at most $\zeta$, since a shared stop has probability
at most $\zeta$. Let $h$, $\zeta$ and the approximation error tend
to zero at fixed $S$. This gives the same necessary bound at exact
timing.
The two bounds characterize the logarithmic sample order in terms
of $\log(1/a)$ when the gap is small. They require no bound on the
rate at which a candidate may complete its propagation.

\subsection{Bounding the timing threshold by the grid radius}
\label{app:grid-enclosure}

On $G$, $a_G(d,\delta)=0$ is equivalent to the existence of an exact
matching table in the endpoint closure: take a minimizing sequence,
pass to a fixed dimension, and extract limits of the initial state,
each adjacent channel, and the target's actual times. All the
fixed-table coordinates are continuous in these variables. The
converse follows by approximating the adjacent channels on the
target's strictly ordered times; coincident times are approached by
moving the clock towards nominal times. The candidate and target can
then report the same time stamps. Finite spanning instrument tests
certify if $a_G>0$, while the uniform adaptive distance bound excludes
finite certification if $a_G=0$. Applying the corresponding full
interface result above gives thresholds from the positive sets of
$a_G$ and $a$. The inequalities
$a(d,\delta+h(G))\le a_G(d,\delta)\le a(d,\delta)$ now imply
Eq.~\eqref{eq:threshold-grid}: a tolerance strictly above $\delta_G$
has zero table separation, and adding $h(G)$ gives zero continuous
separation. The upper bound is horizontal in the tolerance variable;
it does not depend on how rapidly the statistical separation vanishes.

\subsection{Finite designs for classes with a common continuity bound}
\label{app:common-continuity}

\begin{corollary}[Finite-design criterion under a common modulus]
\label{prop:common-continuity}
Fix the intervention budget and the reset interface.
Assume the two process classes have uniformly bounded point-pairing
coordinates with a common modulus of continuity in the actual
ordered time variables, including ordered coalescence. The two
hypotheses may use different unknown, unreported, repeatable
nondecreasing clocks. At any fixed tolerance, a finite table and
finite-outcome design have a positive worst-case Hellinger
separation if and only if finite-run uniform certification is
possible at any fixed error $0<\alpha<1/2$. The necessity covers
continuous random choice of nominal labels, countable local
outcomes, and allowed feedback within and across independent
restarts. The candidate class need not be closed under retiming.
\end{corollary}

Here the coordinates can be taken as a finite basis of accessible
instrument pairings for each ordered intervention pattern. A common
modulus means that changing any actual time tuple by at most $h$
changes each coordinate by at most $\omega(h)$, with $\omega(h)$
tending to zero uniformly over both classes. For example, a common
diamond-norm bound on the joint dynamical generators gives a linear
modulus by telescoping the free channels. Individual smoothness
does not provide a common bound.

For sufficiency, repeat a finite design with squared Hellinger
gap $\eta>0$, keeping its setting label in the record. Test whether
the empirical law is within $\sqrt{\eta}/3$ of the target family.
The empirical bound in Eq.~\eqref{eq:finite-hellinger} gives
uniform error at most $\alpha$ with $O_\alpha(B/\eta)$ runs for
an alphabet of size $B$.

For necessity, suppose every finite design has zero gap and fix
an arbitrary strategy of $S<\infty$ runs. Put all of its private
randomization into a common initial seed; at fixed seed the strategy
has a countable, finite-depth history tree. For each node, consider
the distribution over seeds of its nominal time label, whether or
not that node is reached. Collect their atoms, the anchors, and a
countable dense set on each side into a countable set $D$.
On tuples in $D$ enumerate finite spanning tests of the accessible
pairings, with coalesced operations composed in their prescribed
order. A specified branch of a countable instrument can be tested
using a finite instrument by retaining the specified result and
combining the other outcomes, with arbitrary legal continuation
after a mismatch. Thus these tests need not include infinite-outcome
designs.

Mix the first $j$ spanning tests with equal weights and retain the
test label. Zero gap gives one common pair of model--clock choices
for that design with squared Hellinger gap at most $j^{-3}$.
The squared gap of the mixture is the average of the gaps of its
components. As $j$ grows, the differences of the two models on
every fixed test in the enumeration therefore vanish.

By boundedness and the common modulus, extract a subsequence
whose actual-time coordinates converge uniformly on the closed
ordered regions, for both models and all patterns. This follows
by first extracting on a dense set and then using a finite mesh
and the common modulus. Extract again so that both clocks converge
on $D$. Monotonicity then squeezes their values at every point where
the left and right limits of the dense-set values agree. The
exceptional set $J$ on the two sides and in the two models is
countable: distinct jumps have disjoint interiors in the bounded
range of each clock. A further diagonal extraction gives pointwise
convergence at those exceptional labels as well. Clocks can have
jumps in the limit, so uniform convergence is used for the
actual-time pairings, not for the clocks.

The limiting clocked pairings agree on all tuples in $D$ by the
spanning tests. They also agree on tuples using labels outside
$J$, by approximating these labels from $D$, fixing any entries
already in $D$, and using clock continuity at the other labels
and continuity of the limiting pairings. Approximations preserve
the order of distinct labels and keep repeated labels equal. At
each history node, the probability over the seed of using a label
in $J\setminus D$ is zero because $D$ includes every atom of that
node's label distribution. Countability makes this true at all
nodes for almost every seed.

For such a seed the two laws thus have the same pointwise limits
on complete histories, by linearity of the path pairings and
independence of the restarted runs. The limiting distributions
are normalized. In fact, positivity and causal normalization
survive on each finite tuple, and summing a countable instrument
over its outcomes gives its trace-preserving continuation by
countable additivity in the finite-dimensional process pairing.
The same argument applies to each prefix, so the limiting tree
has total mass one. For the countable set of histories, pointwise
convergence to a normalized law implies total-variation
convergence: retain a finite set carrying all but an arbitrarily
small mass of that law and bound the remaining tails by
normalization. Averaging over the common seed then shows that
the two $S$-run laws approach one another in total variation.
Uniform errors at most $\alpha$ would require total variation
at least $1-2\alpha$, a contradiction. The limiting pairings
need not come from an allowed low-dimensional realization; the
approximating pairs already rule out finite-run certification.

To see why individual smoothness is insufficient, consider exact
timing and an identity qubit target. For each finite set $F$ of
free labels, choose neighborhoods of its future labels and the
anchors of total length less than one quarter of the future
window. A smooth function $\vartheta_F$ is zero near these points
and on the past window, and is $\pi/2$ outside the neighborhoods
in the future window. Smooth cutoffs on the finitely many
neighborhoods give such a function. The candidate uses the common
unitary frame $U_F(t)=\exp[-\ii\vartheta_F(t)X]$ and propagation
by $U_F(t)U_F(s)^\dagger$, with no persistent memory. For any
finite design, use its full label set as $F$; the candidate then
reproduces every record of that design. But resetting to
$\ket{0}$ and reading $Z$ at a uniformly sampled future time
yields outcome $Z=-1$ with probability at least $3/4$ for
every such candidate and never for the target. The error of
accepting the target only after $S$ runs without that outcome
is at most $4^{-S}$. This is a restricted candidate family,
not the class of all dimension-one processes, which would include
the target itself.

\subsection{Approaching the timing threshold}
\label{app:threshold-samples}

Suppose there is a finite positive threshold $\delta_*$ at dimension
$d$, and let $0<\delta<\delta_*$. The previous bounds and continuity
give $a(d,\delta_*)=0$. On a grid of radius $r<\delta$, let $s_g$
be target times realizing zero separation at $\delta_*$. Contract
the clock towards nominal times using
$\tilde s_g=g+[(\delta-r)/\delta_*](s_g-g)$. At these strictly ordered
times realize the same candidate endpoint channels to arbitrary
precision. Both hypotheses may round to this grid and report
$\tilde s_g$. An auxiliary target using the original times $s_g$
for propagation and the same control logic and reports has the
candidate grid statistics. The two target propagations differ
in their time arguments by at most $e=\delta_* -\delta+r$.
For a fixed field path, the associated unitary difference on each
free interval is bounded by $eB(\xi)$ in operator norm, including
when one conditions on a common control history. Dilate the local
instruments with orthogonal records and telescope the controlled
propagations. The difference between the resulting pure vectors is
at most $(n+1)eB(\xi)$. Since taking the norm of each recorded
component is a contraction, their record distributions have
squared Hellinger distance at most $C_n e^2 B(\xi)^2$. Averaging
over the common field path preserves the same bound with
$\mathbb E B(\xi)^2$. Arbitrarily accurate endpoint approximation
changes this bound by an arbitrarily small amount.

With $H^2=1-\int\sqrt{\dd p\,\dd q}$, conditional affinity over $S$
rounds gives $H_S^2\le S\sup H_1^2$ even with adaptive settings, and
$\operatorname{TV}_S\le\sqrt{2H_S^2}$. Letting $r\downarrow0$ and
using the required distance $1-2\alpha$ yields
\begin{equation}
 S_{*,n}(d,\delta,\alpha)
 \ge \frac{c_{n,\alpha}}{\mathbb E B(\xi)^2}
              (\delta_* - \delta)^{-2}.
 \label{eq:threshold-samples}
\end{equation}
Close to the threshold a permissible time shift can nearly reproduce
a clock under which both hypotheses agree. The probability change
then has a quadratic cost in distinguishability per run. Determining
a sufficient sample bound on this scale requires information about
how the gap in Eq.~\eqref{eq:grid-separation} opens below the threshold.

\subsection{A common simulator for three interventions on matched grids}
\label{app:matched-grid}

The threshold bound is useful when a single physical
realization fits the rounded labels. We construct one for the
full three-intervention table by preserving the subspace
reached by the relevant system paths and completing the
compressed maps to unitaries.

Consider random qubit dephasing with an initial system state
independent of the latent variable. Take the phase frames to
be identity at the start, cut, and end, and to have the same
phase multiplication operators $V_j$ at $G$ interior labels
on each side. The latent amplitude space is $L^2$ of the latent
probability measure, with vacuum reference $\Omega=1$.
Let $v_j^\pm=V_j^{\pm1}\Omega$ and set
$H=\operatorname{span}\{\Omega,v_1^\pm,\ldots,v_G^\pm\}$ with
$r=\dim H\le2G+1$. We use one fixed embedding of $H$ in the
simulator memory, with initial state $\Omega$ in this embedding.
Replacing $V_j$ by a memory unitary $U_j$ in the controlled
frame makes a system Kraus block from $b$ to $a$ carry
$U_j^{\,b-a}$. There are at most two free labels per run.

First, a contraction with at most $m$ prescribed complex linear
matrix constraints can be chosen to have at most $\sqrt m$
singular values strictly below one (counting the smaller side
of its rectangular dimensions). In singular-vector coordinates,
if the nonsaturated block is $k$ by $k$ with $k^2>m$, there is
a nonzero homogeneous direction in that block. Move in this
direction until its operator norm reaches one. Such a first
contact exists since the starting norm is strictly below one
and tends to infinity along the line. Each step increases the
number of saturated singular values without changing previous
ones. This proves the bound by iteration. For two vector lists
with fixed internal Gram matrices, their cross-pairings are
contractions between their Gram spaces. In coordinates their
joint realization is $(x_i,0)$ and
$(K y_j,\sqrt{\Id-K^\dagger K}\,y_j)$ for a contraction $K$.
Prescribing $m$ cross-pairings therefore requires dimension at
most the larger Gram rank plus $\lfloor\sqrt m\rfloor$.
A square contraction also has a unitary extension using one
extra dimension for each nonsaturated singular value: on each
such direction use a two-dimensional unitary completion of
the singular value, and restore the left and right singular
bases on the original space.

For two past labels $i<j$, the output paths after the second
operation lie in $H$ plus the two directions
$x_i=V_jv_i^-$ and $y_i=V_j^\dagger v_i^+$. For each fixed $j$,
preserve the projections of all these vectors on $H$ and the
two separate Gram matrices of their residuals. Also preserve
the $j-1$ cross-pairings between the residuals of $x_i$ and $y_i$
with the same $i$. Cross-pairings with different earlier labels
are not observed in a run with free labels $i,j$. The preceding
completion realizes the residuals in at most
$j-1+\lfloor\sqrt{j-1}\rfloor$ extra dimensions. Denote the
completed vectors by $\tilde x_i,\tilde y_i$. The assignments
\[
 \Omega\mapsto v_j^+,\quad v_j^-\mapsto\Omega,\quad
 v_i^-\mapsto\tilde x_i,\quad \tilde y_i\mapsto v_i^+
\]
have matching source and target Gram matrices, because in
the trajectory representation all assignments come from $V_j$.
Thus there is a single past unitary $U_j$ implementing the
assignments. The pairings retained above suffice even when the
cut reads system coherence after the second operation.

For a final future label $j$, let
$H_i=\operatorname{span}\{\Omega,v_i^+,v_i^-\}$. It suffices
to preserve the compression of $V_j$ on $H_i\times H_i$ for every
possible earlier label $i$. Indeed after the last operation
there is only a trace, so paired system paths have the same
final basis state and carry an exponent difference of at most
one. This covers both same-side future labels and one label
on each side; the reset can pass any program in $H_i$ to the
future memory input. On $H$, constrain a contraction $K$ by
$\langle v_j^+,K\Omega\rangle=1$ and
$\langle\Omega,K v_j^-\rangle=1$, and match the four pairings
$\langle v_i^\sigma,Kv_i^\tau\rangle$ for each $i$ to those of
$V_j$. The constraints are feasible with the compressed $V_j$.
The two saturated pairings fix all matrix elements with
$\Omega$ in either leg. A unitary completion therefore takes
at most $r+\lfloor\sqrt{4G+2}\rfloor$ dimensions and preserves
the required future path inner products.

Pad the past and future unitaries to the same dimension,
the maximum of the two bounds, and use the same embedding of
$H$. Connect the node unitaries by smooth paths, keeping the
anchors identity. The controlled endpoint frames compose
exactly. The point-pairing expansion on each adaptive branch
has the same path Gram entries as the target, giving identical
complete records, with coalesced operations composed in their
prescribed order. For evenly spaced midpoints the worst clock
can round to these actual labels with deviation $P/(2G)$.
Choosing $G=d_0/3-O(\sqrt{d_0})$ proves the stated necessary
timing bound.

For the stationary sinusoid at distinct matched interior phases
$\varphi_j$, the exact table also has a lower bound. Read both
complex Ramsey signs at each label, and include the constant by
ignoring the output. The Gram functions are
$1,\exp\{\pm\ii A[\sin(\theta+\varphi_j)-\sin\theta]\}$.
They are linearly independent: on writing $z=\ee^{\ii\theta}$
each is $\exp(\gamma z-\bar\gamma/z)$ with a distinct
$\gamma$ (including zero for the constant). In fact the positive
and negative $\gamma$ groups have opposite signs of their real
parts, and the labels within each group are distinct. A dependence
on the circle extends to the punctured complex plane. On a ray
with distinct real growth rates, divide by the fastest exponential
and take $|z|\to\infty$ to eliminate its coefficient; repeat for
the rest. This gives Gram rank $2G+1$, so $d\ge\sqrt{2G+1}$.
This lower bound uses matched actual times; it does not by itself
give separation at independently perturbed times on the two sides.

\section{Certifying sinusoidal memory with three or four interventions}
\label{app:witness}

The proof of Theorem~\ref{thm:samples} follows the order of the
experiment. Past-path interference supplies positive memory
programs. We localize those programs in angle, test their future
channels, and then convert the overlap bound into a sample count.

\subsection{Positive programs from two timed flips}
\label{app:reconstruct}

We first build an operator that is positive for any candidate
realization and that can concentrate the target phase distribution.
Choose a set of past pulse times $t_a\in(0,P)$. For a label pair
$(a,b)$, place a local control in $\ket{+}$. Apply $X$ to $S$
controlled on $\ket{0}$ at $t_a$ and on $\ket{1}$ at $t_b$.
For $a=b$, compose the controls at that instant. Each control
branch flips the system once. At the cut, record a specified $Z$
outcome $B$ and replace the measured system by the system half of
a fresh Bell pair $\Phi$. Its reference remains local to the
future test. Read the past control in either $X$ or $Y$,
chosen independently with probability $1/2$. For sign readout
$r=\pm1$, set $W=2r$ for $X$ and $W=-2\ii r$ for $Y$.
For a possibly subnormalized control block $R$,
$\Tr[(X-\ii Y)R]=2R_{01}$. Thus $\expect W$ extracts precisely
the off-diagonal branch amplitude, including when weighted by
indicators of other outcomes.

To recover a positive operator from all the pairwise amplitudes,
put the pulse labels on a common time table. By dilating propagation on that table, write the path
with one flip at $t_a$ as $V_a$. The cross terms for a run
with labels $(a,b)$ are obtained by applying the cut branch
to $V_a\rho V_b^\dagger$. Extra times in the common table
carry identities and leave the physical statistics unchanged.
For any complex vector $b_i=(b_{ia})_a$, applying the
quadratic combination with coefficients
$b_{ia}\overline{b_{ib}}$ to the raw cross terms replaces the
path by $\sum_a b_{ia}V_a$. With the cut branch fixed this
defines the unnormalized positive memory operator
\begin{equation}
 X_i=\mathcal C\!\left[
   \left(\sum_a b_{ia}V_a\right)\rho
   \left(\sum_b b_{ib}V_b\right)^\dagger\right]\succeq0,
\end{equation}
where $\mathcal C$ selects the system readout and traces out the system
and discarded dilation registers, leaving $M$. The Bell pair is prepared
independently after this selection.
Equivalently, the amplitude sum is itself a physical branch
after normalization by $\sum_a|b_{ia}|$: a local ancilla can
coherently choose a single flip time and then be projected
onto the required superposition. The quadratic reconstruction
gives access to the same operator with just two timed flips
per experimental setting.

Denote $T_i=\Tr X_i$. If $G$ is a future event, its reconstructed
joint value is $\Tr(X_i E_G)$. These identities use the same
cut instrument, future propagation, and terminal effect across
the past label pairs. They hold for every causal candidate
realization with persistent dimension $d$.

The operator has a simple form for the sinusoidal target, because
the integrated phase over a whole period is zero. A path with a single flip at $t_a$ produces, on the
selected $Z$ branch, a common phase factor times
$\exp[\ii A\sin(\theta+\omega_0t_a)]$, where
$A=\pm A_0/\omega_0$ is fixed by the branch. To see this, let
$U_\theta(t,0)$ be the dephasing propagation up to the flip.
The path operator at the cut is
$U_\theta(t_a,0)^\dagger X U_\theta(t_a,0)$. From one initial
$Z$ basis state to the opposite final one, its matrix element
is the exponential of the signed integrated phase up to
$t_a$. Its factor $\exp[-\ii A\sin\theta]$ is common to
all pulse times. The probability of the chosen branch in
each single path is the corresponding initial $Z$ population.
Choose the branch for which that population is $p\ge1/2$.
The reconstructed phase measure is then
$p|h_i(\theta)|^2\dd\theta/(2\pi)$, with
\begin{equation}
 h_i(\theta)=\sum_a b_{ia}\exp[\ii A\sin(\theta+\omega_0t_a)] .
 \label{eq:hi}
\end{equation}

\subsection{Interpolation with a repeatable clock}
\label{app:interpolation}

Equation~\eqref{eq:hi} gives one phase response for each pulse time.
We combine these responses to approximate a narrow filter at each
of $m$ equally spaced phases. Let $\theta_i=2\pi i/m$ and define
\begin{equation}
 F_i(\theta)=\ee^{\ii k_0\theta}
 \left[\frac1m\sum_{r=0}^{m-1}
        \ee^{\ii r(\theta-\theta_i)}\right]^2 .
 \label{eq:filter}
\end{equation}
The integer $k_0$ will be fixed by the nonzero coupling $A$.
Writing $\rho_i$ for circular distance to $\theta_i$, the
geometric sum implies
$|F_i|^2\le \min(1,\pi^4/(m^4\rho_i^4))$.
For $\rho_i\le1/m$, the sum divided by $m$ has modulus bounded
below by a positive constant: after rotation by its mean
angle each term has real part at least $\cos(1/2)$.
Integrating in these two regions gives
\begin{equation}
 \int |F_i|^2\frac{\dd\theta}{2\pi}\asymp m^{-1},
 \qquad
 \int \rho_i^2|F_i|^2\frac{\dd\theta}{2\pi}=O(m^{-3}).
 \label{eq:moments}
\end{equation}

The filter has finitely many Fourier coefficients. To match them
on a repeatable clock, we first bound the inverse of the Fourier
matrix at the realized pulse times. Let $L_m=4(m+k_0)$,
$K=2L_m+1$, and use nominal pulse times
$t_a=P(a+1/2)/K$, $a=0,\ldots,K-1$. Allow shifts of at most
$P/(8K)$, with the same actual time for each occurrence of a
label. Set $z_a=\exp(\ii\omega_0t_a^{\rm act})$. The circular
spacing of adjacent actual nodes is at least $3\pi/(2K)$.
For $a\ne b$ their chord distance therefore exceeds
$c\,\min(|a-b|,K-|a-b|)/K$ for an absolute constant $c>0$.
In particular,
\begin{equation}
 \prod_{b\ne a}|z_a-z_b|
 \ge (c/K)^{2L_m}(L_m!)^2\ge C^{-K}.
 \label{eq:vand-prod}
\end{equation}
Up to multiplication of columns by phases, the matrix
$V_{ka}=z_a^k$, $-L_m\le k\le L_m$, is a transposed
Vandermonde matrix. Its inverse is bounded by the coefficients
of the Lagrange polynomials. Each numerator has coefficient
$\ell_1$ norm at most $2^{K-1}$ and its denominator obeys
Eq.~\eqref{eq:vand-prod}. Thus $Vb=y$ has a solution with
$\norm{b}_1\le KC_2^K\norm{y}_\infty$, uniformly in the
allowed clock shifts.

The inverse bounds the size of the coefficients required to
interpolate a prescribed Fourier pattern. The strength of the
response at each harmonic is set by the coupling $A$. The Fourier
coefficients in $\exp[\ii A\sin(\theta+\omega_0t_a^{\rm act})]$ are
$J_k(A)z_a^k$. For $k\ge0$, expand the two exponentials in
$\exp[(A/2)(\ee^{\ii x}-\ee^{-\ii x})]$ to obtain
\begin{equation}
 \begin{aligned}
 J_k(A)&=\sum_{r=0}^{\infty}\frac{(-1)^r(A/2)^{k+2r}}{r!(k+r)!},\\
 J_{-k}(A)&=(-1)^kJ_k(A).
 \end{aligned}
 \label{eq:bessel}
\end{equation}
Put $a_*=|A|/2$. The coefficient satisfies
$|J_k(A)|\le \ee^{a_*^2}a_*^k/k!$. The absolute tail after the
first term, relative to that term, is at most
$\exp[a_*^2/(k+1)]-1$. Select $k_0$ large enough that
$|J_k(A)|\ge a_*^k/(2k!)$ for all $k\ge k_0$.

For $k$ in the Fourier support of $F_i$, use the interpolation
target $y_k=\widehat F_i(k)/J_k(A)$, and use zero otherwise.
The coefficients of $F_i$ have modulus at most one and its
highest order is $k_0+2m-2$. The inverse bound and the factorial
estimate yield a common bound
\begin{equation}
 \norm{b_i}_1\le B_m=\exp[O_{A_0,P}(m\log(m+1))].
 \label{eq:amplification}
\end{equation}
More explicitly, $\log B_m\le 2m\log(m+1)+O_{A_0,P}(m)$.
The discarded Fourier tail of $h_i$ is at most
$2 B_m\sum_{k>L_m}|J_k(A)|$. Its logarithm is at most
$-2m\log(m+1)+O_{A_0,P}(m)$. By
Eqs.~\eqref{eq:moments} and \eqref{eq:hi}, for sufficiently
large $m$ this gives $T_i\ge c_0/m$, and the normalized phase
law proportional to $|h_i|^2$ has mean-square circular
distance at most $C/m^2$ from $\theta_i$. To see this, set
$\zeta_m=\norm{h_i-F_i}_\infty$ and use normalized angular measure.
The triangle inequality gives $\norm{h_i}_2\ge\norm{F_i}_2-\zeta_m$, and
\begin{multline}
 \int\rho_i^2|h_i|^2\frac{\dd\theta}{2\pi}
 \le 2\int\rho_i^2|F_i|^2\frac{\dd\theta}{2\pi}+2\pi^2\zeta_m^2.
\end{multline}
The tail estimate makes both corrections negligible at their respective
scales. The estimates are uniform over the repeatable-clock class.

\subsection{Two future channels and the overlap bound}
\label{app:overlap}

The localized positive operators now have to produce channels
appropriate to their phase labels. We test those channels at two
delays so that equal responses at one delay cannot conceal a
phase difference at both. Choose $u_\ell=\ell h$, $\ell=1,2$, with
$0<\omega_0h<\pi/4$ and $4A_0h<\pi/2$. The past and future
settings are chosen independently in the underlying experiment
design. For a future label $(i,\ell)$, test the normalized
Choi state of the phase-specific unitary
\begin{equation}
 \begin{aligned}
 U_{i\ell}&=\exp[-\ii\phi_\ell(\theta_i)Z/2],\\
 \phi_\ell(\theta)&=\frac{A_0}{\omega_0}
 [\sin(\theta+\omega_0u_\ell)-\sin\theta].
 \end{aligned}
 \label{eq:futurephase}
\end{equation}
At each delay the terminal measurement is chosen only after the
common propagation: it is the two-outcome projection onto this pure
Choi state and its orthogonal complement.
Let $L_{i\ell}$ be the reconstructed joint value for the
complement outcome using past coefficients $b_i$. For
$T_i>0$, $e_{i\ell}=L_{i\ell}/T_i$ is the Choi fidelity loss
when the future channel uses program state $\sigma_i$.
Under the target it is the normalized phase average of the
squared sine of half the difference between the actual and
ideal phases. The function in Eq.~\eqref{eq:futurephase} is
Lipschitz in circular distance. A repeatable terminal shift
of size $\delta$ changes the accumulated phase by at most
$A_0\delta$. With $\delta\le P/(8K)=O(P/m)$ and the second
moment in Eq.~\eqref{eq:moments}, this gives
$e_{i\ell}\le E_0/m^2$ for a constant
$E_0>0$ under the target.

Write $x=\omega_0h$ and $a_0=A_0/\omega_0$. The map from
$(\cos\theta,\sin\theta)$ to the two phases has rows
$a_0(\sin(\ell x),\cos(\ell x)-1)$. Its determinant is
$-2a_0^2\sin x(1-\cos x)\ne0$. The chord between
$\theta_i$ and $\theta_j$ is at least $4D_{ij}/m$, and all
phase differences have absolute value at most $4A_0h$.
Thus for every $i\ne j$ there is a delay $\ell$ with
\begin{equation}
 \left|\sin\frac{\phi_\ell(\theta_i)-\phi_\ell(\theta_j)}{2}\right|
 \ge c_2D_{ij}/m .
 \label{eq:phasegap}
\end{equation}

At the delay that resolves a given pair of phases, both memory
states must drive the same physical propagation. Its realized
terminal time is independent of $i$ and of the past settings. A common Stinespring isometry $V$ for the
candidate's future propagation \cite{stine} gives, for a pure
program $\ket{v}$,
$W_v=V(\Id_S\otimes\ket{v})$. For any $\ket{v},\ket{w}$,
$W_v^\dagger W_w=\langle v|w\rangle\Id_S$.
If $e_v$ is the Choi loss of $W_v$ relative to $U_{i\ell}$,
projection of its pure normalized Choi vector onto the ideal
unitary Choi vector picks an environment state $\ket{\eta_v}$.
The distance of the two unit Choi vectors, taking the
environment phase to maximize overlap, is at most
$\sqrt{2e_v}$. Since the input qubit has dimension two, this
bounds the isometry operator-norm error by
$2\sqrt{e_v}$. If $e_v=1$ the same operator-norm bound holds
with any environment unit vector. Applying the bound to
both programs yields
\begin{multline}
 \bigl\|\langle v|w\rangle\Id_S
 -\langle\eta_v|\eta_w\rangle U_{i\ell}^\dagger U_{j\ell}\bigr\|
 \le 2(\sqrt{e_v}+\sqrt{e_w}).
 \label{eq:program-approx}
\end{multline}
The relative unitary has eigenvalues
$\ee^{\pm\ii[\phi_\ell(\theta_i)-\phi_\ell(\theta_j)]/2}$.
Taking the two diagonal entries of
Eq.~\eqref{eq:program-approx}, multiplying each by the
conjugate of its corresponding relative eigenvalue, and
subtracting eliminates the environment overlap. Squaring
the resulting bound gives
\begin{multline}
 |\langle v|w\rangle|^2
 \sin^2\!\left(\frac{\phi_\ell(\theta_i)-\phi_\ell(\theta_j)}{2}\right)
 \le 8(e_v+e_w).
 \label{eq:program-overlap}
\end{multline}
Average over the eigenstate decompositions of $\sigma_i$ and
$\sigma_j$. The left overlap becomes
$\Tr(\sigma_i\sigma_j)$, and the losses average linearly.
For a candidate with $e_{i\ell}\le 2E_0/m^2$ for all $i,\ell$,
Eqs.~\eqref{eq:phasegap} and \eqref{eq:program-overlap} give
$\Tr(\sigma_i\sigma_j)\le 32E_0/(c_2^2D_{ij}^2)$ for $i\ne j$.
There are at most two labels at each positive circular distance from
$i$, and $\Tr(\sigma_i^2)\le1$. Summing over pairs gives
Eq.~\eqref{eq:purity}, for example with
$C'=1+64E_0\sum_{k\ge1}k^{-2}/c_2^2$. The common propagator
therefore permits appreciable overlap only within a few phase
spacings. Resolving more phases requires more memory dimensions.

\subsection{The separation gap and the statistical test}
\label{app:gap-test}

To use this dimension bound on experimental records, we propagate
the errors of the pairwise readouts through the quadratic
reconstruction. There are $O(mK^2)$ raw complex statistics, each of modulus at
most two. Estimate real and imaginary parts of each raw statistic
to accuracy $\tau_m/\sqrt{2}$, and average each conjugate pair
before reconstruction to make the quadratic values real. If every raw statistic is
estimated with absolute error at most
\begin{equation}
 \tau_m=\frac{\kappa}{m^3 B_m^2}
 \label{eq:tau}
\end{equation}
for a small constant $\kappa>0$, then all reconstructed
$T_i,L_{i\ell}$ have errors at most $\kappa/m^3$ simultaneously,
uniformly for $\norm{b_i}_1\le B_m$. This follows by summing
absolute coefficient weights in the quadratic reconstruction.

Reject the low-dimensional hypothesis if there exist
coefficient vectors in these balls for which
\begin{equation}
 \widehat T_i\ge \frac{c_0}{2m},\qquad
 \widehat L_{i\ell}\le\frac{3E_0}{2m^2}\widehat T_i
 \quad\text{for all }i,\ell .
 \label{eq:decision}
\end{equation}
On the uniform error event, the target vectors found by
interpolation satisfy these inequalities. Indeed,
$T_i\ge c_0/m$ and $L_{i\ell}\le E_0T_i/m^2$, leaving a
margin of at least $E_0c_0/(2m^3)$ in the loss inequality
before estimation. Conversely, if a candidate passes, then
$T_i\ge c_0/(4m)$ for sufficiently small $\kappa$, and the
loss obeys
\begin{equation}
 L_{i\ell}
 \le\frac{3E_0}{2m^2}T_i
   +\left(1+\frac{3E_0}{2m^2}\right)\frac{\kappa}{m^3}
 \le\frac{2E_0}{m^2}T_i
\end{equation}
after decreasing $\kappa$ by a fixed factor. Equation~\eqref{eq:purity}
requires $d\ge m/C'$. The interpolation supplies feasible
coefficients for each permissible realization of the clock.
For the statistical rule, the search can use the whole coefficient
ball; the error estimate is uniform over that ball. Feasibility in
Eq.~\eqref{eq:decision} is a closed condition on the data because the
coefficient balls are compact and the inequalities are continuous.
Thus each admissible clock supplies a valid set of coefficients
within the same search region, even if the shifts are unknown.

For two record laws at total variation at most $\varepsilon$, a
complex statistic of modulus at most two differs in expectation
by at most $4\varepsilon$. Thus a $d\le m/(2C')$ candidate
cannot lie within $\tau_m/4$ of the target on all the raw settings.
With Eq.~\eqref{eq:amplification}, this gives Eq.~\eqref{eq:gap}
for a sufficiently large $C_1$. Choosing
$m=\lfloor cL/\log L\rfloor$ for sufficiently small fixed $c$
proves the dimension lower bound of Theorem~\ref{thm:approx}.

For certification against $d\le d_0$, choose $m>C'd_0$ with
$m=O(d_0+1)$. Independent runs at each raw setting, Hoeffding's
inequality \cite{hoeffding}, and a union bound guarantee the
uniform error event at probability at least $1-\alpha$ under
the target and under each candidate. The total sufficient
sample count is
\begin{equation}
 O\!\left(
   mK^2\,\tau_m^{-2}\log\frac{mK}{\alpha}
  \right)
 =\exp[O_{A_0,P,\alpha}(d_0\log(d_0+1))].
\end{equation}
Since $K=O(d_0+1)$, the allowed timing error scales as
$P/(d_0+1)$, with an appropriate fixed prefactor. Together with
Eq.~\eqref{eq:sample-lower}, this completes Theorem~\ref{thm:samples}.
The timing allowance keeps neighboring pulse labels separated for
interpolation. The number of repetitions is set by the accuracy needed
to reconstruct the phase filters from weak high-order components.

\subsection{The three-intervention sinusoidal test}
\label{app:sinthree}

At budget three, a past preparation, a cut readout with reset,
and a future readout supply one entry of the Ramsey Gram matrix
per pair of timing labels. For the sinusoid the independent
directions are angular harmonics. Choose $N$ equally
spaced midpoints $t_j=P(j+1/2)/N$, $0\le j<N$, and shift them by $P$ for the future
readouts. At exact timing the resulting matrix has entries
$\int u_j(\theta)\overline{u_l(\theta)}\dd\theta/(2\pi)$, where
$u_j(\theta)=\exp[\ii A\sin(\theta+\omega_0t_j)]$ and
$A=A_0/\omega_0>0$. In the two phases on opposite sides of the cut,
the factors evaluated at the cut have opposite signs and cancel.
The bounded complex Ramsey statistics estimate the entries, and
the candidate matrix has rank at most $d^2$.

For any fixed $A>0$, the series for $J_k(A)$ has leading term
$(A/2)^k/k!$. The sum of all relative corrections is bounded in
absolute value by $\exp[A^2/(4(k+1))]-1$. Hence for $k\ge k_0(A)$,
$|J_k(A)|\ge (A/2)^k/(2k!)$. Also, for all integer $k$,
$|J_k(A)|\le \exp(A^2/4)(A/2)^{|k|}/|k|!$.
Set $R=d_0^2+1$ and use modes $k_0$ through $k_0+R-1$.
The combination with coefficients
$\exp(-\ii k\omega_0 t_j)/(N J_k(A))$ has coefficient one at mode
$k$. All other nonzero coefficients have orders $k+lN$ with
$l\ne0$, and magnitudes $|J_{k+lN}(A)/J_k(A)|$.
Choose $N$ a fixed sufficiently large multiple of $R+k_0+1$.
Then all these orders have magnitude at least $2(k_0+R)$.
The factorial upper tail and the leading-term lower bound imply
that the sum of their magnitudes is at most $1/(16R)$, increasing
$N$ by a fixed factor for the finitely many small $R$ if needed.
Each synthesized function is therefore within $1/(16R)$ uniformly
of its corresponding unit harmonic. Their target Gram matrix
lies within $1/4$ of the identity in operator norm by the entrywise
triangle inequality and the maximum row sum bound. The synthesized
candidate matrix still has rank at most $d_0^2$.

The coefficient norm per row is bounded by
$B_R=\exp[C R\log(R+1)]$. Estimating each raw entry to
$1/(8RB_R^2)$ bounds the resulting operator norm error by $1/8$.
A threshold of $1/2$ on the smallest singular value distinguishes
the target and all dimension-$d_0$ candidates on the uniform
accuracy event. There are $O(R^2)$ raw settings. Hoeffding's bound
then gives $\log S_{*,3}=O(d_0^2\log(d_0+1))$ at fixed $\alpha$.
Each additional harmonic gives a new operator direction. The
three-intervention test infers dimension from the number of those
directions, without the separate program overlap test that supplies
the linear dimension bound at four interventions.

\subsection{Two-sided frequency selection and sample cost}
\label{app:two-sided-cost}

For a candidate rank bound $r_0$, the same witness has sufficient
log sample cost $2r_0\log r_0+O_{A,\alpha}(r_0)$ at exact timing
and at sufficiently small repeatable clock error of order $P/r_0$.
Choose $R=r_0+1$ integer frequencies from both
$[k_0,m]$ and $[-m,-k_0]$, where $m=r_0/2+O_A(1)$.
The lower Bessel bound above holds for both signs and gives
$|J_k(A)|^{-1}\le\exp[m\log(m+1)+O_A(m)]$.
Use $N=2L+1$ uniformly spaced nominal nodes per side with
$L=m+1$ and angular perturbations $\Delta_j$. The normalized
Fourier sampling matrix changes from its unitary nominal value
$T_0$ by
\[
 \sum_{u\ge1}\frac{\operatorname{diag}(\Delta)^u
 T_0\operatorname{diag}(\ii k)^u}{u!}.
\]
Its norm is bounded by $\exp(L\max_j|\Delta_j|)-1$.
For $\delta\le cP/N$ the inverse norm is at most two,
independently on each side. Each row of the inverse of the
unnormalized Fourier matrix has absolute coefficient sum at most
two by Cauchy--Schwarz. Dividing a selected row by $J_k(A)$
synthesizes its angular harmonic. The discarded tail divided by
$|J_k(A)|$ is uniformly $O_A(m^{-2})$ because the first omitted
order is $m+2$. Hence the two synthesized families give a cross
matrix within $O_A(Rm^{-2})$ of the identity in operator norm.
The two sides need not have the same actual times.

The raw-coordinate estimation argument above applies with
$B_R=\exp[m\log(m+1)+O_A(m)]$ and gives
$\log S\le4m\log(m+1)+O_{A,\alpha}(m)
=2r_0\log r_0+O_{A,\alpha}(r_0)$ at fixed error. The statistic need
not know the actual times: compare the empirical raw matrix
to the closed rank-$r_0$ set in the entrywise norm. The
synthesis argument gives uniform separation from that set at
the stated estimation scale. Taking $r_0=d_0^2$ gives the quantum
sufficient bound $4d_0^2\log d_0+O_{A,\alpha}(d_0^2)$. Taking
$r_0=d_0$ for a classical register with $d_0$ persistent states
gives the matching leading term $2d_0\log d_0+O_{A,\alpha}(d_0)$,
by Eq.~\eqref{eq:relative-sample} and its classical quadrature
candidate. The distinction comes from whether the reset pairing
uses the entire matrix algebra or only a commuting register.

\subsection{Certification with two-sided spectral tails}
\label{app:spectral-cert}

For Proposition~\ref{prop:two-sided-spectrum}, factor the target
kernel using vectors $f(t)$ with entries
$\sqrt{p_k}\ee^{2\pi\ii kt/P}$. Choose $R=r_0+1$ tail modes
of both signs up to absolute index $m=r_0/2+O(1)$, omitting
any exceptional low frequencies. Use $N=2L+1$ evenly spaced
nominal midpoints with spacing $P/N$ on each side. For $\beta>1$ take $L=m$;
for $\beta=1$ take $L=m+\lceil C_a\log(m+1)\rceil$. As in the
preceding Fourier estimate, for $\delta\le cP/N$ each inverse
sampling row has $\ell^1$ norm at most two. The two inverses
are taken separately at the actual labels on the two sides.
Divide a selected inverse row by $\sqrt{p_k}$. It synthesizes
exactly the $k$th unit vector on $[-L,L]$, with coefficient
norm bounded by $C\ee^{a m^\beta/2}$.

For the omitted frequencies, the synthesized vector's norm
is at most
\[
 2p_k^{-1/2}\sum_{|j|>L}\sqrt{p_j}
 \le C\exp[-a((L+1)^\beta-m^\beta)/2].
\]
The tail estimate uses the increasing gaps of $j^\beta$ for
$\beta\ge1$. For $\beta>1$ this is $o(R^{-1})$ at $L=m$.
For $\beta=1$ it is $o(R^{-1})$ with a sufficiently large $C_a$.
The synthesized target cross matrix is thus within $1/4$ of
identity in norm for large enough $r_0$. A candidate of rank
at most $r_0$ remains singular under every such synthesis.
In particular the distance of the raw target matrix from the
rank-$r_0$ set in the maximum-entry norm is bounded below by
$c/[R\exp(a m^\beta)]$. This separation is uniform in the
offsets and the test does not have to reconstruct the offsets.
Estimate $N^2$ bounded entries to a fixed fraction of this
gap and compare to the rank-$r_0$ set. Hoeffding estimation
costs at most a polynomial in $N,R$ times $\exp(2a m^\beta)$
at fixed error. Since $N=O(r_0)$ and
$m^\beta=(r_0/2)^\beta+O(r_0^{\beta-1})$, the log cost is
Eq.~\eqref{eq:spectral-cert}. This argument uses only positivity
and the two-sided tail of the measured kernel, not a particular
trajectory model for the target.

\section{Ramsey compression and path identifiability}
\label{app:ramsey-compress}

We first determine the phase moments of the full
three-intervention interface. The controlled-unitary construction
then reproduces the cross-cut kernel, while a moment from the
same-side part of the table distinguishes that realization.

\subsection{Which phase products are accessible?}
\label{app:phase-products}

Let $v_t$ denote the phase on a trajectory, with $v_t=1$ at
the start, reset, and end anchors. An instrument block from
system basis state $b$ to $a$ carries the phase $v_t^{b-a}$ in
the diagonal interaction picture. Consequently, a ket--bra pair
with population differences $q_{\rm in}$ and $q_{\rm out}$
acquires $v_t^{q_{\rm in}-q_{\rm out}}$ at a free label.
Here a population difference is the difference of the two basis
indices and takes values in $\{-1,0,1\}$. The reset decouples the
two sides. After the final future instrument the system trace
forces the outgoing difference to be zero; a past cut effect
can instead read system coherence.

For two free labels $t<s$, the phase products, including their
single-label reductions, are generated by
\begin{equation}
\begin{array}{c|c}
 \text{placement of }t,s & \text{exponents }(a,b)\text{ in }v_t^a v_s^b\\
 \hline
 \text{past}   & (q_0-q_1,\ q_1-q_2)\\
 \text{across} & (q_0-q_1,\ q_2)\\
 \text{future} & (q_0-q_1,\ q_1)
\end{array}
\label{eq:phase-exponent-table}
\end{equation}
All $q_j$ range over $\{-1,0,1\}$, with the initial-state
restriction on $q_0$ if the first label is in the past. In
particular a $Z$-diagonal initial state has $q_0=0$ on these
past paths. A free label at an anchor carries factor one.
When two operations coalesce, the intervening exponent
telescopes, in agreement with ordered composition at that point.

To see that the table suffices, expand each recorded branch in
system paths, holding the settings and local Kraus labels fixed.
Auxiliary inputs and measurements change the path coefficients,
not their phase products; summing and integrating over records
therefore preserves the representation for adaptive testers.
Conversely, the entries with nonzero initial path weight can be
isolated by local process tomography: choose the corresponding
input/output system matrix elements of the point operations in
the complex linear span of instrument outcomes, and the past cut
effect and future preparation independently. At the last future
label an effect selects the incoming coherence and there is no
outgoing system coherence to select. The span uses physical
settings, not the application of non-positive maps. Thus, for
example, the future pair $(2,-1)$ corresponds to differences
$q_0=1,q_1=-1$, while $(2,1)$ would require $q_0=3$ and is absent.
For a controlled-unitary candidate, the analogous terms are
ordered operator products rather than commuting phase monomials.

On a finite table with at most $G$ free labels on each side,
the real and imaginary parts of the generators in
Eq.~\eqref{eq:phase-exponent-table} give $O(G^2)$ real coordinates.
If the latent support is compact and its phase functions are
continuous in that variable, the vector of their averages is
in the convex hull of the compact coordinate image. By
Carath\'eodory's theorem this vector is a convex combination of
at most one more point than its ambient dimension. Storing this
sampled original trajectory in a classical register gives a
single realization of all three-intervention records on the table.
In contrast, the linear-in-$G$ quantum simulation of
Appendix~\ref{app:matched-grid} can change the trajectories
themselves.

\subsection{Unitary blocks for the Ramsey spectrum}
\label{app:ramsey-blocks}

Use dimensionless times $\phi,\psi$ in the two periods, and
the accumulated phase
$v_\phi(\theta)=\exp\{\ii A[\sin(\theta+\phi)-\sin\theta]\}$.
Preparing $+X$ in the past, reading the two orthogonal Ramsey
components and resetting to $+X$ at the cut, and reading Ramsey
components in the future gives the complex combination
\begin{align}
 K(\phi,\psi)&=\expect\!\left[\overline{v_\phi(\theta)}v_\psi(\theta)\right]
 \notag\\
 &=\sum_k p_k\ee^{\ii k(\psi-\phi)},
 \quad p_k=J_k(A)^2 .
 \label{eq:sin-kernel-spectrum}
\end{align}
The sum is over all integer frequencies. The two periods share
the same latent angle. The Fourier
expansion and Parseval give $p_k=p_{-k}$ and $\sum_kp_k=1$.
Use a controlled-unitary frame $\operatorname{diag}(I,U_\phi)$
with $U_0=I$, and an initial memory state $\rho$ that is maximally
mixed within each block of the frame, with arbitrary weights across
blocks. The past preparation leaves the memory marginal equal to
$\rho$ because each block of $U_\phi$ preserves it. The normalized
signed cut readout selects the coherence block $U_\phi^\dagger\rho$.
After the fixed reset, the matching future coherence readout gives
$\Tr(U_\psi U_\phi^\dagger\rho)$. The block traces are cyclic, so
this equals $\Tr(\rho U_\phi^\dagger U_\psi)$. These are tracial
second moments of unitaries \cite{unitarymoments}.

For a maximally mixed block of size $D$, take an integer
diagonal spectrum $E=\operatorname{diag}(E_1,\ldots,E_D)$
and a unitary $W$. The curve
$V_\phi=\ee^{\ii\phi E}W\ee^{-\ii\phi E}W^\dagger$ has kernel
\begin{equation}
 D^{-1}\Tr(V_\phi^\dagger V_\psi)
 =D^{-1}\sum_{a,b}|W_{ab}|^2\ee^{\ii(E_a-E_b)(\psi-\phi)} .
 \label{eq:trace-frequency-block}
\end{equation}
To obtain this, cyclically cancel the rightmost $W^\dagger$
and the first $W$ in the product, and expand in the diagonal
basis. Multiplication by $\ee^{\ii c\phi}$ shifts the spectrum
by $c$; taking the entrywise conjugate curve mirrors it.

We construct blocks for two finite versions $\bar p$ of the
target spectrum. Choose $k_{\rm b}\ge1$ so that $p_k>0$ at
$|k|\ge k_{\rm b}$. With $a_*=A/2$ set
$w_j=a_*^{2j}/(j!)^2$. The Bessel bounds of
Appendix~\ref{app:sinthree} give $p_j\asymp_A w_j$ for
$j\ge k_{\rm b}$, and $\sum_{j\ge h}w_j=O_A(w_h)$ there
(increase $k_{\rm b}$ if needed). Fix an integer
$c\ge k_{\rm b}$ and $Q>2c+k_{\rm b}$. For free-time
approximation, choose a large integer $m$, take $L=m+L_0$
for fixed $L_0$, and set $R=L+Qm^2-1$.
Keep $p_k$ on $[-R,R]$ and distribute the removed mass
equally at $\pm c$. For exact matching on $G$ equally spaced
labels, set $R=\lfloor G/2\rfloor$,
$m=\lfloor\sqrt{R/Q}\rfloor-1$, and $L=R-Qm^2+1$.
Fold frequencies modulo $G$ onto $[-R,R]$, splitting the
Nyquist class equally between the endpoints for even $G$.
Folding keeps the kernel on this matched grid because its
time differences are multiples of $2\pi/G$ in angular units.
In both cases $L\asymp m$, $R\asymp m^2$ and $\bar p_c\ge p_c$.
Away from $\pm c$, $\bar p_j\asymp_A w_{|j|}$ on
$k_{\rm b}\le |j|\le R$: the nearest representative is the
leading term and folded terms are bounded by the corresponding
tail sum. We take the parameters large enough that $L>2c+k_{\rm b}$.

Take $Q$ pairs of mutually conjugate blocks of size $D=2m$.
Each pair has total weight $\lambda_r=\lambda/Q$,
$0<\lambda<p_c/2$, and weights $\lambda_r/2$ in its two
maximally mixed blocks. In pair $r=0,\ldots,Q-1$, choose
two groups of energies, indexed by $0\le a,b<m$,
\begin{align*}
 x_a&=Qa,\\
 y_b&=L+r+Q(m-1)+Qmb-c .
\end{align*}
The shifted differences $n=c+y_b-x_a$ enumerate each
integer $L,\ldots,R$ once across all pairs. For
$0\le z_n\le\bar p_n$, define the $m$ by $m$ real matrix
$B_{ab}=\sqrt{2Dz_n/\lambda_r}$ with that index $n$ and set
\begin{equation}
 W=\begin{pmatrix}
 \sqrt{I-BB^\dagger} & B\\
 -B^\dagger & \sqrt{I-B^\dagger B}
 \end{pmatrix}.
 \label{eq:ramsey-block-unitary}
\end{equation}
Uniformly over the allowed box of $z$, its squared norm
$\|B\|^2$ is bounded by $(2D/\lambda_r)\sum_{n\ge L}\bar p_n=o(1)$.
Equation~\eqref{eq:ramsey-block-unitary} is then unitary by
the singular-value decomposition of $B$. Use the carrier
$\ee^{\ii c\phi}$ in the principal block and the conjugate
of the resulting curve in its mirror. By
Eq.~\eqref{eq:trace-frequency-block}, the off-diagonal blocks
add weight $z_n$ at each of the positive frequencies $n$
and $n-2c$, and their reflected weights on the negative side.

Let $F_j(z)\ge0$ be the additional positive-frequency weight
from the two square-root blocks. At the carrier $F_c\le\lambda$.
All other such frequencies are $j=k\pm c$ for nonzero
absolute within-group spacing $k$, a positive multiple of $Q$.
They lie above $k_{\rm b}$ and at most $R$. For the left
square root use
$\sqrt{I-BB^\dagger}-I=-Bf(B^\dagger B)B^\dagger$
with $f(x)=(1+\sqrt{1-x})^{-1}$ and $\|f\|\le1$ on the
spectrum. The square of an off-diagonal entry is at most the
product of squared row norms, or of squared column norms
for the right square root. For spacing $k$, one of the two
norm bounds uses the tail $n\ge L+k$: it is the lower-energy
row in the first group, or the higher-energy column in the
second. The other norm uses the tail $n\ge L$. Multiplying by
the trace weights and summing at most $O_Q(D^2)$ ordered
pairs therefore gives
\[
 F_j(z)\le C_A D^3 w_L
       \max_{k:\,j=k\pm c} w_{L+k}\qquad (j\ne c)
\]
whenever the within-group spacing is present. Since
$L+k-j\ge L-c$, the factorial ratio gives
$w_{L+k}/w_j\le w_{L-c}$ for sufficiently large $L$.
Thus $F_j(z)\le\bar p_j/4$ eventually, uniformly in $j,z$
away from the carrier. Also
$\bar p_{j+2c}/\bar p_j=O_A((j+1)^{-4c})\le1/4$
where the shifted tail can contribute (then $j\ge L-2c$).
No within-group or shifted-tail contribution is made at an
exceptional low-order zero of the target spectrum.

Put $z_j=0$ outside $[L,R]$. The continuous map on the box
with components $\bar p_j-z_{j+2c}-F_j(z)$, $L\le j\le R$,
takes values in the box by the preceding bounds. Brouwer's
theorem gives a fixed point, for which all high weights are
exact. The remaining low-frequency mass is nonnegative:
the same bounds apply to any populated low index except $c$,
and at $c$ use $F_c\le\lambda<p_c/2$. No block contributes
at zero. Add one-dimensional curves $\ee^{\ii j\phi}$ for the
residual weights at $|j|<L$. The final weights sum to one since
the matched spectrum has mass one, and the dimension is at most
$2QD+2L-1=O_A(m)$. All time dependence is through integer
frequencies. In particular the direct-sum curve is smooth
and periodic with identity at the cut. The endpoint-frame
propagators compose on one common system--memory space.

\subsection{Optimal kernel orders and a same-side diagnostic}
\label{app:ramsey-echo}

The folded construction gives exact grid agreement in
$O_A(\sqrt G)$ dimensions. For the finitely many small
grids, one scalar block per residue class also realizes the
folded kernel. Conversely, the $G$ by $G$ grid
kernel has eigenvalues $G\sum_{k\equiv\ell\bmod G}p_k$,
all positive since the tails are eventually positive.
Any $d$-dimensional simulator has kernel rank at most $d^2$
by the reset factorization, proving the grid lower bound.
For free timing, moving the tail produces uniform error
at most $2\sum_{|k|>R}p_k=\exp[-\Omega_A(R\log(R+1))]$.
Choose $m$ proportional to $d$ with a sufficiently small
prefactor. For the reverse bound take $G=d^2+1$ and one
representative of each frequency class among the $G$
consecutive indices starting at $k_{\rm b}$. Their weights
are at least $\exp[-O_A(G\log(G+1))]$. Thus the smallest grid
eigenvalue is at least $G$ times this quantity.
A uniform entrywise error $\varepsilon$ can change the
matrix in operator norm by at most $G\varepsilon$, which
proves the necessary kernel error in
Proposition~\ref{prop:ramsey-compress}.

The same-side test resets to $+X$, flips the system at angular
time $\pi$ in the future period, and reads $X$ at the returning
endpoint. Its real phase response is
$\operatorname{Re}\Tr(\rho U_\pi^2)$ for the constructed
candidate and $\operatorname{Re}\expect v_\pi^2=J_0(4A)$
for the target. Indeed, the flip interchanges the system
paths while their second-half evolution ends at the identity
frame, giving opposite double phases. In a scalar block
$U_\pi^2=I$. In each higher-dimensional block,
$W=I+O(\|B\|)$ and therefore
$U_\phi=\ee^{\pm\ii c\phi}I+O(\|B\|)$ uniformly in $\phi$.
The constructed echo tends to one. For any fixed $A>0$,
$J_0(4A)<1$ because the real part of
$\exp[\ii\,4A\sin\theta]$ is strictly less than one on a set
of positive measure. Hence the two binary records have
total-variation separation bounded below by a positive
constant for sufficiently large $G$. If end labels are open,
continuity gives the same conclusion at a readout sufficiently
near the end for each constructed simulator. This test excludes
the construction itself, not every simulator of that dimension.

\subsection{Physical compression of symmetric two-sided spectra}
\label{app:kernel-tail-compression}

\begin{corollary}[Kernel compression beyond sinusoidal spectra]
\label{prop:kernel-tail-compression}
Let a periodic complex response kernel have nonnegative symmetric
integer Fourier weights $p_k=p_{-k}$ with $\sum_kp_k=1$.
Suppose that in both tails $p_k\asymp\exp(-a|k|^\beta)$ for
fixed $a>0$ and $\beta\ge1$. On the matched angular grid of
Proposition~\ref{prop:ramsey-compress} the kernel has minimum exact memory dimension
$\Theta(\sqrt G)$ under the reset pairing, realized by a smooth
controlled-unitary process. For continuous choices of the two
labels, the best uniform kernel error at memory dimension $d$ is
$\exp[-\Theta(d^{2\beta})]$. These claims concern the kernel,
not the full records of a process from which it is measured.
\end{corollary}

To prove the upper bounds, keep the block spectra, carrier shifts,
and truncation or folding of the preceding construction. Replace
its comparison sequence by $w_j=\exp(-a j^\beta)$, $j\ge0$.
Superadditivity of $j^\beta$ for $\beta\ge1$ gives
$w_{j+h}\le w_jw_h$ for $j,h\ge0$. In particular the tail from
$j$ onward is $O(w_j)$, and each folded coefficient above the
fixed low-frequency region is uniformly comparable to its nearest
term, with at most a factor of two lost at a split Nyquist class.
The comparison constants away from the carrier do not depend
on its position.

Choose the fixed carrier $c$ beyond the low-frequency region
and large enough that $\bar p_{j+2c}/\bar p_j\le1/4$ on the
part of the tail where a shifted contribution is possible.
This follows from the comparison constants and
$w_{j+2c}/w_j\le\exp[-a(2c)^\beta]$.
As in Eq.~\eqref{eq:ramsey-block-unitary}, all off-diagonal
blocks are uniformly small since their squared norms are at most
$C D w_L$. The contribution $F_j(z)$ of the within-group
energy spacings $k$ has the same bound as before,
$C D^3 w_L\max_{k:\,j=k\pm c}w_{L+k}$ away from the carrier.
Now $w_{L+k}/w_j\le w_{L-c}$, so
$F_j(z)/\bar p_j\le C D^3 w_Lw_{L-c}=o(1)$.
The carrier mass is still bounded by the assigned block weight
$\lambda<p_c/2$. The map
$z_j\mapsto\bar p_j-z_{j+2c}-F_j(z)$ therefore maps the
box of high-frequency masses into itself. Its fixed point
matches every retained high weight, and the nonnegative
remainders at low frequencies are assigned to scalar blocks.
There are $O(m)$ memory dimensions for a spectrum supported
through $R=\Theta(m^2)$, exactly as in the sinusoidal construction.

Folding gives the claimed grid upper bound, and the early
finite grids can be treated with scalar blocks. With free times,
moving the omitted mass changes the kernel by at most twice
the tail beyond $R$, namely $O(\exp[-aR^\beta])$. Taking
$m$ a small fixed multiple of $d$ gives the uniform error
upper bound. Each folded residue class on a $G$-point grid
has positive mass by eventual tail positivity. The kernel
has rank $G$, so its exact realization requires $d^2\ge G$.
For the error lower bound, take $G=d^2+1$ and select a
representative of each residue class among $G$ consecutive
positive indices beyond the fixed low-frequency region.
Each weight is at least $\exp[-O(G^\beta)]$. Thus the grid
kernel's smallest eigenvalue is at least
$G\exp[-O(G^\beta)]$. A uniform entrywise error changes the
matrix norm by at most $G$ times that error, so approaching
a rank-$d^2$ kernel requires error at least
$\exp[-O(d^{2\beta})]$ as $d$ grows.

This construction assigns the measured Fourier weights to
energy differences of a single physical register. It does not
require a sinusoidal trajectory, nor does it determine what
other interventions on that register would reveal about another
target with the same kernel.

\subsection{Identifiable squared responses}
\label{app:path-products}

\subsubsection{Observable path overlaps}

We first prove the inclusion in Proposition~\ref{prop:identified-squares}.
Use one successive isometric dilation for each finite union of
labels. Inserting an idle point refines a channel dilation by an
environment isometry on its occupied space, by uniqueness of a
minimal dilation. This leaves all path overlaps and the contracted
blocks $T_s^\dagger L$ unchanged. Discarded outputs before $r$ are
spectators in that contraction.

Write $b$ for the path with no flip ending in 0, $a_t$ for a
single flip ending in 1 and $u_{ts}$ for the two flips ending in 0.
Any two of these paths using at most two distinct labels can
interfere. Prepare an auxiliary qubit in an equal superposition.
At each label use the direct sum of the two prescribed Kraus
operators controlled by the qubit, filling idle slots with identities
and completing the contraction by a failure outcome. At the cut,
map each selected system level to 0 conditional on the qubit,
read its $X$ or $Y$ component and reset. Scoring failures as zero
gives the real or imaginary part of the overlap. The cut is the
terminal reading in this test. In the target all selected paths
start in level 0, so the same factor $p$ multiplies their Gram
matrix even for a coherent initial state.

For $0\le t<r$ let $x_t$ be the path just after selecting 1 at
$r$ following a flip at $t$. The interference experiment at
$(t,s,2\pi)$ uses free propagation through $r$. A separate population
calibration at $(t,r,2\pi)$, in the same angular coordinates, gives
$\norm{x_t}^2=p+o(1)$ and vanishing probability for the other
level after the successful flip. Hence
$a_t=Lx_t+o(1)$ and $u_{ts}=T_sx_t+o(1)$ in vector norm.
Since $\norm{a_t}^2=p+o(1)$, also
$\norm{(\Id-L^\dagger L)^{1/2}x_t}=o(1)$.
Put $X_t=x_t/\sqrt p$, $b'=b/\sqrt p$ and $a'_s=a_s/\sqrt p$.
The measured overlaps then give, for early $t,v$ and late $s$,
\begin{align*}
 \langle X_t,X_v\rangle&=\langle g_t,g_v\rangle+o(1),\\
 \langle LX_t,b'\rangle&=\langle g_t,1\rangle+o(1),\\
 \langle LX_t,a'_s\rangle&=\langle g_t,g_s\rangle+o(1),\\
 \langle T_sX_t,b'\rangle&=\langle g_t,g_s\rangle+o(1),\\
 \langle T_sX_t,a'_s\rangle&=\langle g_t,g_s^2\rangle+o(1).
\end{align*}
For the last line the two arms apply $F$ and $\Id$ at $t$, then
$F^\dagger$ and $F$ at $s$, respectively. The cut selects levels
0 and 1 on the respective arms and maps both to 0 before control
readout. This measures $\langle g_t\bar g_s,g_s\rangle$ after
division by $p$, with no intervention at $r$. These limits
hold on every fixed finite table as the uniform record error tends
to zero. The zero-angle path can also be approached from inside the
window by continuity and the uniform error bound.

\subsubsection{The visible and missing modes}

On any open early arc, the closed span of $g_t$ equals
$\operatorname{ran}(\Id-Q)$. Indeed,
\[
 g_t=\sum_{k=-\infty}^{\infty}J_k(-A)e_k\ee^{\ii kt}.
\]
An inner product vanishing on the arc vanishes identically by
analyticity, hence each Fourier coefficient vanishes. The estimates
in Appendix~\ref{app:sinthree} also show that only finitely many
modes are missing. In particular $1=g_0$ and every $g_s$ belong to
the span closure. For any finite combination $f=\sum_t c_tg_t$ let
$X_f^{\rm lin}=\sum_t c_tX_t$. Its limiting norm is $\norm f_2$.
Taking $f$ successively closer to 1 gives the same limiting reference
as $W=x_0/\norm{x_0}$, since
$\norm{X_f^{\rm lin}-W}\to\norm{f-1}_2$ for each fixed combination.

We have $LW=b'+o(1)$ by the second overlap at zero. For fixed
$f$ approximating $g_s$, the third and fourth overlaps and
contractivity give
\begin{align*}
 \limsup\norm{LX_f^{\rm lin}-a'_s}&\le\norm{f-g_s}_2,\\
 \limsup\norm{X_f^{\rm lin}-T_s^\dagger b'}&\le\norm{f-g_s}_2.
\end{align*}
Both follow by expanding the squared norms, using
$\norm{b'},\norm{a'_s}\to1$. Letting the approximation error
decrease to zero gives $LT_s^\dagger b'=a'_s+o(1)$, whence
$D_s^2W=T_s^\dagger a'_s+o(1)$. The last measured overlap now
fixes the inner product of this vector with every $X_t$ in the
limit. For any finite span $U$ of early functions, use fixed
combinations for an orthonormal basis of $U$. The corresponding
candidate Gram block tends to the identity. Its Schur complement
implies for any limit $C_\infty$ that
\[
 C_\infty\succeq[\langle P_U h_i,P_U h_j\rangle]_{ij},
\]
where $P_U$ is orthogonal projection. Increasing $U$ along a dense
sequence gives $C_\infty\succeq K$. Contractivity gives diagonal
entries at most one, proving the claimed inclusion.

\subsubsection{Realizing every residual Gram matrix}

Start the qubit in 0. We first describe a circle-space construction
and then discretize it. Let $G_t$ multiply by $g_t$ on the circle,
with reference $w=1$. Extend it by the identity on an auxiliary
space $B_0$ of dimension equal to the number of late labels and a
further unit direction $c$ orthogonal to both spaces. Choose
$z_i\in B_0$ with Gram $R$ and put
\[
 y_i=z_i+\sqrt{\norm{q_i}_2^2-R_{ii}}\,c.
\]
Since $\norm{y_i}=\norm{q_i}_2$, there are unitaries $S_{s_i}$ on
$\operatorname{ran}Q\oplus B_0\oplus\mathbb C c$ sending $q_i$ to
$y_i$. Extend them by the identity on the visible space. Interpolate
smoothly using Hermitian logarithms and steps flat at the endpoints,
with $S_t=\Id$ outside a late past arc containing the labels.
Use $U_t=S_tG_t$ in the past and $U_t=G_t$ in the future, with
local angular times. In the frame
$V(t)=\operatorname{diag}(\Id,U_t^\dagger)$ a local intervention
block from level $b$ to $a$ carries $U_t^{a-b}$.

To allow strict diagonal loss put $E_c=\Id-\op c$. In the gap
between $r$ and the late arc turn on a smooth unitary $R(t)$ from
identity to $\Id_S\otimes E_c+X_S\otimes\op c$, acting only on the
qubit over $c$, and hold it there. The physical propagator from
$a$ to $t$ is $V(t)R(t)R(a)^\dagger V(a)^\dagger$. In the interaction
picture at $r$ the blocks to the cut are therefore
\[
 L=E_c,\qquad T_s=U_s^\dagger E_c,\qquad D_s=E_c U_s E_c
\]
for the specified late labels. In these coordinates $W=w$.
In the physical basis the blocks are $E_cU_r$ and
$U_s^\dagger E_c U_r$, respectively. Hence $D_s$ becomes
$U_r^\dagger E_c U_s E_c U_r$ and $W$ becomes $U_r^\dagger w$.
The common unitary cancels in the Gram matrix of the squared
responses.
Since $S_s$ fixes every $g_t$, we have
$D_{s_i}w=g_{s_i}$ and $D_{s_i}^2w=h_i+z_i$.

To check the records, expand a branch into system paths. For two
free labels $t<s$ in the past the possible memory vectors are
\[
 w,\qquad U_tw=g_t,\qquad U_sw=g_s,\qquad
 U_s^\dagger U_tw=G_s^\dagger g_t .
\]
They all lie in the circle space. The extra rotation is idle there,
including for interventions during its turn-on. With at most one
past label only $w,g_t$ can reach the cut, and future operations use
the original phase multipliers. Thus all branch overlaps agree,
including for an arbitrary cut instrument and local ancillas.

For finite realizations use the $m$ equally spaced angles $\theta_j$
with $w_m(j)=1/\sqrt m$ and $e_{k,m}(j)=e_k(\theta_j)/\sqrt m$.
The missing modes are orthonormal for all sufficiently large $m$.
Transfer $S_t$ on those modes and the auxiliary spaces, keeping its
orthogonal complement fixed. For the corresponding projection $Q_m$
and diagonal multiplier $G_{t,m}$ we have, for each missing $k$,
\[
 \langle e_{k,m},G_{t,m}w_m\rangle
 =\sum_{\ell\ne0}J_{k+\ell m}(-A)\ee^{\ii(k+\ell m)t}.
\]
Consequently $\sup_t\norm{Q_mG_{t,m}w_m}\le\eta_m$ with
$\eta_m=\exp[-m\log m+O_A(m)]$. Each $S_{s,m}^{\pm1}$ changes a
single ideal path $G_{t,m}w_m$ by at most $2\eta_m$. For a double
flip the two factors $S_{s,m}^\dagger S_{t,m}$ together cost at most
$4\eta_m$. The intermediate rotation fixes every ideal path, so
unitarity also bounds propagated errors during the rotation.
The missing coordinates of $G_{s_i,m}^2w_m$ converge to those of
$q_i$ by quadrature, and the remaining components have Gram tending
to $K$. Applying $E_c U_{s_i,m}E_c$ twice therefore gives the desired
limiting Gram $K+R$.

Each ideal path pairing averages at most four phase factors with
combined sinusoidal amplitude at most $8|A|$. The same Fourier tail
bound controls its quadrature error by $O(\eta_m)$. Thus every
fixed schedule has system Choi error $O(\eta_m)$, uniformly since
there are at most three slots. For adaptive branches use the common
full-rank depolarizing reference of Appendix~\ref{app:grid-samples}.
After merging coincident slots its Choi matrices have smallest
eigenvalue bounded below by a positive constant. The Choi difference
is bounded above and below by $\pm O(\eta_m)$ times this reference.
Pairing with positive branch effects and summing the reference
probabilities gives uniform total variation error $O(\eta_m)$.

For a diagonal input use the preceding block with weight $p$ and
an ordinary phase grid starting in level 1 with weight $1-p$.
The initial system level and memory block are correlated, and the
block label counts in the dimension. The second block never passes
the first flip, leaving $W$ entirely in the first block. This proves
attainability. For $i\ne j$, a positive two-by-two residual block
with saturated diagonal gives the disk stated in the text. For a
missing $k$, the modulus of the corresponding coordinate of $g_s^2$
is $|J_k(|A|\,|2\ee^{\ii s}-1|)|$ by angular translation. It is
nonzero at some pair of labels in every open late arc by analyticity.

\subsection{Certification under bounded path entanglement}
\label{app:path-cert}

To prove Theorem~\ref{thm:path-certification}, take
$N=\lfloor Bd_0\rfloor+1$ equally spaced nominal labels on a
fixed past interior arc of length less than $\pi$. If $\delta\le c'P/N$
with $c'$ small enough, the actual target angles satisfy
$|\ee^{\ii t_i}-\ee^{\ii t_j}|\ge c_0|i-j|/N$. Let
$G_{ij}=p\langle g_{t_i},g_{t_j}\rangle$. Retain $N$ consecutive
Fourier modes starting at a fixed $k_0$ large enough for the lower
Bessel estimate in Appendix~\ref{app:sinthree}. Their coefficients
have moduli at least $\exp[-N\log N-O_A(N)]$. The inverse Vandermonde
matrix has norm at most $\exp[O(N)]$. Indeed the Lagrange denominator
for node $i$ is at least $(c_0/N)^{N-1}(i-1)!(N-i)!$ in modulus and
the numerator coefficient sum is at most $2^{N-1}$. The initial
frequency shift contributes unit phases. Since the other modes give a
positive semidefinite contribution, for a sufficiently large $C_A$,
\[
 \lambda_{\min}(G)\ge \ell_N=\exp[-2N\log N-C_A N].
\]
The candidate Gram matrix of these paths is singular under the
stated bound by Eq.~\eqref{eq:path-bound}, whatever its clock.
Measure the two quadratures of each overlap as above, using the
same realized label in every setting. Entry errors below
$\ell_N/(4N)$ give operator error at most $\ell_N/4$. Thresholding
the smallest eigenvalue of the Hermitian estimate at $\ell_N/2$
therefore suffices. Hoeffding's inequality and a union bound over
$O(N^2)$ settings give $\log S=O(N\log N)$.

The uniform $d_0$-phase register has a fixed purification direction
for each memory row, hence $B=1$ suffices. Equation~\eqref{eq:relative-sample}
gives the matching necessary order even at zero deviation, which is
always allowed. This argument also gives the bounded row at budget
four in Table~\ref{tab:samples}, together with Theorem~\ref{thm:samples}.
For the timing converse use the smooth controlled frames of
Appendix~\ref{app:matched-grid}. Their memory starts pure. For the
selected flip, the input level fixes one common initial purification
direction and there are no discarded outputs. Thus $B=1$ suffices
at arbitrary labels. Rounding to the matched grid hides the entire
record at deviation $O(P/d_0)$, proving the other timing bound.

\subsection{A realization with negative partial transpose}
\label{app:path-npt}

For Counterexample~\ref{ex:path-npt}, take $G\ge6$ distinct
interior angles $t_j$ repeated in both halves.
Write $z_j=g_{t_j}$ and collect the real and imaginary parts of
$z_i^a z_j^b$, including $i=j$ and all integers $|a|,|b|\le2$, in
$m(z)$. For a tracial memory block with normalized trace $\tau$ and
frames $\operatorname{diag}(\Id,U_j^\dagger)$ these moments suffice.
Indeed a pair of paths uses at most two free labels, and its memory
factor is
\begin{align*}
 &\tau\big[(U_j^{s'}U_i^{r'})^\dagger U_j^s U_i^r\big]\\
 &\hspace{1cm}=\tau(U_i^{r-r'}U_j^{s-s'}),
 \qquad r,r',s,s'\in\{-1,0,1\}.
\end{align*}
The equality uses cyclicity within the block. Idle labels have zero
exponent and the anchors carry identity. Summing with the common
system and ancilla coefficients gives all branch probabilities,
including for initially coherent inputs and local feedback.

Let $x$ be the sinusoidal mean of $m(z)$ and $y$ its mean for
independent uniform circle phases. Write $C_0$ for the convex hull
of the sinusoidal moment curve. Then $x$ lies in its relative
interior, since any supporting affine functional vanishing in mean
vanishes on the whole curve by continuity and full support.
We claim $y\in\operatorname{aff} C_0$. With $w=\ee^{\ii\theta}$ and
$\gamma_j=A(1-\ee^{\ii t_j})/2$, each monomial has the form
$\exp(\gamma w-\bar\gamma/w)$ with $\gamma=a\gamma_i+b\gamma_j$.
For distinct labels $\gamma_i/\gamma_j$ is nonreal, so $\gamma=0$
only for $a=b=0$. For equal labels it vanishes exactly for $a+b=0$.
These are precisely the monomials of independent uniform mean one,
all others having mean zero. Group equal exponents in any affine
identity on the curve, including the constant in the zero group.
Distinct exponentials are linearly independent by the complex-ray
argument of Appendix~\ref{app:matched-grid}. The zero group therefore
sums to zero, proving the identity at $y$. Relative interior now gives
\[
 x=\lambda y+(1-\lambda)x',\quad 0<\lambda<1,\quad x'\in C_0.
\]
Both $x$ and $x'$ separately have finite classical phase mixtures by
convexity. Their single-flip states in Eq.~\eqref{eq:path-state}
are separable by the memory-row criterion.

To realize $y$, on five levels take the shift $X\ket j=\ket{j+1}$
modulo five and $Z\ket j=\ee^{2\pi\ii j/5}\ket j$. Assign $Z$ and
$XZ^a$, $0\le a<5$, to the first six labels. Each has fifth power
identity. Their exponent vectors represent the six distinct lines
in $\mathbb F_5^2$, and the normalized trace of a Weyl operator
vanishes off the zero vector. For different labels the trace of
the two powers thus vanishes unless both exponents are zero. For
the same label it vanishes unless their sum is zero, since the sum
has modulus at most four. Give the remaining labels independent
uniform fifth roots of unity as scalar operators, using classical
blocks. Taking the weighted direct sum with the realization of $x'$
and smoothly interpolating the frames gives one composable process
matching every three-intervention record on the table.

Purify the block weights with orthogonal environment flags.
In any positive-weight five-dimensional block the first six
single-flip paths have Gram proportional to $\Id_6$, so their
normalized auxiliary state has partial-transpose trace norm at
least $6/5$ by Eq.~\eqref{eq:path-bound}. The total path Gram is
invertible. Its orthonormalization applies an invertible filter on
the label space in each block. After partial transposition this is
still an invertible congruence and preserves a negative eigenvalue.
Tracing out the memory leaves orthogonal flag blocks, so the full
state has negative partial transpose as claimed.

\section{Periodic pulses and the intervention budget}
\label{app:pulses}

\subsection{Binary Walsh pulses}
\label{app:pulse}

We first construct a common simulator for the complete restricted
interface. We then compare the information available from its
three-intervention statistics with the conditional states that can be
reconstructed using a fourth intervention.

\subsubsection{A smooth phase path and its truncations}

Let $x=(x_1,x_2,\ldots)$ be independent fair bits. Write the binary digits
of $j$ as $j_k$ and define $\chi_j(x)=(-1)^{\sum_kj_k x_k}$. Then
$\chi_0=1$ and $\chi_j\chi_l=\chi_{j\oplus l}$, where $\oplus$ is
bitwise addition modulo two. Each nonconstant character has mean zero.
Expanding $(1+s\chi_j)(1+t\chi_l)/4$ for $s,t\in\{\pm1\}$ shows that
any two distinct nonconstant characters are independent.

Choose consecutive disjoint intervals $I_j=(b_j,b_j+w_j)$ starting at
$b_1=P/8$ with $w_j=c_\nu Pj^{-\nu}$ and $\sum_jw_j=P/8$.
Choose a smooth $0\le\psi\le1$ supported in $(0,1)$ and equal to one on
$[1/4,3/4]$. For $0\le t\le P$, let
\begin{equation}
 g(t,x)=\sum_{j\ge1} a_j\psi((t-b_j)/w_j)\chi_j(x),
 \qquad a_j=a_0(j+1)^{-j},
 \label{eq:pulse-path}
\end{equation}
and extend periodically. For any derivative order $k$, the sum of the
bounds $a_j w_j^{-k}\|\psi^{(k)}\|_\infty$ is finite. Thus $g$ is smooth
uniformly in $x$, including at the accumulation point of the pulses.
The Hamiltonian is $\partial_t g(t,x) Z/2$ and the initial qubit state
is fixed independently of $x$. Trajectory averaging gives a regular
cPT with the point pairing of Proposition~\ref{prop:point}.

Write $\Upsilon^{<m}$ for the truncation that keeps $j<m$. Use the same
bits in the full and truncated processes. On a trajectory, the diamond
norm difference between two interval propagations is bounded by the
integral of $|\partial_t(g-g^{<m})|$ over that interval. Telescoping the
propagations and contracting under each common instrument bounds the
record distance by the integral over the run. With adaptive times one
can replace each propagation in succession, weighting its interval
bound by the law of the common target prefix. The sum then averages the
integrals over consecutive intervals of a target run and obeys the same
bound. In particular,
\begin{equation}
 \operatorname{dist}_{2P}(\Upsilon,\Upsilon^{<m})
 \le 2\|\psi'\|_1\sum_{j\ge m}a_j\le C a_m,
 \label{eq:pulse-tail}
\end{equation}
using $a_{j+1}/a_j\le 1/(j+2)$. The bit values are the correlations
retained by this process. The tiny amplitudes of later pulses control
how strongly the later characters affect any record.

\subsubsection{One realization for all three-intervention tests}

In the classical model let $V_t$ multiply by $\ee^{\ii g(t,x)}$.
The trajectory propagator agrees, up to a common scalar phase, with
the propagator from the controlled frame
$D_t=|0\rangle\langle0|\otimes I+|1\rangle\langle1|\otimes V_t$.
In this frame a system operation block $K_{ab}$ is accompanied by
$V_t^{b-a}$, where $a,b\in\{0,1\}$ are output and input system indices.
This also holds for blocks acting on local ancillary registers.
At the endpoints and cut $V_t=I$.

For a power of two $D$, choose the $D^2-1$ nonidentity Hermitian Pauli
strings $C_j$ on $\log_2 D$ qubits. They obey
$C_j^2=I$, $\Tr C_j=0$, and $\Tr(C_jC_l)/D=\delta_{jl}$.
Use the same controlled frame for the simulator, replacing $V_t$ on
pulse $j<D^2$ by
$U_t=\exp[\ii a_j\psi((t-b_j)/w_j)C_j]$, and setting $U_t=I$
elsewhere. Extend periodically. The joint unitary between any two
times is the product of the final frame and the adjoint of the
initial frame. It is continuous and obeys the two-parameter
composition law. Initialize the memory at $I/D$ and the system at
its target initial state.

A fixed branch with up to two variable times $s\le t$ has a forward
and backward path expansion. The memory coefficient of a path pair
is, with exponents $a,a',b,b'\in\{-1,0,1\}$,
\begin{equation}
 \frac1D\Tr(U_t^b U_s^a U_s^{-a'} U_t^{-b'})
 =\frac1D\Tr(U_s^{a-a'}U_t^{b-b'}).
 \label{eq:pulse-pauli}
\end{equation}
Initial and final traces, together with the cut operation at $U_P=I$,
introduce no further operators on memory. For distinct retained
pulses $j,l$, the coefficient is
$\Tr(\ee^{\ii A C_j}\ee^{\ii B C_l})/D=\cos A\cos B$, with $A,B$
the pulse phases times the exponent differences. This equals the
classical coefficient by pairwise independence. On the same pulse
label, the exponents add and both models give $\cos(A+B)$. At zero
phase a factor is just the identity. This equality holds term by term
for arbitrary local Kraus blocks, on either side of the cut or across
it. A branch fixes its own operation choices and times. Thus the same
calculation gives equal branch weights under feedback and hence equal
record laws after summing or integrating branches. The model realizes
all three-intervention statistics of $\Upsilon^{<D^2}$.

Choose the largest power of two $D\le d_0$. The per-run gap to this
candidate is at most $C a_{D^2}$ by Eq.~\eqref{eq:pulse-tail}. The
coupling argument for Eq.~\eqref{eq:sample-lower} requires
$S C a_{D^2}\ge 1-2\alpha$, even under adaptation across runs. It gives
$\log S_{*,3}^{\rm pulse}=\Omega(d_0^2\log(d_0+1))$. The dimension
$D$ is effective over this interface because its operator space can
supply $D^2-1$ traceless, pairwise orthogonal directions.

For a matching certificate set $q=d_0^2+1$. Choose the centers of the
first $q-1$ flat tops and a reference time in the zero-phase interval.
Use these labels on each side, shifting the future times by $P$.
Prepare the qubit along $+X$ at a past label. At the cut perform a Ramsey
readout followed by re-preparation along $+X$, and at the future label
perform a second Ramsey readout. Randomizing the $X$ and $Y$ bases
and multiplying the signed outcome by $2$ or $-2\ii$, respectively,
gives conditional expectation $\ee^{-\ii\varphi}$ for accumulated
phase $\varphi$. The product of the two encodings has expectation
$K_{jl}=\mathbb E F_j\overline{F_l}$ with $F_0=1$ and
$F_j=\ee^{\ii a_j\chi_j}$. The product has modulus at most four.
For any candidate this matrix has rank at most $d^2$ by the reset
factorization, extended complex linearly to the two readout bases.

Expand $F_j$ in the orthonormal basis $1,\chi_1,\ldots,\chi_{q-1}$.
The resulting coefficient matrix $G$ satisfies $K=GG^\dagger$.
The inverse is given row by row by $1=F_0$ and
$\chi_j=(F_j-\cos(a_j)F_0)/(\ii\sin a_j)$. Thus
$\|G^{-1}\|_{\rm HS}^2\le1+2(q-1)/\sin^2 a_{q-1}$, and
$\lambda_{\min}(K)\ge\kappa=c\sin^2(a_{q-1})/q$ for an absolute
$c>0$. Estimate each entry to absolute accuracy $\kappa/(4q)$.
The resulting operator norm error is at most $\kappa/4$, so a
smallest singular value exceeding $\kappa/2$ rejects dimension $d_0$.
Hoeffding's inequality on the real and imaginary parts and a union
bound give $O(q^4\kappa^{-2}\log(q/\alpha))$ sufficient runs.
Taking logarithms gives $O(d_0^2\log(d_0+1))$. Perturbing each time
within its flat top leaves the target matrix unchanged and preserves
the common cut factorization of every candidate.

\subsubsection{Four interventions test conditional program states}

For the necessary bound valid at any budget, take $m'$ to be the
largest power of two at most $d_0$. The first $m'-1$ characters depend
only on the first $\log_2 m'$ bits. An $m'$-dimensional classical
register realizes $\Upsilon^{<m'}$ for all point instruments. Equations
\eqref{eq:pulse-tail} and \eqref{eq:sample-lower} therefore give
$\log S_{*,n}^{\rm pulse}=\Omega(d_0\log(d_0+1))$.

For sufficiency take $m$ to be the smallest power of two strictly
larger than $2d_0$. Use the first $m-1$ flat tops and the zero-phase
label. In the past, flip once at the selected label and at the cut
record a specified $Z$ outcome before resetting the system. Select
this outcome opposite to a target initial $Z$ eigenstate of population
$p\ge1/2$. The accepted target amplitudes are then proportional to
$f_0=1$ and $f_j=\cos a_j+\ii s\sin a_j\chi_j$, with a common
prefactor of modulus $\sqrt p$ and $s\in\{-1,1\}$ fixed by the
selected outcome. Indeed, the accumulated phases before and after
the flip have opposite signs and their endpoints at $0,P$ have
zero phase. This branch selects a single initial eigenstate
component even for a coherent initial state.

For each possible first $\log_2m$-bit string $y$, Walsh inversion gives
\begin{multline}
 h_y(x)=\frac1m\left[f_0+\sum_{j=1}^{m-1}\chi_j(y)
       \frac{f_j-\cos(a_j)f_0}{\ii s\sin(a_j)}\right] \\
 =\begin{cases}1,&x_{1:\log_2m}=y,\\0,&\text{otherwise}.\end{cases}
 \label{eq:pulse-walsh}
\end{multline}
The equality follows by expanding the product over bit positions of
$1+(-1)^{x_k+y_k}$. Write $h_y=\sum_j b_{yj}f_j$ and
$\|b_y\|_1\le B=1+2/\sin a_{m-1}$.

The experiment obtains the quadratic forms of these amplitudes using
the two-path interference construction of
Appendix~\ref{app:reconstruct}. More explicitly, dilate the candidate's
past propagation on a common refinement of the past labels and
purify its initial state. Let $u_j$ be the accepted vector in $M E$
for a flip at $j$, where $E$ contains the discarded environments.
The two branches of a past reference qubit control the flips at
$j$ and $l$. Measuring the reference in $X$ and $Y$ at the cut,
jointly with the specified system outcome, gives the real and
imaginary parts of the pair block
$\Tr_E|u_j\rangle\langle u_l|$ paired with the specified future effect.
The diagonal is obtained from a single flip. Inserting identities
at unused labels makes the dilation common for all path pairs. Thus
these data reconstruct pairs with the positive operator
\begin{equation}
 X_y=\Tr_E\left|\sum_j b_{yj}u_j\right\rangle
                  \left\langle\sum_j b_{yj}u_j\right| .
 \label{eq:pulse-program}
\end{equation}
The reconstruction of the all-outcome event yields $T_y=\Tr X_y$,
which equals $p/m$ for the target by Eq.~\eqref{eq:pulse-walsh}.
No reference or recorded control information enters the future side.

At the cut prepare the same Bell input for every program. At future
label $j>0$ test the ideal Choi projection for
$\exp[-\ii a_j\chi_j(y)Z/2]$. The ideal measurement setting can be
chosen independently of the past interference setting. The quadratic
reconstruction of the complementary event yields $L_{yj}$, zero in
the target. For a candidate with $T_y>0$, $L_{yj}/T_y=e_{yj}$ is the
Choi loss of program state $\sigma_y=X_y/T_y$. Both programs in a
pair are tested at a common future time. For $y\ne y'$ take a
single-bit character $j$ on which the labels differ. Applying
Eq.~\eqref{eq:program-overlap} to the common processor at this time and
averaging over pure-state decompositions gives
\begin{equation}
 \Tr(\sigma_y\sigma_{y'})\sin^2 a_j\le8(e_{yj}+e_{y'j}).
\end{equation}
If all losses are at most $\eta_m=\sin^2(a_{m-1})/(16m)$, the
pairwise overlaps are at most $1/m$. The average program has purity
less than $2/m$, since each diagonal purity is at most one. Its
purity is at least $1/d$. This excludes $d\le d_0$ by the choice
of $m$.

It suffices to estimate each raw complex statistic to accuracy
$\tau=\eta_m/(32m B^2)$. Indeed each reconstruction error is at most
$B^2\tau$ by the coefficient bound. Reject when all
$\widehat T_y\ge1/(4m)$ and all
$\widehat L_{yj}\le\eta_m/(16m)$, taking real parts in the
reconstructed estimates. These inequalities hold on the uniform
accuracy event for the target. For a candidate that passes on the
same event, $T_y\ge1/(8m)$ and $L_{yj}\le3\eta_m/(32m)$, which
imply the excluded overlap bound. There are at most $O(m^4)$ raw
settings, with bounded observations. Hoeffding's inequality and
a union bound give $O(m^4\tau^{-2}\log(m/\alpha))$ independent
runs, whose logarithm is $O(m\log(m+1))$. Each run uses at most
two past control times, the cut, and one future readout. This
completes the sample separation. The extra time permits measurement
of interference in the past while the future measurement distinguishes
programs by the channels they induce.

\subsubsection{Timing tolerance}

\begin{proposition}[Timing for the pulse separation]
\label{cor:pulse-time}
Let $\delta_{*,n}^{\rm pulse}$ be the supremum of deviations for
which certification is possible against all allowed repeatable clocks.
Then
\begin{equation}
 \delta_{*,n}^{\rm pulse}=
 \begin{cases}
  \Theta(P/(d_0+1)^{2\nu}), & n=3,\\
  \Theta(P/(d_0+1)^{\nu}), & n\ge4 .
 \end{cases}
\end{equation}
With a sufficiently small fixed prefactor in each order, the sufficient
sample order of Theorem~\ref{thm:pulse} remains valid.
\end{proposition}

For sufficiency keep each label at least the allowed deviation from
the boundary of its flat top. The Ramsey test uses the first $d_0^2$
pulses, and the four-intervention test uses the first $m-1=O(d_0+1)$.
The minimum center-to-edge margins are $w_{d_0^2}/4$ and $w_{m-1}/4$,
respectively. The zero-phase reference has a fixed open interval.
For every candidate, repeating the same label supplies the same
actual time to the corresponding factorization or common dilation.
The estimated target values and the dimension arguments therefore
remain valid.

For necessity map nominal times in pulses $j\ge k$ to their nearest
pulse endpoint. Leave the remaining times and the cut fixed and repeat
the map on both periods. This is a nondecreasing clock of maximal
deviation $w_k/2$. Coalescing times keeps the prescribed order of
instrument operations. The phase path at each realized time now
agrees with that of $\Upsilon^{<k}$. The controlled-frame expansion
gives identical records under this shared clock. For three
interventions choose $k=D^2$ and the Pauli simulator. For general
budgets choose $k=m'$ and the classical register. No sample size can
separate the resulting equal record laws, even with the time stamps
available. The timing orders follow from the widths of the highest-index
pulses each certificate resolves.

\subsubsection{Exact control on a phase plateau}

\begin{proposition}[Finite pulses on phase plateaus]
\label{prop:plateau-control}
For Eq.~\eqref{eq:pulse-path}, a local instrument implemented by
Eq.~\eqref{eq:control-shape} inside a phase plateau gives exactly
the point-instrument record law on the target. This holds jointly
for ordered pulses in their respective plateaus and in intervals
of zero phase.
\end{proposition}

On $[b_j+w_j/4,b_j+3w_j/4]$ the accumulated phase equals
$a_j\chi_j(x)$ for every latent string $x$. Its derivative vanishes
there. The preceding phase is retained, and the entire propagation
during a control pulse is the prescribed local unitary. The same
argument applies around the reset at $P$ and the zero-phase
reference. Composing on each trajectory and averaging proves the
claim. Coincident controls can be composed within one plateau.
A shifted center leaves the full pulse inside the plateau under
Eq.~\eqref{eq:plateau-margin}.

For the three- and four-intervention target experiments above,
the narrowest addressed widths are $w_{d_0^2}$ and $w_{m-1}$,
respectively. With a sufficiently small clock error relative to
these widths, one can therefore use common control durations of
order $P/(d_0+1)^{2\nu}$ and $P/(d_0+1)^\nu$, respectively.
These are sufficient durations for the stated control shapes.
The exact equality uses the flat phase of the target throughout
each control interval.

\subsection{Finite-field pulses}
\label{app:field-pulses}

The finite-field extension replaces the Pauli trace identities
by Weyl trace identities. The plateaus first resolve the phase
values on each line; interference then reconstructs the
conditioned states for complete latent labels.

Enumerate the projective lines of finitely supported vectors over
$\mathbb F_p$ by the position of their last nonzero coordinate. Write
$\ell_j(x)$ for the dot product of the $j$th representative with the
uniform latent vector $x$. Repeat the same disjoint pulse windows
$(b_j,b_j+w_j)$ in both periods, all within a subinterval of
length less than $P/4$ in each period. Take the widths and amplitudes nonincreasing,
$0<a_j\le1/4$, and $\sum_j a_jw_j^{-s}<\infty$ for every fixed
nonnegative integer $s$. The phase in that window is
$a_j\psi_p((t-b_j)/w_j)H(\ell_j(x))$, where $H(b)=b/(p-1)$ for
the integer representatives and $0\le\psi_p\le1$ is smooth, zero outside
$(0,1)$, with plateaus at $s/(p-1)$ for $s=1,\ldots,p-1$. Each
plateau has a fixed positive relative width. Outside the windows the
phase is zero. The summability assumption gives uniform convergence of
every derivative of the phase path, including at accumulation points.
Averaging the resulting trajectory probabilities defines a regular cPT.

\subsubsection{Common three-intervention simulator}

For the truncation to $M_k$, embed $\mathbb F_p^k$ linearly in
$\mathbb F_p^{2r}$ with $r=\lceil k/2\rceil$. On $r$ $p$-level
registers, let $W_\lambda$ be the Weyl unitary with index
$\lambda=(a,b)$; it translates the basis label by $a$ and multiplies
it by $\exp(2\pi\ii b\cdot x/p)$. Choose its scalar phase so that
$W_\lambda^p=\Id$. A nontrivial power has zero trace because it
either shifts basis labels or sums a nontrivial character. For
noncollinear indices, a product of powers has zero trace unless both
powers are trivial: its index is their linear combination. Fourier
inversion gives uniform marginal spectral weights and a product
of marginal weights for the trace of any two distinct projective
spectral projections.

Replace $H(\ell_j)$ by the Hermitian spectral function $C_j$ having
value $H(b)$ on the eigenvalue $\exp(2\pi\ii b/p)$ of the Weyl operator
for line $j$. Set $U_t=\exp[\ii a_j\psi_p((t-b_j)/w_j)C_j]$ in
its window and $U_t=\Id$ elsewhere, and use the maximally mixed
$p^r$-dimensional register. Joint propagation is the product of
controlled frames at interval endpoints, as in
Appendix~\ref{app:pulse}. Excluding the compulsory cut, there are at
most two free labels $s,t$. Expansion of each fixed branch in the qubit
basis gives normalized traces of the form
\[
 \tau(U_t^{b}U_s^{a}U_s^{-a'}U_t^{-b'})
   =\tau(U_s^{a-a'}U_t^{b-b'}).
\]
For different lines the two-factor trace rule agrees with the
independent classical marginals. For the same line the two functions
of one Hermitian operator multiply, giving the classical single-variable
average. The expansion works with both labels on the same side and
with either occurrence of a repeated pulse. Local references only change
the coefficients of the system paths. On a fixed adaptive branch the
settings are fixed, so branchwise equality implies equality of the
complete adaptive records.

For exact dimensions, the $p-1$ plateau functions on one line,
together with the constant, are the rows of a Vandermonde matrix
$z_b^s$, $s=0,\ldots,p-1$, at
$z_b=\exp[\ii a_jH(b)/(p-1)]$. They span all functions on that line.
Across the first $M_k$ lines, the resulting characters span all
functions on $\mathbb F_p^k$. A cross-cut Ramsey Gram matrix of these
functions has rank $p^k$ at exact timing. The cut bound therefore
requires $d^2\ge p^k$; for a register of classical states it
requires $d\ge p^k$. This gives the claimed exact three-intervention
interval and the matching value at even $k$.

\subsubsection{Positive programs and the four-intervention dimension}

On each line the inverse Vandermonde coefficients for a function of
modulus at most one have sum of absolute values at most
$C_p a_j^{-(p-1)}$. To see this, each Lagrange denominator contains
$p-1$ factors of magnitude at least $c_p a_j$, and each numerator
has bounded coefficient sum since the nodes lie on the unit circle.
Use these coefficients to synthesize the characters from past
single-flip amplitudes (the complex sign may be reversed, depending
on the accepted cut population). Fourier inversion over $\mathbb F_p^k$
then gives every indicator $1_{\{x_{1:k}=y\}}$ as a combination
of amplitudes with coefficient norm at most
$B=C_pa_{M_k}^{-(p-1)}$: the factor $p^{-k}$ averages the coefficient
bounds of the $p^k$ characters.

Let $m=p^k$. The two-path construction in
Eq.~\eqref{eq:pulse-program} yields positive programs on the same
physical memory of any candidate. The target program weights are
$p_{\rm in}/m$ with accepted initial population $p_{\rm in}\ge1/2$.
For any two different labels, one of the coordinate forms takes
different values. Its highest plateau separates the two target
rotation angles by at least $a_{M_k}/(p-1)$. The corresponding Choi
loss is zero for either target program. The future experiment can
choose its label and a fixed informationally complete measurement
independently of the past setting, then compute each ideal Choi loss
from the same data in postprocessing. At exact agreement, the program
overlap bound in Eq.~\eqref{eq:program-overlap} implies orthogonal
support for every pair of normalized programs. Thus $d\ge m$;
storing the $m$ latent labels realizes the truncation at any budget.

For a robust version, estimate all raw coordinates to accuracy
$\tau=c_pa_{M_k}^2/(m^2 B^2)$. The quadratic reconstructions amplify
each coordinate error by at most $B^2$. A candidate consistent
with target data to this accuracy must have program weights at least
$1/(4m)$ and normalized Choi losses at most $C mB^2\tau$ at the
selected plateaus. The overlap bound then makes every pairwise
overlap at most $1/m$ for sufficiently small $c_p$. The arithmetic
mean of the $m$ normalized programs has purity at most
$1/m+(m-1)/m^2<2/m$. Since any $d$-dimensional density matrix has
purity at least $1/d$, choosing $m$ the smallest power of $p$ strictly
above $2d_0$ gives exclusion. The number of raw settings is polynomial
in $m$ (pairs of past labels, one future label, and fixed-dimensional
readout). Hoeffding estimates and the union bound therefore give
$\log S_{*,n}=O_{p,\alpha}(\Phi(M_k)+\log m)$ at $n\ge4$.

\subsubsection{Tail and timing comparisons}

The two dimension tests resolve different numbers of pulse lines.
We now track the smallest phase signal and the narrowest plateau
needed at each budget. For a three-intervention sufficient test take $R=d_0^2+1$ labels:
one zero reference and the highest plateau of the first $R-1$ lines.
For $F_j=\exp[\ii a_j H(\ell_j)]$ the centered functions are mutually
orthogonal and have variance at least $c_pa_j^2$, as is seen by
retaining the extremal pair of field values in the variance sum.
Subtracting means and dividing by standard deviations
orthonormalizes the $R$ functions, using a matrix of squared operator
norm at most $C_pR/a_{R-1}^2$. Their Ramsey Gram matrix thus has
minimum eigenvalue at least $c_pa_{R-1}^2/R$. Estimating each matrix
entry to accuracy $c'_pa_{R-1}^2/R^2$ separates it from all candidate
matrices of rank at most $d_0^2$ and gives log sample cost
$O_{p,\alpha}(\Phi(R-1)+\log R)$. In either budget the required
plateau centers have margins of order the smallest tested width.
Independent clock shifts on the two sides within these margins
leave target statistics, and hence these bounds, unchanged.

For necessity use the largest $D=p^r\le d_0$. The common Weyl register
matches the truncation to $M_{2r}$ at budget three; the $D$-state
classical register matches the truncation to $M_r$ at any budget.
If $j_0$ is the first omitted line, the phase error at any point is
at most $a_{j_0}$. For a shared latent path, replacing each free
propagation in its trajectory by the truncated one changes the
full one-run record by at most $C_n a_{j_0}$ in total variation,
by channel telescoping with retained outcomes. Averaging and comparing
successive conditional laws gives $S_{*,n}\ge c_{n,\alpha}/a_{j_0}$
even with adaptive settings. Alternatively, a common time map can
round every point in each omitted window to its nearer endpoint.
This map preserves order, moves labels by at most $w_{j_0}/2$, and
sets the omitted phases to zero at every accessed point. Under it
no finite sample can discriminate the two processes. Since the
respective omitted indices are of order $d_0^2$ and $d_0$, the envelope
assumptions give Eq.~\eqref{eq:field-pulse-laws}. The same calculation
shows why the timing scale and the sample exponent can be varied
independently by changing the widths and the amplitude tail.

\subsection{Predicting pulse records at exact timing}
\label{app:pulse-cost}

The phase from a past plateau to the reset is $-g_j$, while
the phase from the reset to the matching future plateau is
$g_j$, where $g_j$ is the phase at that plateau. Conjugate the
past Ramsey mean by reversing the sign of its $Y$ readout.
Both sides then probe the same function of the latent label.
For the finite-field truncation, complex Ramsey means from the
$p-1$ plateaus and the constant function give a Vandermonde
system on the $p$ distinct phase values of each line. The
nonconstant characters obtained on all lines, together with
the constant, span the functions on the first $k$ digits.
Both laboratories have these functions, so their pairing has
rank $p^k$. The classical label supplies the upper bound.
The same reasoning for two distinct signs gives rank two for
the binary echo when both sides resolve the sign.

For the infinite pulse trains use a single plateau or the pulse
center. The conditional $Y$ mean on line $j$ is
$\sin(a_jH(\ell_j(x)))$ or $\chi_j(x)\sin a_j$ for Walsh.
Subtract its mean and divide by two, implemented by local
randomization of the sign. The resulting signs are fair and
their variance of the conditional mean is at least $c_p a_j^2$
since sine has derivative bounded below on the phase range.
Pairwise independence of distinct lines gives a diagonal
correlation matrix on $m$ labels. The cube bound therefore gives
\[
 (\ln2) I(H:Q)\ge
 m[\ell/2-\log m-2\Phi(m)-O_p(1)] .
\]
Take $m$ a sufficiently small constant times $\ell^{1/\beta}$
for the stretched exponential or $\ell/\log\ell$ for Walsh.

For the upper bound keep the first $k$ digits as a latent
variable $V$, ending at $M_k$ lines ($M_k=2^k-1$ for Walsh).
Write $x$ for the full digit sequence. Given the preceding
digits, varying digit $l$ changes a past record law in TV by at
most $C_p\sum_{j>M_{l-1}}a_j$, by coupling later digits and
integrating the phase derivative over the pulses as in
Eq.~\eqref{eq:pulse-tail}. This bound is independent of widths.
For $p$ possible letters with pairwise TV at most $u$ the common
part of their laws has mass at least $1-(p-1)u$, by taking the
minimum density. Revealing the flag for the residual part bounds
the information by $(p-1)u\log_2 p$. The chain rule over digits
therefore bounds $I(H;x\mid V)$ by
$C'_p\sum_{l>k}\sum_{j>M_{l-1}}a_j$. Finite prefixes increase
to the full information by convergence of relative entropy on
generating partitions. For the two stated envelopes this sum
is below $\eta/2$ when $M_k$ first exceeds a sufficiently large
constant times the respective scale for $m$ above. Then
$p^k=O_p(m)$. Round the posterior on $V$ to step $\eta^2/p^k$
per coordinate. Its entropy cost is $O_p(m\ell)$ and the
within-cell entropy error is $o(\eta)$ by finite-alphabet
continuity. As in Appendix~\ref{app:full-prediction},
$I(H;F\mid Q)\le I(H;V\mid Q)+I(H;x\mid V)$.
This proves both orders.

For the general smooth envelopes of
Theorem~\ref{thm:field-pulses}, write
$N(x)=\#\{j:\Phi(j)\le x\}$. The same bounds imply
\[
 c\ell N(c\ell)\le\mathcal R_\alpha(\eta)
 \le C\ell[1+N(4\ell)]
\]
for small fixed $c>0$ and large $\ell$. In the lower bound
use $\log(m+1)=O(\Phi(m))$. For the upper bound stop at the
first complete block containing $N(4\ell)$ lines. Each omitted
$a_j$ is at most $\eta^4$. Since $w_j=O(1/j)$, smoothness
summability gives $\sum_j j\sqrt{a_j}<\infty$ by
Cauchy--Schwarz. The double tail in the digit argument is
therefore $O(\eta^2)$, using $a_j\le\eta^2\sqrt{a_j}$ and
counting each omitted index at most $O(j)$ times.
When $N(2x)=O(N(x))$ this gives the matching order
$\Theta(\ell N(\ell))$.

\subsection{Sample cost and timing for grouped widths}
\label{app:pulse-tradeoff}

Grouping the widths aligns the first pulse that can be omitted
by a small simulator with the narrowest pulses needed by the
tests. We use this alignment to bound the accessible phase on
both sides of the sample--timing law.

Use the pulse placement of Appendix~\ref{app:pulse}, with
$w_j=c_\nu P4^{-\nu\lfloor\log_4 j\rfloor}$ and $c_\nu$ chosen so
that the widths sum to $P/8$. Use the smooth profile of
Theorem~\ref{thm:pulse-tradeoff}, strictly positive on $(0,1)$
and zero on its complement. Thus pulse $j$ has full support
$[b_j,b_j+w_j]$. Since
$\sum_j a_jw_j^{-s}<\infty$ at every fixed derivative order $s$,
grouping the widths preserves smoothness.

\subsubsection{A common clock and simulator}

Delete pulses $j\ge k$. For an omitted pulse with center
$c_j=b_j+w_j/2$ and $\delta<w_j/2$, send
$(c_j-\delta,c_j]$ to $c_j-\delta$ and
$(c_j,c_j+\delta)$ to $c_j+\delta$. When $\delta\ge w_j/2$,
send the entire open pulse to its nearer pulse endpoint, with ties
sent to the left. Keep all other labels fixed and use this map in
both periods. It is nondecreasing and the displacement is at most
$\delta$. In a partially erased pulse, every realized label is at
least $\delta$ from its center, so the remaining phase amplitude is
at most $a_j\psi(1/2-\delta/w_j)$. Since $a_j\le a_k$ and
$w_j\le w_k$ for $j\ge k$, the total phase discrepancy at any
accessed label is at most $a_kR(\delta)$ for $\delta<\delta_*$.
At $\delta\ge\delta_*$ every omitted pulse is erased. Both
hypotheses can use the same map and therefore give the same time stamps.

The $D$-dimensional Pauli model of Appendix~\ref{app:pulse} reproduces
the truncation when $k=D^2$ and $n=3$; the $D$-label classical register
does so for $k=D$ and any budget. At and above the threshold, this
proves equality for every allowed protocol. Below the threshold,
use a common latent path to compare full and truncated trajectories
in the controlled frame. At a free label, replacing the frame before
and after a dilated point instrument changes its isometry by at most
$2a_kR(\delta)$ in operator norm. In the dilation, adaptive choices
are block diagonal on the saved records, so the bound holds on every
branch. Telescoping and projecting onto the final outcome records gives
a per-run squared Hellinger distance at most
$2(n-1)^2[a_kR(\delta)]^2$, with the convention
$H^2(p,q)=1-\int\sqrt{\dd p\,\dd q}$. Including the common latent
path first and then discarding it cannot increase this distance.
If the per-run squared distance is at most $u$ for every common
history, integrating out the last run bounds the joint affinity
below by $1-u$ times the preceding affinity. Iteration gives
$H_S^2\le1-(1-u)^S\le Su$ even with sequential design.
Since total variation must be
at least $1-2\alpha$, it follows that
\begin{equation}
 S_{*,n}\ge c_{n,\alpha}[a_kR(\delta)]^{-2}.
 \label{eq:grouped-lower}
\end{equation}

\subsubsection{Three-intervention test}

Take $q=d_0^2+1$ labels on each side: the first $q-1$ pulse centers
and a zero-phase reference farther than $w_1/2$ from the pulse train.
Since $D^2\le d_0^2<4D^2$, $w_{q-1}=w_{D^2}$. The actual angles at
the centers lie in $[b,a_j]$ on each side, where
$b=a_{q-1}R(\delta)>0$. The two families of Ramsey functions have
$F_0^\pm=1$ and
$F_j^\pm=\cos\beta_j^\pm+\ii\sin\beta_j^\pm\,\chi_j$ with
$\beta_j^\pm\ge b$. In the orthonormal Walsh basis their coefficient
matrices $G_\pm$ therefore have inverses of norm at most
$C\sqrt q/b$: solve each row for $\chi_j$ by subtracting its constant
part and dividing by $\ii\sin\beta_j^\pm$. The cross-cut matrix
$G_-G_+^\dagger$ has smallest singular value at least $c b^2/q$,
even for different offsets on its two sides. Entrywise estimation
to accuracy $c'b^2/q^2$ separates this matrix from the rank-$d_0^2$
candidate class. Estimating the $q^2$ entries gives a sufficient cost
$C q^6 b^{-4}\log(Cq/\alpha)$.

\subsubsection{Four-intervention test with unknown offsets}

Use $m=2D>d_0$, so that $w_{m-1}=w_D$, and write
$b=a_{m-1}R(\delta)$. For the first $m-1$ centers, calibrate the
past and future responses separately. Each angle $\beta_j^\pm$ is
in $[b,a_j]$. An $X$-Ramsey measurement of the corresponding
one-sided interval has mean $\cos\beta_j^\pm$ in the target;
the cut supplies either its readout or its preparation. Clip each
empirical mean to $[\cos a_j,\cos b]$ and invert the cosine.
Since the inverse has derivative bounded by $C/b$ on this interval,
accuracy $c b\Delta$ for the means gives estimates
$\widehat\beta_j^\pm$ accurate to $\Delta$ for the target. Under any
candidate the clipping still keeps the estimates in $[b,a_j]$.

Let $h_y$ be the indicator of a latent label $y$, synthesized by
Eq.~\eqref{eq:pulse-walsh} with the actual past angles. Using the
estimated angles in the coefficients gives $\widehat h_y$ on the
target paths. The derivatives of $\cot\beta$ and $1/\sin\beta$ are
bounded by $C/b^2$, and the Walsh inversion includes a factor $1/m$.
Consequently the coefficient norm is at most $C/b$ and
$\|\widehat h_y-h_y\|_\infty\le C\Delta/b^2$.
For a general candidate the same coefficients, applied to the common
past dilation, give the positive programs of
Eq.~\eqref{eq:pulse-program}. Their weights are $T_y$.
At a future label $j$ measure a fixed informationally complete
POVM on the output and Bell reference, independently of the past
settings. Postprocess the same data using the ideal Choi projection
at angle $\widehat\beta_j^+\chi_j(y)$ to obtain the joint loss
$L_{yj}$. This test does not feed the past label $y$ into the future.

Set $\eta=c_0 b^2/m^2$ and
$\Delta=c_1 b^2\sqrt{\eta/m}$ with sufficiently small constants.
On the target, $\|h_y\|_2=m^{-1/2}$ yields $T_y\ge1/(3m)$
after calibration. The norm of the Choi failure amplitude is at
most $C(\Delta/b^2+\Delta/\sqrt m)$: the first term replaces the
program amplitude by $h_y$, and the second rotates the Choi projector
back to its actual angle on the selected trajectories. Hence
$L_{yj}\le\eta/(64m)$ if $c_1$ is small enough. Estimate the raw
interference and tomography coordinates to accuracy
$c_2\eta b^2/m$ so that the errors in $T_y,L_{yj}$ do not exceed
$\eta/(64m)$, using the squared coefficient bound $C/b^2$.
The test accepts consistency with the target when all estimated
$T_y\ge1/(4m)$ and all estimated $L_{yj}\le\eta/(32m)$.
A candidate passing it on the same concentration event must have
$T_y\ge1/(8m)$ and normalized losses $e_{yj}\le\eta$.

For $y\ne y'$ a single-bit character separates the two specified
future angles, and the sine of their half-difference is at least
$\sin b\ge b/2$. Equation~\eqref{eq:program-overlap} makes the
overlap of their normalized memory programs at most $1/(4m^2)$,
with $c_0$ sufficiently small. Their mean has purity bounded by
$1/m+1/(4m^2)<1/(m-1)\le1/d_0$, ruling out the low-dimensional
class. Calibration uses $O(m(b\Delta)^{-2}\log(m/\alpha))$ runs.
There are at most $O(m^4)$ subsequent settings with bounded raw
scores, giving a combined sufficient bound
$C m^{10}b^{-8}\log(Cm/\alpha)$. Sample splitting makes the
concentration bound uniform conditional on the calibration data.
Taking logarithms of these sufficient estimates and
Eq.~\eqref{eq:grouped-lower} proves Eq.~\eqref{eq:pulse-tradeoff},
because each largest tested index is within a constant factor of $k$.
In particular the surviving phase at the edge enters both estimates,
not just the performance analysis of a particular witness.

\section{Critical exponents for analytic timing experiments}
\label{app:analytic}

\subsection{Critical exponent for a fixed finite design}
\label{app:analytic-design}

The timing constraints are finite-dimensional for a fixed
design. We first use their geometry to obtain the threshold
exponent, then show that its reciprocal gap gives the number
of repetitions needed for that design.

Let $\mathcal X$ be the finite record alphabet, including the sampled
setting. The clock set $T_\delta$ is given by the order, anchor, and
deviation inequalities. Write $p(s)$ for the target record
probabilities and $Q$ for the compact semialgebraic candidate set.
The optimized squared Hellinger gap is
\begin{equation}
 \gamma_{\mathcal D}(\delta)
 =\min_{s\in T_\delta,\;q\in Q}
 \left[1-\sum_{x\in\mathcal X}\sqrt{p_x(s)q_x}\right].
 \label{eq:analytic-gap}
\end{equation}
The target probabilities, restricted to the finitely many compact
ordered timing regions, are definable in the restricted analytic
structure. The nonnegative square root is semialgebraic, including
on zero-probability coordinates. Describing the graph of the
minimum by existence of a minimizing pair and comparison with all
feasible pairs shows that the value function is globally subanalytic
near $\delta_{\mathcal D}$ \cite{boltepuiseux}. A pair attaining zero
at $\delta_{\mathcal D}$ yields vanishing gap from below: contract
the target clock displacements towards zero by
$\delta/\delta_{\mathcal D}$ and keep the candidate fixed.
The one-sided Puiseux expansion of a globally subanalytic
one-variable function then has first nonzero term
$c(\delta_{\mathcal D}-\delta)^\beta$ with $c>0$ and positive rational
$\beta$. If the target has a Hellinger-Lipschitz time bound, the
clock contraction gives $\gamma_{\mathcal D}(\delta)\le
C(\delta_{\mathcal D}-\delta)^2$, hence $\beta\ge2$.

For a fixed error probability $\alpha<1/2$, the minimizing pair in
Eq.~\eqref{eq:analytic-gap} gives the lower bound
$(1-2\alpha)^2/(2\gamma_{\mathcal D})$ on the run count, using the
product Hellinger affinity and the total variation bound. For
sufficiency, the empirical record law $\widehat r$ from $S$ runs
satisfies
\begin{equation}
 \expect_r H^2(\widehat r,r)\le\frac{|\mathcal X|}{2S}.
 \label{eq:finite-hellinger}
\end{equation}
For $r_x>0$, bound the squared difference of the square roots by
$(\widehat r_x-r_x)^2/r_x$ and use the binomial variance. If $r_x=0$,
the coordinate vanishes almost surely. Accept the target if the
empirical law lies within Hellinger distance
$\sqrt{\gamma_{\mathcal D}}/3$ of the target family. The triangle
inequality and Eq.~\eqref{eq:finite-hellinger} bound both errors by
$\alpha$ for $S=O_\alpha(|\mathcal X|/\gamma_{\mathcal D})$.

For the stated examples of candidate classes, assign one unitary
at each node and one initial density operator. The probabilities
are polynomial in their real and imaginary matrix entries, and
the compact constraints are polynomial equalities and inequalities.
Every list of unitary nodes has a smooth joint-unitary interpolation;
coincident realized nodes only restrict the attainable lists and
precise nominal timing realizes the entire list class. The record
image is therefore compact and semialgebraic. For the adjacent
CPTP relaxation use one Choi operator per adjacent interval
instead. For a sinusoidal target, complex time in a bounded
neighborhood leaves the integrands of the phase average uniformly
bounded, which gives the analytic extension on each ordered timing
region. Compactness of the physical endpoint closure alone does not
give the definability needed for this proof.

\subsection{Phase return with an accessible end anchor}
\label{app:analytic-echo}

The anchored test compares a mixed intermediate Choi state
with a pure return at the end. This comparison detects a
small phase through the probability it transfers out of the
ideal Bell state.

Take two half-windows $[0,P]$ and $[P,2P]$, a reset at $P$, and an
accessible fixed end anchor at $2P$. The end readout counts as an
intervention. The random sign $z=\pm1$ is uniform and independent
of the initial system state, and the trajectory phase is
$z\phi(t)$, $\phi(t)=A\sin^m(\pi t/P)$. Let $e=P/2-\delta>0$.
For a $d=1$ candidate, the channel $\Psi$ from the cut to a chosen
intermediate label and the subsequent channel $\Lambda_1$ to the
end must compose. Let $\rho_\Psi$ be the normalized Choi state and
$\Pi_+$ the Bell projector. The direct end success probability is
at most $\lambda_{\max}(\rho_\Psi)$, since
$(\mathrm{id}\otimes\Lambda_1^\dagger)(\Pi_+)$ is positive and has
trace $\Tr[\Lambda_1(\Id)]/2=1$.

In the target, the Choi state at the nominal midpoint $3P/2$ is
diagonal on the two Bell vectors $\Phi^\pm$, with smaller
weight $v=\sin^2(\phi(s)/2)\ge c_{A,m}(e/P)^{2m}$ at every
allowed actual time $s\in[P+e,2P-e]$. The end Choi state is the pure
Bell state. Use a fixed mixture of a Bell-basis readout and the
four projections onto $(\Phi^+\pm\Phi^-)/\sqrt2$ and
$(\Phi^+\pm\ii\Phi^-)/\sqrt2$ at the midpoint, and a Bell test
at the end. There is only one readout in each run. If the squared
Hellinger gap of the mixture is $\gamma<c_0 v$, comparing square
roots with the target weights $1-v\ge 1/2$ and $v$ gives candidate
diagonal entries $a\ge1/4$ and $b\ge v/2$ for sufficiently small
$c_0$. The four coherence tests bound the squared magnitude of the
off-diagonal entry by $C\gamma$, since every setting has fixed
positive weight and its total variation is $O(\sqrt\gamma)$.
Decreasing $c_0$ if necessary gives determinant at least $v/16$
for the two-dimensional compression. Its trace is at most one,
so interlacing gives $\lambda_2(\rho_\Psi)\ge v/16$. The candidate
therefore has end Bell failure probability at least $v/16$.
This outcome has zero probability in the target and contributes
a squared Hellinger gap of order $v$. Thus the mixture separates
uniformly by $c(e/P)^{2m}$ and
Eq.~\eqref{eq:finite-hellinger} gives the sufficient sample order.

For necessity, use a single identity candidate and a common clock.
On either half-window in relative coordinates $x\in[0,P]$, send
$x\le P/2$ to $\max(0,x-\delta)$ and $x>P/2$ to
$\min(P,x+\delta)$. The clock is nondecreasing with deviation
at most $\delta$. Its image lies within $e$ of an anchor when
$\delta<P/2$; at and above $P/2$ it consists entirely of anchors.
Every accessed trajectory phase is thus at most $C(e/P)^m$ in
magnitude below threshold. In the outcome-retaining dilation of
any tester, telescoping at most $n+1$ intervals bounds the
trajectory vector difference by $C_n(e/P)^m$. Projection onto
records and averaging the common sign give squared Hellinger
distance at most $C_n(e/P)^{2m}$ per run; conditional affinity
gives the same bound multiplied by the number of adaptive runs.
This supplies the matching sample lower bound. At and above the
threshold the records are identical, including a common time stamp
if reported. If free labels are required to stay strictly internal,
interpolate the clock toward nominal times with arbitrarily small
positive weight and take the limit at each fixed run count.

For the stationary sinusoid, the intermediate Bell weights are
$[1\pm J_0(B_s)]/2$, with
$B_s=2A|\sin(\pi(s-P)/P)|$ and $A$ its integrated phase amplitude.
For fixed $A>0$, the smaller weight is at least $c_A B_s^2$ on
$0\le B_s\le2A$: the expansion at zero gives the quadratic bound
there, and $|J_0(b)|<1$ for $b>0$ by averaging the nonconstant
unit phasor $\ee^{\ii b\cos\theta}$. Compactness extends the bound
over the fixed interval. The midpoint proof applies with the Bell
vectors exchanged if needed. The end remains a perfect Bell echo.
On the common bad clock, the sinusoidal accumulated phase is of
order at most $e/P$ because it vanishes at each anchor with uniformly
bounded slope. The lower bound therefore matches the upper bound
with exponent two.

\subsection{Open timing windows and the role of initial coherence}
\label{app:open-echo}

Here the free labels are strictly inside the two half-windows;
there is no start or end experiment. Set $h=(P/2-\delta)/P$.
For fixed amplitude $A>0$, the common clock in
Appendix~\ref{app:analytic-echo} already gives nonidentifiability
at $h=0$ and a necessary sample order $h^{-2}$ for every initial
state. We now determine whether the recoverable signal is a
correlation between two weak responses or a return to a pure
state at the cut. The initial state determines which of these
tests sets the optimal cost in the regimes below.

\subsubsection{Two weak responses with no accessible pure-state echo}

Prepare $+X$ at the nominal past midpoint, read $X$ or $Y$ before
reset, and read the matching basis at the future midpoint after
reset to $+X$. The two actual midpoint phases can be written
$x=B\cos\theta$ and $y=C\cos(\theta+\zeta)$, with
$B=2A\sin(a/2)$, $C=2A\sin(b/2)$,
$\zeta=(b-a)/2$, and $a,b\in[2\pi h,2\pi(1-h)]$.
Consistent orientation of the Ramsey signals absorbs the past
phase reversal. Any one-dimensional candidate has zero
cross-cut covariances. For the target,
\begin{align}
 \expect(\sin x\sin y)
 &=\tfrac12 BC\cos\zeta+O[BC(B^2+C^2)],\\
 \operatorname{Cov}(\cos x,\cos y)
 &=\tfrac1{32}B^2C^2\cos 2\zeta
    +O[B^2C^2(B^2+C^2)] .
\end{align}
The first line follows by expanding each sine once. For the second,
center each cosine expansion around its mean; the leading term
uses the covariance of the two squared unit cosines,
$\cos(2\zeta)/8$. If $A$ is sufficiently small and
$|\cos\zeta|\ge 1/2$, the first covariance has magnitude at least
$cBC\ge c_A h^2$. Otherwise $|\cos(2\zeta)|\ge1/2$ and
$2\pi/3<|a-b|<4\pi/3$. The angles cannot then both be within
$\pi/6$ of an endpoint, so at least one of $B,C$ is bounded below
by a positive multiple of $A$, and the other is at least $4Ah$.
The second covariance has magnitude at least $c_A h^2$.
Hoeffding estimates of these two covariances therefore suffice
with $O(h^{-4})$ runs, irrespective of the target initial state.

For necessity, round the past open labels to the nearer of
$2Ph+\nu,P-\nu$ and the relative future labels to the nearer of
$\nu,P-2Ph-\nu$, with $0<\nu\le Ph$ and sufficiently small $h$.
The adjacent gap is $P-2Ph-2\nu$ and the endpoint margin at
most $2Ph+\nu$, so this clock is allowed. We first compare on the
limit table $\nu=0$, reading the past point at the cut before the
reset and the future point at the cut after it. With a diagonal
initial state, each side sees just one active random phase of
amplitude $O_A(h)$. Use the same initial state and, on each active
interval, replace the random rotation by its mean channel.
These two channels are simultaneously realizable by system-only
propagation: their coherence factors $\expect\cos x$ and
$\expect\cos y$ are positive near threshold and are obtained
with nonnegative dephasing rates supported inside the respective
intervals. There is no shared latent label in the candidate.

For a single weak rotation, denote a side's conditional record
law by $p_\theta$ and its average by $\bar p$. The information
quantity
\[
 I(p)=\expect_\theta\sum_{v:\bar p_v>0}
             (p_{\theta,v}-\bar p_v)^2/\bar p_v
\]
is $O_A(h^2)$ uniformly over the local experiment. To see this,
condition on the record before the active interval and write each
subsequent probability as
$\|\cos(x/2)u_v+\sin(x/2)v_v\|^2$, with $u_v$ the output amplitude
for identity and $v_v$ the output with $-\ii Z$ inserted.
Symmetry makes the mixed term vanish on averaging. The mean of
$\cos^2(x/2)$ is bounded below, while
$\sup_\theta\sin^2(x/2)\le C\expect_\theta\sin^2(x/2)$ for a weak
sinusoidal phase (a zero phase is trivial). Thus both the
conditional and identity record probabilities are bounded by
$C\bar p_v$. Replacing the variance center by the identity
probability and applying the norm difference inequality bounds the
sum by a constant times the squared vector difference produced by
the rotation. Summing with the complete local POVM, then averaging
over any prior record, gives $I(p)=O_A(h^2)$.

Conditioned on the settings and hidden angle, the two side records
factorize because no reference or control record crosses the cut.
For their laws $p_\theta,q_\theta$, the full target record is
$\expect_\theta p_\theta\otimes q_\theta$ and the common candidate
has $\bar p\otimes\bar q$. Subtract these products and use
Cauchy--Schwarz on the two centered laws at each joint outcome.
Their squared Hellinger distance is bounded by
$I(p)I(q)/2=O_A(h^4)$. This argument controls rare and zero
probability coordinates as well as the typical records.

For a full-rank initial state $\rho_0$ the same candidate still
works, with an additional estimate on the past marginal. Let
$U_\theta$ be the rotation before the first rounded past label,
$\rho_\theta=U_\theta\rho_0U_\theta^\dagger$, and
$\Delta_\theta=\rho_\theta-\rho_0$. We have
$\|\Delta_\theta\|=O(h)$ and $\|\expect\Delta_\theta\|=O(h^2)$
because the phase has zero mean. For a fixed past branch let
$L_v$ dilate its first operation and $E_v$ denote its later
effect, including the cut effect. Define the input effect
$G_{\theta,v}=T_{\theta,v}^\dagger T_{\theta,v}$ with
$T_{\theta,v}=E_v^{1/2}(U_\theta^\dagger\otimes\Id)L_v$.
Then the true past probability is $\Tr[G_{\theta,v}\rho_\theta]$
and the candidate past marginal is
$r_v=\expect\Tr[G_{\theta,v}\rho_0]$. Writing $G_{{\rm id},v}$
for the identity insertion, the weak-rotation domination above
and the minimum eigenvalue of $\rho_0$ bound the squared
Hilbert--Schmidt norms of $T_{\theta,v}$ and $T_{{\rm id},v}$
by $C_{\rho_0}r_v$. Consequently
\begin{multline*}
 \sum_v\expect\frac{\|G_{\theta,v}-G_{{\rm id},v}\|_1^2}{r_v}
 \\ \le C_{\rho_0}\sum_v\expect
       \|T_{\theta,v}-T_{{\rm id},v}\|_{\rm HS}^2=O(h^2).
\end{multline*}
Terms with $r_v=0$ vanish. The last step sums a complete
subsequent measurement, then a complete first instrument,
on a basis of the input qubit; it is bounded by a constant
times $\expect\|U_\theta-\Id\|^2$ and so does not depend on the
number of records. An unvisited rounded slot can be filled with
identity. Since $\rho_0$ has a positive minimum eigenvalue,
$\rho_\theta$ lies between $(1\pm C_{\rho_0}h)\rho_0$.
This domination and the weak-rotation estimate imply
$I(p)=O(h^2)$ for the true past law. To compare its marginal
with $r$, split $\bar p_v-r_v$ into
$\Tr[G_{{\rm id},v}\expect\Delta_\theta]$ and
$\expect\Tr[(G_{\theta,v}-G_{{\rm id},v})\Delta_\theta]$.
The first term is $O(h^2r_v)$; squaring, dividing by $r_v$,
and summing the second gives $O(h^4)$ by the displayed bound
and $\|\Delta_\theta\|=O(h)$. Thus
$H^2(\bar p,r)=O(h^4)$, and the triangle inequality preserves
the order $O(h^4)$ for the full record.

For positive $\nu$, realize the same mean channels between the
rounded interior points and leave the original reports unchanged.
Replacing the target's propagation times by the limiting table
changes the record Hellinger distance by $O(\nu/P)$ by unitary
telescoping, uniformly in the control branches. Taking
$\nu=o(Ph^2)$ retains the $O(h^4)$ squared bound. Conditional
affinities across runs give the necessary order $h^{-4}$.
All local arguments can first be used on finite partitions of
the outcome measures and then extended by refinement. In
particular, they do not assume an event probability bounded
away from zero.

\subsubsection{Pure initial coherence supplies the cut echo}

Let the target start in $\rho_0=|\psi\rangle\langle\psi|$ with
$v_\psi=1-|\langle\psi|Z|\psi\rangle|^2>0$.
At the nominal past midpoint its unperturbed state is
$\rho_*=(1-b_*)\rho_0+b_*Z\rho_0Z$, where
$b_*=[1-J_0(B)]/2$ and $B\ge4Ah$. The bounds used for the
anchored sinusoid give $b_*\ge c_A h^2$ and
$1-b_*\ge c'_A>0$. In the absence of a midpoint intervention,
the state at the cut is exactly $\rho_0$. Independently
repreparing at the midpoint gives a channel to the cut
$\Lambda_*=(1-b_*){\rm id}+b_*\operatorname{Ad}Z$.

For any $d=1$ candidate use the same midpoint in all settings,
with its reduced state $\rho$ and its subsequent channel
$\Lambda_0$. Mix finite experiments measuring the midpoint
state, tomographing $\Lambda_0$ by re-preparing, and checking
the unperturbed cut echo. If the squared Hellinger gap of the
mixture is $\gamma<c b_*$, the midpoint orthogonal-outcome
probability differs from its target value $b_*v_\psi$ by
$O(\sqrt{b_*\gamma}+\gamma)$ by comparing square roots.
The two midpoint off-diagonal coordinates can be tested by
superposition projections with errors $O(\sqrt\gamma)$.
Their target values are $O(b_*)$, so the determinant error
is $O(\sqrt{b_*\gamma}+\gamma)$. Since
$\det\rho_*=b_*(1-b_*)v_\psi$, this forces
$\lambda_{\min}(\rho)\ge c_1 b_*$. The midpoint-to-cut
tomography gives $\|\Lambda_0-\Lambda_*\|_\diamond=O(\sqrt\gamma)$.
Hence the positive effect
$\Lambda_0^\dagger(\Id-\rho_0)$ has trace at least $1/2$,
using the unitality of $\Lambda_*$. It follows that the
candidate's unperturbed cut failure probability is at least
$c_1b_*/2$, compared with zero for the target. Therefore the
same mixture has squared gap of order at least $h^2$ in both
cases. Using Eq.~\eqref{eq:finite-hellinger} and the previously
established $h^{-2}$ necessary bound gives the second power.
This experiment uses the cut as its last readout and needs
no access to the end anchor.

\section{Excitation transfer and quantum prediction}
\label{app:quantum}

\subsection{Short-window certification of a single spin}
\label{app:spin-cert}

Let $a=t/2$ and $s=(|g|a)^2$. Prepare a Bell pair at $-a$,
apply $Z$ to the probe at $-a/2$, and project onto the ideal
$Z$-rotated pair at the cut. Use the complementary probability
$e$ as the echo error. Two further settings prepare a ground or
excited probe at $-a$, omit the flip and measure at the cut.
Write $u,v$ for the upward and downward transition probabilities.
All three settings use the same ground-state replacement.
Since $ZHZ=-H$, ideal timing gives $e=u=0$ and
$v=\sin^2(ga)$. With errors at most $ct$ the two exchange
durations in the echo differ by at most $3ct$, so
$e\le(3gct)^2$ by the unitary norm bound. The other settings
still have $u=0$ and $v$ between $s/2$ and $2s$ for small
fixed $c$ and sufficiently small $t$.

For a dimension-one candidate write the two qubit Bloch maps
as $x\mapsto A_i x+b_i$. A repeatable clock lets the unflipped
channel factor at the same intermediate time. Each $A_i$ is a
contraction. If $R$ is the rotation of the flip, the Bell
overlap gives
$\Tr(R^\top A_2 R A_1)=3-4e$ by the Pauli expansion.
The trace is at most the sum of the singular values of either
$A_i$, hence $s_{\min}(A_i)\ge1-4e$. Positivity on the Bloch
ball implies $\norm{b_i}\le4e$: for $e<1/4$ use a unit input
whose image under $A_i$ points along $b_i$, and otherwise use
$\norm{b_i}\le1$. Thus
\[
 |v-u|\le\norm{A_2b_1+b_2}\le8e .
\]
Accept the spin if the empirical values of $e,u$ are each
below $s/128$ and that of $v$ exceeds $s/4$. Choose $c$ so
the true echo error is below $s/256$. Every candidate has
either $e$ or $u$ at least $s/64$, or $v\le9s/64$.
Binomial tail bounds now give the desired errors with $O(1/s)$
runs per setting. Conversely the uncoupled realization has
one-run TV error $O(s)$ on the full window, so transcript
coupling requires $\Omega(1/s)$ runs even at exact timing.

\subsection{Uniform truncation of vacuum-damped modes}
\label{app:vacuum-trunc}

Use one Fock space over
$\mathbb C^r\oplus L^2([0,T];\mathbb C^r)$ for the persistent modes
and vacuum input fields. The passive propagation on a time interval
$[s,t]$ is the second quantization of the one-particle input--output
map \cite{gardinercollett}. In channel $j$, an initial mode amplitude
$z_j(s)$ and input wavefunction $f_j$ give a final amplitude $z_j(t)$
and output wavefunction $g_j$ through
\begin{align*}
 \dot z_j(u)&=-(\lambda_j+\ii\omega_j)z_j(u)
             -\sqrt{2\lambda_j}\,f_j(u),\\
 g_j(u)&=f_j(u)+\sqrt{2\lambda_j}\,z_j(u),
 \qquad s\le u\le t .
\end{align*}
The map is the identity on field coordinates outside $[s,t]$.
The equality $\partial_u|z_j|^2=|f_j|^2-|g_j|^2$ shows norm
preservation. Given $z_j(t)$ and $g_j$, substitute
$f_j=g_j-\sqrt{2\lambda_j}\,z_j$ and solve backwards to obtain the
inverse. The integral solution is strongly continuous in the
interval endpoints. Second quantization gives strongly continuous
unitaries that compose on successive intervals and preserve the
total occupation $N$ of persistent modes and fields. Later
intervals leave earlier outputs untouched.

Project the persistent modes to
$P_q=1_{\{\sum_j a_j^\dagger a_j<q\}}$ and put
$a_{j,q}=P_qa_jP_q$. The retained space has dimension
$\binom{q+r-1}{r}$. Let $U_0(t,s)$ denote the passive unitary
together with the uncoupled system propagation. For finite $q$, use
the bounded interaction $H_{{\rm int},q}=P_qH_{\rm int}P_q$ with
zero extension on the same Fock space. Its interaction-picture
Dyson expansion gives the strong limit of products applying
$H_{{\rm int},q}$ and $U_0$ successively on each mesh interval.
Indeed, in that picture the products use step approximations to
$U_0(u,s)^\dagger H_{{\rm int},q}(u)U_0(u,s)$. These converge
strongly almost everywhere and are uniformly bounded at fixed $q$,
so dominated convergence applies to each Dyson integral and its
summable norm bound.

On a step of length $\Delta t$, the persistent amplitude from vacuum
input is attenuated by $\ee^{-(\lambda_j+\ii\omega_j)\Delta t}$.
After tracing out the used field interval, this gives the same
channel as a vacuum beam splitter of transmissivity
$\ee^{-2\lambda_j\Delta t}$ followed by a phase rotation. The passive
action with fresh vacuum input cannot increase persistent occupation.
On the retained space it gives the amplitude-damping generator
$2\lambda_j\mathcal D[a_{j,q}]$ and free rotation at $\omega_j$.
This follows from the loss Kraus operators in
Appendix~\ref{app:ou}, with $\eta=\ee^{-2\lambda_j\Delta t}$.
The reduced step products converge in finite dimension to the
composable GKSL propagation with $H_{{\rm int},q}$ and these
losses. Thus the Fock-space dilation at cutoff $q$ implements the
compressed model on every free interval.

In the interaction picture of $U_0$, the active Hamiltonian
(compressed or uncompressed) obeys
\begin{equation}
 \|H_I(t)P_{N\le l}\|
   \le 2\sqrt{l+1}\sum_j\sup_u\|L_j(u)\|.
 \label{eq:vac-sector}
\end{equation}
This follows from the ladder bounds $\|a_jP_{N\le l}\|\le\sqrt l$ and
$\|a_j^\dagger P_{N\le l}\|\le\sqrt{l+1}$, and from preservation
of bath number by the passive picture. On an initial sector
$N\le l$, the order-$m$ Dyson term is bounded by
$\Lambda^m\sqrt{(l+m)!/l!}/m!$. The bounds are summable, and each
term agrees with the uncompressed term once $q>l+m$. This gives
strong convergence of the cutoff propagators uniformly on
subintervals on each finite-particle sector. The same estimate for
the reversed expansion gives strong convergence of their adjoints.
By density, the limits are mutually adjoint unitaries, are strongly
continuous, and obey the composition law. On finite-particle inputs
the series solves the interaction-picture equation with the full
$H_{\rm int}$, since one more factor bounded by
Eq.~\eqref{eq:vac-sector} leaves the series summable. Together with
the passive input--output map this constructs the untruncated
vacuum-damped evolution on the common Fock space. Tracing each
output interval gives its joint system--mode channel. On inputs
supported on persistent occupation at most $l$, a cutoff
$q\ge l+2$ agrees with the full dilation through first order in the
interaction on a short interval. The terms of order two and higher
give an $O(\Delta t^2)$ bound on the reduced trace-norm difference.
At continuity points of the coefficients, the full channel thus has
the stated Hamiltonian and loss generator on finite-occupation
inputs.

Retain the tester outcomes in orthogonal records and dilate its
local instruments on auxiliary registers. For a finite tree of
timed controls, take the union of its scheduled times and use
identity operations on branches that do not act at a given time.
These instruments and their controlled implementations act only
on the system and auxiliary registers, so the total occupation
estimate holds in the interaction picture that also includes the
tester controls. Equivalently one can round the selected times to
a common ordered mesh for finite tests with more general timing
choices. At fixed cutoff or for the full model, strong continuity
gives trace-norm convergence of the free propagations on each
conditional input state. Telescoping a finite number of operations
and using dominated convergence over the common control histories
gives convergence of the record laws. The occupation bound is
uniform in the mesh and in the recorded controls.

Starting in vacuum, the full and truncated dilations agree through
order $q-1$ in the chronological expansion. At order $j<q$, each product
visits only sectors $N\le j$, in which the two models have
identical active matrix elements. Iterating Duhamel from the
initial vacuum and leaving the remaining
propagation unexpanded gives a $q$th-order remainder. The
remaining evolution is norm preserving in the dilation.
For the full model first use this identity at any higher cutoff
$q'>q$. The first $q$ factors on vacuum are then the full ones.
Strong convergence of the remaining propagator and the integrable
sector bound allow $q'\to\infty$ under the ordered integral.
Equation~\eqref{eq:vac-sector} bounds the product of the first
$q$ couplings by
$(2\sum_j\sup_u\|L_j(u)\|)^q\sqrt{q!}$ on the vacuum input.
The ordered time integral has volume $T^q/q!$, so each remainder
is at most $\Lambda^q/\sqrt{q!}$ in vector norm. Strong continuity
and composition give the continuous point pairings of the full
model, including ordered coalescence of interventions.

The distance of the record laws is at most the purifying
vector difference, which proves Eq.~\eqref{eq:vacuum-trunc}.
The square-root probability vectors of two record laws have
Euclidean distance at most the purifying vector difference
by the reverse triangle inequality in each record sector.
This also gives $H^2\le2\Lambda^{2q}/q!$. In particular, a
single-mode target admits a common $d_0$-dimensional candidate
with $q=d_0$. Conditional affinities then give the necessary
sample bound $S_{*,n}\ge c_\alpha d_0!/\Lambda^{2d_0}$ for
$\Lambda>0$, whenever certification is possible. A sufficient
sample bound requires a test that resolves the discarded
excitation paths. Stirling's estimate and the count of retained
occupation vectors give the finite-accuracy dimension upper
bound in Proposition~\ref{prop:vacuum-trunc}.

\subsubsection{Pulse control in the vacuum dilation}

The occupation estimate also holds during the drives in
Eq.~\eqref{eq:control-shape}. Include their local unitaries in
$U_0$ on the enlarged system and detector space. They commute
with $N$ and preserve the norms of the conjugated $L_j$, so
Eq.~\eqref{eq:vac-sector} and the two remainder bounds still
apply. At cutoff $q$, remove the passive bath evolution and
work in the free system frame with the controls specified there.
The residual drift has norm at most $2\sqrt q\,B$ with
$B=\sum_j\sup_t\|L_j(t)\|$, since $\|a_{j,q}\|\le\sqrt q$.
Apply Eq.~\eqref{eq:control-error} at this cutoff and use
Eq.~\eqref{eq:vacuum-trunc} once for each protocol. For the full
vacuum model this gives
\begin{equation}
 \TV(p_{\rm pulse},p_{\rm pt})
 \le 4\Lambda^q/\sqrt{q!}+4\sqrt q\,B\sum_j\tau_j .
 \label{eq:vacuum-control}
\end{equation}
First increase $q$ to control the two truncation errors, then
shorten the pulses at this fixed $q$. This argument covers the
single Jaynes--Cummings mode and simultaneous or successive
coupling to several damped modes.

\subsection{Coherent transfer, simulation and prediction}
\label{app:jc-record}

We prove Theorem~\ref{thm:jc-record} and
Proposition~\ref{prop:jc-quantum}. The first step applies to
arbitrary modes in Proposition~\ref{prop:vacuum-trunc}.

\paragraph{Quantizing conditional states.}
Given a classical history $h$, let $\rho_h$ be the conditional
state of the persistent modes at the cut and let
$\bar\rho=\expect_h\rho_h$. Past output fields never return.
For a deterministic classical code $Q=Q(H)$, the loss is
$I(H;F\mid Q)\le I(H:M\mid Q)$, the average within-cell Holevo
information of these states. This bound also works if the
future output is kept quantum.

Let $p_k$ be the probability of total persistent occupation $k$
in $\bar\rho$. All Dyson orders below $k$ have zero projection
on occupation at least $k$. The unexpanded remainder estimate
above therefore gives
\[
 \sum_{j\ge k}p_j\le\Lambda^{2k}/k!
\]
uniformly in the protocol, including random settings. Put
$\delta=\sum_{k\ge q}p_k$. Pinch each state into the two blocks
below and above the cutoff (the upper block includes $q$).
The entropy gain lies between zero and the binary entropy of
the block probabilities, by copying the block flag isometrically
and using the entropy triangle inequality. Thus the original
conditional Holevo information is at most the pinched one plus
$h_2(\delta)$, by concavity. The flag itself adds at most another
$h_2(\delta)$. The upper block contributes at most its average
weight times the entropy of the normalized average upper block.
Dephasing in total occupation bounds this product by
\[
 \sum_{k\ge q}p_k
 \left[\log_2(1/p_k)+\log_2\binom{k+r-1}{r-1}\right].
\]
These bounds are finite by the factorial estimate, which also
justifies using the entropy identities in the full space.

Encode the normalized lower block to trace distance $\gamma$
in a net, assigning a fixed index when the block has zero weight.
A maximal separated set has size at most
$(1+2/\gamma)^{d_q^2}$ by the volume bound for disjoint balls
in the Hermitian trace norm. Within a cell each lower state is
within $2\gamma$ of its conditional average, also when weighted
by its lower-block probability. Entropy continuity
\cite{audenaert} bounds the lower contribution by
$h_2(2\gamma)+2\gamma\log_2 d_q$ for small $\gamma$.
With $\gamma=\eta^2$ and $q=\lceil4\ell/\log\ell\rceil$ all
loss terms sum to $o(\eta)$ by Stirling's formula. The code
cost is at most $O(d_q^2\ell)$, proving Eq.~\eqref{eq:mode-record}
for either encoding class. This argument controls the information
loss even when the alphabet of the future record grows.

\paragraph{Coherent writing and reading.}
For $m\ge1$ slots per side let $N=m+1$ be the input dimension.
Use equal slot lengths $\tau=t_0/m$, with $t_0>0$ strictly
shorter than either half-window and $|g|t_0<\pi/4$.
Fresh qubits enter the interaction
by local swaps, with the outgoing qubits stored locally. At the
cut replace the system by a ground-state qubit. Denote the
incoming past string with its last $i$ qubits excited and the
rest in the ground state by $\ket{w_i}$, $0\le i\le m$. Prepare
\[
 \ket{\Psi}=N^{-1/2}\sum_{i=0}^m\ket i_A\ket{w_i}.
\]
Discard the outgoing past qubits. All future inputs are in the
ground state. Keep their outgoing string $B$, and denote by
$\ket{b_i}$ the string with its first $i$ qubits excited.
All swaps, preparations and readouts use only the accessible
system and local ancillas. In particular, the reference $A$
never controls the read process.

Let $\mathcal T$ be the channel from the input string subspace
to $B$, and compress its output to the span of the $\ket{b_i}$
to define $\mathcal T_0$. Use the ordered string bases for the
matrix units $E_{ij}$. Excitation conservation gives
\begin{equation}
 \mathcal T_0(E_{ij})=
 u_i\overline{u_j} E_{ij}+
 \sum_{l=1}^{\min(i,j)}c_{ijl} E_{i-l,j-l},
 \label{eq:jc-triangular-channel}
\end{equation}
where
\[
 u_i=\prod_{k=1}^i[-\ii\sin(g\sqrt k\,\tau)]^2,\qquad u_0=1 .
\]
In fact the discarded past outputs and final mode must coincide
in the bra and ket when traced out. Their common total excitation
is $l$. For $l=0$ every incoming excitation must transfer at its
writing slot and the first $i$ reads must all succeed to give
$\ket{b_i}$. Each remaining slot acts on vacuum. This gives the
displayed coefficient, with $|u_i|=A_i$ of Eq.~\eqref{eq:jc-triangle}.
With vacuum damping the discarded systems also include all
outgoing field modes. Their total excitation enters $l$ in
exactly the same way. The $l=0$ path now requires vacuum output
throughout. In the sector with $k$ excitations the vacuum-to-vacuum
propagator acts in the basis $\ket{e,k-1},\ket{g,k}$ as
\[
 \exp\!\left[\tau
 \begin{pmatrix}
 -\lambda(k-1)&-\ii g\sqrt k\\
 -\ii g\sqrt k&-\lambda k
 \end{pmatrix}\right].
\]
Indeed each passive step projected onto vacuum output multiplies
occupation $j$ by $\ee^{-j\lambda\Delta t}$, and the active steps
preserve this two-dimensional sector. The product limit above
therefore gives the displayed exponential. Replace each factor
$-\ii\sin(g\sqrt k\,\tau)$ in $u_i$ by the off-diagonal entry
\[
 b_k(\tau)=-\ii g\sqrt k\,\tau\,
 \ee^{-\lambda(k-1/2)\tau}
 \frac{\sin(\Omega_k\tau)}{\Omega_k\tau},
\]
where $\Omega_k^2=g^2k-\lambda^2/4$, using the continuous value at zero and analytic continuation
for imaginary $\Omega_k$. Both write and read have this amplitude.
For $1\le k\le m$ the exponential is at least
$\ee^{-\lambda t_0}$ and the sine ratio is at least $2/\pi$.

Thus $|b_k(\tau)|\ge c\sqrt k/m$ with fixed $c>0$, and
\[
 \min_{0\le i<N}|u_i|\ge\exp[-C N\log(N+1)].
\]
The map $\mathcal T_0$ is triangular and invertible, so
$\mathcal T$ is injective as a linear map on the entire input
operator space.
The projection only selects matrix elements. The readout
below assigns a fair sign on its complement, retaining every run.

\paragraph{Two costs from one correlation matrix.}
Take the Hilbert--Schmidt orthonormal Hermitian basis $G_i$
of the off-diagonal subspace consisting of the symmetric
and antisymmetric combinations of matrix units divided by
$\sqrt2$ (with a factor $\ii$ for the antisymmetric ones).
There are $D=N(N-1)$ directions. Measure signs with mean
observables $G_i^\top$ on $A$ and $G_j$ on $B$, extending the
latter by zero. These are contractions with effects
$(I\pm G)/2$. The signs are unbiased because $\rho_A=\Id/N$
and $\mathcal T_0(\Id)$ is diagonal. Their correlation matrix is
\[
 C_{ij}=N^{-1}\Tr[G_j\mathcal T_0(G_i)] .
\]
The Choi pairing follows directly by expanding $\ket{\Psi}$.
On each unordered off-diagonal pair the leading complex multiplier
in Eq.~\eqref{eq:jc-triangular-channel} has real determinant
$|u_i u_j|^2$. Thus, for a window-dependent constant $C_0$,
\begin{equation}
 \begin{aligned}
 |\det C|&=N^{-D}\prod_{0\le i<j<N}|u_i u_j|^2\\
 &\ge\exp[-C_0 D N\log(N+1)] .
 \end{aligned}
 \label{eq:jc-det}
\end{equation}

For prediction, draw $\theta$ uniformly from $[-1,1]^D$
and use the single past observable
$D^{-1}\sum_i\theta_i G_i^\top$. Choose $j$ uniformly and
independently in the future. For past sign $X$ the vector of
future conditional means is $XC^\top\theta/D$. As in
Appendix~\ref{app:full-prediction}, the square-root measurement
bound of Eq.~\eqref{eq:pgm-loss} and the entropy of the transformed
cube give
\[
 (\ln2)I(H:Q)\ge
 D[\ell/2-\log D-O(1)]+\log|\det C| .
\]
Choosing $N=\lfloor c\ell/\log\ell\rfloor$ with a sufficiently
small fixed $c>0$ gives $\Omega(D\ell)$ for both encodings.
This matches the one-mode upper bound.

For simulation, the separate binary settings defining $C$ are
ordinary reset tests. Measure $A$ at the cut. By
Eq.~\eqref{eq:cut}, a candidate of dimension $d$ gives a matrix
of rank at most $d^2$ with operator norm error at most
$2D\varepsilon$. Since $\norm C\le D$ in operator norm, if
$d^2\le D/2$ at least half the singular values are at most
$2D\varepsilon$. For $\varepsilon<1/2$ this requires
\[
 |\det C|\le D^D(2\varepsilon)^{D/2}.
\]
Taking $N=\lfloor cL/\log L\rfloor$ for sufficiently small $c$
contradicts Eq.~\eqref{eq:jc-det}. Hence $d=\Omega(L/\log L)$.
Proposition~\ref{prop:vacuum-trunc} with $L_1=g\sigma_-$ and
$\lambda_1=\lambda$ gives the matching upper bound.

\paragraph{Preserving quantum outputs.}
Keep $A$ and $B$ before the two sign measurements. Their joint
state is $N^{-1}\sum_{ij} E_{ij}\otimes\mathcal T(E_{ij})$.
For an encoder isometry $A\to QE$, zero loss is equivalent to
$I(E:B\mid Q)=0$ by the chain rule. Exact recovery
\cite{fawzirenner} reconstructs $QE$ from $Q$ jointly with $B$.
Composing with a channel that inverts the isometry on its image
gives a decoder $\mathcal D$ with
\[
 [(\mathcal D\circ\mathcal E)\otimes{\rm id}](\rho_{AB})
 =\rho_{AB}.
\]
The $\mathcal T(E_{ij})$ are linearly independent by
Eq.~\eqref{eq:jc-triangular-channel}. Comparing coefficients
forces $\mathcal D\circ\mathcal E$ to fix every matrix unit.
Thus the encoder preserves a maximally entangled input with $R$
under decoding, giving $I(R:Q)=2\log_2 N$ by data processing
in both directions. The identity attains the bound, and
$I(R:Q)\le2\log_2\dim Q$ gives the dimension claim.
A measurement followed by a decoding channel would give a
separable state with $R$, excluding such recovery for $N\ge2$.

For $N=2$ the write and read slots may have different lengths.
Up to a known phase the channel is amplitude damping with
survival probability $p$. Indeed the transferred amplitude is
$b_1(a)b_1(b)$, with every other one-excitation branch
leaving an excitation in the discarded systems. In the basis
$\ket{00},\ket{01},\ket{10},\ket{11}$ put
$\ket{v_p}=\ket{00}+\sqrt p\ket{11}$. A Bell input gives
\[
 \rho_{AB}=\tfrac12[\op{v_p}+(1-p)\op{10}].
\]
The partial transpose has a block on $\ket{01},\ket{10}$ with
eigenvalues $1/2,-p/2$. The original state has eigenvalues
$(1+p)/2,(1-p)/2,0,0$, giving
\[
 I(A:B)=1+h_2(p/2)-h_2((1-p)/2).
\]
A classical encoder measures $A$. Refining its POVM to rank one
can only increase the retained information. Such a measurement
prepares an ensemble of pure inputs to the channel with average
$\Id/2$. A pure input with excited population $x$ gives output
determinant $p(1-p)x^2$ and entropy $f(2\sqrt{p(1-p)}x)$, where
$f(z)=h_2((1+\sqrt{1-z^2})/2)$. This function is convex:
with $u=\sqrt{1-z^2}$ its second derivative is
$(\operatorname{arctanh}u-u)/(u^3\ln2)$ in the interior.
The ensemble mean of $x$ is $1/2$, so Jensen's bound is attained
by measuring $A$ in the $X$ basis. Subtracting the resulting
maximum classical information from $I(A:B)$ yields
Eq.~\eqref{eq:jc-discord}. For $p=1$ the full quantum cost curve
is $(2-\eta)_+$ bits, achieved by flagged random erasure, since
$B$ itself purifies $A$ up to a local unitary.

\subsection{Several modes and finite intervention budgets}
\label{app:multi-jc}

Use the blocks of Sec.~\ref{sec:jc-record}. In each idle gap
the probe can be removed and the next input inserted by a
single swap. Schedule swaps at gap midpoints, including the first
preparation and final collection in the outer gaps. Take the
clock tolerance below half the shortest gap.
For each mode $j$ divide its write and read blocks into $m$
equal slots on the nominal clock. For a deviation at most $c/m$
with $c>0$ sufficiently small, every actual interaction duration
is in $[t_j/(2m),2t_j/m]$. For one continuously coupled mode
use the consecutive slots ending and beginning at the fixed
cut as above, taking the outer labels strictly inside the
window. Their durations obey the same bounds. Before the first
slot the probe and the mode are in the ground state. Subsequent
evolution after the last read has no effect on the saved outputs.

The tensor product of the single-mode inputs and separate
swaps implement a product of transfer channels. The outgoing
probes never return. Between the two blocks for mode $j$, its
no-emission amplitude at occupation $i$ is multiplied by
$\exp(-\lambda_j i s_j)$ over the waiting time $s_j$, up to a
free phase. Each emission reduces occupation. In
Eq.~\eqref{eq:jc-triangular-channel} replace the two equal
factors for excitation $k$ by the write and read amplitudes
at their actual durations. The estimate
$|b_k|\ge c_j\sqrt{k}/m$ holds for both, uniformly for
$k\le m$, by the displayed sine ratio and the bound on $t_j$.
The projected channel for a single mode is still triangular.
These same no-emission paths give the positive diagonal of
the counting experiment, using the last $i$ write slots and
the first $i$ read slots for each count $i$.

Write $N=(m+1)^r$. Order the matrix units of the tensor product
by the sum of the occupations of their two indices. In the image
of $E_{\bm i,\bm j}$ the leading coefficient is
$u_{\bm i}\overline{u_{\bm j}}$, with $u_{\bm i}$ the product
of the single-mode amplitudes including the waits. All other
terms subtract the same nonzero nonnegative vector from both
indices. In particular the diagonal and off-diagonal spaces
are separately invariant, and
\[
 \min_{\bm i}|u_{\bm i}|\ge\exp[-C_r m\log(m+1)] .
\]
The full transfer is injective. Applying the recovery argument
above to its maximally entangled input gives lossless cost
$2\log_2 N$ and minimum quantum output dimension $N$. Every
measurement on the past output incurs strictly positive loss.
For the binary measurements the determinant argument
of Eq.~\eqref{eq:jc-det} now gives, with $D=N(N-1)$,
\begin{equation}
 |\det C|\ge\exp[-C_r D m\log(m+1)] .
 \label{eq:multidet}
\end{equation}
Taking $m=\lfloor c_r\ell/\log\ell\rfloor$ in the cube bound
and $m=\lfloor c_rL/\log L\rfloor$ in the simulation bound,
respectively, proves Eq.~\eqref{eq:multi-rates} for sufficiently
small fixed $c_r$. The upper bounds follow from
Eqs.~\eqref{eq:vacuum-trunc} and \eqref{eq:mode-record}.
All lower bounds use a ground-state replacement at the cut.

\paragraph{Finite budgets.}
The protocol uses at most $2rm+O(r)$ interventions, since the
string measurements can be collected at the cut and the last
readout. At exact timing the injective transfer gives rank
$N^2$ by spanning local measurements on the two outputs.
Thus $d\ge N$. Conversely the joint excitation number starts
at zero. The exchange and free evolution conserve it, losses
can only decrease it, and a qubit operation can raise its support
by at most one. The cutoff at total mode occupation $n+1$
therefore implements all tests with $n$ interventions exactly,
using $\binom{n+r}{r}$ states. These bounds prove the first
claim of Corollary~\ref{cor:jc-budget}.

\paragraph{Samples and timing.}
Choose $m=\lceil C m_0\rceil$ so $d_0^2\le D/2$. All entries
of $C$ have modulus at most one. Its singular value at index
$d_0^2+1$ is at least $s=\exp[-C'_r m\log(m+1)]$, since otherwise
$|\det C|\le D^{d_0^2}s^{D-d_0^2}$ would contradict
Eq.~\eqref{eq:multidet} for large $C'_r$. Repeatability keeps
the same slots for every entry. Every candidate matrix has rank
at most $d_0^2$ even at its own allowed actual times. Estimate
each correlation to $s/(4D)$ and threshold the indicated singular
value at $s/2$. Entry errors give operator error at most $s/4$.
Hoeffding's inequality and a union bound cost
$O(D^4s^{-2}\log(2D^2/\alpha))$ runs. This proves the sufficient
sample bound and the lower timing bound uniformly over clocks.

For the reverse sample bound choose a total occupation cutoff
$q=\lfloor c_r m_0\rfloor$ fitting in $d_0$ dimensions.
Equation~\eqref{eq:vacuum-trunc} gives one-run TV error at most
$\exp[-c'_r m_0\log(m_0+1)]$ even for arbitrary finite tests.
Sequential coupling bounds the transcript error by the number
of runs times this quantity. Testing requires TV at least
$1-2\alpha$ even at exact timing. Finally, round each half-window
in order to a grid with $\lfloor c''_r m_0\rfloor$ intervals,
keeping the anchors. Its deviation is $O_r(1/m_0)$.
All operations at a common actual time compose to one instrument
with all outcomes retained. The finite-budget cutoff just proved
then fits in $d_0$ for small $c''_r$, and the same clock on the
target and the truncation makes their records identical. This
proves Eq.~\eqref{eq:jc-cert}.

\subsection{Partial transfer and predictive loss}
\label{app:partial-qib}

For an encoder $\mathcal E$ with loss at most $\eta$, let
$\pi=\Id/2$, $\omega=\mathcal E(\pi)$. The loss is the
conditional mutual information of the encoder environment and
$B$ given $Q$. It can only decrease under a measurement of $B$.
Measuring $X$ or $-Y$ on $B$ in the two-level state above gives
a fair sign and conditional states $\pi\pm\sqrt p P/2$ on $A$,
where $P=X$ or $Y$, respectively. For each such test the input
is diagonal in the $P$ basis. Equivalently one encodes a fair
eigenvalue $x$ in $\mathcal E((\Id+xP)/2)$ to predict a sign of
mean $x\sqrt p$.

The square-root measurement in Eq.~\eqref{eq:pgm-loss} is
measurement of $P$ after the common recovery
\[
 \mathcal D(W)=\tfrac12\mathcal E^*
  (\omega^{-1/2}W\omega^{-1/2})
\]
on the support of $\omega$, extended by preparing a fixed state
on the complement. Put $\mathcal N=\mathcal D\mathcal E$.
Then $\mathcal N(\pi)=\pi$ and
\[
 2p(1-t_P)\le4(\ln2)\eta,\qquad
 t_P=\tfrac12\Tr[P\mathcal N(P)] .
\]
On the normalized Choi state of $\mathcal N$ the two commuting
tests $P^\top\otimes P$ have expectations $t_P$. Their common
positive eigenspace is the input Bell line. Summing the failure
probabilities gives infidelity at most $z=2(\ln2)\eta/p$.
Both marginals are $\pi$. Dephasing in the Bell basis bounds
the joint entropy from above and hence for $z\le3/4$,
\[
 I(R:Q)\ge 2-h_2(z)-z\log_2 3 .
\]

For an achievable saving take Kraus operators
$\operatorname{diag}(\sqrt{1-q},1)$ and $\sqrt q\ket1\bra0$.
The output on $QB$ is supported on the orthogonal vectors
$\sqrt{1-q}\ket{00}+\sqrt p\ket{11}$ and $\ket{10}$,
with second weight $(1-p+q)/2$. On the purification one
sets $p=1$. The loss and cost are therefore
\begin{align*}
 \Delta_p(q)&=1-h_2((1-q)/2)-h_2((1-p)/2)\\
 &\quad+h_2((1-p+q)/2),\\
 C(q)&=1+h_2((1-q)/2)-h_2(q/2).
\end{align*}
For $0\le q\le1/4$,
$2\Delta'_p(q)=h_2'((1-p+q)/2)-h_2'((1+q)/2)$.
The arguments lie in $[(1-p_0)/2,5/8]$ and differ by $p/2$,
so the derivative is bounded above and below by positive
multiples of $p$. Taking $q=c_{p_0}\eta/p$ for small enough
$c_{p_0}$ gives loss at most $\eta$ and saving of order
$q\log(1/q)$. This proves Corollary~\ref{cor:partial-qib}.

\subsection{Unrestricted local preparation of quantum outputs}
\label{app:local-qib}

At $D_c=1$ all local tomographic probabilities factor, so
$\rho_{AB}$ is a product and the cost is zero. At $D_c>1$
the construction in Appendix~\ref{app:rank-cost} with one
direction and a fixed nonzero setting yields fair signs $X,Y$
of correlation $a>0$ after relabeling. Take source dimension
$n=4m$ for any sufficiently large integer $m$. Use $X$ to prepare the
two states $\rho_\pm=\sigma\pm\Delta$ of Eq.~(13) in
Ref.~\cite{songzong}, discard $X$, and take $B=Y$.
Conditioned on $Y$ the states are $\sigma\pm a\Delta$.
Only the quantum output reaches the encoder.

The loss is the mean relative entropy decrease for this
ensemble with reference $\sigma$. Universal recovery
\cite{junge} gives one decoder fixing the average after
encoding. For a relative entropy decrease $u$ in bits the
trace-norm error is at most $2\sqrt{1-2^{-u}}$. Averaging
and using linearity, the decoded channel has mean trace-norm
error $\delta\le2\sqrt{(\ln2)\eta}/a$ on $\rho_\pm$.
Here the decoder fixes the average $\sigma$, so the two output
errors for $\sigma\pm a\Delta$ are exactly $a$ times those for
$\rho_\pm$. Before imposing any Kraus rank restriction,
Eqs.~(30) and (40) of Ref.~\cite{songzong} bound
$\sum_j\min_z\norm{L_j-z\Id}_2^2$ by $4\cdot10^6 n\delta$,
where $L_j=\sigma^{-1/2}K_j\sigma^{1/2}$ for the decoded Kraus
operators, $n$ is the source dimension and the norm is
Hilbert--Schmidt. Trace preservation and minimization over
complex scalars give the entanglement infidelity
\begin{align*}
 1-\sum_j|\Tr\sigma K_j|^2
 &=\sum_j\min_z\norm{\sigma^{1/2}(L_j-z\Id)}_2^2\\
 &\le 4\cdot10^6 n\delta\norm{\sigma}_\infty .
\end{align*}
Since $\norm{\sigma}_\infty\le3/(2n)$ this is at most $1/4$
for sufficiently small fixed loss depending only on $a$.
For the decoded output $\widehat A$, data processing gives
$I(R:Q)\ge I(R:\widehat A)$. Both recovered marginal entropies
equal $S(\sigma)$. Dephasing in a basis containing the input
purification bounds the joint entropy from above and gives
\[
 I(R:Q)\ge2S(\sigma)-h_2(1/4)-\tfrac14\log_2(n^2-1).
\]
As $S(\sigma)\ge\log_2(2n/3)$ the cost diverges along this
family of local preparations.


\clearpage
\begin{thebibliography}{81}

\bibitem{access}
H. Wang,
Temporal-access resource theory for continuous process tensors,
\href{https://arxiv.org/abs/2610.13110}{arXiv:2610.13110}.

\bibitem{gutoski}
G. Gutoski and J. Watrous,
Toward a general theory of quantum games,
\href{https://arxiv.org/abs/quant-ph/0611234}{arXiv:quant-ph/0611234}.

\bibitem{chiribella08}
G. Chiribella, G. M. D'Ariano, and P. Perinotti,
Quantum circuit architecture,
\href{https://doi.org/10.1103/PhysRevLett.101.060401}
{Phys. Rev. Lett. \textbf{101}, 060401 (2008)}.

\bibitem{chiribella09}
G. Chiribella, G. M. D'Ariano, and P. Perinotti,
Theoretical framework for quantum networks,
\href{https://doi.org/10.1103/PhysRevA.80.022339}
{Phys. Rev. A \textbf{80}, 022339 (2009)}.

\bibitem{pollock18}
F. A. Pollock, C. Rodr\'iguez-Rosario, T. Frauenheim,
M. Paternostro, and K. Modi,
Non-Markovian quantum processes: Complete framework and efficient
characterization,
\href{https://doi.org/10.1103/PhysRevA.97.012127}
{Phys. Rev. A \textbf{97}, 012127 (2018)}.

\bibitem{milz}
S. Milz, F. Sakuldee, F. A. Pollock, and K. Modi,
Kolmogorov extension theorem for (quantum) causal modelling and
general probabilistic theories,
\href{https://doi.org/10.22331/q-2020-04-20-255}
{Quantum \textbf{4}, 255 (2020)}.

\bibitem{pollockmarkov}
F. A. Pollock, C. Rodr\'iguez-Rosario, T. Frauenheim,
M. Paternostro, and K. Modi,
Operational Markov condition for quantum processes,
\href{https://doi.org/10.1103/PhysRevLett.120.040405}
{Phys. Rev. Lett. \textbf{120}, 040405 (2018)}.

\bibitem{tarantoorder}
P. Taranto, F. A. Pollock, S. Milz, M. Tomamichel, and K. Modi,
Quantum Markov order,
\href{https://doi.org/10.1103/PhysRevLett.122.140401}
{Phys. Rev. Lett. \textbf{122}, 140401 (2019)}.

\bibitem{tarantostruct}
P. Taranto, S. Milz, F. A. Pollock, and K. Modi,
Structure of quantum stochastic processes with finite Markov order,
\href{https://doi.org/10.1103/PhysRevA.99.042108}
{Phys. Rev. A \textbf{99}, 042108 (2019)}.

\bibitem{white20}
G. A. L. White, C. D. Hill, F. A. Pollock, L. C. L. Hollenberg,
and K. Modi,
Demonstration of non-Markovian process characterisation and control
on a quantum processor,
\href{https://doi.org/10.1038/s41467-020-20113-3}
{Nat. Commun. \textbf{11}, 6301 (2020)}.

\bibitem{white22}
G. A. L. White, F. A. Pollock, L. C. L. Hollenberg, K. Modi,
and C. D. Hill,
Non-Markovian quantum process tomography,
\href{https://doi.org/10.1103/PRXQuantum.3.020344}
{PRX Quantum \textbf{3}, 020344 (2022)}.

\bibitem{wassner}
C. Wassner, J. Fuksa, J. Eisert, and G. A. L. White,
An operational continuum limit of quantum combs,
\href{https://arxiv.org/abs/2601.16974}{arXiv:2601.16974 [quant-ph] (2026)}.

\bibitem{fuksa}
J. Fuksa, C. Wassner, J. Eisert, and G. A. L. White,
Dilation theorem for continuum quantum stochastic processes,
\href{https://arxiv.org/abs/2609.35403}{arXiv:2609.35403}.

\bibitem{costashrapnel}
F. Costa and S. Shrapnel,
Quantum causal modelling,
\href{https://doi.org/10.1088/1367-2630/18/6/063032}
{New J. Phys. \textbf{18}, 063032 (2016)}.

\bibitem{allenetal}
J.-M. A. Allen, J. Barrett, D. C. Horsman, C. M. Lee, and R. W. Spekkens,
Quantum common causes and quantum causal models,
\href{https://doi.org/10.1103/PhysRevX.7.031021}
{Phys. Rev. X \textbf{7}, 031021 (2017)}.

\bibitem{giarmatzicosta}
C. Giarmatzi and F. Costa,
A quantum causal discovery algorithm,
\href{https://doi.org/10.1038/s41534-018-0062-6}
{npj Quantum Inf. \textbf{4}, 17 (2018)}.

\bibitem{crutchfield}
J. P. Crutchfield and K. Young,
Inferring statistical complexity,
\href{https://doi.org/10.1103/PhysRevLett.63.105}
{Phys. Rev. Lett. \textbf{63}, 105 (1989)}.

\bibitem{gu12}
M. Gu, K. Wiesner, E. Rieper, and V. Vedral,
Quantum mechanics can reduce the complexity of classical models,
\href{https://doi.org/10.1038/ncomms1761}
{Nat. Commun. \textbf{3}, 762 (2012)}.

\bibitem{thompson}
J. Thompson, A. J. P. Garner, J. R. Mahoney, J. P. Crutchfield,
V. Vedral, and M. Gu,
Causal asymmetry in a quantum world,
\href{https://doi.org/10.1103/PhysRevX.8.031013}
{Phys. Rev. X \textbf{8}, 031013 (2018)}.

\bibitem{elliott}
T. J. Elliott and M. Gu,
Superior memory efficiency of quantum devices for the simulation of
continuous-time stochastic processes,
\href{https://doi.org/10.1038/s41534-018-0064-4}
{npj Quantum Inf. \textbf{4}, 18 (2018)}.

\bibitem{berk}
G. D. Berk, J. Thompson, and M. Gu,
Isolating cause in a quantum world,
\href{https://arxiv.org/abs/2611.40329}{arXiv:2611.40329}.

\bibitem{bisio}
A. Bisio, G. M. D'Ariano, P. Perinotti, and M. Sedl\'ak,
Memory cost of quantum protocols,
\href{https://doi.org/10.1103/PhysRevA.85.032333}
{Phys. Rev. A \textbf{85}, 032333 (2012)}.

\bibitem{guo}
C. Guo,
Memory complexity of quantum processes,
\href{https://arxiv.org/abs/2203.01492}{arXiv:2203.01492}.

\bibitem{liu}
C. Liu, A. Yosifov, X. Wang, Z. Liu, and J. Sun,
Memory dimension detection in open quantum dynamics via pseudo-control,
\href{https://arxiv.org/abs/2609.40281}{arXiv:2609.40281}.

\bibitem{ib}
N. Tishby, F. C. Pereira, and W. Bialek,
The information bottleneck method,
\href{https://arxiv.org/abs/physics/0004057}{arXiv:physics/0004057} (2000).

\bibitem{stillib}
S. Still,
Information bottleneck approach to predictive inference,
\href{https://doi.org/10.3390/e16020968}
{Entropy \textbf{16}, 968--989 (2014)}.

\bibitem{grimsmo}
A. L. Grimsmo and S. Still,
Quantum predictive filtering,
\href{https://doi.org/10.1103/PhysRevA.94.012338}
{Phys. Rev. A \textbf{94}, 012338 (2016)}.

\bibitem{marzen}
S. E. Marzen and J. P. Crutchfield,
Nearly maximally predictive features and their dimensions,
\href{https://doi.org/10.1103/PhysRevE.95.051301}
{Phys. Rev. E \textbf{95}, 051301(R) (2017)}.

\bibitem{pasini}
S. Pasini, T. Fischer, P. Karbach, and G. S. Uhrig,
Optimization of short coherent control pulses,
\href{https://doi.org/10.1103/PhysRevA.77.032315}
{Phys. Rev. A \textbf{77}, 032315 (2008)}.

\bibitem{sanderresponse}
A. Sander, J. F. Kam, Gauthameshwar S., R. Wille, and K. Modi,
Quantum non-Markovian response spectra,
\href{https://arxiv.org/abs/2610.10684v2}{arXiv:2610.10684v2} (2026).

\bibitem{fawzi}
H. Fawzi, J. Gouveia, P. A. Parrilo, R. Z. Robinson, and R. R. Thomas,
Positive semidefinite rank,
\href{https://doi.org/10.1007/s10107-015-0922-1}
{Math. Program. \textbf{153}, 133--177 (2015)}.

\bibitem{lee}
T. Lee, Z. Wei, and R. de Wolf,
Some upper and lower bounds on PSD-rank,
\href{https://doi.org/10.1007/s10107-016-1052-0}
{Math. Program. \textbf{162}, 495--521 (2017)}.

\bibitem{holevo}
A. S. Holevo,
Bounds for the quantity of information transmitted by a quantum
communication channel,
\href{https://www.mathnet.ru/eng/ppi903}
{Probl. Inf. Transm. \textbf{9}, 177--183 (1973)}.

\bibitem{kubo}
R. Kubo,
Note on the stochastic theory of resonance absorption,
J. Phys. Soc. Jpn. \textbf{9}, 935--944 (1954),
\href{https://doi.org/10.1143/JPSJ.9.935}{doi:10.1143/JPSJ.9.935}.

\bibitem{anderson}
P. W. Anderson,
A mathematical model for the narrowing of spectral lines by exchange
or motion,
J. Phys. Soc. Jpn. \textbf{9}, 316--339 (1954),
\href{https://doi.org/10.1143/JPSJ.9.316}{doi:10.1143/JPSJ.9.316}.

\bibitem{cywinski}
{\L}. Cywi\'nski, R. M. Lutchyn, C. P. Nave, and S. Das Sarma,
How to enhance dephasing time in superconducting qubits,
\href{https://doi.org/10.1103/PhysRevB.77.174509}
{Phys. Rev. B \textbf{77}, 174509 (2008)}.

\bibitem{alvarez}
G. A. \'Alvarez and D. Suter,
Measuring the spectrum of colored noise by dynamical decoupling,
\href{https://doi.org/10.1103/PhysRevLett.107.230501}
{Phys. Rev. Lett. \textbf{107}, 230501 (2011)}.

\bibitem{bylander}
J. Bylander, S. Gustavsson, F. Yan, F. Yoshihara, K. Harrabi,
G. Fitch, D. G. Cory, W. D. Oliver, Y. Nakamura, and J.-S. Tsai,
Noise spectroscopy through dynamical decoupling with a superconducting
flux qubit,
\href{https://doi.org/10.1038/nphys1994}
{Nat. Phys. \textbf{7}, 565--570 (2011)}.

\bibitem{yuge}
T. Yuge, S. Sasaki, and Y. Hirayama,
Measurement of the noise spectrum using a multiple-pulse sequence,
\href{https://doi.org/10.1103/PhysRevLett.107.170504}
{Phys. Rev. Lett. \textbf{107}, 170504 (2011)}.

\bibitem{sza}
P. Sza\'nkowski, G. Ramon, J. Krzywda, D. Kwiatkowski, and
{\L}. Cywi\'nski,
Environmental noise spectroscopy with qubits subjected to dynamical
decoupling,
J. Phys.: Condens. Matter \textbf{29}, 333001 (2017),
\href{https://doi.org/10.1088/1361-648X/aa7648}
{doi:10.1088/1361-648X/aa7648}.

\bibitem{fink}
T. Fink and H. Bluhm,
Noise spectroscopy using correlations of single-shot qubit readout,
\href{https://doi.org/10.1103/PhysRevLett.110.010403}
{Phys. Rev. Lett. \textbf{110}, 010403 (2013)}.

\bibitem{norris}
L. M. Norris, G. A. Paz-Silva, and L. Viola,
Qubit noise spectroscopy for non-Gaussian dephasing environments,
\href{https://doi.org/10.1103/PhysRevLett.116.150503}
{Phys. Rev. Lett. \textbf{116}, 150503 (2016)}.

\bibitem{sung}
Y. Sung \textit{et al.},
Non-Gaussian noise spectroscopy with a superconducting qubit
sensor,
\href{https://doi.org/10.1103/PhysRevX.9.031022}
{Phys. Rev. X \textbf{9}, 031022 (2019)}.

\bibitem{anderssoncarlsson}
F. Andersson and M. Carlsson,
On general domain truncated correlation and convolution operators
with finite rank,
\href{https://doi.org/10.1007/s00020-015-2217-6}
{Integral Equations Operator Theory \textbf{82}, 339--370 (2015)}.

\bibitem{uo}
G. E. Uhlenbeck and L. S. Ornstein,
On the theory of the Brownian motion,
\href{https://doi.org/10.1103/PhysRev.36.823}
{Phys. Rev. \textbf{36}, 823 (1930)}.

\bibitem{dutta}
P. Dutta, P. Dimon, and P. M. Horn,
Energy scales for noise processes in metals,
\href{https://doi.org/10.1103/PhysRevLett.43.646}
{Phys. Rev. Lett. \textbf{43}, 646 (1979)}.

\bibitem{falco}
E. Paladino, L. Faoro, G. Falci, and R. Fazio,
Decoherence and $1/f$ noise in Josephson qubits,
\href{https://doi.org/10.1103/PhysRevLett.88.228304}
{Phys. Rev. Lett. \textbf{88}, 228304 (2002)}.

\bibitem{paladino}
E. Paladino, Y. M. Galperin, G. Falci, and B. L. Altshuler,
$1/f$ noise: Implications for solid-state quantum information,
\href{https://doi.org/10.1103/RevModPhys.86.361}
{Rev. Mod. Phys. \textbf{86}, 361 (2014)}.

\bibitem{budini}
A. A. Budini,
Conditional past-future correlation induced by non-Markovian dephasing
reservoirs,
\href{https://doi.org/10.1103/PhysRevA.99.052125}
{Phys. Rev. A \textbf{99}, 052125 (2019)}.

\bibitem{ding}
F. Ding, L. Qiu, and T. Chen,
Reconstruction of continuous-time systems from their non-uniformly
sampled discrete-time systems,
Automatica \textbf{45}(2), 324--332 (2009).
\href{https://doi.org/10.1016/j.automatica.2008.08.007}
{doi:10.1016/j.automatica.2008.08.007}.

\bibitem{garraway}
B. M. Garraway,
Nonperturbative decay of an atomic system in a cavity,
\href{https://doi.org/10.1103/PhysRevA.55.2290}
{Phys. Rev. A \textbf{55}, 2290 (1997)}.

\bibitem{tamascelli}
D. Tamascelli, A. Smirne, S. F. Huelga, and M. B. Plenio,
Nonperturbative treatment of non-Markovian dynamics of open quantum
systems,
\href{https://doi.org/10.1103/PhysRevLett.120.030402}
{Phys. Rev. Lett. \textbf{120}, 030402 (2018)}.

\bibitem{ratedist}
S. Salek, D. Cadamuro, P. Kammerlander, and K. Wiesner,
Quantum rate-distortion coding of relevant information,
\href{https://arxiv.org/abs/1704.02903}{arXiv:1704.02903} (2017).

\bibitem{nielsen}
M. A. Nielsen and I. L. Chuang,
Programmable quantum gate arrays,
\href{https://doi.org/10.1103/PhysRevLett.79.321}
{Phys. Rev. Lett. \textbf{79}, 321 (1997)}.

\bibitem{hillery}
M. Hillery, V. Bu\v{z}ek, and M. Ziman,
Probabilistic implementation of universal quantum processors,
\href{https://doi.org/10.1103/PhysRevA.65.022301}
{Phys. Rev. A \textbf{65}, 022301 (2002)}.

\bibitem{yang}
Y. Yang, R. Renner, and G. Chiribella,
Optimal universal programming of unitary gates,
\href{https://doi.org/10.1103/PhysRevLett.125.210501}
{Phys. Rev. Lett. \textbf{125}, 210501 (2020)}.

\bibitem{jc}
E. T. Jaynes and F. W. Cummings,
Comparison of quantum and semiclassical radiation theories with
application to the beam maser,
Proc. IEEE \textbf{51}, 89--109 (1963),
\href{https://doi.org/10.1109/PROC.1963.1664}
{doi:10.1109/PROC.1963.1664}.

\bibitem{pleasance}
G. Pleasance, B. M. Garraway, and F. Petruccione,
Generalized theory of pseudomodes for exact descriptions of
non-Markovian quantum processes,
\href{https://doi.org/10.1103/PhysRevResearch.2.043058}
{Phys. Rev. Research \textbf{2}, 043058 (2020)}.

\bibitem{woods}
M. P. Woods and M. B. Plenio,
Dynamical error bounds for continuum discretisation via Gauss
quadrature rules---a Lieb--Robinson bound approach,
J. Math. Phys. \textbf{57}, 022105 (2016),
\href{https://doi.org/10.1063/1.4940436}{doi:10.1063/1.4940436}.

\bibitem{brune}
M. Brune, F. Schmidt-Kaler, A. Maali, J. Dreyer, E. Hagley,
J. M. Raimond, and S. Haroche,
Quantum Rabi oscillation: A direct test of field quantization in a
cavity,
\href{https://doi.org/10.1103/PhysRevLett.76.1800}
{Phys. Rev. Lett. \textbf{76}, 1800 (1996)}.

\bibitem{hofheinz}
M. Hofheinz \textit{et al.},
Generation of Fock states in a superconducting quantum circuit,
\href{https://doi.org/10.1038/nature07136}
{Nature \textbf{454}, 310 (2008)}.

\bibitem{tongtrunc}
Y. Tong, V. V. Albert, J. R. McClean, J. Preskill, and Y. Su,
Provably accurate simulation of gauge theories and bosonic systems,
\href{https://doi.org/10.22331/q-2022-09-22-816}
{Quantum \textbf{6}, 816 (2022)}.

\bibitem{discord}
H. Ollivier and W. H. Zurek,
Quantum discord: A measure of the quantumness of correlations,
\href{https://doi.org/10.1103/PhysRevLett.88.017901}
{Phys. Rev. Lett. \textbf{88}, 017901 (2001)}.

\bibitem{henderson}
L. Henderson and V. Vedral,
Classical, quantum and total correlations,
\href{https://doi.org/10.1088/0305-4470/34/35/315}
{J. Phys. A \textbf{34}, 6899 (2001)}.

\bibitem{verstraete}
F. Verstraete and J. I. Cirac,
Continuous matrix product states for quantum fields,
\href{https://doi.org/10.1103/PhysRevLett.104.190405}
{Phys. Rev. Lett. \textbf{104}, 190405 (2010)}.

\bibitem{haegeman}
J. Haegeman, J. I. Cirac, T. J. Osborne, and F. Verstraete,
Calculus of continuous matrix product states,
\href{https://doi.org/10.1103/PhysRevB.88.085118}
{Phys. Rev. B \textbf{88}, 085118 (2013)}.

\bibitem{songzong}
W. Song and X.-L. Zong,
Quantum incompressibility with a binary classical reference,
\href{https://arxiv.org/abs/2612.03046v1}{arXiv:2612.03046v1} (2026).

\bibitem{junge}
M. Junge, R. Renner, D. Sutter, M. M. Wilde, and A. Winter,
Universal recovery maps and approximate sufficiency of quantum
relative entropy,
\href{https://doi.org/10.1007/s00023-018-0716-0}
{Ann. Henri Poincar\'e \textbf{19}, 2955--2978 (2018)}.

\bibitem{choi}
M.-D. Choi,
Completely positive linear maps on complex matrices,
Linear Algebra Appl. \textbf{10}, 285--290 (1975),
\href{https://doi.org/10.1016/0024-3795(75)90075-0}
{doi:10.1016/0024-3795(75)90075-0}.

\bibitem{stine}
W. F. Stinespring,
Positive functions on $C^*$-algebras,
Proc. Am. Math. Soc. \textbf{6}, 211--216 (1955),
\href{https://doi.org/10.2307/2032342}{doi:10.2307/2032342}.

\bibitem{hjw}
L. P. Hughston, R. Jozsa, and W. K. Wootters,
A complete classification of quantum ensembles having a given density
matrix,
Phys. Lett. A \textbf{183}, 14--18 (1993),
\href{https://doi.org/10.1016/0375-9601(93)90880-9}
{doi:10.1016/0375-9601(93)90880-9}.

\bibitem{frenkel}
P. E. Frenkel,
Integral formula for quantum relative entropy implies data processing
inequality,
\href{https://doi.org/10.22331/q-2023-09-07-1102}
{Quantum \textbf{7}, 1102 (2023)}.

\bibitem{qubitrecords}
H. Wang,
Probing temporal quantum correlations and boundary conformal data
with continuous qubit measurements, manuscript, Appendix B.5.

\bibitem{slepianprocess}
A. Zhigljavsky and J. Noonan,
First passage times for Slepian process with linear and piecewise
linear barriers,
\href{https://doi.org/10.1007/s10687-021-00406-6}
{Extremes \textbf{24}, 565--589 (2021)}.

\bibitem{nelson}
E. Nelson, The free Markoff field,
\href{https://doi.org/10.1016/0022-1236(73)90025-6}
{J. Funct. Anal. \textbf{12}, 211--227 (1973)}.

\bibitem{hoeffding}
W. Hoeffding,
Probability inequalities for sums of bounded random variables,
J. Am. Stat. Assoc. \textbf{58}, 13--30 (1963),
\href{https://doi.org/10.1080/01621459.1963.10500830}
{doi:10.1080/01621459.1963.10500830}.

\bibitem{unitarymoments}
K. Dykema and K. Juschenko,
Matrices of unitary moments,
\href{https://doi.org/10.7146/math.scand.a-15186}
{Math. Scand. \textbf{109}, 225--239 (2011)}.

\bibitem{boltepuiseux}
J. Bolte, A. Daniilidis, and A. Lewis,
The {\L}ojasiewicz inequality for nonsmooth subanalytic functions with
applications to subgradient dynamical systems,
\href{https://doi.org/10.1137/050644641}
{SIAM J. Optim. \textbf{17}, 1205--1223 (2007)}.

\bibitem{gardinercollett}
C. W. Gardiner and M. J. Collett,
Input and output in damped quantum systems: Quantum stochastic
differential equations and the master equation,
\href{https://doi.org/10.1103/PhysRevA.31.3761}
{Phys. Rev. A \textbf{31}, 3761--3774 (1985)}.

\bibitem{audenaert}
K. M. R. Audenaert,
A sharp continuity estimate for the von Neumann entropy,
\href{https://doi.org/10.1088/1751-8113/40/28/S18}
{J. Phys. A \textbf{40}, 8127--8136 (2007)}.

\bibitem{fawzirenner}
O. Fawzi and R. Renner,
Quantum conditional mutual information and approximate Markov chains,
\href{https://doi.org/10.1007/s00220-015-2466-x}
{Commun. Math. Phys. \textbf{340}, 575--611 (2015)}.

\end{thebibliography}
\end{document}